\documentclass[12pt,a4paper]{article}

\usepackage[T1]{fontenc}
\usepackage[utf8]{inputenc}
\usepackage{lmodern}
\usepackage[margin=2.5cm]{geometry}
\usepackage{amsmath,amssymb,amsthm}
\usepackage{graphicx}
\usepackage{booktabs}
\usepackage{array}
\usepackage{makecell}
\usepackage{hyperref}
\usepackage[table]{xcolor}
\providecommand{\doi}[1]{\href{https://doi.org/#1}{doi:~\nolinkurl{#1}}}
\usepackage{listings}
\usepackage{microtype}
\usepackage{authblk}
\usepackage{natbib}
\usepackage{algorithm}
\usepackage{algpseudocode}
\usepackage{caption}
\usepackage{subcaption}
\usepackage{longtable}
\usepackage{float}

\newtheorem{proposition}{Proposition}

\newcommand{\AMD}{\mathrm{AMD}}
\newcommand{\Rset}{\mathbb{R}}
\newcommand{\norm}[1]{\left\lVert#1\right\rVert}
\newcommand{\wchem}{\lambda}
\newcommand{\Rfull}{R^{\mathrm{ext}}}
\newcommand{\Rlf}{R^{\mathrm{LF}}}
\newcommand{\ellc}{L_{\mathrm{c}}}
\newcommand{\AMDr}{\AMD_{\lambda}}
\newcommand{\AMDlat}{\AMD_{\mathrm{lat}}}
\newcommand{\alat}{a_{\mathrm{lat}}}

\newcommand{\verifyref}[1]{{\color{red!70!black}\footnotesize\,[verify reference: \url{#1}]}}

\title{An Interpretable and Invertible\\
       Structure--Chemistry Distance for Crystals}

\author[1,*]{Rogério Almeida Gouvêa}
\author[1]{Anand Babu}
\author[1]{Anfal Anjum}
\author[1,2,*]{Gian-Marco Rignanese}
\affil[1]{Institute of Condensed Matter and Nanosciences, Université
          Catholique de Louvain, Louvain-la-Neuve, Belgium}
\affil[2]{WEL Research Institute, Avenue Pasteur 6, Wavre, Belgium}
\affil[*]{Corresponding authors: \href{mailto:rogeriog.em@gmail.com}{rogeriog.em@gmail.com};
          \href{mailto:gian-marco.rignanese@uclouvain.be}{gian-marco.rignanese@uclouvain.be}}

\date{}

\begin{document}
\maketitle

\begin{abstract}
Evaluating generative models of crystals relies on a distance between
structures, but the learned featurisers give distances that cannot be
decomposed and representations that cannot be inverted.  The augmented
average minimum distance (AAMD) framework adds chemistry, a lattice
block, and a scale--shape decomposition to the average minimum distance
(AMD) while keeping its exact invariances, and resolves every distance
into named blocks.  Among crystals sharing a formula with training
crystals, its metric representation $R$ detects copies with a ROC AUC
of $0.93$ against StructureMatcher, above the pointwise distance
distribution ($0.89$) and the AMD ($0.87$), and is the only tested
representation that varies linearly under strain, displacement, and
substitution.  A decoder reconstructs $64.9\%$ of test crystals from
the extended representation, $81.3\%$ with coordinates retrieved from
training crystals.  One representation is both an interpretable
distance and a decodable latent space, in which a flow-matching model
generates crystals as a first demonstration.
\end{abstract}

\section{Introduction}
\label{sec:intro}

Generative models for inorganic crystals are evaluated by the fraction
of their samples that are stable, unique, and novel with respect to a
training
set~\citep{xieCrystalDiffusionVariational2022,zeniGenerativeModelInorganic2025,negishiContinuousSUNStable2026}.
Novelty reduces to a distance between a generated crystal and the
training crystals.  The usual criterion, the StructureMatcher of
\texttt{pymatgen}~\citep{ongPythonMaterialsGenomics2013}, returns a
binary match that depends on heuristic tolerances, does not quantify
the degree of similarity, and can change under small coordinate
perturbations~\citep{negishiContinuousSUNStable2026}.  The continuous
SUN metric combines the element mover's
distance~\citep{hargreavesEarthMoverDistance2020} with the average
minimum distance (AMD)~\citep{widdowsonAverageMinimumDistances2022}.
The Transport Novelty Distance
(TNovD)~\citep{hagemannTransportNoveltyDistance2025} and the
coarse--fine transport distance
(CFTD)~\citep{hagemannRepresentationsPretrainedMachine2026} compare a
generated set with a training set by optimal transport in the feature
space of a graph neural network (GNN) or of MACE-MP-0b3
features~\citep{batatiaFoundationModelAtomistic2025}, and the
ecumetric~\citep{chornaHierarchicalUniversalOpen2026} distils universal
interatomic potentials into a distance for database stratification.

These proposals draw on two families of representation.  Analytic
isometry invariants such as the AMD and the pointwise distance
distribution (PDD)~\citep{widdowsonPointwiseDistanceDistributions2026}
are continuous and independent of the choice of unit cell by
construction, but treat all atoms as identical points, discard the
Bravais lattice, and entangle the length scale of a structure with the
shape of its neighbour-distance distribution.  Learned featurisers are
chemistry-aware and carry energetic information, but their invariances
are learned from training augmentations and hold approximately, and
their coordinates have no direct structural interpretation
(Table~\ref{tab:comparison}).

A distance that can be decomposed would state why two crystals differ,
as a change of scale, of neighbour-shell geometry, of lattice, or of
chemistry.  A representation that can be inverted would allow a sampled
or interpolated point to be mapped back to a crystal.
Existing invertible representations of crystals achieve inversion at the
cost of continuous geometry or
invariance~\citep{xiaoInvertibleInvariantCrystal2023,renInvertibleCrystallographicRepresentation2022},
and inversion of geometric descriptors requires the atom count or the
lattice as input~\citep{fungAtomicStructureGeneration2022,bohmFUCrIMODo2026}.  The learned
featurisers used to evaluate generators provide a distance but neither
of these two properties.  When both hold for one representation, the
space in which novelty is measured is also a space from which crystals
can be decoded.  The distance used to measure novelty also enters the
training of generative models.  The novelty reward of Chemeleon2, a latent
diffusion model fine-tuned by reinforcement learning, is the
$L^\infty$ AMD distance to structures of the same reduced
formula~\citep{parkGuidingGenerativeModels2026},
whose agreement with StructureMatcher copies is measured here (ROC AUC
$0.867$, against $0.928$ for the distance introduced below).

Here we introduce the augmented average minimum distance (AAMD)
framework.  AAMD factorises the AMD into a characteristic length and a
dimensionless shape vector, applies the same decomposition to the
primitive lattice recovered by linear algebra, augments neighbour
distances with elemental embeddings, and resolves the species-swap
degeneracy of pairwise chemical encodings with a Gaussian block built
from an absolute chemical coordinate.  The metric representation $R$
serves distance-based tasks, and the extended representation $\Rfull$
keeps composition and spatially resolved chemistry as separate blocks.
We establish the exact invariances and the completeness of the lattice
and composition blocks, use $R$ for a per-structure evaluation of six published
generators, show that a
decoder recovers the crystal from $\Rfull$ alone, and train a
flow-matching generator in $\Rfull$ as a demonstration of the latent
space.

\begin{table}[H]
\centering
\small
\setlength{\tabcolsep}{3.5pt}
\renewcommand{\arraystretch}{1.2}
\caption{Comparison of crystal-structure descriptors.  Invariance is
  separated into isometry (rotation, translation, reflection),
  permutation (atom relabelling), and supercell (choice of unit cell for
  the same crystal).  GNN denotes contrastively trained graph networks
  (TNovD, CFTD), and MLIP the pooled features of interatomic potentials
  (MACE-MP-0b3, ecumetric).  \checkmark~= property holds; $\times$~= does
  not hold; ``arch.''~= depends on the architecture and readout;
  ``pw.''~= piecewise Lipschitz (continuous, with neighbour re-ordering
  at shell boundaries; see Proposition~\ref{prop:continuity}); ``cut.''~= continuous within a fixed radial
  cutoff; ``pooled''~= depends on the pooling choice.  ``Determines
  Bravais'' means unique specification up to isometry in the
  infinite-spectrum limit.  ``Inverted to a structure'' means that a
  decoder recovering the crystal from the representation is demonstrated
  here.  Per-cell justifications, including SOAP and the Coulomb matrix,
  are in Supplementary Section~\ref{sec:supp_table_justification}.}
\label{tab:comparison}
\begin{tabular}{>{\centering\arraybackslash}m{0.30\textwidth}cccccc}
\toprule
Feature & $R$ & $\Rfull$ & AMD & PDD & GNN & MLIP \\
\midrule
Isometry invariant & \checkmark & \checkmark & \checkmark & \checkmark & \checkmark & arch. \\
Permutation invariant & \checkmark & \checkmark & \checkmark & \checkmark & \checkmark & \checkmark \\
Supercell invariant & \checkmark & \checkmark & \checkmark & \checkmark & arch. & arch. \\
Lattice info.\ retained & \checkmark & \checkmark & $\times$ & $\times$ & $\times$ & $\times$ \\
Chemical sensitivity & \checkmark & \checkmark & $\times$ & $\times$ & \checkmark & \checkmark \\
Continuous under\newline coord.\ perturb.\ & pw. & pw. & pw. & pw. & cut. & cut. \\
No structure-level training & \checkmark & \checkmark & \checkmark & \checkmark & $\times$ & $\times$ \\
Explicit scale--shape\newline decomposition & \checkmark & \checkmark & $\times$ & $\times$ & $\times$ & $\times$ \\
Species-swap resolution & \checkmark & \checkmark & $\times$ & $\times$ & arch. & arch. \\
Explicit composition info.\ & $\times$ & \checkmark & $\times$ & $\times$ & pooled & pooled \\
Determines Bravais lattice & \checkmark & \checkmark & $\times$ & $\times$ & $\times$ & $\times$ \\
Fixed dimension & \checkmark & \checkmark & \checkmark & $\times$ & pooled & pooled \\
Block-wise attribution & \checkmark & \checkmark & $\times$ & $\times$ & $\times$ & $\times$ \\
Inverted to a structure & -- & \checkmark & $\times$ & $\times$ & $\times$ & $\times$ \\
\bottomrule
\end{tabular}
\end{table}

\section{Results}
\label{sec:results}

\subsection{The AAMD framework}
\label{sec:representation}

\begin{figure}[H]
  \centering
  \includegraphics[width=\linewidth]{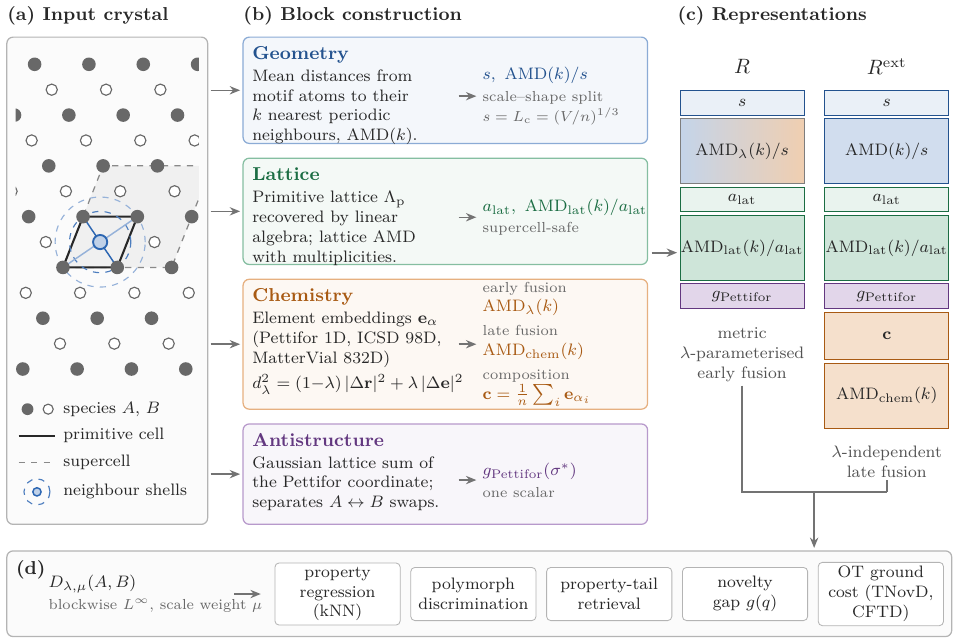}
  \caption{The AAMD framework.  (a) A periodic crystal is specified by
  its lattice, motif, and species.  The primitive cell (solid) and any
  supercell (dashed) describe the same crystal, and the neighbour
  shells around each motif site define the AMD.  (b) Four constructions
  produce the descriptor blocks, namely the geometric AMD with a
  scale--shape split, the lattice AMD on the recovered primitive lattice,
  chemical augmentation by elemental embeddings through the pair distance
  $d_\lambda$, and the Gaussian antistructure block.  (c) The metric
  representation $R$ (Eq.~\ref{eq:R}) combines geometry and chemistry
  in a single early-fusion block $\AMDr(k)/s$ (shaded), weighted by
  $\lambda$.  The extended representation $\Rfull$ (Eq.~\ref{eq:Rfull})
  keeps the geometric, compositional, and spatial chemical blocks
  separate and does not depend on $\lambda$; blocks at the same height
  are common to both.  (d) The distance $D_{\lambda,\mu}$
  (Eq.~\ref{eq:distance}) between representations is used for the
  evaluation and inversion tasks.}
  \label{fig:architecture}
\end{figure}

AAMD provides a compact metric representation, $R$, and an extended
representation, $\Rfull$ (Fig.~\ref{fig:architecture}).  $R$ uses a
chemical weight $\lambda$ to interpolate between geometric and chemical
similarity.  $\Rfull$ keeps geometric, compositional, and spatially
resolved chemical blocks separate and is not parameterised by
$\lambda$.  Both share the same periodic neighbour construction and
primitive-lattice recovery.

\paragraph{Chemical augmentation.}
\label{sec:chem_aug}
Each element $\alpha$ is represented by an embedding vector
$\mathbf{e}_\alpha \in \Rset^d$.  The augmented distance between atoms
$i$ (of element $\alpha$) and $j$ (of element $\beta$) is
\begin{equation}
  d_\lambda(i,j) = \sqrt{(1{-}\lambda)\,\|\mathbf{r}_i - \mathbf{r}_j\|^2
    + \lambda\,\|\mathbf{e}_\alpha - \mathbf{e}_\beta\|^2},
  \label{eq:daug}
\end{equation}
where $\lambda \in [0,1]$ is the chemical weight.  Substituting
$d_\lambda$ for the spatial distance throughout the AMD construction
(neighbour selection, sorting, and averaging) yields the chemically
augmented AMD, $\AMDr(k)$.  Because chemistry then takes part in the
neighbour ordering, we call this construction \emph{early fusion}.  In
\emph{late fusion} the neighbour list is fixed by spatial distance and
two AMD vectors are kept, one of spatial distances and one of embedding
distances to the same neighbours, averaged over neighbours at equal
distance (multiplicity averaging).  The elemental embeddings and the
fusion modes are described in Methods.

\paragraph{Metric representation $R$.}
\label{sec:Rcanon}
$R$ separates a characteristic length from the normalised AMD vector,
so that a uniform dilation changes only the scale entry, and adds the
same decomposition for the primitive lattice:
\begin{equation}
  R = \Bigl(\;
    \underbrace{s}_{\text{crystal scale}},\;\;
    \underbrace{\AMDr(k)/s}_{\text{crystal geometry}},\;\;
    \underbrace{\alat}_{\text{lattice scale}},\;\;
    \underbrace{\AMDlat(k)/\alat}_{\text{lattice geometry}},\;\;
    \underbrace{g_{\mathrm{Pettifor}}(\sigma^*)}_{\text{species-swap block}}
  \;\Bigr).
  \label{eq:R}
\end{equation}
Here $\AMDr(k)$ is the chemically augmented AMD of order
$k$~\citep{widdowsonAverageMinimumDistances2022}, $\AMDlat(k)$ is the
AMD of the primitive lattice $\Lambda_{\mathrm{p}}$ with multiplicities,
$s$ is the mean spacing $\ellc=(V/n)^{1/3}$ (Methods compares it with the
nearest-neighbour distance $a_0$), and $\alat=V_{\mathrm{prim}}^{1/3}$.
Both lengths scale linearly under a dilation and leave the normalised
blocks unchanged, and both are computed at $\lambda=0$.  $R$ denotes a
family of representations that differ in the elemental embedding,
$\lambda$, the order $k$, the block weights, and the norm.  The
reference formulation, used throughout unless stated otherwise, has
$k=50$, $\lambda=0.5$, the 832-dimensional MatterVial embedding, and the
$L^\infty$ distance (Methods).  The embedding is static and does
not adapt to the local coordination environment, and its nearly equal
pairwise distances on the unit sphere weaken the discrimination of
elements in the early-fusion chemical term, a sensitivity that
compression of the same embedding or a higher chemical weight restores
(Supplementary Section~\ref{sec:supp_formulations}).  Trained only on the occurrence
statistics of DFT-relaxed structures, it self-organises into the topology
of the periodic table, and it reaches a chemical-analogy accuracy of
$73.9\%$ top-1 against $43.5\%$ for the ICSD substitution vectors, which
are derived from experimental substitution statistics (Supplementary
Section~\ref{sec:supp_embeddings_part}).

\paragraph{Gaussian antistructure block.}
\label{sec:gaussian}
\label{sec:fusion}
For an equimolar binary $A_{n/2}B_{n/2}$, a global species swap
$A\leftrightarrow B$ preserves every augmented pairwise distance,
because the multiset of pairwise embedding distances is unchanged.  The
resulting degeneracy is exact at every size and every $\lambda$ and is
a property of pairwise-difference chemical encodings.  It is removed by
one block built from an absolute chemical coordinate.  With $p_i$ the
modified Pettifor coordinate of site $i$, $\bar p$ its site mean, and
$a_0$ the nearest-neighbour length,
\begin{equation}
  g_{\mathrm{Pettifor}}(\sigma^*) = \frac{1}{n}\sum_{i}\,
    \sum_{j,\,\text{images}}
    \exp\!\Bigl(-\,\frac{|\mathbf{r}_i - \mathbf{r}_j|^2}
      {(a_0\sigma^*)^2}\Bigr)\,(p_j - \bar{p}),
  \label{eq:gaussian}
\end{equation}
where the inner sum runs over all periodic images.  Because $p_j$
enters as an absolute value, the swap changes $g$.  The block is
isometry-invariant, permutation-invariant, supercell-safe, continuous,
and zero for a chemically uniform crystal.  A single width $\sigma^*=1$
resolves the degeneracy, and the reported experiments use five widths,
$\sigma^*\in\{0.25,0.5,1,2,4\}$.

\paragraph{Extended representation $\Rfull$.}
\label{sec:Rfull}
The extended representation exposes its chemical information in
separate blocks and does not depend on $\lambda$:
\begin{equation}
\begin{aligned}
  \Rfull = \Bigl(\;&s,\; \AMD(k)/s,\; \alat,\;
  \AMDlat(k)/\alat,\; g_{\mathrm{Pettifor}}(\sigma^*),\\
  &\underbrace{\mathbf{c}}_{\text{embedding composition}},\;
  \underbrace{\AMD_{\mathrm{chem}}(k)}_{\text{spatial chemical information}}
  \;\Bigr),
\end{aligned}
\label{eq:Rfull}
\end{equation}
where $\mathbf{c}=n^{-1}\sum_{i}\mathbf{e}_{\alpha_i}$ is the averaged
elemental embedding (NMF-30 compression) and $\AMD_{\mathrm{chem}}$ is
the late-fusion chemical AMD (PCA-15 compression).  At
$k=k_{\mathrm{lat}}=50$, $\Rfull$ has $187$ dimensions and is used for
the decoder and all reconstruction results.  $\Rfull$ retains, in
principle, the atom count from the density relation
\begin{equation}
  \left(\frac{\AMDlat(k)}{\AMD(k)}\right)^3
  \;\xrightarrow{k\to\infty}\; n,
  \label{eq:density-n}
\end{equation}
the elemental inventory from $\mathbf{c}$, the Bravais lattice from
$\AMDlat$, and spatial chemistry from $\AMD_{\mathrm{chem}}$.
Section~\ref{sec:completeness} tests the first three.

\paragraph{Primitive lattice recovery.}
\label{sec:primitive_recovery}
The lattice AMD is not supercell-safe on its own, because a supercell
introduces extra lattice vectors.  The primitive lattice is recovered by
linear algebra from the symmetry translations of the motif, without a
symmetry-detection library (Methods and Supplementary
Algorithm~\ref{alg:primitive}).  Its distance tolerance is the only
numerical tolerance in $R$.

\paragraph{Distances between structures.}
\label{sec:distance}
The block structure of $R$ admits several distances.  The general form
is
\begin{equation}
\begin{aligned}
 D_{\lambda,\mu}(A,B)^2 ={}&
 \mu(s^A-s^B)^2+
 \left\|\frac{\AMDr^A}{s^A}-\frac{\AMDr^B}{s^B}\right\|^2\\
 &+\mu(\alat^A-\alat^B)^2+
 \left\|\frac{\AMDlat^A}{\alat^A}-\frac{\AMDlat^B}{\alat^B}\right\|^2
 +(g^A-g^B)^2 ,
\end{aligned}
\label{eq:distance}
\end{equation}
where $\mu\ge0$ weights the length scales and $\|\cdot\|$ is the
$L^\infty$ norm unless stated otherwise.  The evaluation of generated
crystals uses the Chebyshev ($L^\infty$) distance on the log-scale tuple
$(\log s,\ \AMDr/s,\ \log\alat,\ \AMDlat/\alat,\ g)$, so that the block
with the largest difference sets the distance.  This is the distance
denoted $R$ below.  $R_{\mathrm{eucl}}$ is the Euclidean distance on the
same vector after $z$-scoring on the training reference.  Both are
metrics on $R$-equivalence classes.

\subsection{Invariances, continuity, and completeness}
\label{sec:properties}
\label{sec:properties_core}
\label{sec:isometry}

The invariance propositions hold for every formulation of $R$ and for
$\Rfull$, because every block depends on the positions only through
interatomic distances.

\begin{proposition}[Isometry and supercell invariance]
$R(S)$ is invariant under rigid motions of $S$, and under reflection up
to the chirality degeneracy of Section~\ref{sec:degeneracy}.  If $S'$ is
a supercell of $S$, then $R(S)=R(S')$ provided the primitive lattice is
recovered in both cases.
\end{proposition}

The crystal AMD is supercell-safe because a supercell multiplies the
motif without changing any atomic
environment~\citep{widdowsonAverageMinimumDistances2022}.  Over
$40{,}000$ crystal--supercell pairs from Alex-MP-20, including random
non-diagonal supercells, $R$ is unchanged to machine precision with
lattice recovery and changes by order unity without it (Supplementary
Section~\ref{sec:supp_e1}).

\paragraph{Continuity under perturbation.}
\label{sec:continuity}
\begin{proposition}[Continuity]
\label{prop:continuity}
The crystal scale, the crystal geometry block, and the Gaussian block
are continuous under perturbations of atomic positions and cell
parameters, including perturbations that enlarge the primitive cell.
Each is Lipschitz with a block-dependent constant, except at
shell-reordering events where the sorted-distance representation has a
piecewise-smooth kink.  A chemical block indexed by neighbour identity
is discontinuous at shell crossings unless multiplicity averaging is
applied.  The lattice scale and lattice geometry blocks are continuous
under perturbations that preserve the translation lattice.  When a
perturbation removes a translation subgroup of index $m$, the
primitive volume increases by the factor $m$ and the lattice blocks
change discontinuously.
\end{proposition}

A $2{\times}2{\times}2$ supercell perturbed above the recovery
tolerance therefore differs from its parent by $\ln 2$ in the logarithm
of the lattice scale $V_{\mathrm{prim}}^{1/3}$, while its crystal blocks
differ by an amount proportional to the perturbation.  Perturbation
statistics over $200{,}000$ displaced structures follow the proposition
block by block (Supplementary Section~\ref{sec:supp_e2}).

\subsection{Completeness and degeneracies}
\label{sec:degeneracy}

No descriptor built solely from interatomic distances is universally
complete, because distinct crystals can share the same per-site
distance lists.  Table~\ref{tab:obstructions} lists the known
obstructions and the block of $R$ that resolves each one, where a
resolution exists.

\begin{table}[H]
\centering
\caption{Degeneracy resolution matrix.  Each row is a known obstruction;
  each column is a block of the AAMD representation.  \checkmark\ =
  resolved, $\times$ = unresolved, $\sim$ = partially resolved, -- =
  not applicable.}
\label{tab:obstructions}
\small
\setlength{\tabcolsep}{3pt}
\begin{tabular}{p{0.15\textwidth}p{0.34\textwidth}ccccc}
\toprule
Obstruction & Mechanism & Geom.\ & Lat.\ & Chem.\ & Chem.\ & Gauss.\ \\
            &           & AMD   & AMD   & (early) & (late) & block  \\
\midrule
Species swap & pairwise differences invariant to label swap & $\times$ & $\times$ & $\times$ & $\times$ & \checkmark \\
Averaging loss & AMD averages sites, loses decoration & $\times$ & $\times$ & $\sim$ & $\sim$ & -- \\
Isospectral pair & identical $\theta$ series with all sites equivalent, so that the PDD rows coincide & $\times$ & $\times$ & $\times$ & $\times$ & $\times$ \\
Chirality & mirror preserves distances & $\times$ & $\times$ & $\times$ & $\times$ & $\times$ \\
\bottomrule
\end{tabular}
\end{table}

\paragraph{Species swap.}
\begin{proposition}[Species-swap degeneracy]
In an equimolar binary $A_{n/2}B_{n/2}$, a global species swap
preserves every pairwise embedding distance, so the chemical,
geometric, and lattice blocks of $R$ are invariant to the swap.  The
Gaussian block (Eq.~\ref{eq:gaussian}) encodes absolute chemistry, is
not swap-invariant, and resolves the degeneracy.
\end{proposition}

We generated the exact antistructure of all $8{,}516$ strictly
equimolar binaries in Alex-MP-20 by exchanging the two element labels
at fixed positions.  A StructureMatcher with
$\mathrm{ltol}=\mathrm{stol}=10^{-5}$ classifies $6{,}399$ pairs as
distinct crystals and $2{,}117$ as the same crystal relabelled, as in
rocksalt, where the exchange is a symmetry combined with a translation.
Without the Gaussian block all $8{,}516$ pairs are degenerate to machine
precision.  With it, all $6{,}399$ distinct pairs are separated and all
$2{,}117$ isometric pairs remain at zero distance to floating-point
precision (Supplementary Section~\ref{sec:supp_e4}).

\paragraph{Averaging loss, isospectral crystals, and chirality.}
The AMD averages the per-site rows of the PDD, so decorations with
identical site averages collide, and the inequivalent isospectral pair
of Wang and Torquato~\citep{wangCanOneHear2024} shares every block of
$R$ from $k=20$ to $k=2000$.  A crystal in one of the 65 Sohncke
groups~\citep{flackChiralAchiralCrystal2003} and its enantiomorph share
$R$ exactly.  The completeness of $R$ is therefore generic and not
universal (Supplementary Sections~\ref{sec:averaging_loss}
and~\ref{sec:supp_assignment_details}).

\paragraph{Lattice completeness and atom count.}
\label{sec:completeness}
\label{sec:schiemann}
The lattice and composition blocks are the parts of $\Rfull$ from which
the decoder of Section~\ref{sec:inversion} recovers the cell and the
composition.
\begin{proposition}[Lattice completeness]
The lattice component $(\alat,\AMDlat(k)/\alat)$ determines a
three-dimensional Bravais lattice up to isometry in the limit
$k\to\infty$.
\end{proposition}

The lattice AMD is the sorted list of lattice-vector lengths with
multiplicities, i.e.\ the representation numbers of the ternary
quadratic form of the lattice, and Schiemann's
theorem~\citep{schiemannTernaryPositiveDefinite1997} states that a
positive-definite ternary form is determined up to
$GL_3(\mathbb{Z})$ equivalence by its representation numbers.  We
reconstruct the cell from $\AMDlat(50)$ and the cell volume stored in
$R$, with seeds built from the successive minima of the length spectrum
and a least-squares fit over exactly enumerated lattice vectors.  On
$70{,}000$ Alexandria structures ($10{,}000$ per crystal system) the true
lattice is returned for $69{,}832$ structures ($99.8\%$).  For $143$
cells the fit converges to a different lattice that reproduces all 50
lengths and the volume to within $10^{-6}$\,\AA; these cells are
elongated ($a_{\max}/a_{\min}>3.5$), and their first 50 lattice vectors
do not fix the offset of the long axis.  With the 400 shortest lattice
vectors and the volume the true lattice is returned for all $70{,}000$
structures, consistent with the proposition, which holds as $k\to\infty$
(Supplementary Section~\ref{sec:supp_e5_full}).
\label{sec:density_n}
The atom count per primitive cell follows from a cumulative form of
Eq.~\ref{eq:density-n},
\begin{equation}
  \hat{n}(k) \;=\;
  \left[\frac{\sum_{j=1}^{k}\AMDlat(j)}
               {\sum_{j=1}^{k}\AMD(j)}\right]^3,
  \label{eq:cumsum-n}
\end{equation}
which rounds to the correct integer for $99.52\%$ of the same
$70{,}000$ structures at $k=200$ and for all but one at $k=2000$.

\paragraph{Composition injectivity.}
\label{sec:assignment_collisions}
Element counts are recovered from $\mathbf{c}$ by solving
$E^\top\mathbf{h}=n\mathbf{c}$ by non-negative least squares (NNLS)
followed by rounding, where $E$ is the compressed embedding matrix and
$\mathbf{h}$ the count vector.  Below 89 dimensions the system is
underdetermined, and recovery relies on the chemical sparsity of real
crystals.  On $100{,}000$ synthetic formulas (binaries to senaries,
$n\le20$) and $100{,}000$ real Alex-MP-20
compositions~\citep{omatgAlexMP20}, NMF-30 recovers the exact inventory
in $100\%$ of cases for MatterVial, while PCA-15 recovers only
$15.4\%$/$25.7\%$ (synthetic/real), because variance-maximising
directions are poorly aligned with the non-negative solver
(Supplementary Section~\ref{sec:supp_e5_full}).

\subsection{Attributing a distance to its blocks}
\label{sec:interpretability}

The $R$ distance is the maximum of differences between named blocks,
namely the crystal scale, the crystal shape per neighbour shell, the
lattice scale and shape, and the Gaussian chemistry block.  For every
pair of structures the block that sets the distance can be recorded,
and a distance can be read as a change of scale, of neighbour-shell
geometry, of lattice, or of chemistry.

Polymorph energetics shows what the attribution adds.  On 997
same-formula polymorph pairs the unweighted $R$ correlates only weakly
with $|\Delta E_{\mathrm{hull}}|$ (Spearman $\rho=0.20$, against
$0.70$ for the ecumetric and $0.68$ for projected MACE-MP-0b3
features).  Because the distance decomposes into named blocks, the
cause can be read directly.  The lattice-shape block sets the maximum
on $85\%$ of pairs, but primitive-cell aspect ratios change across
polytypes and cell settings without energetic meaning, and indeed this
block correlates at only $\rho=0.17$; the packing-density scale
$|\Delta\log\ellc|$, which does carry energetic meaning, reaches
$\rho=0.48$ on its own.  Down-weighting the lattice blocks and
equalising the neighbour shells is then a mechanical consequence of
the diagnosis rather than a fitted correction, and applied to the same
blocks without retraining it gives a held-out $\rho$ of
$0.563\pm0.064$ for the best variant (Supplementary
Section~\ref{sec:n5}).  A learned embedding, which returns a single
distance per pair, admits no such diagnosis; a weak correlation in
such a space can be changed only by retraining.  The remaining gap to
the interatomic-potential features reflects energetic information
learned from DFT energies and forces.

\subsection{Property locality and linearity}
\label{sec:locality_linearity}

Two further properties decide whether a distance can organise a crystal
database, namely whether neighbours in the space share properties, and
whether the space interpolates along physical paths.  Property locality
was measured by $k$-nearest-neighbour regression of 29 JARVIS-DFT
properties on a stratified $10{,}000$-structure subset (Supplementary
Section~\ref{sec:benchmarks}).  The best AAMD configuration, the matrix
fingerprint at full chemical weight, reaches a mean normalised error of
$0.455$, ahead of every classical descriptor.  It improves on both
Coulomb-matrix variants on 27 of 29 properties, on tensor-reduced SOAP
on 25 of 29, and on the XRD and lattice-only distances by about
$27$--$29\%$.  Only the two learned representations do better (GNN
Chamfer $0.416$, pooled MatterVial features $0.433$), whose node
embeddings adapt to the local environment.  The early-fusion
construction of $R$ reaches $0.540$ at its best chemical weight.

\begin{figure}[!htbp]
  \centering
  \includegraphics[width=\linewidth]{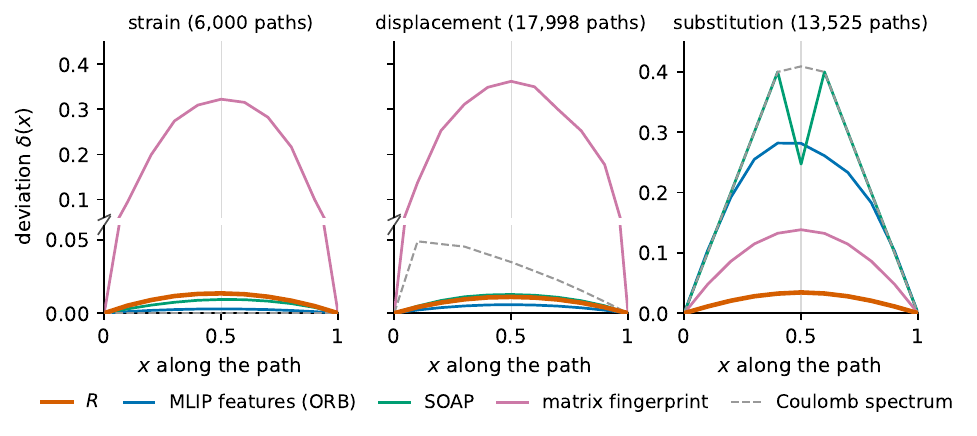}
  \caption{Deviation $\delta(x)$ of each representation from the straight
  line between the endpoint representations, along interpolation paths
  that vary one physical variable.  Lines are medians over the paths of
  each family.  On the
  strain and displacement panels the deviation axis is broken at $0.06$
  to resolve the small deviations.  The median deviation of $R$ stays below
  $0.04$ on all three families.  The interatomic-potential features are
  more linear than $R$ on both structural path families, and SOAP and the
  Coulomb spectrum on strain paths, but all three fail on substitution
  paths, where their deviation rises to a sharp peak that marks a
  discontinuous change of the representation; the matrix fingerprint
  deviates on all three families (Supplementary
  Section~\ref{sec:linearity}).}
  \label{fig:linearity}
\end{figure}

Linearity measures whether the representation of an interpolated
structure stays on the straight line between the endpoint
representations, along paths that vary one physical variable (strain,
displacement, fractional substitution; Supplementary
Section~\ref{sec:linearity}).  $R$ is the only tested representation
linear on every path family (median deviation $\delta\le0.034$,
Fig.~\ref{fig:linearity}; the remaining representations are compared in
Fig.~\ref{fig:supp_linearity_comparison}).  $\mu_1\nu_1$ SOAP lies
outside the comparison because its contraction is linear in species
populations by construction, as do representations that do not change
along a path (Supplementary Section~\ref{sec:linearity}).  The interatomic-potential features are more
linear on structural paths but fail substitution paths
($\delta=0.28$), composition models fail them entirely, and SOAP and the
Coulomb spectrum each fail one side, because chemistry enters all of
them either not at all or through channels that switch discontinuously.
In $R$ the geometric and chemical contributions enter each pair distance
before sorting, so no channel switches.  Uniform linearity is what makes
interpolation, and therefore the latent-space uses of
Section~\ref{sec:latent}, meaningful in this space.  The two tests
expose one trade-off.  Keeping geometry and chemistry in separate
channels favours locality, and combining them in the pair distances
favours linearity; the matrix fingerprint and the early fusion of $R$
sit on the two sides of this choice.

\subsection{Per-structure evaluation of generated crystals}
\label{sec:evaluation}

Evaluating a generative model requires three answers for each generated
structure, namely whether it reproduces a training crystal, how far it
is from a relaxed structure, and in which respect it differs from known
crystals.  StructureMatcher returns a binary match for a pair, and
distributional scores such as TNovD and CFTD aggregate a whole set into
one number.  We tested $R$ on 5{,}000 samples from each of six published
generators trained on MP-20 (MatterGen, DiffCSP, DiffCSP++, CDVAE, ADiT,
Chemeleon-DNG; xtalmet collection~\citep{negishiContinuousSUNStable2026}), on
5{,}000 structures of the MP-20 test split as a reference of DFT-relaxed
crystals, and on controlled copies of training structures.  The
reference set is the MP-20 training split ($27{,}136$ structures).

\begin{figure}[H]
  \centering
  \includegraphics[width=\linewidth]{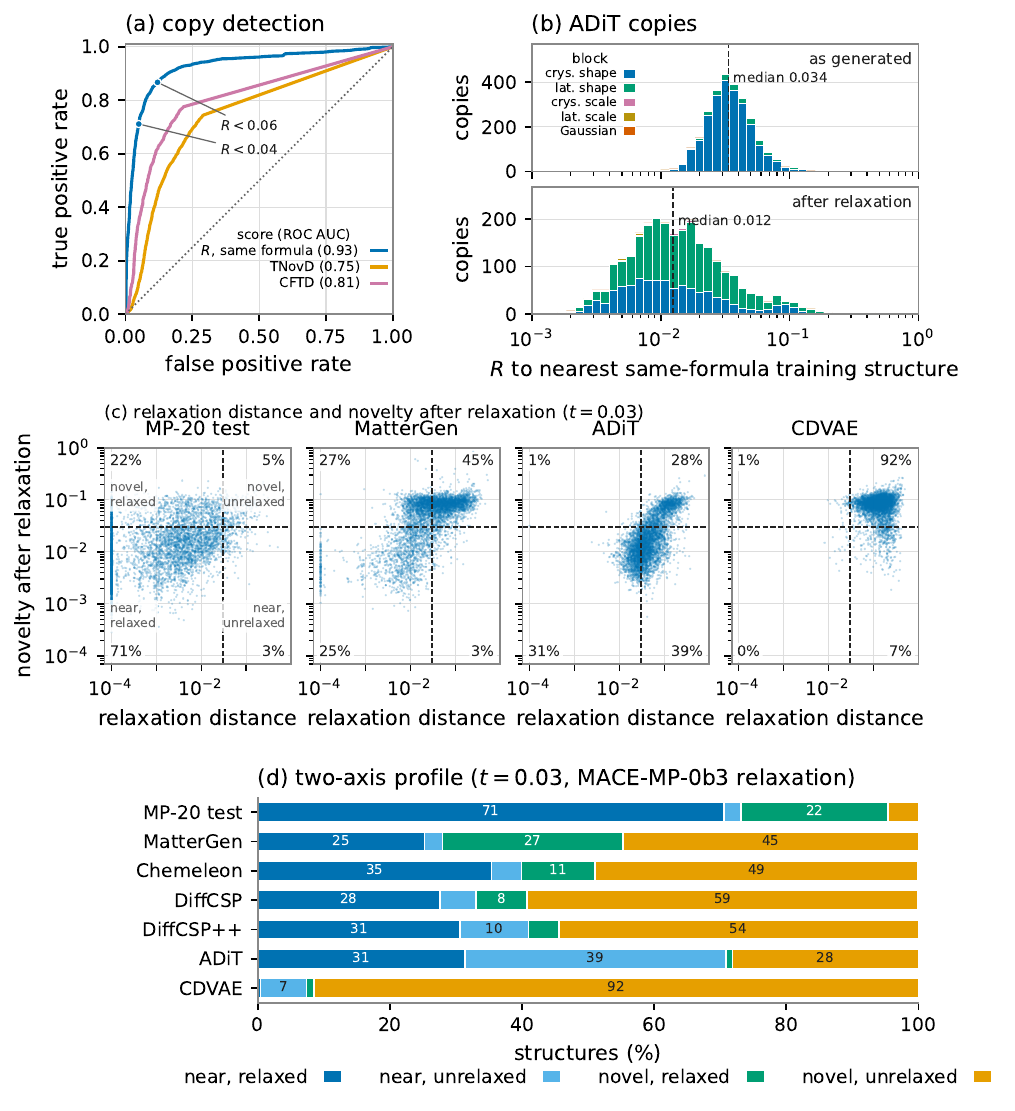}
  \caption{Per-structure evaluation of generated crystals with $R$ (MP-20
  training split as reference).  (a) ROC curves for copy detection against
  StructureMatcher labels on the $9{,}284$ structures that have a training
  structure of the same reduced formula.  $R$ is the distance to the
  nearest such training structure.  The TNovD (quantile calibration) and
  CFTD per-structure memorisation terms are scored on copies whose source
  lies in their reference subsets.  Areas under the curve are given in the
  legend, and dots mark the thresholds $R<0.04$ and $R<0.06$.  (b) Distance
  from each ADiT copy to the nearest training structure of the same
  formula, as generated (top) and after relaxation with MACE-MP-0b3
  (bottom).  Bars are stacked by the block of $R$ that sets the distance,
  and dashed lines mark the medians.  (c) Relaxation distance against
  novelty after relaxation for the MP-20 test split, MatterGen, ADiT, and
  CDVAE.  Dashed lines mark $t=0.03$.  Values below $10^{-4}$ are drawn at
  $10^{-4}$.  (d) Fraction of each set in the four groups at $t=0.03$
  for the MP-20 test split and the six generators ($5{,}000$ structures
  per set; values in Supplementary Table~\ref{tab:two_axis}).}
  \label{fig:evaluation}
\end{figure}

\paragraph{Copy detection.}
Copy detection tests the distance against the binary judgement of
StructureMatcher, and the validated detector then measures the
memorisation of each generator.  A copy in the sense of StructureMatcher
has the reduced formula of its source, so a structure cannot be a copy
unless a training structure has the same formula.  This excludes $73\%$
of the $35{,}000$ test and generated structures and alone separates
copies from non-copies with a ROC AUC of $0.93$.  The evaluation
therefore rests on the remaining $9{,}284$ structures, the filtered set
of Table~\ref{tab:copy_detection}, where every distance is taken to the
nearest training structure of the same formula.  Here composition is
fixed, and the distance must separate a distorted copy from a different
polymorph or atomic ordering of the same formula.  Reference labels come
from StructureMatcher (Methods) on every pair of a structure and a
training structure of the same formula ($17{,}392$ pairs) and identify
$5{,}129$ copies, $55\%$ of the filtered set.  On the filtered set $R$
reaches an AUC of $0.928$, against $0.894$ for the PDD, $0.867$ for the
AMD, $0.845$ for the ecumetric, and $0.83$ for the MACE-MP-0b3 features
and the GNN embedding of TNovD and CFTD (Fig.~\ref{fig:evaluation}a),
and each difference to $R$ lies outside the $95\%$ bootstrap interval
of zero.  The advantage concentrates near zero distance, where the
copies lie.  At the threshold where $90\%$ of the structures below it
are true copies, $R$ recovers $87\%$ of all copies, the PDD $36\%$, and
the other distances at most $28\%$.  The scale--shape decomposition
absorbs the uniform dilation of a distorted copy and the chemical
augmentation pushes same-formula structures with a different atomic
ordering away, so copies are captured before non-copies enter the
high-precision region.  The labels depend on the matcher tolerances,
and this dependence has a definite direction.  The PDD is the matrix
form of the AMD construction and retains every neighbour distance of
every atom, whereas $R$ keeps only the sorted AMD coefficients, so the
comparison is conservative for $R$.  With stricter tolerances (ltol
$0.1$, stol $0.15$, $3^\circ$), giving $4{,}471$ barely distorted
copies, fine geometric detail decides and $R$ ($0.920$) and the PDD
($0.919$) are not separated.  With looser tolerances (ltol $0.3$, stol
$0.5$, $10^\circ$) heavily distorted copies enter the labels, the
absorption of distortion decides, and $R$ reaches $0.921$ against
$0.862$ for the PDD.  Measured with this detector, the copy fractions
with bootstrap $95\%$ intervals are $54\%$ $[53, 55]$ for ADiT,
$14\%$ $[13, 15]$ for Chemeleon-DNG, $12\%$ $[11, 13]$ for
DiffCSP++, $10\%$ $[9, 11]$ for DiffCSP, $8\%$ $[7, 9]$ for
MatterGen, and $1\%$ $[1, 1]$ for CDVAE.  The MP-20 test split
itself contains $4\%$ $[3, 4]$ structures that match a training
structure, the background level for real crystals never seen in
training.

\begin{table}[H]
\centering\small
\caption{Copy detection against StructureMatcher on $35{,}000$ test and
generated structures ($5{,}129$ copies; labels from StructureMatcher on
every pair of a structure and a training structure of the same reduced
formula).  $R$ is the reference formulation ($k=50$, $\lambda=0.5$;
Methods).  Each distance is taken to the nearest training structure of
the same reduced formula (infinite when there is none).  Same formula
only: score $1$ when a training structure of the same formula exists.
Filtered: the $9{,}284$ structures with a same-formula training structure.
Intervals are $95\%$ bootstrap intervals ($1{,}000$ resamples).}
\label{tab:copy_detection}
\begin{tabular}{lccc}
\toprule
Distance & AUC, all & AUC, filtered & Recall at $90\%$ precision, filtered \\
\midrule
Same formula only & $0.930$ & -- & -- \\
$R$ (recommended) & $0.990$ & $0.928$ [$0.922$, $0.933$] & $0.87$ [$0.85$, $0.88$] \\
PDD ($k=100$) & $0.985$ & $0.894$ [$0.887$, $0.901$] & $0.36$ [$0.31$, $0.43$] \\
AMD ($k=100$) & $0.982$ & $0.867$ [$0.860$, $0.875$] & $0.09$ [$0.00$, $0.24$] \\
MACE-MP-0b3 features & $0.976$ & $0.828$ [$0.820$, $0.837$] & $0.28$ [$0.14$, $0.35$] \\
GNN embedding (TNovD, CFTD) & $0.976$ & $0.825$ [$0.816$, $0.833$] & $0.02$ [$0.00$, $0.11$] \\
ecumetric & $0.978$ & $0.845$ [$0.837$, $0.854$] & $0.14$ [$0.06$, $0.35$] \\
\bottomrule
\end{tabular}
\end{table}

\paragraph{Distorted copies.}
A graded distance records how far a copy is displaced from its source.
Copies generated by ADiT are displaced replicas of their sources,
lying at $R\approx0.03$ (median $0.034$, fewer than $0.1\%$ below
$0.01$), and the crystal-shape block sets this distance.  The copies
of Chemeleon-DNG are instead near-exact, with $60\%$ below $R=0.01$
(median $0.007$; Fig.~\ref{fig:evaluation}b).  After relaxation with
MACE-MP-0b3 (Methods) the fraction of ADiT structures matched by
StructureMatcher to their nearest training structure in $R$ rises from
$31\%$ to $52\%$, as distorted copies relax back onto the crystals
they derive from.  The relaxed ADiT structures have the lowest median
energy above hull of all generators ($0.024$~eV/atom against
$0.166$~eV/atom before relaxation), the stability of the training
crystals themselves.  A large part of the ADiT output therefore
consists of training crystals with distorted atomic positions.
StructureMatcher records only the copies within its tolerances; the
$R$ distance and its block attribution quantify every distortion.

\paragraph{Distance to the relaxed structure.}
All $35{,}000$ test and generated structures were relaxed with
MACE-MP-0b3.  The $R$ distance between a structure and its relaxed form
tracks the energy released by the relaxation, with a Spearman
correlation of $0.87$ over all structures and between $0.62$ (CDVAE)
and $0.97$ (MP-20 test) within each set.  MP-20 test structures move by
a median of $R=0.002$, the scale of a crystal already at its minimum.
The correlation holds across all formulations tested (Supplementary
Section~\ref{sec:supp_two_axis}).

\paragraph{Memorisation, relaxation, and novelty profile.}
Two distances place each generated structure on a map, both measured
relative to its relaxed form.  The relaxation distance, from the
structure to its relaxed form, asks whether the generator placed the
structure at a local minimum of the potential.  The novelty distance,
from the relaxed form to the nearest training structure, asks whether
what the structure becomes is already known.  Novelty is meaningful
only for structures already near their minima.  A structure far from
its relaxed form is a high-energy configuration rather than a crystal,
trivially far from every training structure, and what it becomes is
decided by the relaxation rather than by the generator.  With a
threshold $t$ on both axes, each structure falls into one of four
groups (Fig.~\ref{fig:evaluation}c,d): copies or near-copies, close to
training and already relaxed; distorted copies, close to training but
far from their relaxed form; novel candidates at a local minimum, far
from training and already relaxed; and structures far from both, which
are not crystals as generated.  The MP-20 test split calibrates the
map.  These are real relaxed crystals and nearly all sit at small
relaxation distance, but the train/test split is random over one
database, so most test structures share a structure type with training
structures without copying them.  $22\%$ $[21, 23]$ are novel and
relaxed, the level expected of real crystals not seen in training.
MatterGen exceeds this level with $27\%$ $[26, 29]$, Chemeleon-DNG and
the DiffCSP models produce $5$--$11\%$, and ADiT and CDVAE produce
$1\%$.  The map separates the reasons for these low rates.  ADiT
places $39\%$ of its output among distorted copies and a further
$31\%$ close to training at minima, so most of its output re-emits
training structures with or without displaced coordinates.  CDVAE
places $92\%$ far from training and far from relaxed.  Its output does
not overlap the manifold of relaxed crystals, and its apparent novelty
is the trivial novelty of high-energy configurations, not of crystals
the generator produced.  The ordering of the generators is the same
for $t$ between $0.02$ and $0.06$, and relaxing the first $500$
structures of each set with eSEN-30M-OMAT changes every group fraction
by at most three percentage points (Supplementary
Section~\ref{sec:supp_mlip}).  A set-level score does not make these
distinctions.  On the same raw sets the TNovD total with the published
GNN featuriser, one number per generator for which lower is better,
ranks ADiT first ($0.668$, against $0.682$--$0.815$ for the other
generators), although $54\%$ of the ADiT output reproduces training
crystals.  A distributional score compares distributions, and a
memorised distribution is close to the reference distribution by
construction, so copying is invisible to it.  Sets with a known
fraction of copies are analysed in Supplementary
Section~\ref{sec:supp_mixtures}.

\subsection{Inversion of \texorpdfstring{$\Rfull$}{R\_ext} to the crystal}
\label{sec:inversion}

\begin{figure}[H]
  \centering
  \includegraphics[width=\linewidth]{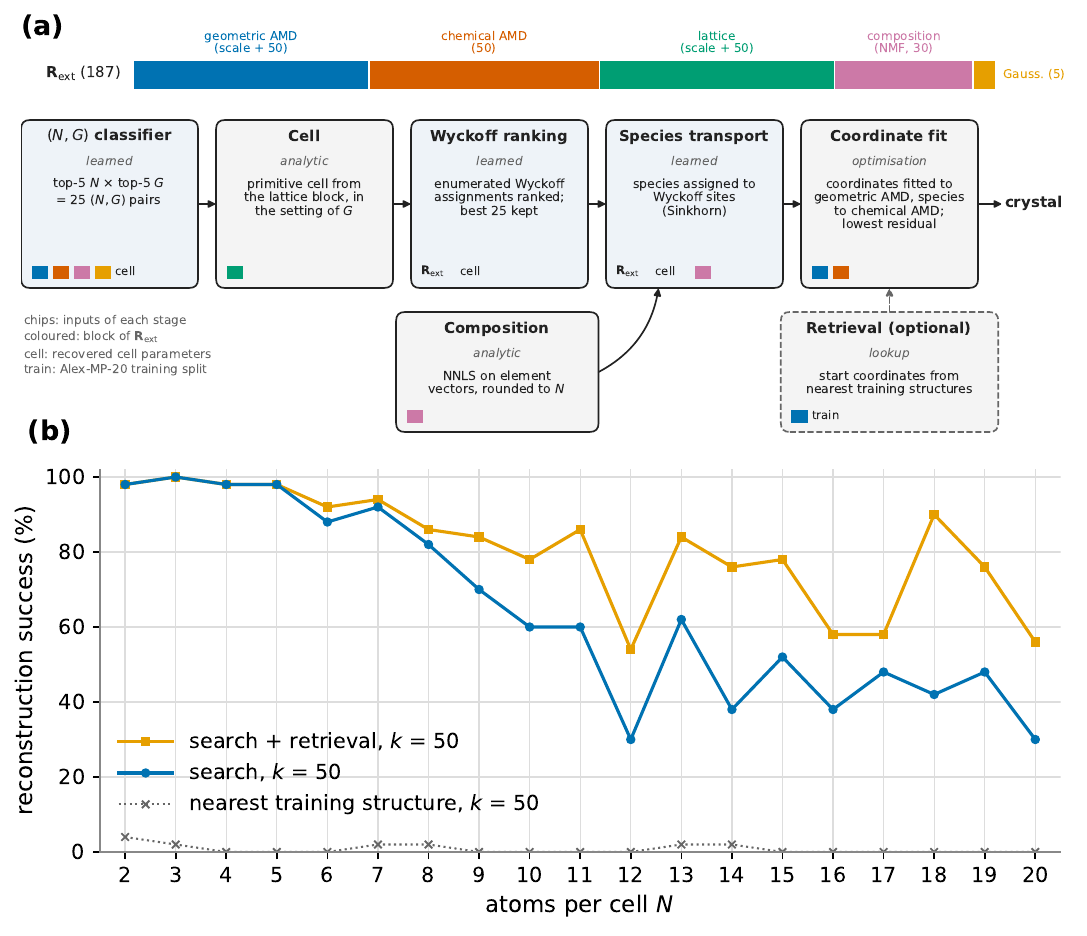}
  \caption{Inversion of $\Rfull$.  (a) Decoder
  stages and the information each one reads.  Coloured chips mark the
  blocks of $\Rfull$ ($k=50$, $187$ dimensions) used by each stage.  The
  $(N,G)$ classifier, the Wyckoff ranker, and the species transport head
  are learned models trained on the Alex-MP-20 training split.  The cell
  is recovered from the lattice block, and the composition by NNLS on the
  composition block.  The free coordinates are fitted to the geometric
  AMD block and the species scored against the chemical AMD block.  The
  optional retrieval initialiser supplies starting coordinates from the
  training structures nearest in the geometric AMD block.
  (b) Reconstruction success against the atom count $N$ ($50$ test
  structures per $N$) with the coordinate search alone and with retrieved
  starting coordinates.  The dotted line shows how often the nearest
  training structure in $\Rfull$ matches the test structure.}
  \label{fig:inversion}
\end{figure}

The lattice, atom-count, and composition blocks of $\Rfull$ determine
the cell, the atom count, and the species inventory of a crystal
(Section~\ref{sec:completeness}).  We tested whether the crystal itself
can be recovered from its $\Rfull$ vector alone with a decoder
that combines learned and analytic steps (Fig.~\ref{fig:inversion}a;
Methods).  A neural classifier predicts the atom count $N$ and the space
group $G$.  The primitive cell is recovered analytically from the lattice
block and expressed in the conventional setting of the predicted space
group.  A Wyckoff ranker scores the symmetry-compatible Wyckoff
assignments of each predicted $(N,G)$ pair, and a transport head assigns
species to the Wyckoff sites, with the composition recovered from the
composition block by NNLS.  The free coordinates of the $25$ best-ranked
candidates are fitted to the geometric and chemical AMD blocks, and the
candidate with the lowest residual is returned.  No information about the
target other than its $\Rfull$ vector enters any step.  The models were
trained on the Alex-MP-20 training split and evaluated on its test
split; the decoder of the MP-20 generation comparison of
Section~\ref{sec:latent} was retrained on MP-20 (Methods).
Supplementary Section~\ref{sec:supp_inv_literature} compares the inversion
of $\Rfull$ with invertible crystal representations and descriptor-inversion
methods.

\paragraph{Atom count, space group, and Wyckoff assignment.}
On the $65{,}915$ test structures with a recovered lattice, the classifier
predicts the atom count correctly for $99.67\%$ and the space group for
$94.68\%$.  The composition block raises space-group accuracy from
$83.0\%$ for $R$ to $94.7$--$94.9\%$ (Supplementary
Section~\ref{sec:supp_inv_representation}).  In the full pipeline,
evaluated on $950$ test structures ($50$ for each $N$ from $2$ to $20$),
the true
Wyckoff assignment is ranked first among all candidates of all predicted
$(N,G)$ pairs for $56.5\%$ of the structures and lies within the $25$
candidates passed to reconstruction for $91.1\%$.  The composition
recovered from the composition block equals the true composition for
$97.9\%$ of the evaluated structures.

\paragraph{Structure reconstruction.}
On these $950$ structures the decoder reconstructs $64.9\%$ to a
StructureMatcher match with the target (Methods) by the coordinate
search alone (Fig.~\ref{fig:inversion}b), from $98\%$ at $N=2$ to $30\%$
at $N=20$.  Returning the nearest training structure in $\Rfull$
without any decoding matches the target crystal in only $0.7\%$ of
cases, so the reconstruction does not reduce to a database lookup.  Of
the $333$ failures, $266$ occur in the coordinate stage, as a failed
coordinate search, the time limit, or a search stopped at a wrong
candidate whose geometric residual is already below the stopping
threshold.  The failures concentrate in this stage because the learned
stages before it rarely fail.  Nearly all structure types of the test
structures also occur in the training data, since the split is random
over one database.
A retrieval initialiser supplies starting coordinates for this stage
from the training structures that share the candidate's space group and
Wyckoff assignment and lie nearest in the geometric AMD block (Methods).
It transfers only free Wyckoff coordinates, which are refined against the
target $\Rfull$ in the target cell.  With it the rate is $81.3\%$, and
$123$ of the $178$ remaining failures are in the coordinate stage.  The
gain largely reflects structure types seen in training.  The analytic stages read lattice,
atom count, and composition from the fingerprint in every case; what
retrieval supplies is a starting point for the continuous coordinate
search, the stage in which these failures occur.  Retrieval initialises
well because nearest training structures are usually of the same
structure type.  For the same $950$ structures the nearest training
structure has the correct space group in $94.5\%$ of cases and the
correct Wyckoff assignment in $85.5\%$, but the retrieved coordinates
are those of a different compound of that type and supply only a
starting point for the search; the nearest training structure is
itself the target in only $0.7\%$ of cases.  The gain grows with the
number of free coordinates.  Of the $136$ structures with twelve or
more, the search alone reconstructs $5$ and retrieval $54$.  The gain
is not explained by overlap between the splits.  Restricting the
evaluation to the $916$ test structures with no StructureMatcher
duplicate in the training split, where retrieval cannot copy a true
answer, gives $81.3\%$ with retrieval and $64.5\%$ without it.

The failure modes of the decoder were examined on structure types absent
from or rare in training, on crystals produced by published generative
models, and with a coordinate solver that relaxes symmetric starts with an
interatomic potential (Supplementary Section~\ref{sec:supp_failure}).
For types absent from training the losses move from the coordinate stage
to the learned prediction of the space group and Wyckoff assignment.
With these given, the coordinate search reconstructs $53\%$ of
the unseen types, so $\Rfull$ retains most of the information needed to
reconstruct them.

\subsection{\texorpdfstring{$\Rfull$}{R\_ext} as a decodable latent space}
\label{sec:latent}

The vectors of $\Rfull$ that correspond to crystals are a small,
constrained subset of $\Rset^{187}$: the lattice block must be the
length spectrum of a real lattice, the composition block a non-negative
combination of element vectors, and the AMD blocks ordered sequences
consistent with a single geometry.  A generative model sampling in this
space therefore produces vectors that decode only approximately, and the
deviation from the nearest valid representation decides whether a sample
becomes a crystal.  The space differs essentially from the learned
latent space of a generative model.  Every coordinate has a physical
meaning, and a sampled vector is interpretable as the complete,
invariant description of a crystal before any decoding, so a sample can
be audited, filtered, and compared without reference to the model that
produced it.  The latent-space tests use the decoder restricted to
$N\leq12$, the easier end of the reconstruction problem, for which it
reconstructs $88\%$ of the evaluation structures with retrieval.  Two
samplers built from the training vectors alone, a Gaussian sampler and a
nearest-neighbour interpolation sampler, serve as baselines and yield
far fewer new crystals near the hull per sampled vector (Supplementary
Section~\ref{sec:supp_latent}).

A conditional flow-matching model (Methods) was trained on the
standardised $\Rfull$ vectors of the training split, conditioned on $N$,
and $1{,}320$ vectors were sampled, $120$ for each $N$ from $2$ to $12$.
The lattice block of the generated vectors is close to that of a valid
cell (median residual $0.068$, against $0.93$ for the Gaussian samples),
so the model has learned the lattice constraints of the space.  Their
median distance to the nearest training vector is $1.20$ times that of
unseen test crystals, where the interpolation samples score $0.51$ and
the Gaussian samples $2.86$.  The flow samples sit slightly outside the
training distribution, as real new crystals do, rather than inside it or
far from it.  A cell is recovered for every vector, and $1{,}289$ of the
$1{,}320$ vectors decode to a structure.

\paragraph{Comparison with published generators.}
The flow model and the published generators were scored with the same
criterion on their samples with $2\leq N\leq12$, relaxed with MACE-MP-0b3
under the same settings, with novelty taken against the union of the
Alex-MP-20 and MP-20 training splits (Table~\ref{tab:generators}).  Two
asymmetries shape the comparison.  The flow model produces a vector that
must still be decoded into a crystal structure, a step the
coordinate-space generators do not face, so the comparison of quality is
made conditional on a valid, ordered decode.  The flow model was trained
on MP-20 and on Alex-MP-20, so each block of Table~\ref{tab:generators}
compares generators trained on the same data, and the head-to-head
comparison is with MatterGen in both.  Among the samples of the flow
model trained on Alex-MP-20 that decode to a valid, ordered structure,
$72.4\%$ are new and $97.8\%$ unique, against $70.2\%$ and $99.9\%$ for
MatterGen trained on Alex-MP-20, and $68.6\%$ lie within $0.1$\,eV per
atom of the hull, against $81.8\%$.  Trained on MP-20, the flow model
gives $80.1\%$ new and $97.7\%$ unique structures, against $78.9\%$ and
$98.9\%$ for MatterGen trained on MP-20, and $32.2\%$ within $0.1$\,eV per atom of the hull, against $56.7\%$.  The hull distances of the
Alex-MP-20 samples have a Spearman correlation of $0.84$ with those of a
second interatomic potential (UMA).  Of the $308$ structures that are new
with respect to the Alex-MP-20 training split and lie within $0.1$\,eV
per atom of the Materials Project hull, $253$ have no match in the
LeMat-Bulk database (Supplementary Section~\ref{sec:supp_uma}).

The decoder also returns structures in which a Wyckoff orbit carries
more than one species, an output that generators assigning one species
to each site cannot produce.  Read as solid solutions and ordered
deterministically into small supercells (Methods), these decodes raise
the fraction of sampled vectors that give a valid, ordered structure
from $54.5\%$ to $95.0\%$.  Of all valid, ordered decodes after this
ordering, $82.5\%$ are new, $98.5\%$ unique, and $64.0\%$ within
$0.1$\,eV per atom of the hull; the ordered solid solutions seldom have
a training counterpart, which raises the novelty of the pool.  The rate
of new, unique, valid, ordered crystals within $0.1$\,eV per atom of
the hull is then $44.5\%$ per sampled vector and $46.8\%$ among the
valid, ordered decodes, against $22.5\%$ and $41.2\%$ for the raw decodes and $53.8\%$ for MatterGen trained on Alex-MP-20.  The six
published generators trained on MP-20 give $16.8$--$36.7\%$ per sample.
The remaining comparisons are given in
Table~\ref{tab:generators} and Supplementary
Section~\ref{sec:supp_generators}.

The yield depends on the amount of training data.  Trained on MP-20, a
considerably smaller database, flow model and decoder give $3.9\%$ per
sampled vector, because $30.1\%$ of the vectors decode to a valid, ordered
structure, against $54.5\%$ with Alex-MP-20, and fewer of these lie near
the hull.  Larger training databases would therefore raise the yield, as
would well-informed data augmentation that constrains the sampler towards
the region of valid crystals.  Reinforcement learning is a further route.
Chemeleon2, fine-tuned with novelty and interatomic-potential stability
rewards, reaches $80.5\%$ on Alex-MP-20~\citep{parkGuidingGenerativeModels2026},
and its novelty reward is the AMD distance to training structures with the
same composition.  $\Rfull$ supplies sharper signals of this kind.
The distance of a sampled vector to the nearest training vector, known
before decoding, predicts novelty after decoding with ROC AUC $0.78$,
against $0.71$ for the same distance on the geometric AMD block alone.
After decoding, the distance in $R$ to the nearest training structure
with the same reduced formula gives $0.986$, against $0.968$ for the AMD
(paired bootstrap, $p<0.001$).  Used
as rewards, these quantities could guide reinforcement-learning
fine-tuning of the sampler.

\begin{table}[H]
\centering\small
\caption{Generation in $\Rfull$ against published generators ($2\leq N\leq12$
after primitive reduction; relaxation with MACE-MP-0b3 and energy above
the Materials Project hull as in Section~\ref{sec:evaluation}).  Rate is
the fraction of samples (for the flow model, of sampled vectors) that
give a new, unique, valid, ordered crystal within $0.1$\,eV per atom of
the hull, where new means matched to no structure of the Alex-MP-20 or
MP-20 training splits.  Rate,
valid ordered: the same among the samples that are valid and ordered
(for the flow model, decoded to a valid, ordered structure).  New vs own
training is the fraction of samples matched to no structure of the
model's own training split.  Published MP-20 rows are the xtalmet sample
sets.  Flow model: coordinate search, temperature $0.4$ (Alex-MP-20) and
$0.6$ (MP-20, selected by the same rule), $120$ vectors per $N$, decoded
with a decoder trained on the same data.  Sample counts, $N$-balanced
rates, and the full set of criteria are given in Supplementary
Section~\ref{sec:supp_generators}.
$^{a}$Released samples of the model after reinforcement
learning with novelty and interatomic-potential stability rewards.
$^{b}$Samples drawn here from the released Alex-MP-20 checkpoint.
$^{c}$Each Wyckoff orbit decoded with a single species.
$^{d}$Disordered decodes read as solid solutions and ordered
deterministically into small supercells.}
\label{tab:generators}
\setlength{\tabcolsep}{4pt}
\begin{tabular}{lcccc}
\toprule
Generator & Valid, ordered & New vs own & Rate & Rate, valid \\
 & (\%) & training (\%) & (\%) & ordered (\%) \\
\midrule
\multicolumn{5}{l}{\emph{Trained on MP-20}} \\
MatterGen & $100.0$ & $90.2$ & $36.7$ [$35.2$, $38.2$] & $36.7$ \\
DiffCSP & $100.0$ & $86.7$ & $32.7$ [$31.1$, $34.3$] & $32.7$ \\
DiffCSP++ & $100.0$ & $85.5$ & $21.6$ [$20.2$, $23.0$] & $21.6$ \\
CDVAE & $99.9$ & $98.9$ & $35.3$ [$33.8$, $36.8$] & $35.3$ \\
ADiT & $99.1$ & $34.6$ & $16.8$ [$15.5$, $18.0$] & $16.9$ \\
Chemeleon-DNG & $99.9$ & $81.8$ & $32.0$ [$30.4$, $33.5$] & $32.0$ \\
Chemeleon2 (RL)$^{a}$ & $100.0$ & $96.9$ & $49.3$ [$47.6$, $51.0$] & $49.3$ \\
Flow in $\Rfull$ & $30.1$ & $95.6$ & $3.9$ [$2.9$, $4.9$] & $12.8$ \\
\midrule
\multicolumn{5}{l}{\emph{Trained on Alex-MP-20}} \\
MatterGen$^{b}$ & $100.0$ & $70.6$ & $53.8$ [$52.3$, $55.3$] & $53.8$ \\
Chemeleon2 (RL)$^{a}$ & $100.0$ & $97.4$ & $80.5$ [$79.1$, $81.8$] & $80.5$ \\
Flow in $\Rfull$ & $54.5$ & $83.1$ & $22.5$ [$20.2$, $24.8$] & $41.2$ \\
Flow, one species per site$^{c}$ & $64.2$ & $48.5$ & $26.9$ [$24.5$, $29.3$] & $41.9$ \\
\midrule
Flow, solid-solution ordering$^{d}$ & $95.0$ & $81.7$ & $44.5$ [$41.8$, $47.2$] & $46.8$ \\
\bottomrule
\end{tabular}
\end{table}

\section{Discussion}
\label{sec:discussion}

The AAMD framework adds chemical identity, lattice information, and an
explicit scale--shape decomposition to the AMD while keeping its
analytic invariances.  It adds two properties that the learned
featurisers used to evaluate generators do not have, attribution and
invertibility.  Because $R$ is built
from named blocks, the block that sets a distance can be read for every
pair.  On polymorph pairs the attribution showed why the unweighted
distance correlates weakly with energy differences.  For generated
crystals it turned a set-level novelty score into per-structure answers,
with copies detected against StructureMatcher above the AMD, the PDD,
and learned embeddings under the same search, distorted copies
distinguished from exact ones, and each structure placed by its distance
to its relaxed form and to the training set.  This evaluation is checked
against independent references, StructureMatcher and two interatomic
potentials.  For
invertibility, the lattice block determines the lattice, the
composition block determines the composition, and the remaining blocks
constrain the Wyckoff assignment and the coordinates well enough that a
decoder recovers most crystals with up to 20 atoms from $\Rfull$ alone,
where returning the nearest training structure recovers almost none.
The word invertible has covered different constructions in the
literature.  FTCP stores the crystallographic information in the
feature vector, so inversion reads back stored fields and the
representation is invariant to neither rotation nor cell
choice~\citep{renInvertibleCrystallographicRepresentation2022}.
SLICES and its variants encode composition and bonding topology, and
the continuous geometry of a reconstructed crystal is generated by
force fields during reconstruction, since the string does not encode
it~\citep{xiaoInvertibleInvariantCrystal2023,wangSLICESPLUS2025,zhangImprovingSLICES2025}.
The inversion of geometric descriptors by optimization recovers cell
shape and coordinates but requires the atom count, and in some cases
the lattice, as input, because the descriptor does not determine
them~\citep{fungAtomicStructureGeneration2022,cobelliInversionChemical2022,bohmFUCrIMODo2026}.
Here the lattice, the atom count, the composition, and the coordinates
are all recovered from the fingerprint itself, on a test set without
applicability exclusions.  The strongest inversion of a geometric
descriptor we could find in the literature, reported in 2026, costs hours of computation per
structure because the descriptor leaves the atom count
undetermined~\citep{bohmFUCrIMODo2026}; the decoder here operates within
a fifteen-minute budget per structure (Supplementary
Section~\ref{sec:supp_inv_literature}).

Generative models of crystals act on atomic coordinates
(MatterGen~\citep{zeniGenerativeModelInorganic2025},
DiffCSP~\citep{jiaoCrystalStructurePrediction2023}) or on a latent space
defined by a trained encoder
(ADiT~\citep{joshiAllatomDiffusionTransformers2025},
Chemeleon2~\citep{parkGuidingGenerativeModels2026}), and the novelty of
their output is measured afterwards with a separate distance.  The flow
model presented here samples in the space in which novelty
is measured.  The distance of a sample to the training vectors is known
before decoding and set by the sampling temperature (in one sample,
from $1.83$ to $1.21$ times that of unseen test crystals as the
temperature decreases from $1.0$ to $0.4$), and it predicts novelty
after decoding.  As a generator the flow model is a first
demonstration rather than a competitor, and its results are better read
through what they establish.  The structures it decodes are as novel and
unique as those of MatterGen, the principal loss, disordered decodes, is
an identifiable and partially recoverable failure rather than noise, and
the rate nearly doubles when disorder is resolved by solid-solution
ordering.  The
throughput of this route is set by the classical decoder (up to $15$
minutes per structure).

The learned featurisers retain three advantages in these tests.  They
correlate more strongly with polymorph energy differences, they give
better $k$-nearest-neighbour property locality on global JARVIS-DFT
properties, and they are insensitive to small perturbations, which favours
them in perturbed-query retrieval (Supplementary
Sections~\ref{sec:n5}, \ref{sec:benchmarks}, and~\ref{sec:n6}).  $R$ takes $0.45$\,s per structure on one
CPU core, against $12$--$32$\,ms per structure for the GNN, MACE, and
ecumetric features on one A100 GPU.  The two kinds of representation are
therefore complementary.  Because $\Rfull$ is invertible, interpretable in
every block, and continuous under perturbations of the structure, the
same vector that detects copies and measures memorisation also supports
database deduplication (Supplementary
Section~\ref{sec:supp_e6_dedup}), instance-level novelty scoring, retrieval-based
initialisation of structure prediction, and reward or filtering signals
for the training of generative models, uses developed in the applications
of this work.  The representation of an
interatomic potential remains the natural choice when a single quality
score correlated with energy is needed.

\paragraph{Limitations.}
Two limitations are intrinsic to the construction.  Pairwise-distance
representations do not resolve chirality, isospectral crystals, or the
averaging loss of the AMD (Section~\ref{sec:degeneracy}).
The distance is continuous but piecewise smooth, so small perturbations
of a structure remain visible in it; sensitivity to distortion and
sensitivity to noise are the same property.
Two limitations are scope of the present implementation.  The inversion
is limited to crystals of at most 20 atoms per cell, and because the
learned stages and the retrieval initialiser depend on the structure
types of the training data, reconstruction degrades for types absent
from training ($17.5\%$) and for crystals from generative models
($28.7\%$), and few triclinic crystals are reconstructed.  Generation in
$\Rfull$ is data-hungry because the crystal-valid region of the space is
a small, constrained subset that the generator must learn from the
training vectors alone.  A larger training set, or augmentation of the
training structures by perturbations that keep the vectors within the
crystal-valid region, is the direct route to widen this coverage.

\paragraph{Outlook.}
The most direct application is evaluation itself.  The per-structure
instruments introduced above, copy detection, the quantification of
distorted copies, and the separation of novelty from relaxation,
transfer directly to other generator studies.  The block attribution extends this from evaluation
to analysis, because the aspects of structure that drive a distance can
be read, weighted, and tested, as the polymorph-energetics diagnosis shows.  In generative training the
natural use of $R$ is guidance rather than replacement of
coordinate-space generators.  The novelty reward of Chemeleon2 falls
back on the AMD distance to structures of the same reduced formula.  In
exactly this setting $R$ agrees better with StructureMatcher copies than
the AMD (ROC AUC $0.928$ against $0.867$), resolves chemistry without
the formula restriction, and can reward a chosen kind of novelty through
its blocks, so replacing the AMD term by $R$ in such a reward is a
direct test of the framework in generative training.  A further
signal is available in $\Rfull$ before decoding, the distance of a
sample to the training vectors, and it can filter or weight training
data.  On the inversion side, the decoder already answers in fifteen minutes
per structure what inversion of a geometric descriptor by optimisation
answers in hours~\citep{bohmFUCrIMODo2026}, and a faster learned decoder
together with an extension beyond twenty atoms would close the remaining
throughput gap and make these signals available at the scale that
generative training requires.

\section{Methods}
\label{sec:methods}

\subsection{Elemental embeddings}
\label{sec:methods_embeddings}
\label{sec:embedding_quality}
Three elemental embeddings are supported, the modified Pettifor
scale~\citep{pettiforChemicalScaleCrystalstructure1984,belskyNewDevelopmentsInorganic2002}
($d=1$), the ICSD substitution
matrix~\citep{hautierDataMinedIonic2011,cerqueiraNonorthogonalRepresentationMaterials2026}
($d=98$), and MatterVial embeddings ($d=832$).  The MatterVial embedding
of an element is the mean of the node features of a ten-model GNN
ensemble~\citep{gouveaCombiningFeaturebasedApproaches2026} over all
occurrences of the element in $5{,}068{,}744$ DFT-relaxed Alexandria
structures~\citep{schmidtMachineLearningAssistedDeterminationGlobal2023},
$z$-scored and projected onto the unit sphere, for 89 elements.  It gives
the highest chemical-analogy accuracy of the three ($73.9\%$ top-1,
against $43.5\%$ for the ICSD substitution vectors and $34.8\%$ for the
Pettifor scale), and linear probes saturate at 10--20 principal
components (Supplementary Section~\ref{sec:supp_embedding_extraction}).  The
late-fusion chemical AMD therefore uses PCA-15, and the composition
vector uses NMF-30, because all elements must be distinguished
simultaneously in the non-negative composition recovery.  Learned element
spaces of four to twelve
dimensions~\citep{rignaneseElementDimension2026}
can replace the MatterVial embedding in the chemical block; with the
eight-dimensional space the copy-detection AUC is
$0.927$ and the relabelling AUC
$0.930$ (Supplementary
Section~\ref{sec:supp_element_spaces}).

\subsection{Reference formulation}
\label{sec:methods_reference}
The reference formulation of $R$ uses $k=50$, $\lambda=0.5$, $\ellc$
normalisation, the 832-dimensional MatterVial global-mean embedding, the
five-width Pettifor Gaussian block, and the $L^\infty$ distance on the
log-scale tuple.  It is designated \texttt{R\_CANONICAL} in the code.
The other formulations differ in $\lambda$, the embedding, block weights
and the norm, and are compared with it on copy detection, chemical
sensitivity, and the chemical hierarchy in Supplementary
Section~\ref{sec:supp_formulations}.  No structure-level training is
involved.

\subsection{Characteristic-length normalisation}
\label{sec:scale_shape}
Normalising by $a_0$ anchors the representation to the shortest bond,
whereas $\ellc$ separates structures with identical local bonds but
different packing densities.  On the geometric block ($\lambda=0$) of
$25{,}983$ MP-20 structures in the 15 most populated space groups,
$\ellc$ gives higher $k$-NN space-group purity at $k=10$, 20, and 50
($0.781$, $0.736$, $0.667$ against $0.757$, $0.710$, $0.641$) and a
higher global silhouette ($-0.006$ against $-0.092$).  In property
regression, $\ellc$ lowers the mean absolute error by more than $0.5\%$
in 38 of 48 configurations ($k=10$), with a mean gain of $1.4\%$
(Supplementary Section~\ref{sec:supp_fusion_sweep}).

\subsection{Fusion modes}
\label{sec:fusion_methods}
All fusion modes share the same adaptive-radius periodic neighbour
search.  In early fusion each site-to-neighbour distance is
$d_\lambda(i,j)$ (Eq.~\ref{eq:daug}), so chemistry and geometry jointly
determine the neighbour ordering, and the inter-structure distance is
the $L^\infty$ norm of the difference of the AMD vectors.  In late fusion
the neighbour list is fixed by spatial distance, $\AMD_{\mathrm{geom}}$
stores the averaged spatial distances and $\AMD_{\mathrm{chem}}$ the
averaged embedding distances to the same neighbours, with multiplicity
averaging over degenerate shells, and the distance is
$(1-\lambda)\|\Delta\AMD_{\mathrm{geom}}\|_\infty+\lambda\|\Delta\AMD_{\mathrm{chem}}\|_\infty$.
A multiplicative cross-term and a matrix fingerprint are defined in
Supplementary Section~\ref{sec:supp_fusion_extra}.

\subsection{Primitive lattice recovery}
\label{sec:methods_primitive}
Candidate translations between atoms of the same species as a reference
atom are kept when they map the motif onto itself, species included,
within a distance tolerance.  These symmetry translations and the cell
vectors form an over-complete generating set, which is reduced to a short
basis by LLL reduction, and three independent vectors whose
parallelepiped volume equals $V_{\mathrm{cell}}/N_{\mathrm{trans}}$ are
selected (Supplementary Algorithm~\ref{alg:primitive}).  The recovery is
implemented in \texttt{primitive\_lattice} and the supercell-safe
lattice AMD in \texttt{lattice\_amd\_primitive}.

\subsection{Evaluation of generated crystals}
\label{sec:methods_evaluation}
The generated structures are random subsamples of $5{,}000$ structures
(seed $42$) from the xtalmet sample sets of the six generators
($10{,}000$ structures each) released with the continuous SUN
study~\citep{negishiContinuousSUNStable2026}, and the reference sets are
the MP-20 training split ($27{,}136$ structures) and a random sample of
$5{,}000$ of the $9{,}046$ structures of its test split.  Copy labels come from StructureMatcher (lattice tolerance
$\mathrm{ltol}=0.2$, site tolerance $\mathrm{stol}=0.3$, angle tolerance
$5^\circ$; the pymatgen defaults at the time of writing) on every pair
of a structure and a training structure
with the same reduced formula, and the distance of each descriptor is
taken to the nearest such training structure.  Intervals are $95\%$
bootstrap intervals over structures ($1{,}000$ resamples).  All
structures were relaxed with MACE-MP-0b3 (medium, float64, FIRE with a
cell filter, maximum force $0.05$\,eV/\AA{} or $500$ steps), and the
first $500$ of each set also with eSEN-30M-OMAT as a robustness check
against the choice of relaxation potential.  The energy above the
hull is taken against the Materials Project phase diagram of
uncorrected GGA and GGA$+U$ entries.  The two-axis groups use the
reference $R$ for both axes with the same threshold $t$.  The transport
scores and their protocols are described in Supplementary
Section~\ref{sec:supp_novelty_protocols}.

\subsection{Inversion decoder}
\label{sec:methods_inversion}

\paragraph{Data.}
The decoder is trained on the Alex-MP-20 split of the Alexandria
database~\citep{schmidtMachineLearningAssistedDeterminationGlobal2023}
(at most 20 atoms per cell), with $540{,}037$ training, $67{,}509$
validation, and $67{,}506$ test structures that have at least two atoms.
Rows whose primitive cell is not recovered from the lattice block are
excluded from training and counted as failures in the evaluation.  For
the generation comparison on MP-20 training data
(Section~\ref{sec:latent}) the same models were retrained on the MP-20
training split with unchanged architectures and hyperparameters, with
early stopping on the validation loss, and the retrieval index was
rebuilt from the MP-20 training structures.

\paragraph{Input representation.}
Each structure is featurised as an $\Rfull$ vector
\[
[\ellc,\; \AMDr^{(0)}/\ellc,\; \AMDr^{\mathrm{chem}},\; \alat,\;
\AMDlat/\alat,\; \mathbf c,\; g],
\]
where $\AMDr^{(0)}$ is the geometric
AMD with multiplicity averaging, $\AMDr^{\mathrm{chem}}$ the chemical AMD
in spatial neighbour order with the PCA-15 MatterVial embedding,
$\mathbf c$ the NMF-30 composition block, and $g$ the five-width Pettifor
Gaussian block, at $k=k_{\mathrm{lat}}=50$ ($187$ dimensions).  The six
cell parameters recovered analytically from $\alat\,\AMDlat$ are a
further input.

\paragraph{Models.}
The $(N,G)$ classifier encodes the geometric and chemical AMD sequences as
a two-channel sequence with a 1-D convolutional encoder (four residual
blocks, 64 base channels, latent dimension 512), concatenates the result
with the cell parameters, the composition block, and the Gaussian block,
and predicts the atom count ($1$--$20$) and the space group.  The Wyckoff
ranker scores the Wyckoff assignments of an $(N,G)$ pair, enumerated with
a cap of $50{,}000$ candidates and a $30$\,s time limit.  It is trained
against sampled negative assignments with a curriculum in the number of
negatives, from $16$ to $256$, doubled every five epochs.  The transport
head predicts a site--species assignment matrix under Sinkhorn
normalisation ($20$ iterations) with a soft cross-entropy loss.  The
ranker and the transport head encode $\Rfull$ together with the cell
parameters, and the transport head also receives the composition.

\paragraph{Training.}
The three models are trained independently with AdamW (learning rate
$10^{-3}$, weight decay $10^{-4}$) in single precision, with batch sizes
128, 32, and 64 and fixed budgets of 61, 97, and 42 epochs.  The learning
rate is halved after five epochs without validation improvement, and the
checkpoint with the lowest validation loss is kept; for the ranker, the
best-loss tracking restarts at each change of the number of negatives.

\paragraph{Decoding.}
For each test structure the five most probable atom counts and space
groups give $25$ $(N,G)$ pairs.  A pair is kept when a cell of its space
group fits the lattice block within an adaptive threshold ($0.05$--$0.15$,
increasing with $N$ and decreasing symmetry; the most probable pair is
always kept).  Each kept pair contributes at most $30+10N$ Wyckoff
candidates (cap $300$, doubled when at most two pairs are kept), and the
transport head assigns species to each candidate.  Candidates are ordered
by a calibrated joint score, and the best $25$ are reconstructed.  The
composition is recovered from the composition block by NNLS on the element
vectors, rounded to the predicted $N$ by largest remainders.  The cell of
a candidate is the primitive cell recovered from the lattice block,
expressed in the conventional standard setting of its lattice symmetry,
when its crystal system equals that of the candidate's space group, and
otherwise a cell of that space group fitted to the lattice block.  The
crystal system of the recovered cell is determined with a symmetry
tolerance of $0.01$ and, if it does not match there, of $0.1$, a value
fixed on the validation split.  For trigonal space groups the recovered
cell is accepted when its lattice type matches the group, and for $P1$
and $P\bar{1}$ the Niggli-reduced recovered cell is used.  Free Wyckoff
coordinates are fitted to the first 50 values of the geometric AMD by
random sampling followed by gradient refinement in the space of the free
coordinates, and species are then assigned to minimise the chemical-AMD
residual, computed as in the featuriser.  The search stops early when the
geometric residual falls below $0.06$.  When the residual that triggers
the stop lies above $10^{-3}$, the next five ranked candidates are fitted
as well, and one of them replaces the selected candidate only if it fits
the geometric block to within $10^{-3}$.  The final configuration uses a
wide coordinate search (random samples $\times4$, restarts $\times3$) and
a per-structure time limit of $900$\,s.  Before these multipliers the
search draws $\min(300,30+15n_f)$ random samples for $n_f<8$ free
coordinates and $\min(800,40+30n_f)$ for $n_f\geq8$, and refines
$\min(12,1+\lfloor n_f/2\rfloor)$ of them, with caps of $3{,}200$
samples and $36$ restarts after the multipliers.  The retrieval initialiser
replaces at most eight random starts of the refinement by the free
Wyckoff coordinates of the eight training structures with the
candidate's space group and Wyckoff histogram nearest to the target in
the geometric AMD block ($L^2$), expressed in the ITA standard setting and
mapped to the candidate's orbits by Wyckoff letter.  The retrieved starts
are refined first, and the refinement ends when a start reproduces the
geometric AMD block to within $10^{-3}$, so a candidate never receives
more refinements with the initialiser than without it.  A score-based
coordinate prior over the free Wyckoff
coordinates~\citep{jiaoCrystalStructurePrediction2023,jiaoSpaceGroupConstrained2024}
was tested as a second initialiser and is described in Supplementary
Section~\ref{sec:supp_inv_init}.  A reconstruction counts as successful
when StructureMatcher (\texttt{primitive\_cell=True}, \texttt{scale=False},
\texttt{attempt\_supercell=True}, default tolerances) matches it to the
target.  The evaluation set contains 50 test structures for each $N$ from
2 to 20 (seed 0).  The structure type of a test structure is its space
group and Wyckoff histogram, and the given-$G$ arms of
Supplementary Table~\ref{tab:supp_heldout} use the true space group and Wyckoff
histogram with the decoder's cell and species.  Near-miss tolerances and the
protocols of the noise and interpolation tests are given in Supplementary
Section~\ref{sec:supp_inversion}.

\subsection{Latent-space samplers and generator}
\label{sec:methods_latent}
The samplers act on the standardised $\Rfull$ vectors of the training
split, grouped by $(N,G)$ for $N\leq12$ and groups of at least $50$
members with a recovered lattice.  For each $N$ the group is drawn with
probability proportional to its size (seed $0$).  The Gaussian sampler
uses the $\min(10,n-1)$ leading principal directions of the $n$ group
members, with the eigenvalues reduced by the mean residual eigenvalue as
in probabilistic PCA.  The interpolation sampler takes $x=(1-\lambda)x_a+\lambda
x_b$ for a random member $a$, one of its five nearest members $b$ (exact
duplicates excluded), and $\lambda\sim U(0.25,0.75)$.  The cell is
recovered from the sampled lattice block by the same procedure as for
test vectors, keeping the best-fitting cell without the exactness check.
The generator is a rectified-flow model with a residual MLP (width
$1024$, six blocks, exponential moving average $0.999$), trained for
$150{,}000$ steps (batch $2048$) on the standardised $\Rfull$ vectors of
the training split with $N$ as condition.  The checkpoint with the lowest
validation loss (step $60{,}000$) was kept.  Samples are drawn with the
initial noise scaled by a temperature $T$.  $T=0.4$ was chosen among
$1.0$, $0.8$, $0.6$, and $0.4$ from the lattice residual, the fraction
without a recovered cell, and the distance to the nearest training
vector, compared with the test vectors, before any decoding.  For the
model trained on MP-20 the same rule selects $T=0.6$.  Two
samples of $660$ vectors, $60$ for each $N$ from $2$ to $12$, are drawn
with seeds $0$ and $1$.  The distance
of a sampled vector to the training data is the Euclidean distance
between standardised $\Rfull$ vectors to the nearest training vector with
the same $N$, divided by the median of the same distance over the test
vectors with that $N$.  A decoded structure is valid when every pair of
atoms within $3.5$\,\AA{} is at least half the sum of their covalent
radii, new when StructureMatcher (default tolerances) matches it to no
training structure of the same reduced formula, and unique when it
matches no earlier decoded structure of the same set.  Ordered decoded
structures are relaxed and scored as in
Section~\ref{sec:methods_evaluation}.  For the second interatomic
potential, the reference phases of each chemical system are the
LeMat-Bulk entries (PBE, de-duplicated, cross-compatible) within
$0.05$\,eV per atom of the hull computed from their PBE energies;
candidates and reference phases are relaxed with UMA (uma-m-1.1, OMat
task; same FIRE settings), and the energy above the hull is computed
from the UMA energies alone.  A decoded structure is matched to
LeMat-Bulk by StructureMatcher against all entries of the same reduced
formula.

\subsection{Comparison with published generators}
\label{sec:methods_generators}
The xtalmet samples of each published generator were reduced to their
primitive cells and restricted to $2\leq N\leq12$.  They were relaxed with
MACE-MP-0b3 with the settings of Section~\ref{sec:methods_evaluation},
which are those used for the decoded structures, and scored against the
same phase diagram.  Validity, uniqueness within the set, and novelty use
the criteria of Section~\ref{sec:methods_latent}, with novelty tested
against the union of the Alex-MP-20 and MP-20 training splits, against
Alex-MP-20 alone, and against the model's own training split.  The
N-balanced rate is the mean of the per-$N$ rates, and intervals are
$95\%$ bootstrap intervals over samples, stratified by $N$ for the
N-balanced rate.

\subsection{Software implementation}
\label{sec:software}
The AAMD framework is implemented in the \texttt{xtaldist} Python
package.  The entry point \texttt{structure\_to\_rep(structure, k)}
returns a \texttt{CrystalRep} dataclass with all blocks, and the flat
vector is obtained via \texttt{representation\_vector(structure, k)}.
Embeddings are selected through the \texttt{Embedding} enumeration
(Pettifor, ICSD substitution, MatterVial), fusion modes are implemented
in \texttt{fusion.py}, and the Gaussian block in \texttt{gaussian.py}.
The periodic-image expansion used in the AMD construction is finite and
exhaustive (Supplementary Section~\ref{sec:supp_neighbor_search}).  The
decoder, the samplers and the flow model are in the \texttt{inversion}
directory of the repository.

\subsection{Use of AI tools}
\label{sec:ai_tools}
Language editing and the development of analysis, benchmark and
plotting code were assisted by an AI model (Claude, Anthropic), and all
code, results and text were checked by the authors, who take
responsibility for the content.

\subsection*{Data availability}
The structures used in this work are taken from MP-20, Alex-MP-20,
JARVIS-DFT 3D, the Alexandria database, and LeMat-Bulk, all publicly
available.  The sample sets of the six generators (MatterGen, DiffCSP,
DiffCSP++, CDVAE, ADiT, and Chemeleon-DNG) are those of the xtalmet collection
released with the continuous SUN study~\citep{negishiContinuousSUNStable2026}.
The learned element spaces are those of the Materials Cloud Archive record
\doi{10.24435/materialscloud:jg-04}.  Derived descriptors, benchmark
outputs, and the MatterVial elemental-embedding dictionaries are
available at \url{https://github.com/modl-uclouvain/xtaldist_SupportData}.
The weights of the decoder and of the flow-matching generator, the
retrieval index, and the descriptor caches of the reconstruction tests
are deposited at Zenodo (\doi{10.5281/zenodo.25093884}).

\subsection*{Code availability}
The \texttt{xtaldist} package, which includes the decoder, is available
at \url{https://github.com/modl-uclouvain/xtaldist}.  All benchmark
scripts, the results files, and the provenance file are available at
\url{https://github.com/modl-uclouvain/xtaldist_SupportData}.  Every number in
the main text and the Supplementary Information is registered in
\texttt{claims.toml} with the results file it is read from, the script
and command that wrote that file, and the environment.
\texttt{check\_claims.py} re-extracts each number, and
\texttt{provenance\_table.md} lists them.

\subsection*{Acknowledgements}
We acknowledge the supercomputing facilities of the Université
catholique de Louvain (CISM/UCL) and the Consortium des Équipements de
Calcul Intensif en Fédération Wallonie Bruxelles (CÉCI) for
computational resources.  This work also used Lucia, the Tier-1
supercomputer of the Walloon Region.  This study was financed by
Université catholique de Louvain.

\subsection*{Author contributions}
G.-M.R. proposed incorporating chemistry into the AMD through MatterVial
embeddings.  R.A.G. and G.-M.R. refined the concept and the idea of its
inversion.  R.A.G. refined and benchmarked all formulations, adapted
MatterVial for the chemical embeddings, implemented the software,
performed the benchmarks and calculations, and wrote the manuscript.
G.-M.R. developed the stage-2 coordinate solver.  A.B. contributed to the
invariance, locality, and linearity benchmarks.  A.A. contributed to the
property-locality benchmark and to the analysis of the $a_0$ and $\ellc$
normalisations.  G.-M.R. supervised the project.  All authors reviewed the
manuscript.

\subsection*{Competing interests}
The authors declare no competing interests.

\bibliographystyle{plainnat}
\bibliography{my_library,paper_additions,v6_additions}

\newpage
\section*{Supplementary Information}
\phantomsection
\pdfbookmark[1]{Supplementary Information}{supp.info}
\small\sloppy

\newcounter{suppsection}
\setcounter{suppsection}{0}
\renewcommand{\thesuppsection}{S\arabic{suppsection}}
\newcommand{\suppsection}[1]{%
  \refstepcounter{suppsection}%
  \phantomsection
  \pdfbookmark[2]{\thesuppsection:\ #1}{suppsection.\thesuppsection}%
  \subsection*{\thesuppsection:\ #1}%
}
\newcounter{suppsubsection}[suppsection]
\renewcommand{\thesuppsubsection}{\thesuppsection.\arabic{suppsubsection}}
\newcommand{\suppsubsection}[1]{%
  \refstepcounter{suppsubsection}%
  \phantomsection
  \pdfbookmark[3]{\thesuppsubsection\ #1}{suppsubsection.\thesuppsubsection}%
  \subsubsection*{\thesuppsubsection\ \ #1}%
}

\setcounter{table}{0}
\renewcommand{\thetable}{S\arabic{table}}
\setcounter{figure}{0}
\renewcommand{\thefigure}{S\arabic{figure}}
\setcounter{equation}{0}
\renewcommand{\theequation}{S\arabic{equation}}
\setcounter{algorithm}{0}
\renewcommand{\thealgorithm}{S\arabic{algorithm}}

\paragraph{Reproducibility.}
Every number in the main text and in this Supplementary Information is
read from a results file written by a script of the \texttt{xtaldist}
repository.  The registry \texttt{reproducibility/claims.toml} lists each
printed number with the file that holds it, the extraction rule, the
script and command that wrote the file, and the computing environment.
\texttt{reproducibility/check\_claims.py} re-extracts every registered
number from the results files and reports any that differ, and
\texttt{reproducibility/provenance\_table.md}, generated from the
registry by \texttt{reproducibility/make\_provenance\_table.py}, lists
the numbers by section with their sources.  The scripts and results of
the experiments summarised here are under \texttt{benchmarks/} and
\texttt{inversion/}; each part names the directory that holds the full
result grids.

\paragraph{Extended results.}
The grids, sweeps and diagnostic figures omitted for length are
repository materials.  Completeness grids are in
\texttt{benchmarks/completeness/results/}; JARVIS property-locality
sweeps in \texttt{benchmarks/jarvis/results/}; interpolation-linearity
sweeps in \texttt{benchmarks/linearity/}; novelty-distance,
formulation, copy-detection and transport-score outputs in
\texttt{benchmarks/novelty\_distance/data/}; elemental-embedding sweeps
in \texttt{benchmarks/elemental\_embeddings\_benchmarking/}; and
inversion, held-out, latent-space and generator outputs in
\texttt{inversion/results/}.  Diagnostic figures that are no longer
displayed remain in \texttt{figures/} or beside the corresponding
results and are regenerated by the scripts named in the relevant
section.  These extended outputs support the robustness checks and
parameter sweeps summarised here; they are not additional evidence
required for the main-text conclusions.

\suppsection{Framework and exact properties}
\label{sec:supp_framework}

\suppsubsection{Justification of the descriptor comparison (Table~\ref{tab:comparison})}
\label{sec:supp_table_justification}
This section justifies the entries of the descriptor comparison
(Table~\ref{tab:comparison}).  Invariance is treated along three
independent axes, isometry (rotation, translation, reflection),
permutation (atom relabelling), and supercell (the same crystal described
by a larger cell), because a descriptor can satisfy some of them and not
the others.

\paragraph{Isometry invariance.}
$R$ and $\Rfull$ inherit isometry invariance from the AMD, a provably
isometry-invariant descriptor of periodic point
sets~\citep{widdowsonAverageMinimumDistances2022}, and the same holds for
the PDD~\citep{widdowsonPointwiseDistanceDistributions2026}.  The SOAP
power spectrum is built from rotationally invariant contractions of the
neighbour-density
expansion~\citep{bartokRepresentingChemicalEnvironments2013}.  The
Coulomb matrix depends only on interatomic distances and nuclear
charges~\citep{ruppFastAccurateModeling2012}, and its periodic
generalisations (Ewald-sum, extended Coulomb, and sine matrices) preserve
this invariance~\citep{faberCrystalStructureRepresentations2015}.
Distance-based message-passing GNNs such as
SchNet~\citep{schuttSchNetDeepLearning2018} and
CGCNN~\citep{xieCrystalGraphConvolutional2018} produce isometry-invariant
graph embeddings through an invariant readout~\citep{pmlr-v70-gilmer17a}.
The contrastive GNNs used by TNovD and CFTD are in this family.
Interatomic potentials such as MACE are instead equivariant in their
internal node features.  Their invariant energy readout is
isometry-invariant, but a pooled feature vector is invariant only when it
retains invariant scalar channels or contracts equivariant channels into
invariants.  The projected MACE-MP-0b3 features evaluated here include
equivariant node channels and retain a small nonzero tail under rigid
isometries (Section~\ref{sec:novelty}).  The MLIP entry is therefore
architecture-dependent.

\paragraph{Permutation invariance.}
The AMD averages sorted per-site neighbour distances and is invariant to
the labelling of the motif~\citep{widdowsonAverageMinimumDistances2022},
and the PDD collapses identical rows with multiplicity
weights~\citep{widdowsonPointwiseDistanceDistributions2026}; $R$ and
$\Rfull$ inherit this property.  SOAP sums over the neighbour density
and is permutation-invariant per
species~\citep{bartokRepresentingChemicalEnvironments2013}.  GNN and
MLIP message passing is permutation-equivariant, and their pooled
readouts are permutation-invariant~\citep{pmlr-v70-gilmer17a}.  The raw
Coulomb matrix depends on the atom indexing.  Sorting the rows by norm,
taking the eigenspectrum, or averaging over random row permutations
restores invariance, but the eigenspectrum loses uniqueness and the
sorted variant is discontinuous under atom
reorderings~\citep{ruppFastAccurateModeling2012,NIPS2012_115f8950},
hence the entry ``sort''.

\paragraph{Supercell invariance.}
The AMD and PDD are defined on the underlying periodic point set and are
unchanged when the same crystal is described by a larger
cell~\citep{widdowsonAverageMinimumDistances2022}; $R$ and $\Rfull$
inherit this.  SOAP averaged per atom is likewise supercell-invariant.
For GNN and MLIP readouts the answer depends on the pooling.  A mean
over atoms is supercell-invariant when the periodic local environments
are unchanged, whereas a sum scales with the number of atoms in the
cell, hence ``arch.''.  The Coulomb matrix grows with the number of
atoms in the chosen cell and requires padding, and the Ewald-sum and
sine-matrix constructions depend on the lattice vectors of the chosen
cell~\citep{ruppFastAccurateModeling2012,faberCrystalStructureRepresentations2015}.

\paragraph{Lattice information and Bravais determination.}
Only $R$ and $\Rfull$ retain an explicit lattice block
($\alat, \AMDlat(k)/\alat$).  AMD, PDD, SOAP, and the Coulomb matrix are
point-set or local descriptors that discard the lattice.  GNN and MLIP
featurisers use the lattice to construct the periodic graph, but do not
store it as a separate readable block.  ``Determines Bravais lattice''
is a stronger claim.  Schiemann proved that ternary (three-dimensional)
positive-definite quadratic forms are uniquely determined, up to
$GL_3(\mathbb{Z})$ equivalence, by their representation numbers (the
theta series)~\citep{schiemannTernaryPositiveDefinite1997}.  Since the
lattice AMD is exactly the sorted list of representation numbers
(squared lattice-vector lengths with multiplicities), the Bravais
lattice is provably recoverable from $\AMDlat$ alone in the
$k\to\infty$ limit (Section~\ref{sec:schiemann}).  Binary forms
were already known to be determined by their theta series, and
counterexamples exist in dimensions $\geq 4$ (e.g.\ Witt's 16-dimensional
pair), so the result is specific to three dimensions.

\paragraph{Chemical sensitivity.}
The geometric AMD and PDD treat all atoms as identical points and are
invariant to chemistry~\citep{widdowsonAverageMinimumDistances2022}.  $R$
and $\Rfull$ inject chemistry through the augmented distance and the
Gaussian antistructure block.  SOAP becomes chemically sensitive through
species-resolved channels or alchemical
mixing~\citep{bartokRepresentingChemicalEnvironments2013}.  GNN and MLIP
featurisers receive element-dependent inputs, learned or nuclear-charge
based, and are therefore chemically
sensitive~\citep{xieCrystalGraphConvolutional2018,batatiaFoundationModelAtomistic2025}.
The Coulomb matrix encodes chemistry only through nuclear charges $Z$ on
the diagonal and the $Z_i Z_j$ product in off-diagonal entries, which
does not distinguish elements with similar atomic numbers or capture
bonding chemistry~\citep{ruppFastAccurateModeling2012}, hence
``partial''.

\paragraph{Continuity, training, dimension, and size.}
AMD and PDD are Lipschitz-continuous under perturbations of the point
set but piecewise (neighbour re-ordering at shell
boundaries)~\citep{widdowsonAverageMinimumDistances2022}; $R$ and
$\Rfull$ inherit this.  SOAP, GNN, and MLIP descriptors are continuous
within a fixed radial cutoff, with neighbour-crossing discontinuities
when the cutoff is not smoothed, and the choice of a single atomic
environment in a periodic crystal introduces a discontinuity that
SOAP-type descriptors do not
resolve~\citep{widdowsonGeographicstyleMapsLocal2025}.  The contrastive
GNNs are trained at structure level, and interatomic potentials are
trained on structure energies and forces.  PDD has a
structure-dependent number of rows, and the Coulomb matrix requires
padding to the largest structure, whereas AMD, SOAP, $R$, and $\Rfull$
are fixed-dimensional for a fixed neighbour order, cutoff, and embedding
size.  For GNN and MLIP features the dimension is fixed only after the
architecture and pooling are fixed, hence ``pooled''.  The reported
sizes follow from the definitions.  $R$ has two order-$k$ AMD blocks
($O(2k)$), $\Rfull$ adds a chemical AMD block and a $d$-dimensional
composition vector ($O(3k{+}d)$), PDD scales as $O(mk)$ for $m$ motif
rows, and the Coulomb matrix as $O(n^2)$ for $n$ atoms.

\paragraph{Scale, composition, attribution, and inversion.}
$R$ and $\Rfull$ separate a characteristic length from a dimensionless
shape vector by construction.  AMD, PDD, SOAP, GNN, and MLIP features
have no analogous named scale and shape coordinates.  The Gaussian
block of $R$ and $\Rfull$ resolves species swaps through an absolute
chemical coordinate.  GNN and MLIP features can separate species swaps
when their element inputs and many-body interactions suffice, but this
is a property of the architecture and training rather than of the
representation construction, hence ``arch.''.  Only $\Rfull$ carries an
explicit composition block.  Pooled GNN and MLIP features often contain
composition-weighted element information, but not the elemental
inventory as a separate block, hence ``pooled''.  Distances between
learned feature vectors cannot be assigned to named structural blocks,
and no decoder from the TNovD, CFTD, MACE-MP-0b3, or ecumetric features
to a crystal is demonstrated here.  The inversion entry therefore holds
only for $\Rfull$.  Generic completeness of the PDD is a separate
theoretical property and does not imply that a decoder is available.

\suppsubsection{Construction details of the AAMD blocks}
\label{sec:supp_construction_details}

\paragraph{Sensitivity of early and late fusion.}
In early fusion the $L^\infty$ norm is applied to a single combined
vector $\Delta\AMDr$, so the worst-shell discrepancy mixes geometric and
chemical differences at the same neighbour rank.  In late fusion the two
discrepancies are maximised separately before being weighted by
$\wchem$.  Since $\max_j|a_j+b_j| \le \max_j|a_j| + \max_j|b_j|$, the
late-fusion distance is at least as large as the distance obtained by
first collapsing the two blocks into a single vector.  The price is a
descriptor of size $2k$ in place of $k$ and the need for multiplicity
averaging when spatial shells are degenerate
(Section~\ref{sec:supp_mult_avg}).  Early fusion is unaffected by shell
degeneracy but cannot separate geometric from chemical contributions
after addition.

\paragraph{Chemical ordering modes.}
The $\AMD_{\mathrm{chem}}$ block of $\Rfull$ can be computed under three
ordering conventions.  In the \emph{spatially ordered} mode the $k$
nearest neighbours are sorted by geometric distance, as in the standard
AMD.  In the \emph{chemically ordered} mode they are grouped by species
and sorted by chemical embedding distance within each group.  In the
\emph{chemically sorted fixed-cell} mode the same sorting is applied to
the $n-1$ atoms within the primitive cell and the list is repeated to
length $k$, which gives a compact descriptor for comparing strained
cells.  In early fusion the ordering is fixed by the combined distance
$d_\lambda$ and becomes purely chemical only at $\lambda=1$.  The
spatially ordered mode is the most susceptible to discontinuities where
the geometric neighbour ranking changes under strain
(Section~\ref{sec:linearity}).

\paragraph{Composition recovery.}
For reconstruction-oriented applications, the composition vector
$\mathbf{c}$ is compressed by NMF to 30 dimensions, and element counts
can be recovered by solving $E^\top \mathbf{h} = n\,\mathbf{c}$ via
non-negative least squares followed by rounding.  Here $\mathbf{h}$ is
the explicit elemental inventory, with $h_Z=\#\{i:\alpha_i=Z\}/n$ giving
the fraction of sites occupied by element $Z$.  The composition
representation supports exact recovery of this inventory from
$\mathbf{c}$ alone.
Section~\ref{sec:assignment_collisions} tests empirical injectivity of
$\mathbf{c}$ over physically relevant compositions, measures
collisions at numerical precision, and evaluates constrained integer
decomposition.

\paragraph{Primitive-lattice recovery.}
Algorithm~\ref{alg:primitive} recovers the primitive lattice of a crystal
given in any cell by linear algebra, without a symmetry-detection library
such as \texttt{spglib}.  The only numerical tolerance enters in step~2,
a direct distance comparison.

\begin{algorithm}[!htbp]
\caption{Primitive-lattice recovery (spglib-free)}
\label{alg:primitive}
\begin{algorithmic}[1]
\State Collect candidate translations $\mathbf{t} = \mathbf{f}_i -
       \mathbf{f}_0$ between atoms of the same species as atom~$0$.
\State Keep those $\mathbf{t}$ that are genuine symmetry translations, for which
       $\{\mathbf{f}_j + \mathbf{t}\}$ coincides with
       $\{\mathbf{f}_j\}$ (matching species) within a tolerance.
\State Form the generating set of symmetry translations (in Cartesian
       form) together with the cell vectors
       $\mathbf{a}, \mathbf{b}, \mathbf{c}$.
\State Reduce this over-complete generating set to a short basis
       (size reduction / LLL).
\State Among the reduced vectors, select three independent ones whose
       parallelepiped volume equals $V_{\mathrm{cell}} / N_{\mathrm{trans}}$,
       where $N_{\mathrm{trans}}$ is the number of symmetry translations.
\end{algorithmic}
\end{algorithm}

\suppsubsection{Multiplicity-averaged chemical AMD}
\label{sec:supp_mult_avg}

In late fusion, the neighbour list for each site is locked by pure
spatial distance, so the shell ordering matches the geometric AMD.
However, high-symmetry crystals frequently produce \emph{degenerate
shells}, groups of neighbours at exactly the same distance from a
site.  When the neighbour list is truncated at order $k$, a hard cut
may fall \emph{inside} such a shell, selecting an arbitrary subset of
its members.  Two isometric representations of the same crystal can
then select different subsets purely from tie-break order, making the
per-shell chemical distance $\AMD_{\mathrm{chem}}$ ill-defined.  On the
cubic perovskite test set, this artefact reaches
$\max|\Delta\AMD_{\mathrm{chem}}| = 0.85$.

\emph{Multiplicity averaging} removes this dependence in two steps:

\begin{enumerate}
  \item \textbf{Shell completion.}  The neighbour search extends past
    the $k$-th neighbour to include \emph{all} periodic images whose
    distance is within a tolerance $\tau$ (default $10^{-3}$\,\AA) of
    the $k$-th distance.  This ensures that no degenerate shell is
    split by the cut.  If the search radius is insufficient to complete
    the shell, it is grown iteratively until all members are found.
  \item \textbf{Shell-mean assignment.}  For each group of equidistant
    neighbours (detected by consecutive distances within $\tau$), the
    chemical distances $\|\mathbf{e}_j - \mathbf{e}_i\|$ are replaced
    by their arithmetic mean.  This mean is then assigned to every slot
    in that shell before truncation to $k$.
\end{enumerate}

The result is that $\AMD_{\mathrm{chem}}[j]$ depends only on the
$j$-th shell distance and the \emph{average} embedding distance over
all images at that distance, not on the arbitrary ordering within the
shell.  With multiplicity averaging the artefact vanishes
($\max|\Delta\AMD_{\mathrm{chem}}| = 0.0$ for isometric structures).
Multiplicity averaging is applied by default (\texttt{chem\_multiplicity\_average=True})
to the late-fusion chemical block of $\Rfull$ and $\Rlf$.  Setting it to \texttt{False} recovers
the earlier behaviour (raw spatial-order chemical distances,
tie-break dependent).

\begin{figure}[!htbp]
  \centering
  \includegraphics[width=0.95\linewidth]{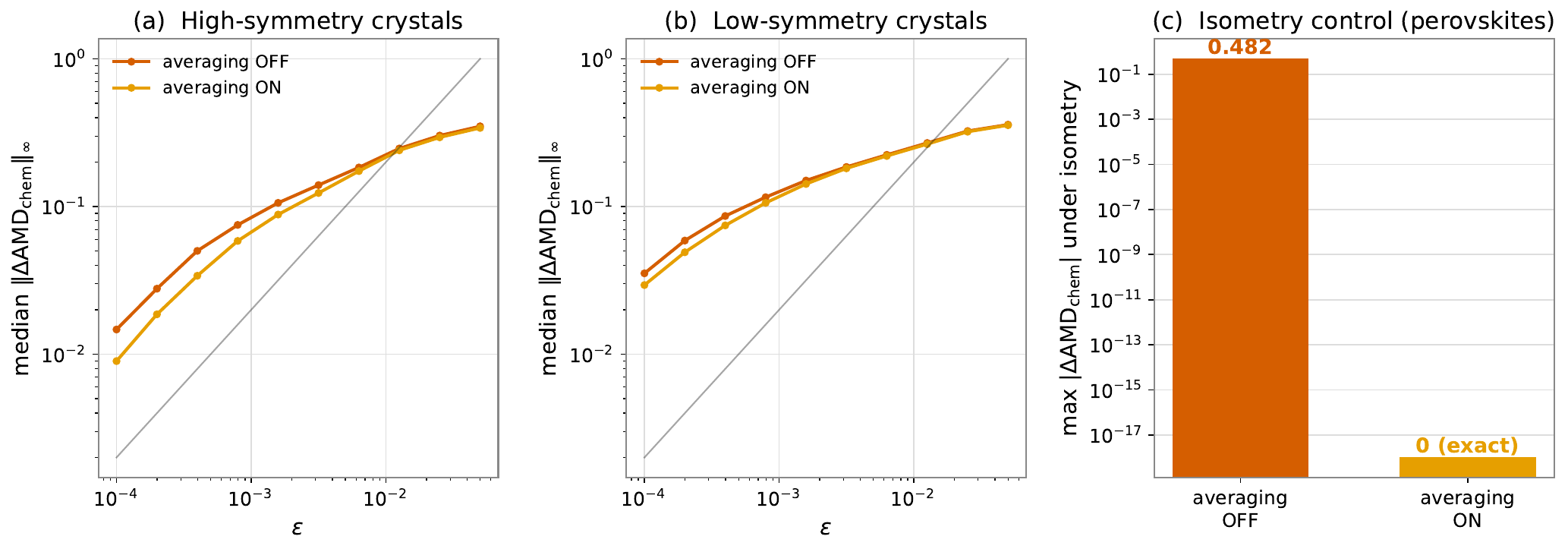}
  \caption{Multiplicity averaging.  (a) High-symmetry crystals, chemical
  block with averaging on and off against a slope-1 reference.  Averaging
  suppresses the tie-break jump most where degenerate shells are common.
  (b) Low-symmetry crystals, where degenerate shells are rare and the
  correction has little effect.  (c) Isometry control, the chemical-block
  distance between each structure and a randomly rotated, translated copy
  of itself.  With averaging the distance is exactly zero.}
  \label{fig:supp_e2_multiplicity}
\end{figure}

\suppsubsection{Periodic neighbour-search correctness proof}
\label{sec:supp_neighbor_search}

\paragraph{Proposition S1 (Pruning oracle).}
For the augmented distance
\begin{equation}
  d_{\mathrm{aug}} = \sqrt{(1-\wchem)|\Delta\mathbf{r}|^2
    + \wchem|\Delta\mathbf{e}|^2},
\end{equation}
any periodic image with $|\Delta\mathbf{r}| > r$ satisfies
$d_{\mathrm{aug}} > \sqrt{1-\wchem}\,r$.

\textit{Proof.}
Since $\wchem \in [0,1]$ and $|\Delta\mathbf{e}|^2 \geq 0$,
\begin{align*}
d_{\mathrm{aug}}^2
  &= (1{-}\wchem)|\Delta\mathbf{r}|^2 + \wchem|\Delta\mathbf{e}|^2 \\
  &\geq (1{-}\wchem)|\Delta\mathbf{r}|^2
   > (1{-}\wchem)r^2,
\end{align*}
where the second inequality follows from $|\Delta\mathbf{r}| > r$.
Taking square roots gives the result. \qed

\paragraph{Adaptive-radius neighbour search.}
To find the $k$ nearest augmented neighbours for each site without
enumerating all periodic images:

\begin{enumerate}
  \item Initialise search radius $r = 5.0$~\AA.
  \item For each site, query all periodic neighbours within radius $r$
    using \texttt{pymatgen.core.Structure.get\_all\_neighbors(r)}.
  \item For each site, sort neighbours by augmented distance and retain
    the $k$ closest.
  \item Check convergence.  If every site has at least $k$ neighbours and
    the $k$-th augmented distance is $\leq r$, stop.
  \item Otherwise, grow the radius geometrically, $r \leftarrow 1.5r$,
    and repeat from step~2 (maximum 12 iterations).
\end{enumerate}

The geometric growth factor of 1.5 balances rapid expansion with
moderate overhead.  Starting at 5~\AA\ covers the first coordination
shell for most crystal systems.

\suppsubsection{Isometry and supercell invariance}
\label{sec:supp_e1}

All blocks depend on positions only through interatomic distances, and
the crystal AMD is supercell-safe because a supercell multiplies the
motif without changing any atomic
environment~\citep{widdowsonAverageMinimumDistances2022}.
\label{sec:supercell}
We sampled $10{,}000$ structures from Alex-MP-20 and compared each with
four supercells ($2{\times}1{\times}1$, $2{\times}2{\times}2$,
$3{\times}1{\times}1$, and a random non-diagonal cell with
$|\det|\in\{2,3,4\}$), giving $40{,}000$ crystal--supercell pairs at
$k=k_{\mathrm{lat}}=100$ (geometric and lattice blocks).  With Algorithm~\ref{alg:primitive} enabled,
$\|\Delta R\|_\infty$ is zero to machine precision for every pair, and
recovery never failed.  Disabling the recovery gives
$\|\Delta R\|_\infty$ of order unity, so the step is necessary.  A noise
sweep on 400 structures shows that recovery collapses exact supercells
onto the primitive cell but keeps coordinate-perturbed supercells
distinct, as they are lower-symmetry crystals
(below).  For rigid isometries of perovskite
structures, the chemical-block distance is exactly zero when
multiplicity averaging is applied to degenerate shells
(Section~\ref{sec:supp_mult_avg}), and between $0.088$
(PbTiO$_3$, PbZrO$_3$) and $0.48$ (SrTiO$_3$) without it, because the
tie-break order otherwise depends on the orientation.  These values are
three fifths of the Pettifor separation of the A cation and oxygen,
which share the $a/\sqrt{2}$ shell around each of the three oxygen
sites.

The distance in the supercell test is the $L^\infty$ difference of the
geometric block ($a_0$ normalisation) and the lattice blocks at
$k=k_{\mathrm{lat}}=100$, written $\|\Delta R\|_\infty$.
Table~\ref{tab:supp_e1_numbers} gives the statistics of the $40{,}000$
crystal--supercell comparisons.  Invariance holds for diagonal and
sheared non-diagonal cells alike, and the implementation reproduces the
library's own \texttt{structure\_to\_rep} bit-for-bit.

\begin{table}[!htbp]
\centering
\caption{\textbf{Supercell invariance} over $40{,}000$
crystal--supercell comparisons ($10{,}000$ structures $\times$ 4 supercell
variants). With primitive-lattice recovery every pair falls below the
$10^{-8}$ tolerance; without it, none do.}
\label{tab:supp_e1_numbers}
\small
\resizebox{\linewidth}{!}{%
\begin{tabular}{lcccc}
\toprule
 & median $\|\Delta R\|_\infty$ & 99th pct. & max & fraction $<10^{-8}$ \\
\midrule
with recovery (Algorithm~\ref{alg:primitive} on)   & $2.7\times10^{-15}$ & $1.4\times10^{-14}$ & $3.6\times10^{-14}$ & $\mathbf{100.0\%}$ \\
without recovery (off)           & $1.8$ & $8.1$ & $11.3$ & $0.0\%$ \\
\bottomrule
\end{tabular}}
\end{table}

\paragraph{Recovery under coordinate noise.}
Exact $2{\times}2{\times}2$ supercells of $400$ \texttt{alex\_mp\_20}
structures were perturbed by Gaussian coordinate noise~$\sigma$ and
passed to recovery at four tolerance settings ($10^{-4}$ to $10^{-1}$).
The collapse rate is $100\%$ at $\sigma=0$ and $0\%$ at every
$\sigma>0$ for all tolerances, and the overcollapse rate is $0\%$
throughout.  An exact supercell is therefore recognised as the same
crystal re-tiled, and a perturbed one is kept as a distinct,
lower-symmetry crystal.  At the recommended tolerance ($10^{-4}$)
recovery never fails numerically.  Raising the tolerance does not
recover noisy supercells; it only destabilises the linear-algebra
matching.  Scripts and result files are in
\texttt{benchmarks/metric\_properties/} (\texttt{e1\_supercell\_safety.py},
\texttt{e1\_t4\_noise\_robustness.py}).

\begin{figure}[!htbp]
  \centering
  \includegraphics[width=0.9\linewidth]{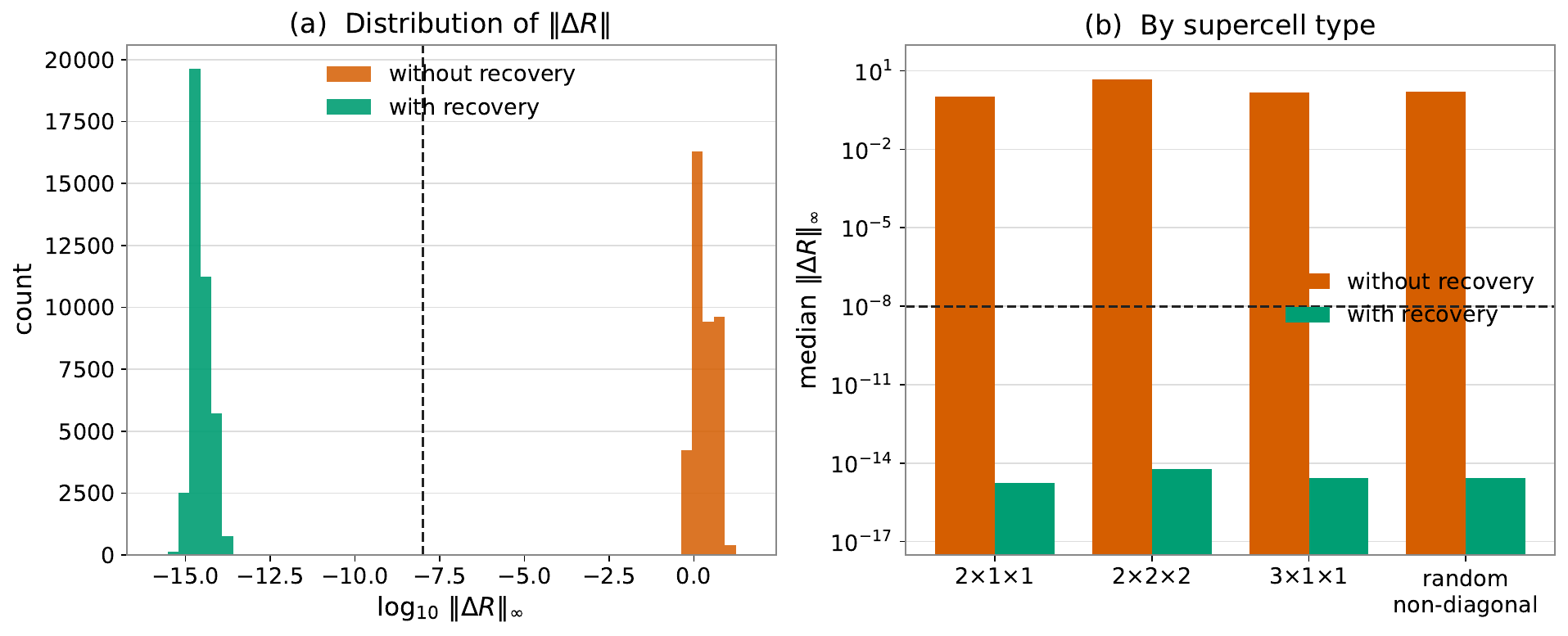}
  \caption{Supercell safety of $R$.  (a) Distribution of
  $\log_{10}\|\Delta R\|_\infty$ over all $40{,}000$ crystal--supercell
  comparisons.  With primitive-lattice recovery the values cluster at
  machine precision; without recovery they sit at order unity.  The
  dashed line marks the $10^{-8}$ invariance tolerance.  (b) Median
  $\|\Delta R\|_\infty$ per supercell type.}
  \label{fig:supp_e1_safety}
\end{figure}

\begin{figure}[!htbp]
  \centering
  \includegraphics[width=0.7\linewidth]{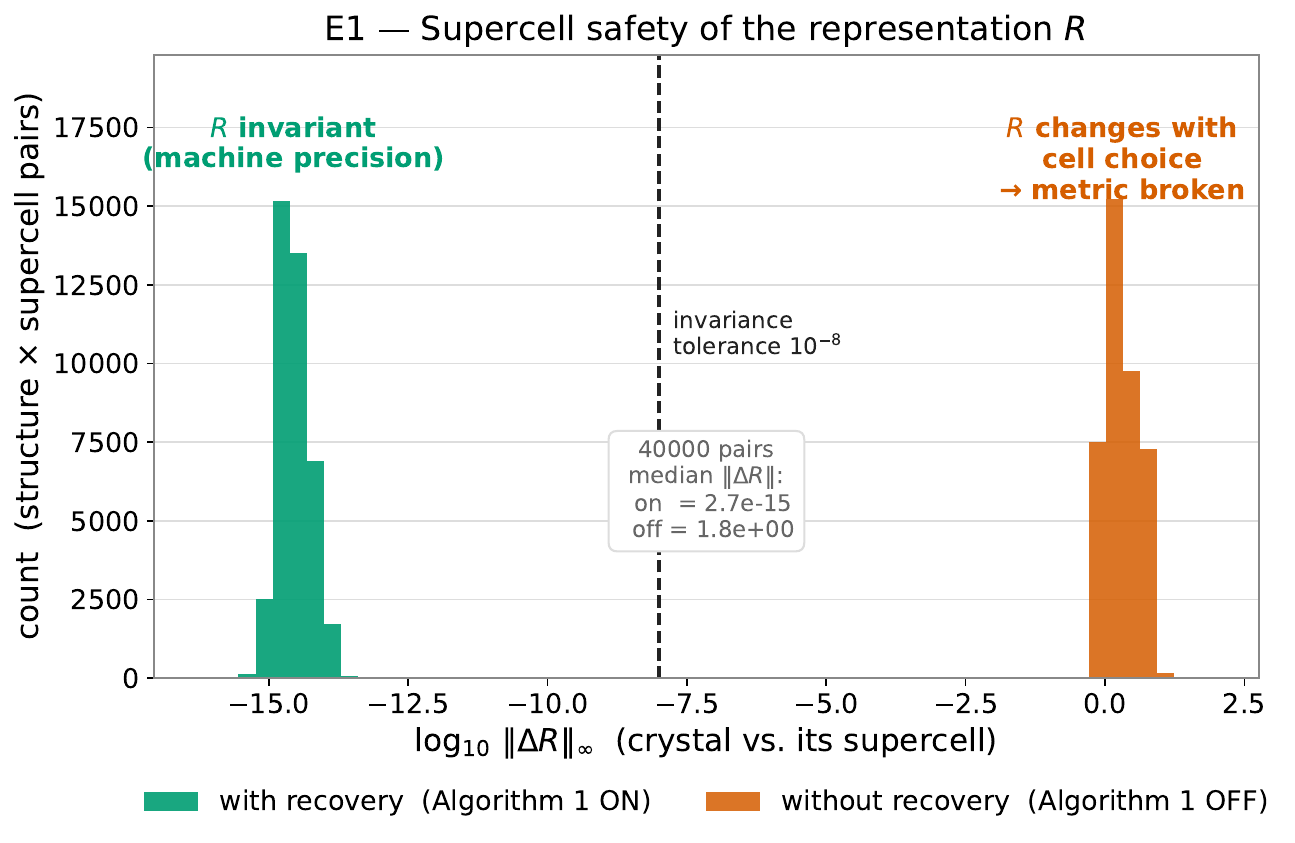}
  \caption{Histogram of $\|\Delta R\|_\infty$ for the crystal--supercell
  comparisons with and without primitive-lattice recovery.}
  \label{fig:supp_e1_hist}
\end{figure}

\begin{figure}[!htbp]
  \centering
  \includegraphics[width=0.8\linewidth]{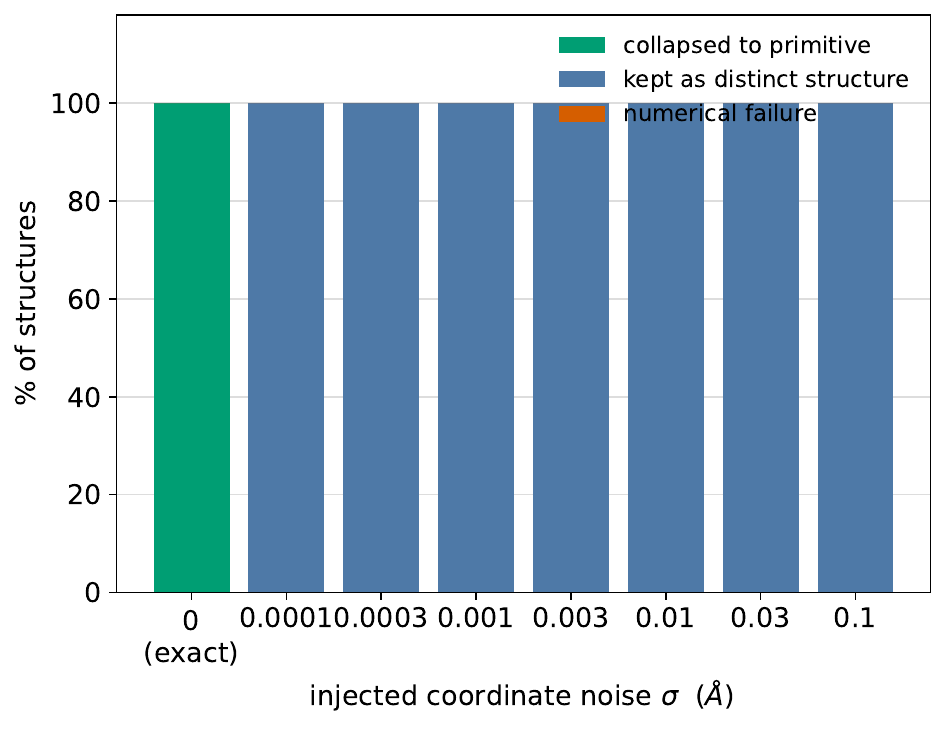}
  \caption{Primitive-lattice recovery under coordinate noise.  Outcome at
  the default tolerance ($10^{-4}$) as a function of the injected noise
  $\sigma$: collapsed to the primitive cell, kept distinct, or numerical
  failure.  Exact supercells collapse at every tolerance; perturbed
  supercells are kept distinct, and the over-collapse rate is zero
  throughout.}
  \label{fig:supp_e1_noise}
\end{figure}

\suppsubsection{Continuity under perturbation}
\label{sec:supp_e2}

Over $200{,}000$ perturbations of $1{,}000$ structures at fixed cell
($\varepsilon$ from $10^{-4}$ to $5\times10^{-2}$, twenty seeds), the
ratio $\|\Delta \Rlf\|_\infty/\varepsilon$ separates the blocks of $\Rlf$ as the
proposition predicts.  The crystal scale, lattice scale, and lattice
shape are exactly invariant to atomic motion inside a fixed cell, the
geometry block is bounded, and the identity-indexed chemical block
jumps by $\|\mathbf{e}_a-\mathbf{e}_b\|$ when two nearly equidistant
neighbours of different species exchange rank.  Multiplicity averaging
suppresses this discontinuity.  Under hydrostatic strain of $\pm5\%$ the
scale--shape split is exact to machine precision.
All tests in this section use $\Rlf$ (Section~\ref{sec:properties}).

Table~\ref{tab:supp_e2_blocks} reports the per-block ratio
$\|\Delta \Rlf\|_\infty/\varepsilon$ at the two extremes of the sweep.  A
bounded ratio is Lipschitz continuity; a ratio that grows as
$\varepsilon\to0$ marks a jump of fixed size.  Three blocks are exactly
invariant to machine zero, the geometry block is bounded and therefore
Lipschitz, and the chemical block carries a fixed jump whose ratio
diverges as $\varepsilon$ shrinks.  Multiplicity averaging suppresses
the jump but does not eliminate the underlying discontinuity, and the ratio
still diverges, more slowly.

\begin{table}[!htbp]
\centering
\caption{\textbf{Per-block response to coordinate
perturbation.}  Median ratio
$\|\Delta R_{\mathrm{block}}\|_\infty/\varepsilon$ at the two ends of
the sweep ($\varepsilon=10^{-4}$ and $5\times10^{-2}$), over $1{,}000$
\texttt{alex\_mp\_20} structures with $20$ seeds each
($200{,}000$ perturbations total, $k=k_{\mathrm{lat}}=100$).  A bounded
ratio as $\varepsilon\to0$ means the block is Lipschitz; a ratio that
grows as $\varepsilon$ shrinks means the block carries a fixed-size
jump.  Three blocks are exactly invariant because moving atoms inside a
fixed cell changes neither the cell volume nor the recovered primitive
lattice.  The geometry block is bounded and therefore Lipschitz.  The
chemical block carries a fixed jump whose ratio diverges as
$\varepsilon\to0$; multiplicity averaging suppresses the jump but does
not eliminate the underlying discontinuity.}
\label{tab:supp_e2_blocks}
\small
\resizebox{\linewidth}{!}{%
\begin{tabular}{llcc}
\toprule
Block of $\Rlf$ & behaviour & $\|\Delta \Rlf\|_\infty/\varepsilon$ at $10^{-4}$ & at $5\times10^{-2}$ \\
\midrule
crystal scale $s$                        & exactly invariant & $0$ & $0$ \\
lattice scale $\alat$                    & exactly invariant & $0$ & $0$ \\
lattice shape $\AMDlat/\alat$            & exactly invariant & $0$ & $0$ \\
geometry shape $\AMD/s$                  & Lipschitz (bounded) & $3.71$ & $3.27$ \\
chemical, multiplicity averaging on      & jumps suppressed & $171.6$ & $6.99$ \\
chemical, multiplicity averaging off     & tie-break jumps & $254.9$ & $7.08$ \\
\bottomrule
\end{tabular}}
\end{table}
\paragraph{Isometry control.}
A rotation and translation of a crystal is an isometry, so the
chemical-block distance between the original and the transformed copy
must be exactly zero.  We construct such pairs from the perovskite CIFs
shipped with the repository.  Each structure is subjected to a random
rigid rotation of the cell vectors and a random fractional shift of the
atomic coordinates (wrapping into the unit cell), and the chemical
block is computed with multiplicity averaging on and off.  With
averaging enabled the distance is exactly $0$ on every structure; with
it disabled a leak of $0.088$ remains, because the tie-break order
changes under the rotation even though the geometry is identical.
At the smallest perturbation ($\varepsilon=10^{-4}$) multiplicity averaging cuts the
chemical-block change by $39\%$ for high-symmetry crystals, where
degenerate shells are common, but only $17\%$ for low-symmetry crystals.

\paragraph{Dilation.}
Under hydrostatic strain of $\pm5\%$ the scale--shape split holds
exactly.  The worst deviation of any normalised block across all
structures is $4.9\times10^{-15}$, and the scale scalars track the
applied strain to $6.7\times10^{-16}$.  Primitive-lattice recovery did
not trigger its fallback once across the entire run.
The scripts are \texttt{e2\_continuity.py} and \texttt{e2\_make\_plots.py} in \texttt{benchmarks/metric\_properties/}.

\begin{figure}[!htbp]
  \centering
  \includegraphics[width=0.95\linewidth]{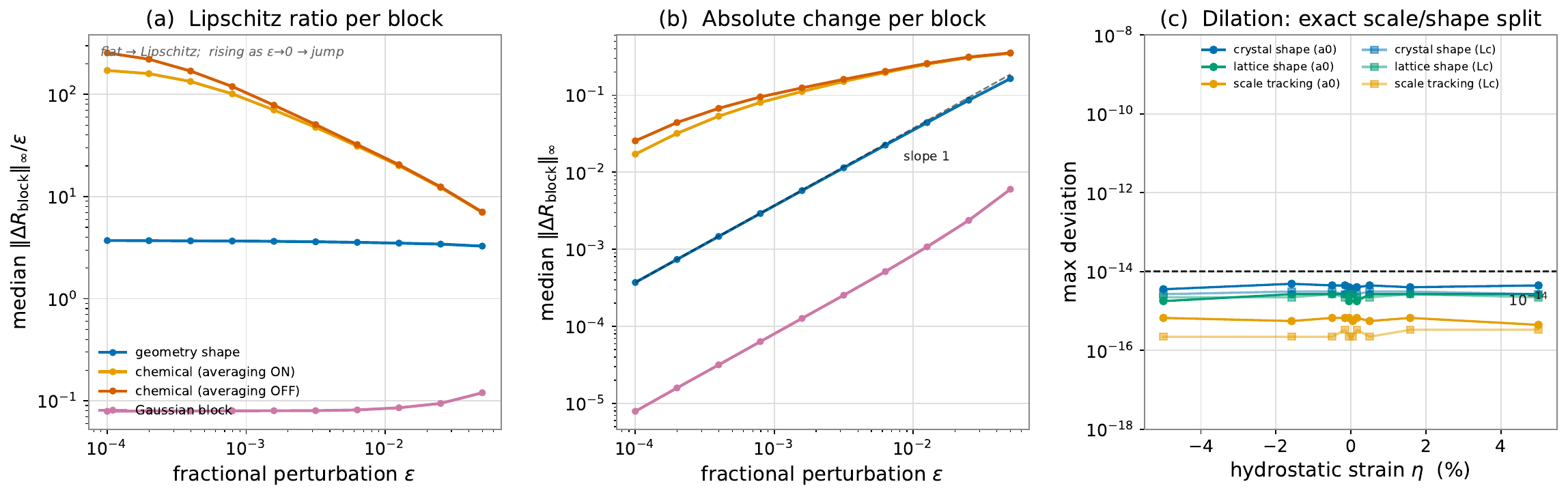}
  \caption{Per-block continuity and dilation tests.  (a) Lipschitz ratio
  $\|\Delta R_{\mathrm{block}}\|_\infty/\varepsilon$ against
  $\varepsilon$ for each block.  Flat curves are Lipschitz; a curve
  rising as $\varepsilon\to0$ marks a fixed-size jump.  (b) Absolute
  change against $\varepsilon$ with a slope-1 reference.  The geometry
  block tracks the reference; the chemical block flattens at small
  $\varepsilon$, confirming the finite jump of the unaveraged
  construction.  (c) Dilation test.}
  \label{fig:supp_e2_continuity}
\end{figure}

\suppsubsection{Characteristic-length normalisation}
\label{sec:supp_e3}
The comparison of the $a_0$ and $\ellc$ normalisations (Methods) uses
the 15 most populated space groups of MP-20 (at least 820 structures per
group), a cohort of $25{,}983$ structures in which SG~225
(Fm$\bar{3}$m) contributes $6{,}714$ structures and SG~129 (P4/nmm)
$820$.  Geometric AMDs ($k=100$, $\wchem=0$) are normalised by $a_0$ or
$\ellc$ and compared with the $L^\infty$ norm.  Cluster purity at $k$
is the fraction of the $k$ nearest neighbours of a structure that share
its space group, averaged over all structures.  The silhouette uses the
space groups as cluster labels on the precomputed distance matrix, and
the intra-/inter-group ratio divides the mean within-group distance by
the mean between-group distance (lower values indicate tighter
within-group clusters).  The ratio favours $a_0$
(Table~\ref{tab:e3_scale_shape}) because $a_0$ merges distinct
frameworks that share rigid local bonds into tighter clusters, at the
cost of between-group separation.  The pipeline is in
\texttt{benchmarks/scale\_shape/task2\_scale\_shape\_metrics/}.

\begin{table}[!htbp]
\centering
\caption{Crystallographic discrimination on the MP-20 top-15-space-group
cohort (25{,}983 structures).  Cluster purity at three $k$ values,
global silhouette, and intra-/inter-space-group distance ratio for
$a_0$ and $\ellc$ normalisations.  Bold marks the better value per
row.}
\label{tab:e3_scale_shape}
\begin{tabular}{lcc}
\toprule
Metric & $a_0$ & $\ellc$ \\
\midrule
Cluster purity ($k{=}10$)  & 0.757 & \textbf{0.781} \\
Cluster purity ($k{=}20$)  & 0.710 & \textbf{0.736} \\
Cluster purity ($k{=}50$)  & 0.641 & \textbf{0.667} \\
Global silhouette           & $-0.092$ & $\mathbf{-0.006}$ \\
Intra/inter distance ratio  & $\mathbf{0.719}$ & 0.689 \\
\bottomrule
\end{tabular}
\end{table}

\paragraph{Scale convention in the transport, stratification, and polymorph experiments.}
\label{sec:supp_scale_comparison}
The experiments of Sections~\ref{sec:n5}, \ref{sec:stratification}
and~\ref{sec:novelty_benchmarks} use $\ellc$ and were repeated under
the $a_0$ convention.  Both conventions satisfy the same invariances, and
the qualitative conclusions are the same under both.  Three
quantitative outcomes move.  The perturbed-query retrieval accuracy
improves under $\ellc$ at every level (top-1 of $R_{\mathrm{eucl}}$ at
$\sigma_{\mathrm{pos}}=0.05$\,\AA{} $0.567$ against $0.240$), the $R$
d2/9 threshold of TNovD is small but nonzero under $\ellc$ where it is
exactly zero under $a_0$, and the $R_{\mathrm{eucl}}$ coreset coverage
decays more slowly under $\ellc$ ($\sim7$ against $\sim24$ from 2 to
1\,024 picks).  On the 997 polymorph pairs, the scale blocks carry more
energy signal under $\ellc$ (crystal scale $\rho=0.483$ against
$0.396$), and once the lattice blocks are downweighted and the shells
equalised, $R_{\mathbf w}$ and $R_{\mathrm{stab}}$ reach almost the same
correlation under both conventions ($\rho=0.512$--$0.522$ under $\ellc$,
$0.515$ under $a_0$).  Both sets of results are in
\texttt{benchmarks/novelty\_distance/data/}.

\suppsubsection{Species-swap degeneracy}
\label{sec:supp_e4}
All tests in this section use $\Rlf$ (Section~\ref{sec:properties}).
The Gaussian block resolves the species-swap degeneracy on all $8{,}516$
equimolar binaries in \texttt{alex\_mp\_20}.

A single Gaussian width ($\sigma=1.0$) achieves $100\%$ resolution on
the $6{,}399$ genuinely distinct pairs with no false positive on the
$2{,}117$ isometric pairs, the same as the full five-width bank.

The isometric labels come from a StructureMatcher with
$\mathrm{ltol}=\mathrm{stol}=10^{-5}$.  At $10^{-4}$ one further pair is
labelled isometric, mp-30365 BeAu ($P2_13$, B20 type, $8$ sites).  Be
and Au occupy two $4a$ sites $(x,x,x)$ with $x_{\mathrm{Be}}=0.8454151$
and $x_{\mathrm{Au}}=0.1546092$.  The species swap maps the crystal
onto itself only if $x_{\mathrm{Be}}+x_{\mathrm{Au}}=1$, and the sum is
$1.0000243$, so the antistructure is a distinct crystal displaced by
$2.4\times10^{-5}$ in fractional coordinates (about
$1.1\times10^{-4}$\,\AA).  StructureMatcher identifies the two
at $10^{-4}$ and separates them at $10^{-5}$ and below.  The geometric,
chemical, and lattice blocks of $\Rlf$ are zero for this pair and the
Gaussian block gives $5.5\times10^{-7}$.

The geometric, chemical, and lattice blocks are invariant to the swap
($0\%$ separation on both subsets); only the Gaussian block separates
the distinct pairs ($100\%$) and it leaves every isometric pair at
the floating-point floor.  The Gaussian-block contributions of the
distinct pairs span $7.1\times10^{-10}$ to $1.09$ (median
$6.1\times10^{-3}$), and those of the isometric pairs $0$ to
$1.2\times10^{-13}$ (median $4.4\times10^{-16}$), so the resolution
threshold of $10^{-12}$ lies between the two populations.  For example,
RbGa (\texttt{alex<agm002066480>}, $C2/m$, $4$ sites) is a genuinely
distinct pair whose $\Rlf$ distance is $0.0$ without the Gaussian block
and $0.583$ with it.  The run covers the train, validation, and test
splits at $k=k_{\mathrm{lat}}=100$
(\texttt{benchmarks/metric\_properties/e4\_degeneracy.py}).

\begin{figure}[!htbp]
  \centering
  \includegraphics[width=0.95\linewidth]{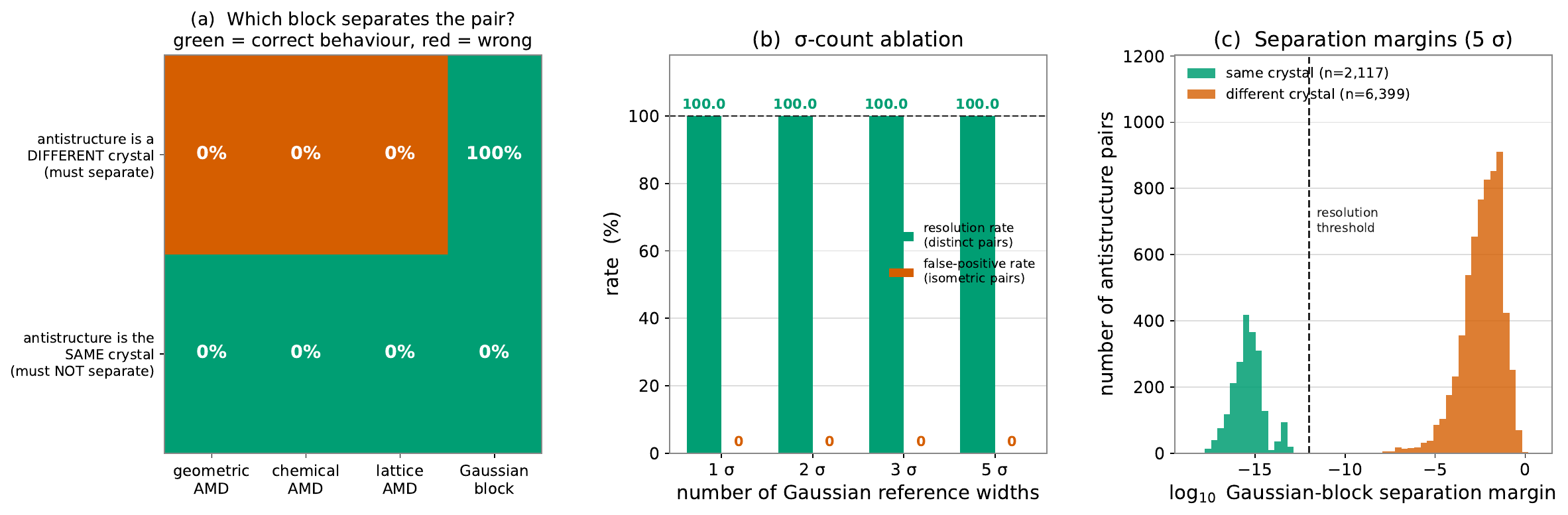}
  \caption{Species-swap degeneracy resolution.  (a) Block-attribution
  heatmap showing which block separates the antistructure pairs.  Only
  the Gaussian block separates the genuinely distinct pairs; the
  geometric, chemical, and lattice blocks are invariant to the swap.
  (b) Width-count ablation for one to five Gaussian widths.  A single
  width suffices for full resolution.  (c) Separation-margin
  distributions on a logarithmic scale.}
  \label{fig:supp_e4_degeneracy}
\end{figure}

\begin{figure}[!htbp]
  \centering
  \includegraphics[width=0.7\linewidth]{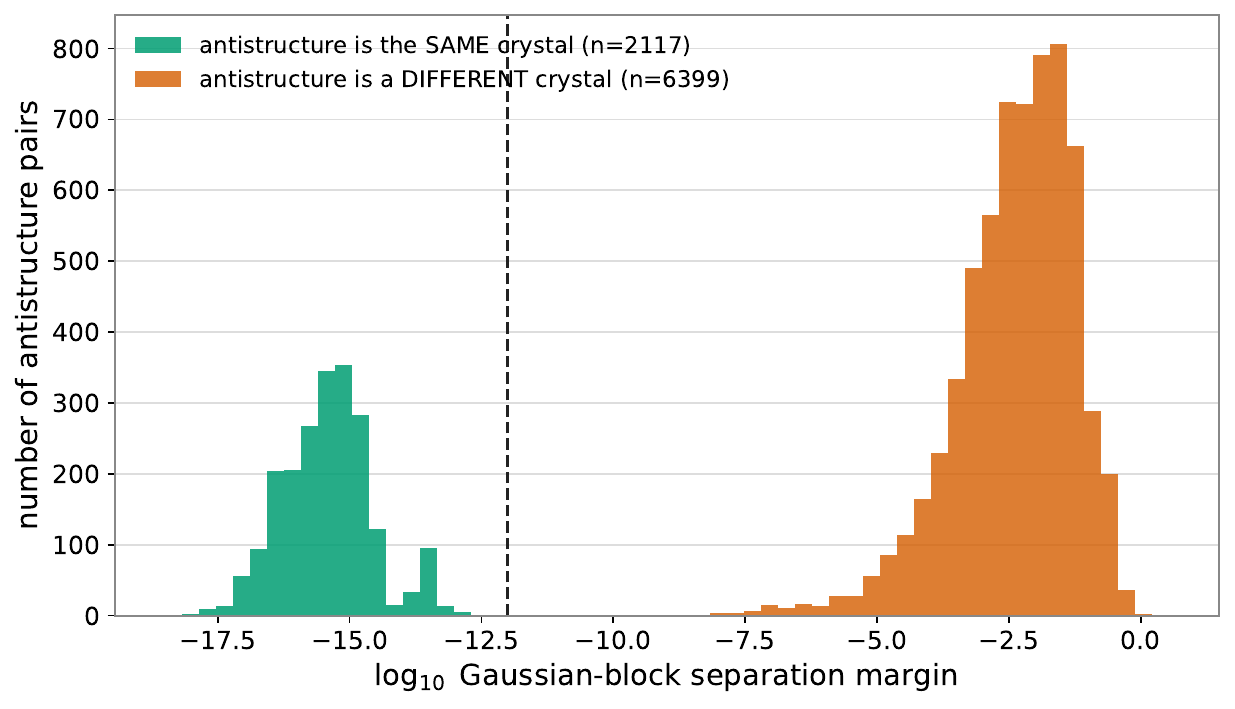}
  \caption{Separation-margin distributions.  Gaussian-block contribution
  to the distance for genuinely distinct antistructure pairs and for
  isometric pairs, on a $\log_{10}$ scale.  The dashed line marks the
  resolution threshold ($10^{-12}$).  The two populations do not overlap.}
  \label{fig:supp_e4_margins}
\end{figure}

\suppsubsection{Averaging loss, isospectral crystals, and chirality}
\label{sec:averaging_loss}
\label{sec:isospectral}
\label{sec:chirality}
The remaining rows of Table~\ref{tab:obstructions} are realised by
explicit examples.  The AMD is the mean of the per-site rows of the
PDD, and averaging is not injective.  The one-dimensional periodic
sets $\{0,1,4,7\}$ and $\{0,2,5,7\}$ modulo 16 have identical AMD for
every $k$ from 20 to 200, while their PDDs differ
(below).  The AMD depends on how the
pair distances are distributed among the sites, so an identical
$\theta$-series does not in general imply an identical AMD.  It does
when all sites are equivalent, because every row of the PDD then equals
the per-site share of the distance multiset.  The inequivalent
isospectral pair of Wang and Torquato~\citep{wangCanOneHear2024} has
two atoms of one species per cell, related by inversion through their
midpoint, and belongs to this class.  On the reconstructed pair, every
block of $\Rlf$, the PDD, and the $\theta$-series agree at the
floating-point floor from $k=20$ to $k=2000$
(Section~\ref{sec:supp_e4_wt}).  Whether isospectral crystals
with inequivalent sites share $R$ is not established.  Improper isometries
preserve distances, so a crystal in one of the 65 Sohncke
groups~\citep{flackChiralAchiralCrystal2003} and its enantiomorph share
$R$ exactly, as verified on $\alpha$-quartz ($P3_121$/$P3_221$).  The
completeness of $R$ is therefore generic and not universal; whether it
is generically complete up to reflection remains a conjecture,
consistent with collision scans and adversarial searches that found no
degeneracy outside this characterised set
(Section~\ref{sec:supp_assignment_details}).

\paragraph{Chirality.}
\label{sec:supp_e4_exact}
Right-handed $\alpha$-quartz ($P3_121$) was compared with its left-handed
enantiomorph ($P3_221$), generated by the spatial inversion
$\mathbf{f}\rightarrow-\mathbf{f}$, an improper isometry that preserves
all pairwise distances.  At $k=k_{\mathrm{lat}}=100$ every block of
$\Rlf$ and the PDD are identically zero.  StructureMatcher also reports
the pair as identical, because it matches structures up to any isometry,
including improper ones.

\paragraph{Averaging loss.}
An exhaustive search over subsets of $\mathbb{Z}_{16}$ yields the two
sets $S_1=\{0,1,4,7\}$ and $S_2=\{0,2,5,7\}$ modulo 16 with identical
AMDs and different PDDs.  Each set is embedded as a one-dimensional chain
along the $z$-axis of a tetragonal cell $\mathrm{diag}(L,L,16)$ with a
single species, with $L$ large enough that the first $k$ neighbours of
every site lie within the chain, and StructureMatcher confirms that the
embedded crystals are distinct.  The AMD difference is zero at
$k=20$, $50$, $100$, and $200$, while the PDD separates the pair by $3$
at every $k$, since $S_1$ has four distinct neighbour rows (weights
$\tfrac14$ each) and $S_2$ two (weights $\tfrac12$ each).  Both
demonstrations are in
\texttt{benchmarks/metric\_properties/e4\_exact\_degeneracies.py}.

\suppsubsection{Wang--Torquato isospectral pair}
\label{sec:supp_e4_wt}
The pair~\citep{wangCanOneHear2024} is parametrised by five shared
lattice parameters $(c_1,\dots,c_5)$ and two fractional basis positions
$p_2^{(1)}$, $p_2^{(2)}$, one per crystal, and the cell is rescaled to
volume $2$ (number density $1$ with $n=2$ particles).  The published
values, truncated to four significant figures, do not reproduce an
isospectral pair.  Their maximum $\theta$-series mismatch is
$1.5\times10^{-2}$ over $400$ pair distances, against the $10^{-8}$
convergence threshold of the original paper.  Isospectrality was
restored by minimising the sum of squared differences of the two
pair-distance spectra over the shared lattice and both basis positions
(Nelder--Mead, four random restarts).  Refining the basis alone leaves
the mismatch at $1.6\times10^{-2}$, and refining lattice and basis
reaches $2.0\times10^{-14}$, the floating-point floor
(Table~\ref{tab:supp_e4_wt_pub}).  The refined pair is inequivalent.
StructureMatcher returns no match at four tolerances from $10^{-5}$ to
$0.2$, an exhaustive scan over the eight point-group operations of the
shared lattice followed by translation matching gives a best isometry
residual of $0.71$, and both crystals are $P\bar{1}$.  On the refined
pair every block of $\Rlf$ agrees at $k=k_{\mathrm{lat}}=100$ (largest
difference $1.7\times10^{-14}$, in the geometric block), and the
$\theta$-series, AMD, and PDD mismatches are equal to each other at every
$k$ from $20$ to $2000$ ($1.2\times10^{-14}$ to $2.7\times10^{-14}$),
including $k=1000$ and $2000$, beyond the $400$ shells used in the
refinement (\texttt{benchmarks/metric\_properties/e4\_wang\_torquato.py}).

\begin{table}[!htbp]
\centering
\caption{\textbf{Published vs.\ refined parameters.}  The
five shared lattice parameters and two basis positions, as reported in
Wang and Torquato (Tables~II and~III, $d=3$ column) at four significant
figures, alongside the values obtained by numerical refinement.  The
refined pair is a genuine isospectral pair but is not numerically
identical to the published one.}
\label{tab:supp_e4_wt_pub}
\small
\begin{tabular}{lcc}
\toprule
Parameter & Published (4 sig.\ fig.) & Refined \\
\midrule
$c_1 = |a_2|/|a_1|$         & $0.9968$ & $1.0000$ \\
$c_2 = |a_3|/|a_2|$         & $0.8087$ & $0.8062$ \\
$c_3 = \angle(a_1,a_2)$     & $1.264$  & $1.2662$ \\
$c_4$ (azimuth ratio)       & $0.4268$ & $0.4350$ \\
$c_5$ (out-of-plane angle)   & $1.542$  & $1.5708\;(\pi/2)$ \\
$p_2^{(1)}$ (crystal 1)     & $(0.03015,\,0.5288,\,0.9164)$ & $(0.0312,\,0.5312,\,0.9182)$ \\
$p_2^{(2)}$ (crystal 2)     & $(0.7093,\,0.2096,\,0.5583)$ & $(0.7091,\,0.2091,\,0.5624)$ \\
\bottomrule
\end{tabular}
\end{table}

\suppsubsection{Assignment-collision scan}
\label{sec:supp_assignment_details}

For each of 270 structures sampled from alex-mp-20 (30 per atom count
$n \in \{2, \ldots, 10\}$), every distinct assignment of the
structure's species multiset over its sites is enumerated (identical
species exchanges deduplicated, capped at 250 uniformly sampled
decorations), $\AMD_{\mathrm{chem}}$ is computed at $k{=}40$ with
shell-completed multiplicity averaging, and decorations with identical
vectors ($\|\Delta\|_\infty < 10^{-6}$) are checked for isometry with
StructureMatcher at the species-swap tolerances.  A collision is counted
when a vector-identical decoration pair is non-isometric.

\begin{table}[!htbp]
\centering
\small
\caption{Assignment-collision rate by atom count $n$ (fraction of the
30 sampled structures with at least one confirmed non-isometric
collision pair), for $\AMD_{\mathrm{chem}}$ computed with MatterVial
PCA-15 and with the modified-Pettifor scale.  The Pettifor column uses
raw 1-D embedding values, matching the production path.}
\label{tab:supp_assignment_rate}
\begin{tabular}{cccc}
\toprule
$n$ & MatterVial PCA-15 & Pettifor (raw) & decorations/structure (median) \\
\midrule
2  & 0.000 & 0.000 & 2   \\
3  & 0.000 & 0.067 & 6   \\
4  & 0.100 & 0.533 & 12  \\
5  & 0.000 & 0.067 & 60  \\
6  & 0.067 & 0.233 & 30  \\
7  & 0.100 & 0.700 & 210 \\
8  & 0.267 & 0.933 & 250 \\
9  & 0.400 & 0.800 & 250 \\
10 & 0.433 & 0.933 & 250 \\
\bottomrule
\end{tabular}
\end{table}

The PCA-15 rate reaches $0.43$ at $n=10$, consistent with the $\sim$40\%
figure cited in the main text, and rises monotonically from $n=7$
onwards as the number of enumerated decorations outgrows the number of
symmetry-distinct chemical profiles the site-averaged AMD can
represent.  Nonzero rates at $n \in \{4, 6\}$ come from single
structures (3/30 and 2/30).  Across the 41 colliding structures under
PCA-15, 117 non-isometric vector-identical pairs were recorded.  In 42
of the 117 the per-site chemical neighbour rows still distinguish the
pair (pure averaging loss; the per-atom PDD would separate them).  In
the remaining 75 the per-site row multisets coincide, so the collision
is present already before the final mean over sites; three of these
are the global species-swap complements documented in the
antistructure analysis, and the rest involve three- or four-species
structures whose chemical-environment multisets coincide under a site
permutation that no isometry realises.

Embedding sensitivity is substantial.  With Pettifor distances the
rate reaches $0.93$ at $n=10$; a one-dimensional scale offers far fewer
distinct pairwise distances, so coincidental vector coincidences are
more frequent and most collisions are averaging loss (318 of 376
pairs).  The 1-D Pettifor column requires the raw embedding values.
Unit-normalising a positive 1-D scale maps every species to $+1$, so
the chemical channel is identically zero and every decoration collides.
The production \texttt{site\_embedding} applies unit normalisation only
for $d > 1$ embeddings; it does not affect multi-dimensional
embeddings such as PCA-15.

\suppsubsection{Completeness of the lattice, atom-count, and composition blocks}
\label{sec:supp_e5_full}
The scripts and full result grids of this section are in
\texttt{benchmarks/completeness/} (\texttt{results/}).

\paragraph{Lattice recovery.}

For each of the seven crystal systems, 10{,}000 Alexandria structures
were sampled (70{,}000 in total), and the cell was recovered from
$\AMDlat(k{=}50)$ and the cell volume, the information stored in $R$ and
available to the inversion model.  The recovery (\texttt{xtaldist.lattice.recover\_lattice})
builds Gram-matrix seeds from the successive minima read off the length
spectrum, polishes each seed by a least-squares fit in which the integer
coordinates of the lattice vectors are enumerated exactly at every
step, and adds $40$ random starts only when the best residual exceeds
$10^{-4}$.  Recovery is scored by lattice identity with \texttt{pymatgen}
\texttt{Lattice.find\_mapping}, which tests equality up to rotation and
change of basis, at a tight tolerance ($\mathrm{ltol}=10^{-5}$,
$10^{-3}$\,deg) and a loose one ($\mathrm{ltol}=10^{-2}$, $0.5$\,deg).
Neither the AMD residual nor the Niggli-parameter error is a sufficient
criterion, because Niggli reduction can return a different but
equivalent cell.

Table~\ref{tab:supp_schiemann} gives the per-crystal-system breakdown.

\begin{table}[!htbp]
\centering
\small
\caption{Lattice recovery from $\AMDlat(50)$ and the cell volume
(10{,}000 structures per crystal system).  ``Identical'' counts
recovered lattices equal to the true lattice at the loose (tight)
tolerance.  ``Shares stored data'' counts cells whose recovered lattice
is different but reproduces the 50 lattice lengths and the volume to
below $10^{-6}$\,\AA.}
\label{tab:supp_schiemann}
\resizebox{\linewidth}{!}{%
\begin{tabular}{lccccc}
\toprule
Crystal system & Identical & Residual $<10^{-2}$ & Shares stored data & Mean residual & Median residual \\
\midrule
Cubic         & 10{,}000 (10{,}000) & 10{,}000 & 0  & $9.4\times10^{-12}$ & $4.0\times10^{-15}$ \\
Hexagonal     & 10{,}000 (9{,}998)  & 10{,}000 & 0  & $4.8\times10^{-15}$ & $4.6\times10^{-15}$ \\
Monoclinic    & 9{,}974 (9{,}962)   & 9{,}990  & 26 & $1.8\times10^{-5}$  & $6.2\times10^{-15}$ \\
Orthorhombic  & 9{,}967 (9{,}958)   & 9{,}997  & 15 & $1.2\times10^{-5}$  & $4.7\times10^{-15}$ \\
Tetragonal    & 9{,}988 (9{,}963)   & 9{,}987  & 11 & $3.2\times10^{-5}$  & $3.4\times10^{-15}$ \\
Triclinic     & 9{,}968 (9{,}964)   & 9{,}998  & 30 & $5.6\times10^{-6}$  & $6.2\times10^{-15}$ \\
Trigonal      & 9{,}935 (9{,}934)   & 10{,}000 & 61 & $4.4\times10^{-7}$  & $5.9\times10^{-15}$ \\
\midrule
Total         & 69{,}832 (69{,}779) & 69{,}972 & 143 & & \\
\bottomrule
\end{tabular}}
\end{table}

\paragraph{Cells not determined by the stored lattice data.}
For $143$ cells the recovery converges to a lattice that reproduces all
50 lengths and the volume to below $10^{-6}$\,\AA\ but is not the true
lattice.  These cells are elongated ($a_{\max}/a_{\min}\geq3.5$;
trigonal 61, triclinic 30, monoclinic 26).  A basis vector longer than
every one of the first 50 lattice vectors has its height fixed by the
volume, but its offset in the plane of the shorter vectors is not
determined by the first 50 lengths.  With the 400 shortest lattice
vectors and the volume the true lattice is returned for all $70{,}000$
structures ($69{,}994$ at the tight tolerance, median $1.45$\,s per
structure), so these cells are fixed by a longer length list.  The proposition in the main text holds in the
limit $k\to\infty$, and these cells require a lattice block longer than
$k=50$.  A further $25$ cells (18 orthorhombic) are not recovered and
end with a residual between $1.5\times10^{-4}$ and $1.9\times10^{-2}$\,\AA;
no stage fails for any structure.  The recovery takes a median of
$0.85$\,s per structure.

\paragraph{Atom count.}
The atom count $n_{\mathrm{prim}}$ per primitive cell is recovered from
the cumulative-sum ratio
\begin{equation}
  \hat{n}(k) \;=\;
  \left[\frac{\sum_{j=1}^{k}\AMDlat(j)}
               {\sum_{j=1}^{k}\AMD(j)}\right]^3,
  \label{eq:supp_cumsum_n}
\end{equation}
which converges to $n_{\mathrm{prim}}$ as $k\to\infty$ because the
lattice point density is $n$ times the crystal point density.  The
cumulative sum smooths the shell-crossing oscillations of the pointwise
ratio.  On the $70{,}000$-structure sample (10{,}000 per crystal system),
rounding $\hat{n}(200)$ yields the correct integer for $69{,}666$
structures ($99.52\%$), with mean relative error $0.76\%$.  The $334$
failures are concentrated in high-symmetry systems (trigonal 107,
hexagonal 86, tetragonal 75) and correlate with lattice anisotropy
($r=0.89$ between $a_{\max}/a_{\min}$ and the estimation error).  Of
them, 274 resolve at $k=300$, 317 by $k=500$, and 333 by $k=2000$.  The
last one (mp-1027916, trigonal $P3m1$, $n=12$, $c/a=11.8$) is a
quasi-two-dimensional layered cell whose estimate enters the rounding
band at $k\approx2257$ and remains correct through $k=5000$.

\paragraph{Composition.}

Exact recovery is not limited to clean, fully-occupied formulas.  Over
20{,}000 real alex-mp-20 query compositions, perturbing 1--3 elements
by removing 5--50\% of their site occupancy (simulating multi-element
vacancies) and re-solving via NNLS recovers the \emph{exact defective}
composition with the same fidelity as the clean case, provided the
compression dimension is adequate.  For the ICSD Substitution embedding, JL
and JL-sparse reach $\geq 96\%$ exact recovery at $k=25$ and $\geq 99\%$
at $k=30$, across every tested vacancy fraction and up to 3 simultaneous
vacant elements.  NMF achieves 100\% exact recovery at $k=25$ for
MatterVial and $\geq 99.6\%$ for ICSD Substitution, so the NMF-30 recommended choice
for $\Rfull$ is well within the perfect-recovery regime.
PCA lags substantially, and even at $k=50$ it achieves only 63--64\%,
confirming that variance maximisation is poorly suited to composition
recovery, while methods that preserve non-negativity (NMF) generalise
well to defective compositions.

Exact composition recovery was tested for five compression methods
(PCA, JL, JL-sparse, NMF, coherence-optimised projection) and the
full-dimensional descriptor at dimensions $5$ to $50$, for the ICSD
Substitution (98-D) and MatterVial (832-D) embeddings, on 100{,}000
synthetic formulas (binaries through senaries, $n\le20$) and 100{,}000
real compositions sampled from alex-mp-20.  At NMF-30, composition
recovery is 100\% (MatterVial) on both synthetic and real formulas, and
99.6\% / 100\% (ICSD Substitution, synthetic / real).  PCA-15 achieves
only 15.4\% / 25.7\% (MatterVial, synthetic / real) and PCA-30 reaches
76.6\% / 88.4\%.  The composition map at PCA-15 is nevertheless
injective as a continuous function.  The minimum separation among
100{,}000 synthetic formulas is $0.140$ (ICSD Substitution) and $0.392$
(MatterVial), and among 96{,}126 unique real compositions $0.015$ and
$0.16$, all far above the NNLS solver tolerance ($10^{-6}$).  The
coherence-optimised projection improves recovery at low dimension
($66.7\%$ against $15.4\%$ for PCA at $k=15$ on synthetic formulas),
and NMF reaches $63.6\%$ at the same dimension, because its
non-negativity constraint aligns the embedding geometry with the NNLS
solver.  The vacancy model removes a fraction of the site occupancy of
one to three elements per formula and does not represent correlated
disorder or charge-balancing substitutions.

\begin{figure}[!htbp]
  \centering
  \includegraphics[width=0.85\linewidth]{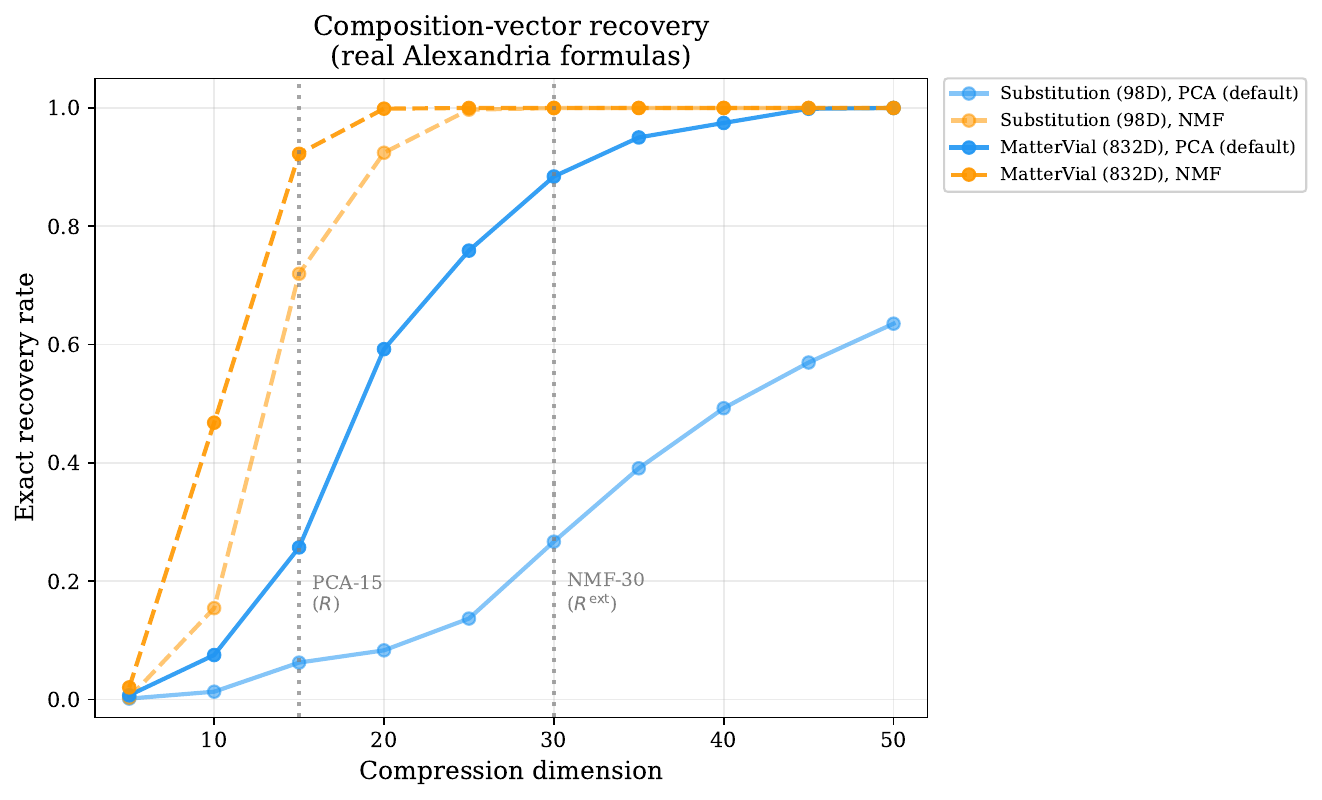}
  \caption{Composition-vector injectivity.  Exact-recovery rate of the
  element inventory by NNLS against the compression dimension for real
  Alex-MP-20 compositions, PCA against NMF.  The dashed lines mark the
  PCA-15 compression of the chemical AMD block and the NMF-30 composition
  block of $\Rfull$.  NMF recovers the exact inventory in every case at
  the operating dimension.}
  \label{fig:supp_e5_injectivity}
\end{figure}

\begin{figure}[!htbp]
  \centering
  \includegraphics[width=0.95\linewidth]{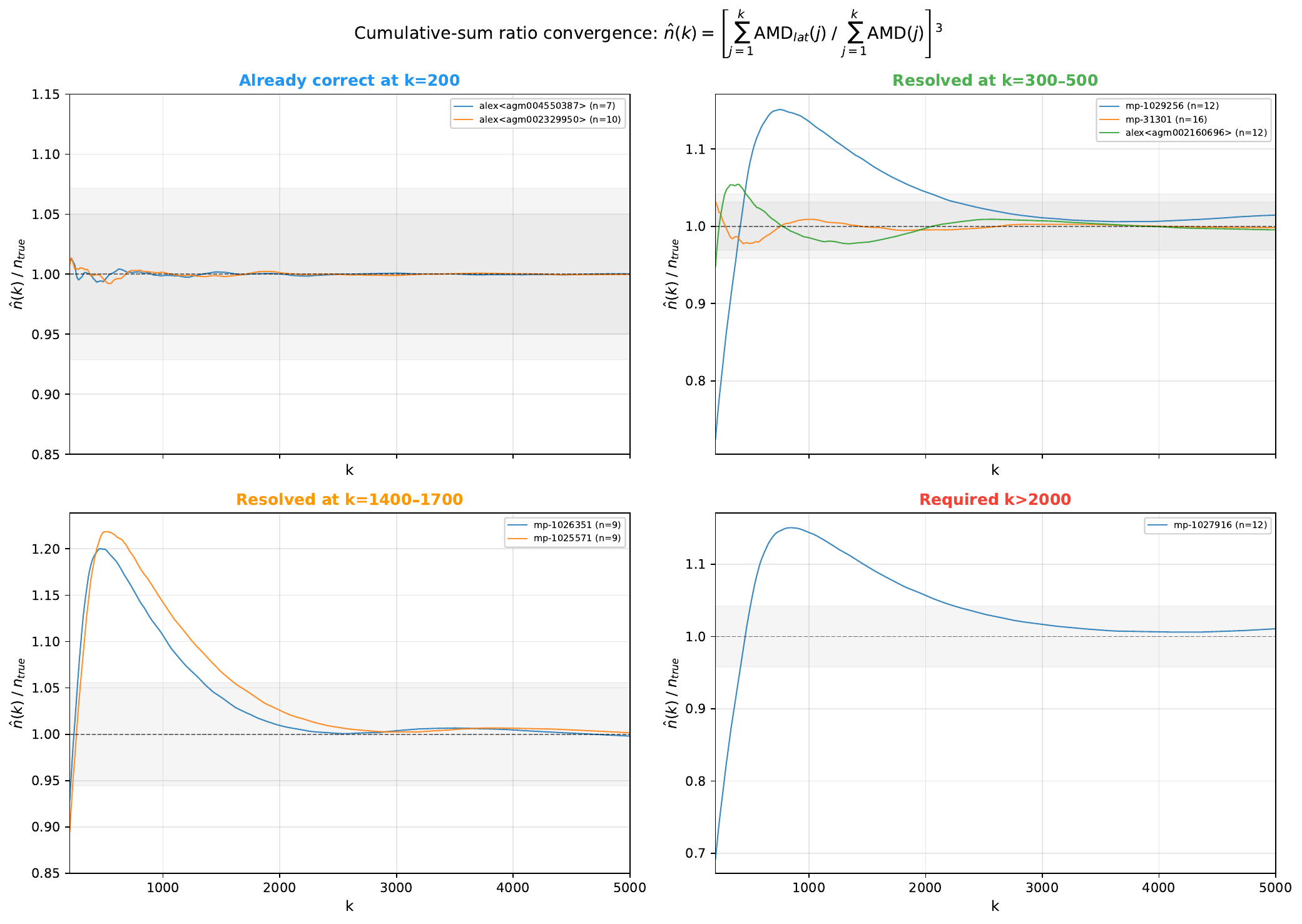}
  \caption{Convergence of the cumulative atom-count estimate
  $\hat{n}(k)/n_{\mathrm{true}}$ beyond $k=200$, grouped by resolution
  difficulty.  (a) Structures already correct at $k=200$.  (b) Structures
  resolved at $k=300$--$500$.  (c) Structures resolved at
  $k=1400$--$1700$.  (d) The final holdout, converging only at
  $k\approx2300$.  The shaded band is the rounding interval.}
  \label{fig:supp_e5_density}
\end{figure}

\suppsection{Elemental embeddings}
\label{sec:supp_embeddings_part}

\suppsubsection{Extraction of the MatterVial embeddings}

\paragraph{MatterVial AtomicFeaturizer.}
\label{sec:atomic_featurizer}

To enable large-scale extraction of elemental representations from the
Alexandria database, we extended the MatterVial featurizer with an
AtomicFeaturizer module.  This component aggregates GNN node features
across entire databases by streaming compressed structure files without
requiring full material structures in memory, making it feasible to
extract embeddings at the scale of millions of entries.

\paragraph{Extraction from the Alexandria database.}
\label{sec:extraction}

The Alexandria
database~\citep{schmidtMachineLearningAssistedDeterminationGlobal2023}
provides 5{,}068{,}744 DFT-relaxed inorganic crystal structures
(comprising 49{,}659{,}307 atomic environments in total) with formation
energies, band gaps, and convex-hull distances ($E_{\mathrm{hull}}$).
Each structure is featurized by the MatterVial
featurizer~\citep{gouveaCombiningFeaturebasedApproaches2026}, an
ensemble of ten GNN models spanning four architectural families:
MEGNet-based property models (MVL, six models, 32D each), latent graph
models ($\ell$-MM and $\ell$-OFM, 128D each), ROOST models (two
variants, 64D each), and the ORB foundation model (256D).
Concatenating all node features yields an 832-dimensional vector per
atom.

For each element $\alpha$, we accumulate the sum $\mathbf{s}_\alpha$ and
sum-of-squares $\mathbf{q}_\alpha$ of all node vectors across the entire
database by streaming the Parquet files,
\begin{equation}
  \boldsymbol{\mu}_\alpha = \frac{\mathbf{s}_\alpha}{n_\alpha}, \qquad
  \boldsymbol{\sigma}_\alpha = \sqrt{\frac{\mathbf{q}_\alpha}{n_\alpha}
    - \boldsymbol{\mu}_\alpha^2},
\end{equation}
where $n_\alpha$ is the count of occurrences of element $\alpha$.

The mean vectors are Z-scored using the global statistics
$(\bar{\mu}_k, \bar{\sigma}_k)$ computed in the Global pass, then
projected onto the unit hypersphere ($L^2$ normalisation).  Applying the
\emph{same} Global Z-score parameters to the Hull embeddings places both
dictionaries in the identical coordinate system, enabling direct
comparison.

We define two extraction strategies:
\begin{itemize}
  \item \textbf{Global}: all structures regardless of stability.
  \item \textbf{Hull}: only structures with
        $E_{\mathrm{hull}} \leq 50$~meV/atom, excluding thermodynamically
        implausible environments.
\end{itemize}
This yields two sets of 832-dimensional $\boldsymbol{\mu}$/$\boldsymbol{\sigma}$
vectors covering 89 elements (those with sufficient representation in
Alexandria).  For use in AAMD, the $\boldsymbol{\mu}$ vectors are
compressed by PCA to $k=15$ components for the chemical AMD blocks, or
by NMF to $k=30$ components for the composition vector.  The per-element
standard-deviation vectors $\boldsymbol{\sigma}_\alpha$ also yield a
\emph{Promiscuity Index}, $\|\boldsymbol{\sigma}_\alpha\|_2$, which
measures how much the GNN's representation of an element fluctuates
across different crystal environments
(Section~\ref{sec:supp_promiscuity}).

\suppsubsection{Representational quality}
\label{sec:supp_embedding_extraction}
\label{sec:supp_umap_rq}

\paragraph{Representational quality metrics.}
\label{sec:rq_metrics}

We evaluate the elemental embeddings on four tasks spanning the range
from chemical classification to relational reasoning:
\begin{description}
  \item[RQ1 -- Linear probing] A logistic regression is trained on the
    embedding vectors to predict categorical elemental properties
    (metal/non-metal, period, orbital block $s/p/d/f$, transition-metal
    membership).  High accuracy with a linear model indicates that the
    property is linearly separable in the embedding space.
  \item[RQ2 -- $k$-NN Jaccard] For each element, the five nearest
    embedding-space neighbours are compared with the five nearest
    neighbours by electronegativity, atomic radius, period, and group
    using the Jaccard index (intersection over union).  This tests
    whether the local neighbourhood structure of the embedding agrees
    with conventional chemical similarity.
  \item[RQ3 -- UMAP trustworthiness] Measures whether pairs that appear
    close in the 2D UMAP projection are genuinely close in the
    full-dimensional space~\citep{van2008visualizing}, guarding against
    visual artefacts in the projection.
  \item[RQ4 -- Chemical analogy] Vector arithmetic of the form
    $\mathbf{e}_{\mathrm{Na}} - \mathbf{e}_{\mathrm{Li}} +
    \mathbf{e}_{\mathrm{K}}$ is evaluated; the nearest neighbour to the
    resulting vector should be $\mathbf{e}_{\mathrm{Rb}}$.  Top-1
    accuracy is reported over 23 such analogy pairs.
\end{description}

The RQ1--RQ4 tasks are applied to the elemental embeddings before they
enter the crystal representation (Table~\ref{tab:embedding_quality}).
The Global MatterVial dictionary is the recommended choice, with the
best chemical-analogy accuracy, strong linear separability, and the
highest $k$-NN Jaccard similarity among data-driven embeddings.  Without
supervision, a UMAP projection of the 832-dimensional space recovers a
periodic-table-like layout, with halogens and noble gases in tight
clusters and transition metals in contiguous bands.  Mantel tests
between pairwise embedding distances and pairwise electronegativity
differences ($r = 0.386$, $p < 10^{-90}$) and atomic radius
($r = 0.331$, $p < 10^{-90}$) give moderate, highly significant positive
correlations.

\begin{table}[!htbp]
\centering
\small
\caption{Element-embedding quality.  The first four columns (Metal,
Period, Block, TM) are RQ1 linear-probe classification accuracies for
each property; RQ2 is group-neighbour Jaccard similarity; RQ3 is UMAP
trustworthiness at $k=5$; and RQ4 is chemical-analogy top-1 accuracy.
Bold marks the best value in each column.}
\label{tab:embedding_quality}
\begin{tabular}{lccccccc}
\toprule
Embedding & Metal & Period & Block & TM & RQ2 & RQ3 & RQ4 \\
\midrule
MatterVial Global (832D) & 95.5\% & \textbf{53.9\%} & \textbf{98.9\%} & \textbf{95.4\%} & 0.331 & \textbf{0.986} & \textbf{73.9\%} \\
MatterVial Hull (832D) & \textbf{96.6\%} & 51.7\% & 97.8\% & 95.4\% & 0.325 & 0.978 & 60.9\% \\
ICSD Substitution (98D) & 98.8\% & 34.7\% & 94.4\% & 91.0\% & 0.281 & 0.885 & 43.5\% \\
Pettifor (1D) & 81.0\% & 32.6\% & 77.6\% & 65.2\% & \textbf{0.375} & 0.998 & 34.8\% \\
Random (832D) & 75.3\% & 30.3\% & 47.2\% & 59.5\% & 0.037 & 0.741 & 0.0\% \\
\bottomrule
\end{tabular}
\end{table}

The full 832-dimensional space is redundant for chemical
representation.  Linear-probing and analogy metrics saturate at about
10--20 PCA components.  At $k=10$ the Hull dictionary reaches 98.9\%
orbital-block accuracy and 69.6\% analogy accuracy, and the Global
dictionary 97.8\% and 60.9\%, while RQ3 stays above 0.98 for both.
PCA-15 is the recommended choice for the late-fusion chemical AMD block
($\Rfull$ and the other late-fusion constructions), where only pairwise
embedding distances enter, and the reference formulation of $R$ uses the
full 832-dimensional embedding.  Composition recovery requires a higher
dimensionality and a different compression
(Section~\ref{sec:supp_e5_full}).

\paragraph{Global and Hull dictionaries.}
\label{sec:supp_global_hull}
Global embeddings achieve higher analogy accuracy (73.9\% against
60.9\%), better period and block classification, and higher UMAP
trustworthiness.  Hull embeddings perform marginally better on
metal/non-metal classification (96.6\% against 95.5\%) and on $k$-NN
stability prediction (80.1\%$\pm$0.87\% against 79.7\%$\pm$1.25\%).
Global embeddings are the recommended choice for structure comparison,
and Hull embeddings may be preferred when stability prediction is the
primary goal.

\paragraph{Promiscuity index.}
\label{sec:supp_promiscuity}
The $L^2$ norm of the per-element standard-deviation vector
$\boldsymbol{\sigma}_\alpha$, the \emph{Promiscuity Index}, is large for
elements that occupy a diverse range of bonding environments and small
for chemically uniform elements.  For the MatterVial Global dictionary
it correlates with the elemental bulk modulus (Spearman $\rho=0.546$,
$p<10^{-6}$), and transition metals have a higher mean value than
non-transition elements (46.7 against 40.9).  The highest values are
those of Re (54.3), Os (53.6), and V (53.5), and the lowest those of Ne
and Ar (14.2) and O (29.0).  The full ranking is in
\texttt{figures/phase4\_flexibility\_ranking.json}.

\begin{figure}[!htbp]
  \centering
  \begin{minipage}{0.48\linewidth}\centering
    \includegraphics[width=\linewidth]{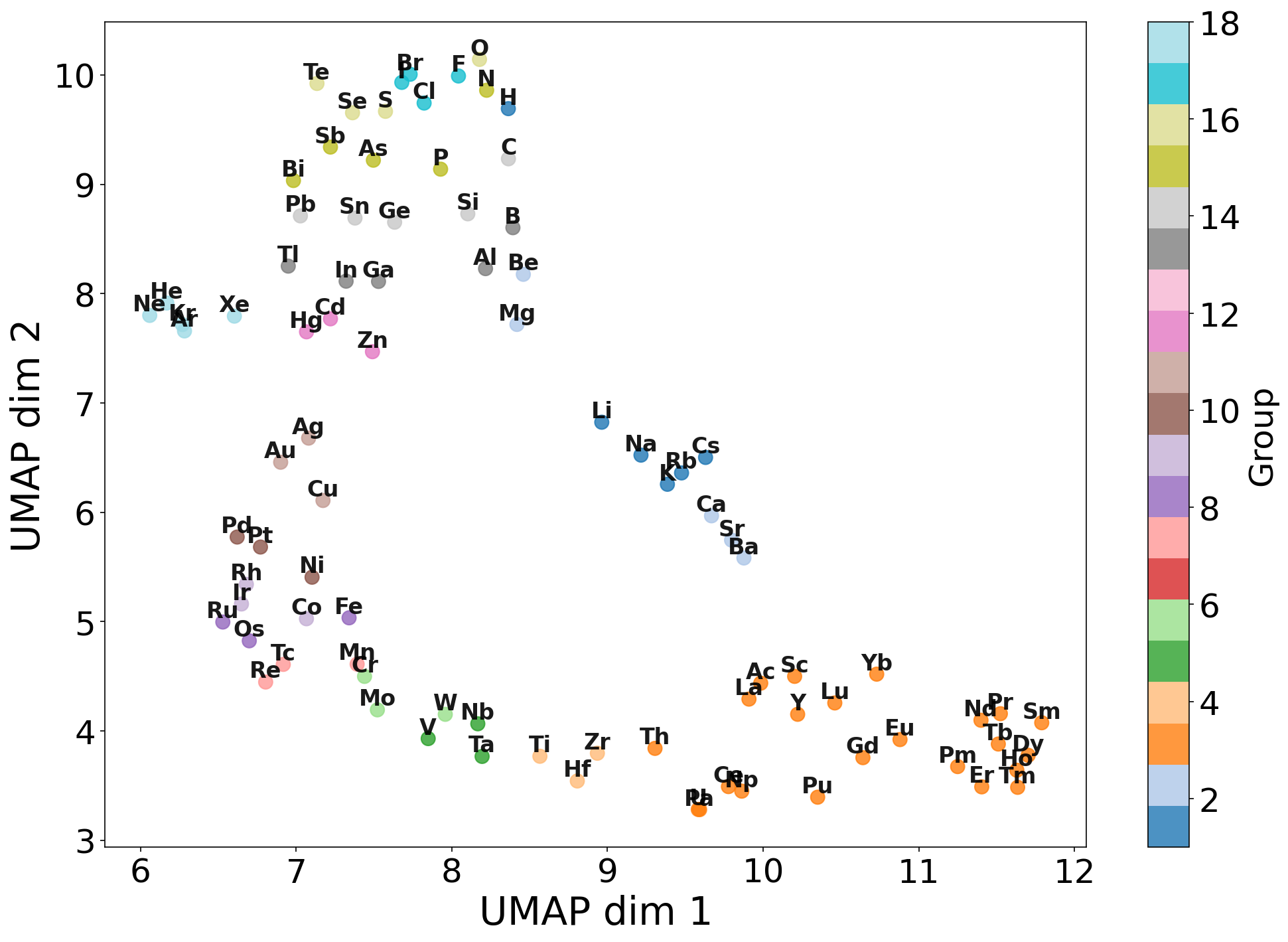}\\[2pt]
    (a) coloured by group
  \end{minipage}\hfill
  \begin{minipage}{0.48\linewidth}\centering
    \includegraphics[width=\linewidth]{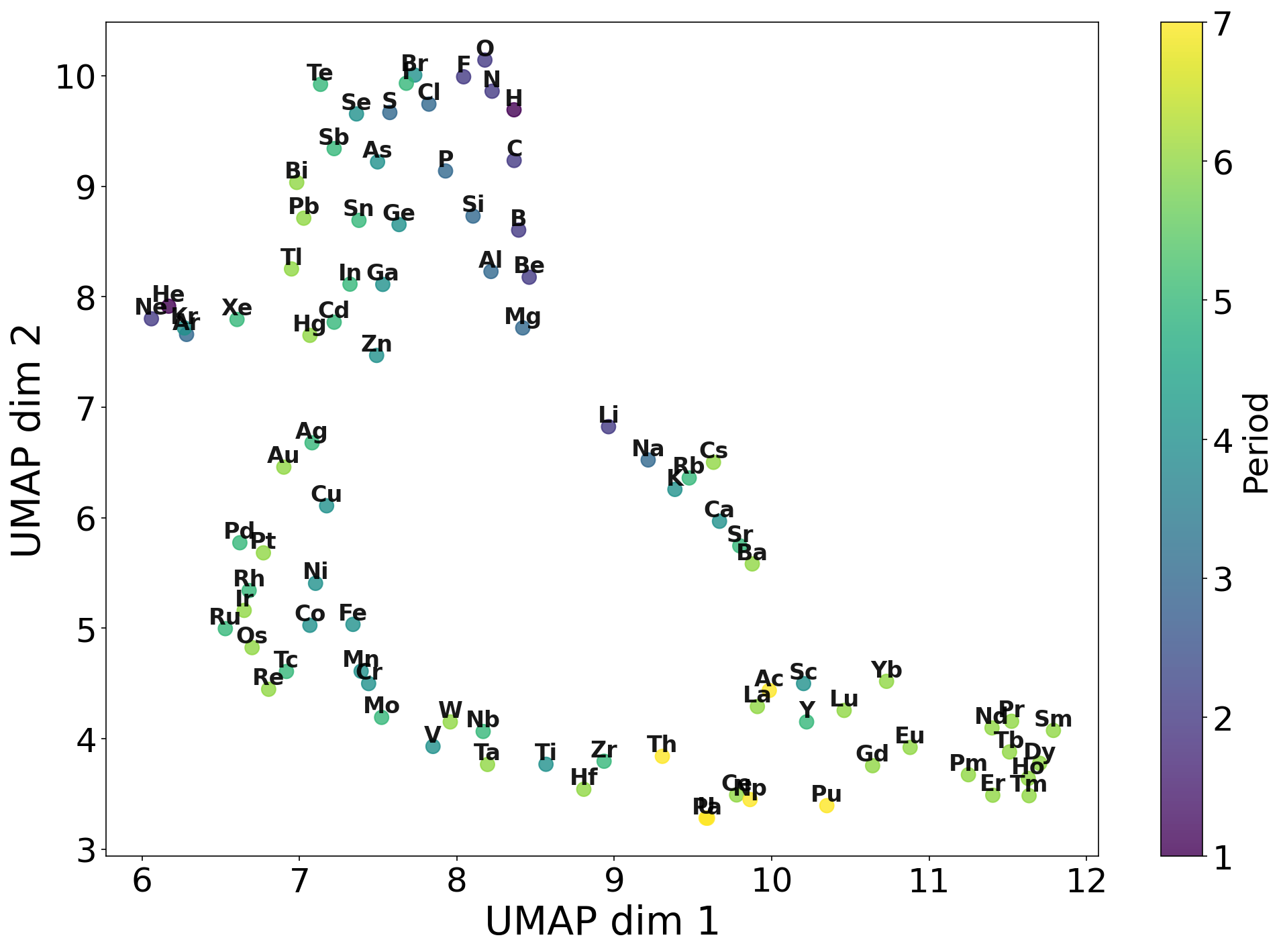}\\[2pt]
    (b) coloured by period
  \end{minipage}
  \caption{UMAP projection of the 89 MatterVial elemental embeddings
  (832-dimensional).  The elements self-organise into a
  periodic-table-like topology without explicit supervision, with the
  alkali and alkaline-earth metals, transition metals, lanthanides and
  actinides, and non-metals occupying distinct regions.}
  \label{fig:supp_umap_group_period}
\end{figure}

\begin{figure}[!htbp]
  \centering
  \begin{minipage}{0.48\linewidth}\centering
    \includegraphics[width=\linewidth]{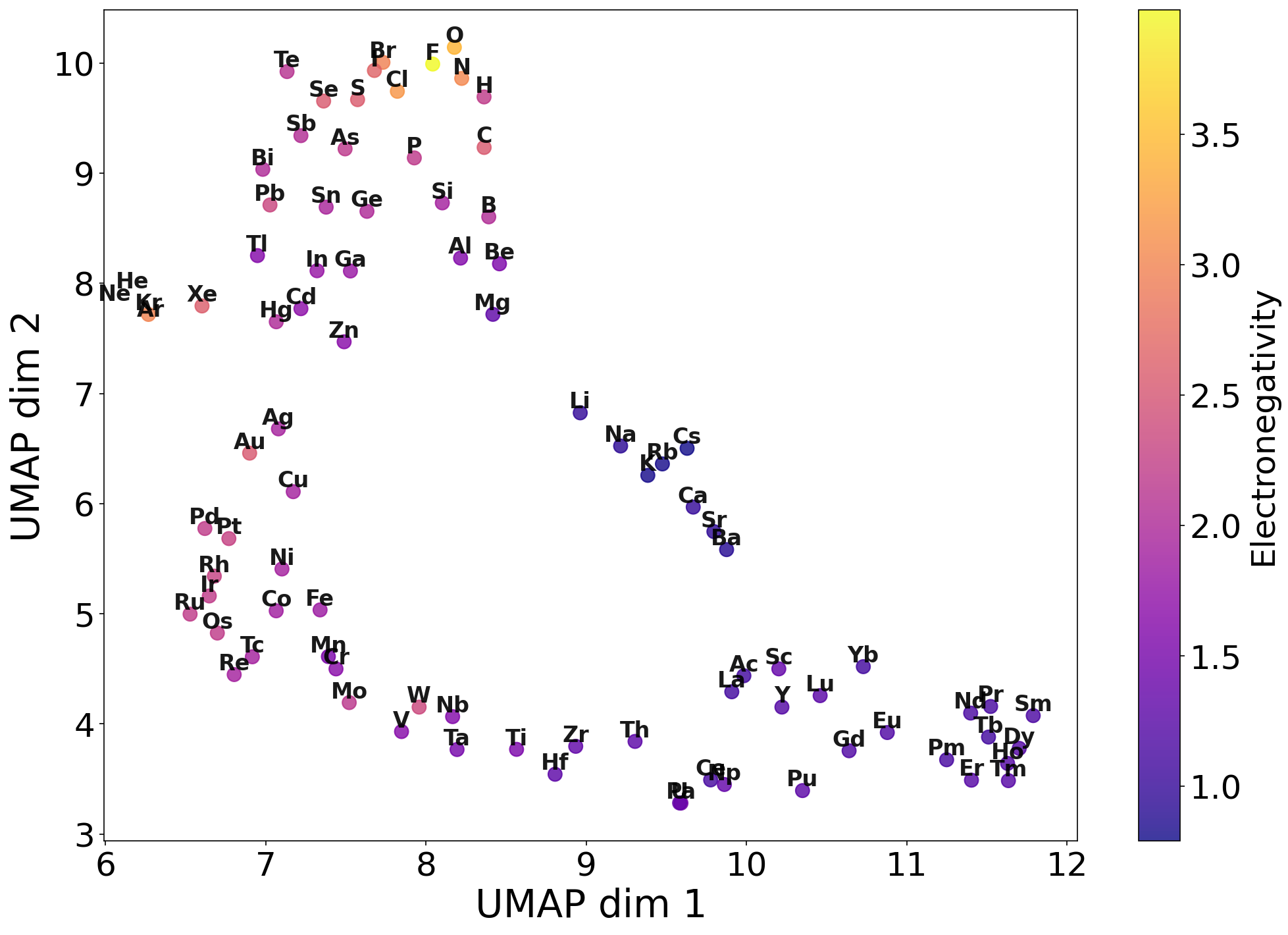}\\[2pt]
    (a) coloured by electronegativity
  \end{minipage}\hfill
  \begin{minipage}{0.48\linewidth}\centering
    \includegraphics[width=\linewidth]{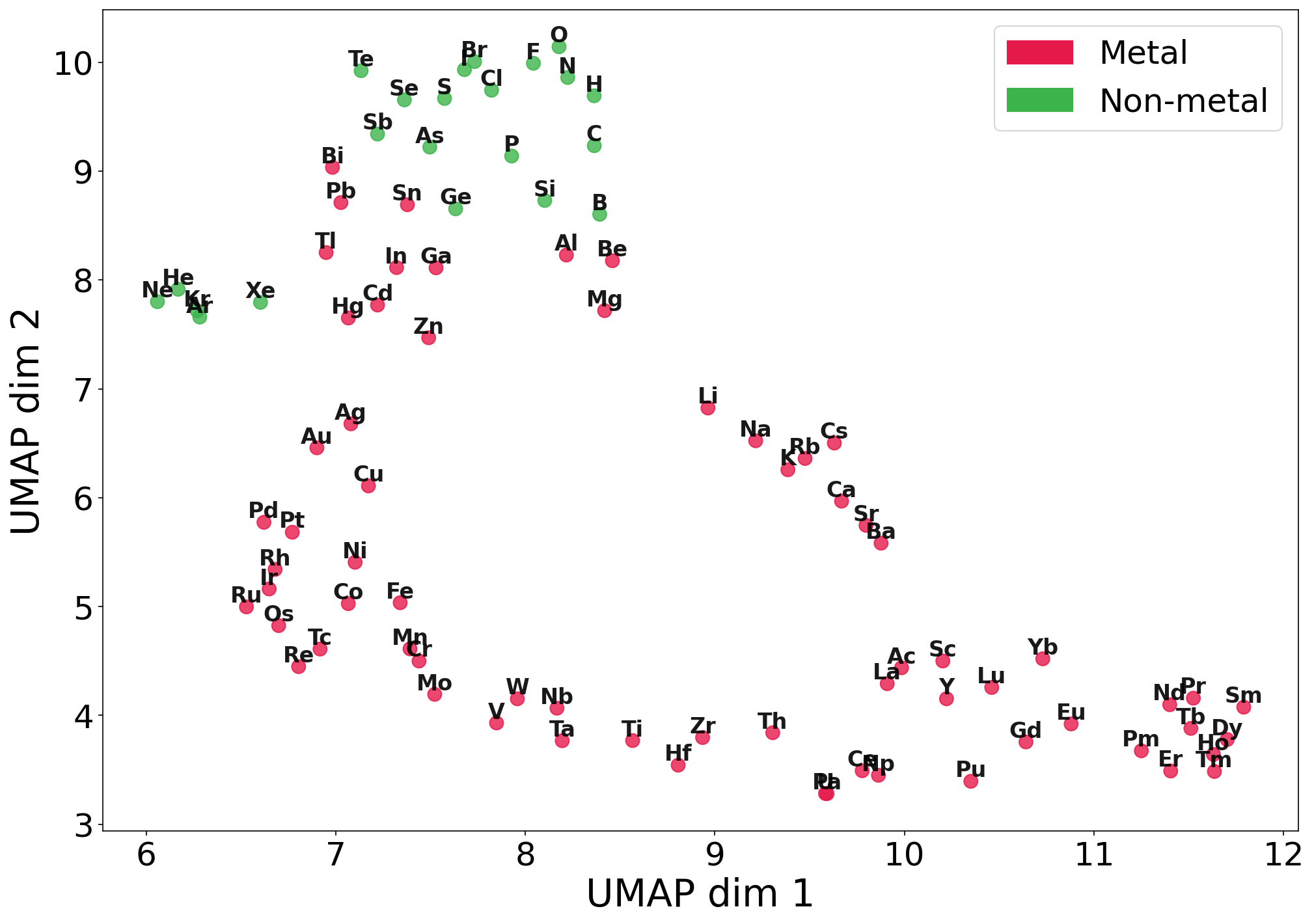}\\[2pt]
    (b) coloured by metal identity
  \end{minipage}
  \caption{The same UMAP projection coloured by electronegativity and by
  metal/non-metal identity.  Both quantities vary smoothly over the
  embedding space, although no property information enters the
  construction of the embeddings beyond the occurrence statistics of
  DFT-relaxed structures.}
  \label{fig:supp_umap_en_metal}
\end{figure}

\begin{figure}[!htbp]
  \centering
  \includegraphics[width=0.6\linewidth]{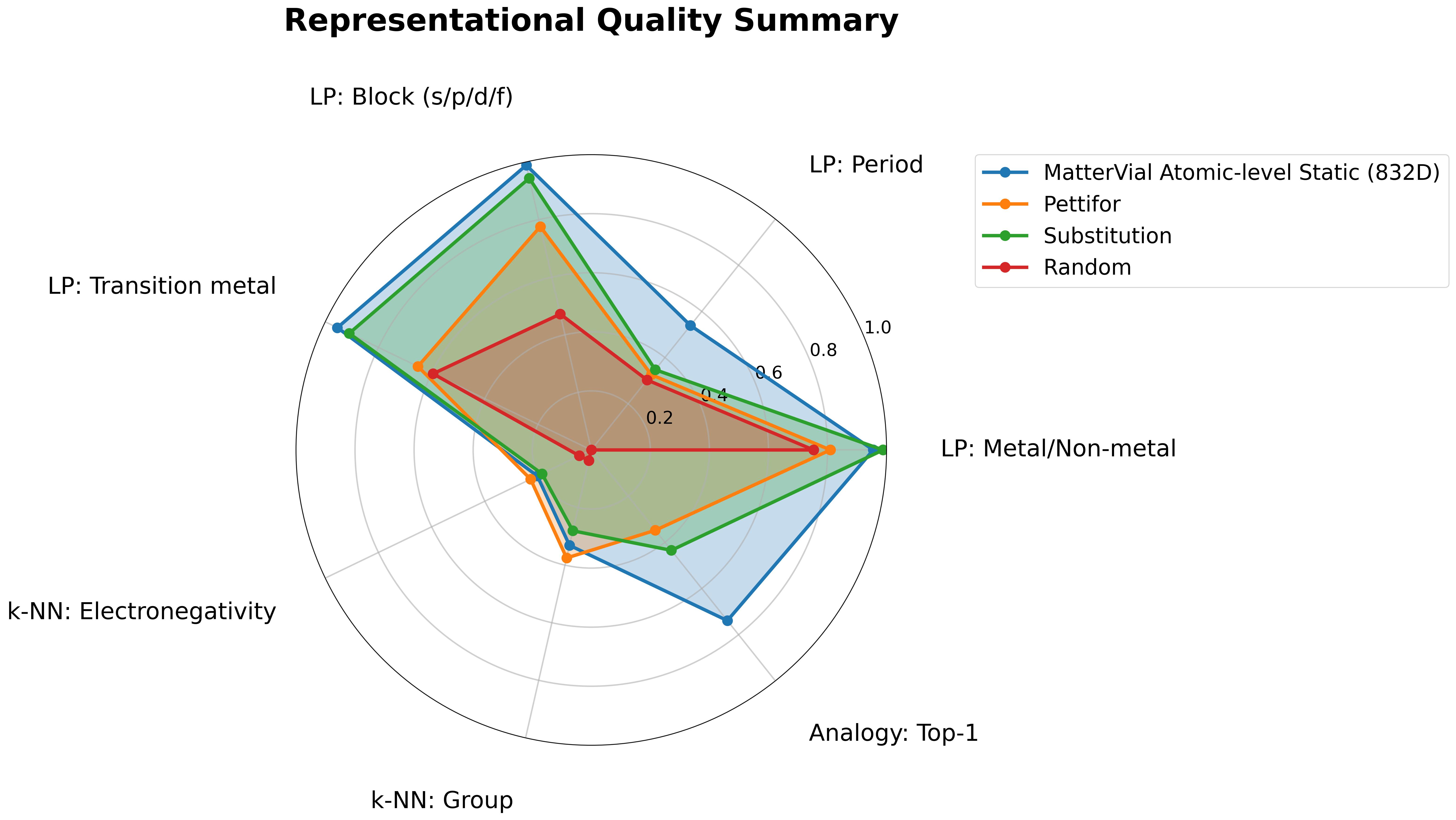}
  \caption{Representational-quality summary (linear probing, $k$-NN
  agreement, trustworthiness, chemical analogy) for the elemental
  embeddings.  The MatterVial embedding scores highest on most metrics,
  in particular chemical analogy ($73.9\%$ top-1).}
  \label{fig:supp_rq_radar}
\end{figure}

\suppsubsection{Compression of the embeddings}
\label{sec:supp_phase9}
\label{sec:compression_methods}

For composition-recovery and embedding-quality sweeps, five compression
methods are compared:
\begin{description}
  \item[PCA] Principal component analysis fit on the per-element
    embedding matrix, retaining $k$ components.
  \item[Johnson--Lindenstrauss (JL)] Dense random Gaussian projection
    onto $k$ dimensions.
  \item[JL-sparse] Sparse random projection onto $k$ dimensions.
  \item[NMF] Non-negative matrix factorisation of the embedding matrix
    into $k$ components.
  \item[Coherence-optimised projection] A learned projection trained to
    minimise the mutual coherence of the compressed embedding matrix,
    designed to maximise sparse-recovery injectivity for composition
    decoding (Section~\ref{sec:assignment_collisions}).
\end{description}
The same RQ1--RQ4 battery is applied to each compressed embedding, with the results below.

\paragraph{RQ1--RQ4 sweep.}
Table~\ref{tab:supp_phase9_rq} reports RQ1--RQ4 for each compression
method at selected dimensions.  For the MatterVial embedding, PCA and
NMF best preserve chemical semantics (RQ1 0.77--0.85, RQ4 0.39--0.70),
while JL and JL-sparse are intermediate (RQ1 0.54--0.80, RQ4 0.09--0.65)
and improve with dimension.  The ICSD Substitution embedding follows the
same ranking at lower scores (RQ1 0.63--0.78, RQ4 0.36--0.56).  For all
methods except the coherence-optimised projection, RQ3 remains above
0.92 for MatterVial.

\begin{table}[!htbp]
\centering
\small
\caption{Compression-method representational quality.  RQ1--RQ4 results for selected compression dimensions.
RQ1 is linear-probe mean accuracy; RQ2 is group-neighbour Jaccard mean;
RQ3 is UMAP trustworthiness at $k=5$; RQ4 is chemical-analogy top-1 accuracy.}
\label{tab:supp_phase9_rq}
\begin{tabular}{llccccccccc}
\toprule
& & \multicolumn{4}{c}{MatterVial} & \multicolumn{4}{c}{Substitution} \\
\cmidrule(lr){3-6} \cmidrule(lr){7-10}
Method & $k$ & RQ1 & RQ2 & RQ3 & RQ4 & RQ1 & RQ2 & RQ3 & RQ4 \\
\midrule
PCA & 5  & 0.770 & 0.188 & 0.991 & 0.478 & 0.737 & 0.161 & 0.985 & 0.360 \\
PCA & 15 & 0.842 & 0.200 & 0.990 & 0.565 & 0.778 & 0.170 & 0.966 & 0.520 \\
PCA & 25 & 0.837 & 0.198 & 0.980 & 0.696 & 0.755 & 0.161 & 0.893 & 0.560 \\
PCA & 50 & 0.795 & 0.199 & 0.980 & 0.652 & 0.628 & 0.157 & 0.866 & 0.440 \\
\midrule
JL & 5  & 0.647 & 0.094 & 0.950 & 0.087 & 0.647 & 0.090 & 0.941 & 0.040 \\
JL & 15 & 0.643 & 0.127 & 0.936 & 0.217 & 0.688 & 0.116 & 0.905 & 0.200 \\
JL & 25 & 0.730 & 0.154 & 0.942 & 0.478 & 0.685 & 0.134 & 0.923 & 0.360 \\
JL & 50 & 0.725 & 0.160 & 0.933 & 0.522 & 0.752 & 0.149 & 0.900 & 0.440 \\
\midrule
JL-sparse & 5  & 0.542 & 0.067 & 0.934 & 0.087 & 0.628 & 0.077 & 0.930 & 0.040 \\
JL-sparse & 15 & 0.795 & 0.127 & 0.930 & 0.391 & 0.641 & 0.124 & 0.886 & 0.240 \\
JL-sparse & 25 & 0.727 & 0.136 & 0.924 & 0.348 & 0.745 & 0.122 & 0.891 & 0.440 \\
JL-sparse & 50 & 0.778 & 0.171 & 0.955 & 0.652 & 0.750 & 0.141 & 0.884 & 0.520 \\
\midrule
NMF & 5  & 0.772 & 0.147 & 0.991 & 0.391 & 0.745 & 0.144 & 0.977 & 0.400 \\
NMF & 15 & 0.851 & 0.192 & 0.987 & 0.652 & 0.773 & 0.154 & 0.930 & 0.480 \\
NMF & 25 & 0.854 & 0.193 & 0.982 & 0.652 & 0.750 & 0.137 & 0.861 & 0.560 \\
NMF & 50 & 0.848 & 0.191 & 0.971 & 0.609 & 0.726 & 0.103 & 0.734 & 0.400 \\
\midrule
Coh. & 5  & 0.512 & 0.035 & 0.943 & 0.048 & 0.514 & 0.034 & 0.881 & 0.000 \\
Coh. & 15 & 0.511 & 0.036 & 0.602 & 0.000 & 0.500 & 0.034 & 0.576 & 0.048 \\
Coh. & 25 & 0.495 & 0.044 & 0.553 & 0.000 & 0.480 & 0.040 & 0.569 & 0.000 \\
Coh. & 50 & 0.442 & 0.039 & 0.537 & 0.048 & 0.494 & 0.039 & 0.530 & 0.048 \\
\bottomrule
\end{tabular}
\end{table}

\paragraph{AMD correlation.}
For 1{,}000 random polymorph pairs from Alexandria, we compute the
Pearson correlation between the AMD distance in the compressed embedding
space and the ground-truth Chamfer distance.  All compression methods
yield comparable correlations ($r \approx 0.54$--$0.55$), with NMF
marginally highest ($r = 0.553$ at $k=50$) and coherence-opt marginally
lowest ($r \approx 0.54$).  The correlation is largely insensitive to
both compression method and dimension, indicating that the AMD--Chamfer
relationship is preserved regardless of how the embedding is compressed.

\paragraph{Property correlation.}
A balanced sample of 380 structures (190 metals and 190 non-metals) from
Alexandria tests the Pearson correlation between the first PCA component
of the structure-level embedding and the DFT band gap, and the balanced
accuracy of a $k$-NN metal/insulator classifier.  NMF achieves the
strongest band-gap correlation for MatterVial ($r\approx-0.38$ at
$k=15$), and PCA of the substitution embedding the best metal
classification accuracy ($81\%$ at $k=30$).  JL and JL-sparse give
band-gap correlations whose sign changes across dimensions, and the
coherence-optimised projection is near chance on both metrics.  The
full sweeps are in \texttt{benchmarks/elemental\_embeddings\_benchmarking/}.

\paragraph{Coherence-optimised projection.}
The coherence-optimised projection improves composition recovery at low
dimension (Section~\ref{sec:supp_e5_full}) but lowers every
representational-quality metric (RQ1--RQ4, band-gap correlation, and
metal/insulator classification), with an AMD--Chamfer correlation only
marginally lower than that of the other methods.  NMF combines strong
composition recovery (63.6\% at $k=15$) with preserved chemical
semantics and is the preferred non-PCA compression when both objectives
matter.

\suppsubsection{Learned element spaces in the chemical block}
\label{sec:supp_element_spaces}
The learned element spaces of Ref.~\citenum{rignaneseElementDimension2026}
(Materials Cloud Archive \doi{10.24435/materialscloud:jg-04}) give a vector of
four, eight or twelve dimensions for 86 elements, learned through a bottleneck
from crystal structures (structural network, $N=10^5$) or from compositions
alone.  They replace the MatterVial embedding in the early-fused chemical block
of $R$ (forms G and C) and are compared at equal dimension with PCA
compressions of the MatterVial (P) and ICSD substitution (S) embeddings.
Because the delivered structural space is not centred while the PCA controls
are, the structural space is run both as delivered (G) and centred on the 84
well-determined elements (Gc); the centred arm is the like-for-like
comparison.  Structures containing He, Ne or Ar, which have no learned vector,
are excluded from every form (common mask), and dropping structures with Kr or
Xe, which are flagged as not well determined, changes no AUC by more than
$1.1\times10^{-4}$.  Table~\ref{tab:supp_element_spaces} reports copy
detection (same-formula search, filtered set as in
Table~\ref{tab:copy_detection}), the relabelling AUC (random element
replacement at fixed geometry against $0.03$\,\AA\ positional noise), and the
pass rate on the 872 chemical-hierarchy triplets.

\begin{table}[!htbp]
\centering\small
\caption{Learned element spaces in the chemical block of $R$ on the common
mask.  $d$-dependent length is the length of the part of the vector that
depends on the embedding dimension.  Intervals and paired differences are in
\texttt{n15g\_formulations.json}.}
\label{tab:supp_element_spaces}
\resizebox{\linewidth}{!}{%
\begin{tabular}{lcccc}
\toprule
Form & $d$-dependent length & Copy AUC, filtered & Relabelling AUC & Hierarchy pass rate \\
\midrule
G4 (structural, as delivered) & 0 & 0.927 & 0.958 & 91.3\% \\
G8 & 0 & 0.926 & 0.920 & 87.6\% \\
G12 & 0 & 0.927 & 0.884 & 87.7\% \\
G4c (structural, centred) & 0 & 0.927 & 0.965 & 90.3\% \\
G8c & 0 & 0.927 & 0.930 & 88.3\% \\
G12c & 0 & 0.928 & 0.891 & 86.6\% \\
C8 (composition route) & 0 & 0.927 & 0.918 & 88.1\% \\
P8 (MatterVial PCA, $d=8$) & 0 & 0.927 & 0.923 & 90.1\% \\
S8 (substitution PCA, $d=8$) & 0 & 0.927 & 0.945 & 91.9\% \\
F0 (MatterVial-832, reference) & 0 & 0.928 & 0.773 & 86.4\% \\
F1 (MatterVial PCA-15) & 0 & 0.927 & 0.881 & 88.2\% \\
F2 (Pettifor) & 0 & 0.923 & 0.658 & 89.2\% \\
\bottomrule
\end{tabular}}
\end{table}

\suppsection{Applied distance tests}
\label{sec:supp_applied}
These tests compare formulations of $R$ with classical and learned
descriptors on property locality, linearity along physical paths,
polymorph discrimination, chemical ranking, energy correlation,
stratification, and retrieval.

\suppsubsection{Formulations of \texorpdfstring{$R$}{R} and fusion modes}
\label{sec:supp_formulations}

The formulations of $R$ share the AAMD blocks and differ in the
elemental embedding, the chemical weight $\lambda$, the weighting of the
blocks, and the norm (Table~\ref{tab:formulations}; definitions in
Methods).  The reference formulation (Section~\ref{sec:Rcanon}) uses the 832-dimensional MatterVial
embedding, whose element vectors have unit norm and nearly equal pairwise
distances (median $1.45$, $10$th--$90$th percentile $1.25$--$1.54$).  Its
chemical term therefore records whether neighbouring sites carry the same
element more than which elements they carry.  Replacing every element of
$1{,}000$ MP-20 test structures by a random other element at fixed
geometry moves the reference $R$ by a median of $0.024$, and this change is
separated from $0.03$\,\AA\ positional noise with a ROC AUC of only $0.77$.
The weight $\lambda=0.75$ and the extended representation $\Rfull$, which
keeps an explicit composition block, raise this AUC to $0.94$.  On the
chemical-hierarchy triplets of Section~\ref{sec:hierarchy},
$\lambda=0.75$ keeps the pass rate of the reference ($86.5\%$ against
$86.4\%$, all distortion triplets passed), $\lambda=1$ loses distortion
sensitivity ($90\%$ of distortion triplets), and $\Rfull$ reaches $96.2\%$.
Copy detection with a same-formula search reaches an AUC of $0.92$--$0.93$
for the unweighted formulations and $\Rfull$, and $0.86$ for $\lambda=1$ and
$R_{\mathrm{stab}}$ (Section~\ref{sec:evaluation}).
For tasks that depend on chemical identity at fixed geometry,
$\lambda=0.75$ or $\Rfull$ is the recommended choice.

\begin{table}[!htbp]
\centering\small
\caption{Chemical sensitivity and hierarchy of the $R$ formulations.
Relabelling AUC separates random element relabelling at fixed geometry
from $0.03$\,\AA\ positional noise ($1{,}000$ MP-20 test structures).
Copy AUC uses the same-formula search of Section~\ref{sec:evaluation} on
the $9{,}284$ structures with a same-formula training structure.
Hierarchy is the pass rate over $872$ triplets from $100$ prototype
families.  Further variants are described below.}
\label{tab:formulations}
\resizebox{\linewidth}{!}{%
\begin{tabular}{llccc}
\toprule
Formulation & Change from the reference & Relabelling AUC & Copy AUC & Hierarchy \\
\midrule
$R$ (reference) & MatterVial-832, $\lambda=0.5$, $L^\infty$ & 0.77 & 0.928 & 0.864 \\
$R$, PCA-15 & PCA-15 embedding & 0.88 & 0.927 & 0.882 \\
$R$, Pettifor & 1-D Pettifor embedding & 0.66 & 0.923 & 0.892 \\
$R$, $\lambda=0.75$ & chemical weight & 0.94 & 0.933 & 0.865 \\
$R$, $\lambda=1$ & chemical weight & 0.78 & 0.861 & 0.820 \\
$R_{\mathrm{eucl}}$ & $z$-scored, Euclidean & 0.56 & 0.925 & 0.864 \\
$R_{\mathrm{stab}}$ & shell normalisation $j^{-1/3}$, lattice weight & 0.81 & 0.860 & 0.856 \\
$R_{\mathbf w}$ & block weights & 0.86 & 0.887 & 0.880 \\
$R_{\mathrm{crys}}$ & crystal blocks only & 0.60 & 0.903 & 0.844 \\
$\Rfull$ & late fusion, composition block & 0.94 & 0.921 & 0.962 \\
\bottomrule
\end{tabular}}
\end{table}

All formulations share the AAMD blocks of the reference $R$ ($k=50$,
$\ellc$ scale, Gaussian block).  Featurised formulations recompute the
descriptor (PCA-15 or Pettifor embedding, $\lambda=0.75$ or $1$, and
$\Rfull$ with $k=40$, PCA-15 chemical AMD, NMF-30 composition block).
Derived formulations reweight the stored reference vectors
($R_{\mathrm{eucl}}$, $R_{\mathrm{stab}}$, $R_{\mathbf w}$,
$R_{\mathrm{crys}}$).  Relabelling, copy-detection, and nearest-neighbour
statistics use the sets of Section~\ref{sec:evaluation}; hierarchy pass
rates use the chemical-hierarchy triplets of
Section~\ref{sec:supp_e8}, rebuilt with the same families and seed.

\paragraph{Variants of $\Rfull$.}
Three further variants of $\Rfull$ each change one element, namely the
norm ($L^\infty$ in place of the Euclidean norm), the weight of the two
lattice blocks (scaled by $0.1$), and the composition block (removed).
Scaling the lattice blocks changes each of these statistics by less than
$0.03$.  The $L^\infty$ norm lowers the relabelling AUC to $0.89$ and
the hierarchy pass rate to $0.919$, through the distortion ($0.93$) and
double-substitution ($0.83$) triplets.  Without the composition block,
the distance after random relabelling at fixed geometry is smaller than
the distance after $0.03$\,\AA\ noise (AUC $0.44$), $77\%$ of the
closest pairs have a different reduced formula, and the single- and
double-substitution pass rates fall to $0.86$ and $0.73$, close to those
of the reference $R$.  Same-formula copy detection ($0.98$--$0.99$) is
unchanged by all three variants.  The full table, with copy detection
without the same-formula condition and the per-type hierarchy rates of
every formulation, is written by
\texttt{benchmarks/novelty\_distance/b15\_formulations.py} and
\texttt{b15b\_hierarchy.py}.

\paragraph{Cross-term and matrix-fingerprint fusion.}
\label{sec:supp_fusion_extra}
Two fusion modes besides early and late fusion (Methods) enter the
property-locality and linearity benchmarks
(Sections~\ref{sec:jarvis} and~\ref{sec:linearity}).
\begin{description}

  \item[Cross-Term Interaction] A multiplicative coupling between
    geometry and chemistry at the per-neighbour distance level,
    \begin{equation}
      d_{\mathrm{cross}}(i,j)
        = |\mathbf{r}_i - \mathbf{r}_j|\;\exp\!\bigl(\wchem\,|\mathbf{e}_i - \mathbf{e}_j|\bigr).
    \end{equation}
    The exponential factor inflates the effective geometric distance
    between chemically dissimilar sites, biasing the neighbour ordering
    toward chemically compatible environments.  An AMD vector is built
    from these cross-term distances and compared with $L^\infty$.

  \item[Matrix Fingerprint] Retains the full chemical embedding of each
    neighbour shell.  The $k$ spatially nearest neighbours are
    identified and the per-site information is averaged into a
    $(k \times (d+1))$ matrix $M$, where row $j$ stores the average
    spatial distance to the $j$-th shell (column 0, scaled by
    $\sqrt{1-\wchem}$) and the average embedding of the $j$-th shell
    neighbour (columns $1$--$d$, scaled by $\sqrt{\wchem/d}$).  The
    $1/\sqrt{d}$ normalisation equalises the weight of the spatial and
    chemical columns.  Two structures are compared via the Frobenius
    norm $\|M(S_1) - M(S_2)\|_F$, which expands to
    $(1-\wchem)\sum_j(\Delta r_j)^2 +
    \frac{\wchem}{d}\sum_j\|\Delta\mathbf{e}_j\|^2$.
\end{description}

\suppsubsection{Property locality}
\label{sec:benchmarks}
\label{sec:jarvis}
\label{sec:supp_fusion_sweep}

A distance supports nearest-neighbour regression, screening, and active
learning when structures close in descriptor space have similar
properties.  We measured this property locality on the JARVIS-DFT 3D
dataset~\citep{choudharyJointAutomatedRepository2020} with $k$-nearest
neighbour regression ($k=10$) on a 10,000-structure subset drawn by
stratified property sampling and validated against the full
distribution by two-sample Kolmogorov--Smirnov tests.  Errors are
reported as $\mathrm{nMAE}=\mathrm{MAE}/\sigma_p$ averaged over 29
properties, with 1000-iteration bootstrap confidence intervals and
paired Wilcoxon signed-rank tests on per-structure residuals.  The grid
covers 183 AAMD configurations (four fusion constructions, six chemical
weights, three norms, four elemental embeddings) and thirteen baselines
spanning structure-only (lattice AMD, XRD), classical
structure--chemistry (SOAP, Coulomb matrix), composition-only
(stoichiometric sums of the same elemental embeddings, ElMD), and
learned representations (pooled MatterVial features and a Chamfer
distance between MatterVial node embeddings;
Section~\ref{sec:methods_baselines}).

\begin{figure}[!htbp]
  \centering
  \makebox[\linewidth][c]{\includegraphics[width=\linewidth]{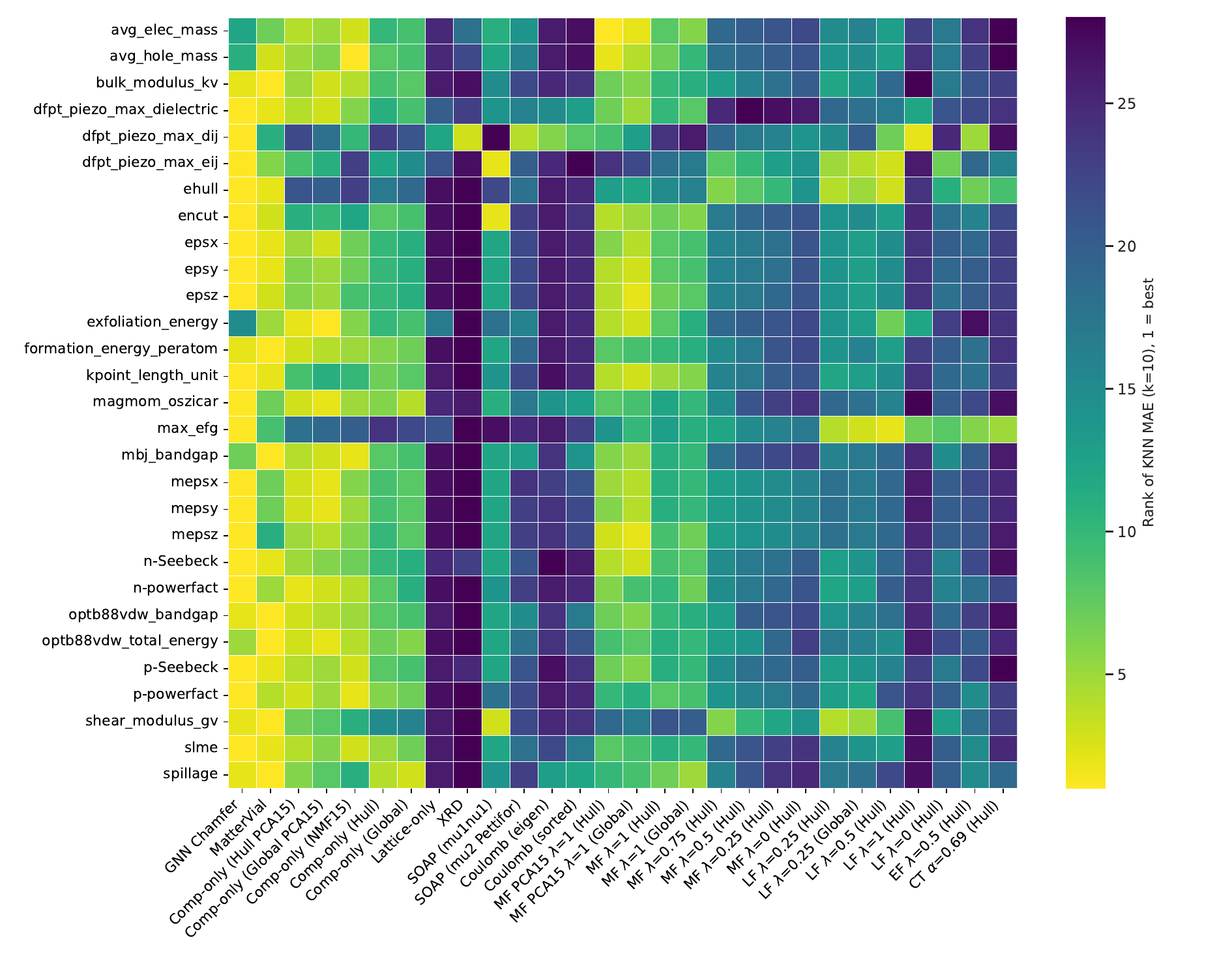}}
  \caption{KNN regression MAE rank across 29 JARVIS-DFT properties
  (rows) and descriptor methods (columns) on the locked 10K subset
  ($k{=}10$). Each row is rank-normalised so that properties with
  different physical units are visually comparable; darker cells
  indicate lower (better) rank. Columns are grouped left-to-right as
  learned baselines, composition-only baselines, structural baselines
  (lattice-only, XRD, SOAP, Coulomb matrix), and AAMD configurations
  (matrix fingerprint, late fusion, early fusion, cross-term). GNN
  Chamfer (dynamic node embeddings) achieves the best overall rank,
  followed by MatterVial features and the composition-only PCA-15
  variants. The best AAMD configuration (matrix fingerprint with
  PCA-15 chemistry, $\wchem{=}1$) is competitive with the learned
  baselines on many properties.}
  \label{fig:jarvis_heatmap}
\end{figure}

Table~\ref{tab:e6_baselines} places the best AAMD configurations within
this hierarchy.  The fusion constructions order consistently across
embedding sources.  The matrix fingerprint at $\lambda=1$ gives the
lowest error ($\mathrm{nMAE}=0.455$ with PCA-15 chemistry), late fusion
follows ($0.527$ at $\lambda=0.25$, $L^\infty$), and early fusion, the
construction of $R$, gives $0.540$ (Table~\ref{tab:e6_fusion_summary}).  Against classical descriptors the
best AAMD configuration is significantly better on most properties.  It
outperforms both Coulomb-matrix variants on 27 of 29 properties (by
20--23\% in mean nMAE), tensor-reduced SOAP on 25 of 29, and the XRD and
lattice-only distances by 29\% and 27\%.  It is significantly worse than
the two learned representations, GNN Chamfer ($0.416$) and pooled
MatterVial features ($0.433$); GNN Chamfer wins 24 of 29 properties and
MatterVial features 13 of 29 (14 draws).
Their node embeddings are conditioned on the local environment, a
capacity that fixed elemental embeddings do not have.  The optimal
chemical weight is property-dependent.  In late fusion, electronic
properties peak at $\lambda\in[0.10,0.25]$, mechanical and energetic
properties at $\lambda\in[0.25,0.50]$, and the matrix fingerprint
improves monotonically towards $\lambda=1$, where the neighbour-shell
order already carries the geometry.

\begin{table}[!htbp]
  \centering
  \caption{Mean nMAE ($k{=}10$) averaged over all 29 JARVIS-DFT
  properties for the best AAMD
  configurations and all baseline descriptors on the locked 10K
  subset.  AAMD is a descriptor method; composition-only and
  lattice-only isolate individual blocks of $\Rfull$; SOAP and Coulomb
  matrix are classical structure--chemistry descriptors; MatterVial
  features and GNN Chamfer use learned representations from pretrained
  models (not trained on the target property); XRD-pattern distance is
  a purely unsupervised structural fingerprint.  Lower is better; bold
  marks the best method overall.}
  \label{tab:e6_baselines}
  \begin{tabular}{lc}
    \toprule
    Method & $\mathrm{nMAE}$ \\
    \midrule
    \multicolumn{2}{l}{\textit{AAMD}} \\
    Matrix fingerprint (PCA-15 chem), $\wchem{=}1$, Hull & 0.456 \\
    Matrix fingerprint (PCA-15 chem), $\wchem{=}1$, Global & 0.455 \\
    Matrix fingerprint, $\wchem{=}1$, Hull & 0.465 \\
    Matrix fingerprint, $\wchem{=}1$, Global & 0.465 \\
    Late fusion, $\wchem{=}0.25$, $L^\infty$, Hull & 0.527 \\
    Early fusion (best $\wchem$), Hull & 0.540 \\
    \midrule
    \multicolumn{2}{l}{\textit{Baselines}} \\
    GNN Chamfer (dynamic, Eq.~\ref{eq:chamfer}) & \textbf{0.416} \\
    MatterVial features & 0.433 \\
    Composition-only (Hull PCA-15) & 0.451 \\
    Composition-only (Global PCA-15) & 0.451 \\
    Composition-only (Global NMF-15) & 0.455 \\
    Composition-only (Hull) & 0.463 \\
    Composition-only (Global) & 0.463 \\
    ElMD ($k{=}10$, mod-petti) & 0.467 \\
    SOAP ($\mu_1\nu_1$, PCA-832) & 0.499 \\
    SOAP ($\mu_2$+$Z$, 252-d) & 0.551 \\
    Coulomb matrix (sorted) & 0.572 \\
    Coulomb matrix (eigenspectrum) & 0.588 \\
    Lattice-only (AMD) & 0.618 \\
    XRD-pattern distance & 0.638 \\
    \bottomrule
  \end{tabular}
\end{table}

Composition alone carries most of the predictive signal for these
global properties.  The stoichiometric sum of PCA-15 MatterVial
embeddings reaches $\mathrm{nMAE}=0.451$, statistically tied with the
best AAMD configuration, and AAMD draws with the PCA-15 and NMF-15
composition-only descriptors on 18--20 of 29 properties in paired
tests, while outperforming the uncompressed composition-only
descriptors on 12--14 of 29.  ElMD, an
independent composition metric, reaches $0.467$.  The convergence of
two independent composition-only methods near $0.45$--$0.47$ sets a
composition ceiling for this benchmark.  Composition-only descriptors
are, however, degenerate on fixed-composition manifolds and cannot
separate polymorphs, follow strain paths, or retrieve structural
neighbours, which are the tasks examined in the remainder of this
section and in Section~\ref{sec:polymorphs}.

\paragraph{Fusion constructions, embedding sources, and characteristic length.}
Table~\ref{tab:e6_fusion_summary} breaks the mean nMAE down by fusion
construction and embedding source.  The four embedding sources perform
nearly identically in late fusion ($\mathrm{nMAE}{=}0.495$--$0.515$).  In
the matrix fingerprint, Hull and Global are tied at $\sim$0.465, the
ICSD Substitution vector is intermediate (0.480), and Pettifor lags at
0.527.  In late fusion the error is U-shaped in $\wchem$, and in the
matrix fingerprint it decreases monotonically towards $\wchem{=}1$.
Replacing $a_0$ by $\ellc$ in late fusion ($\wchem{=}0.5$) lowers the
error by more than $0.5\%$ in 38 of 48 configurations (4 properties
$\times$ 4 embedding sources $\times$ 3 norms), raises it in 3, and
leaves 7 within $0.5\%$, with a mean improvement of $1.4\%$.  The
improvement is strongest for Pettifor (up to $3.9\%$) and for the $L^1$
and $L^2$ norms.  The sweep comprises 191 configurations and 9{,}878
evaluated rows, with 200-iteration $m$-out-of-$n$ bootstrap intervals.
Per-property results, the optimal $\wchem$ per property, the Wilcoxon
tests, and the locked subset are in \texttt{benchmarks/jarvis/results/}.

\begin{table}[!htbp]
  \centering
  \caption{Mean nMAE ($k{=}10$) averaged over all 29 JARVIS-DFT
  properties, broken down by fusion
  construction (rows) and elemental embedding source (columns).  Each
  entry reports the best $\wchem$ for that combination.  Lower values
  indicate better property locality.  Matrix fingerprint with
  $\wchem{=}1.0$ (neighbour-shell-ordered chemistry alone) achieves
  the best AAMD performance; the bold entries mark the two best rows
  overall.}
  \label{tab:e6_fusion_summary}
  \begin{tabular}{lcccc}
    \toprule
    Fusion mode & Hull & Global & ICSD & Pettifor \\
    \midrule
    Late fusion (best $\wchem$)     & 0.495 & 0.494 & 0.515 & 0.515 \\
    Matrix fingerprint (best $\wchem$) & \textbf{0.465} & \textbf{0.465} & 0.480 & 0.527 \\
    Early fusion (best $\wchem$)    & 0.540 & 0.540 & 0.540 & 0.533 \\
    Cross-term (best $\alpha$)      & 0.552 & 0.552 & 0.550 & 0.546 \\
    \bottomrule
  \end{tabular}
\end{table}

\paragraph{JARVIS protocol.}
The evaluation pipeline is \texttt{jarvis\_evaluation.py} in
\texttt{benchmarks/jarvis/}, and the core metrics are in
\texttt{xtaldist/evaluation/local\_metrics.py}.  Memory-safe KNN
extraction uses \texttt{numpy.argpartition} with threaded parallelism.

\begin{figure}[!htbp]
  \centering
  \includegraphics[width=0.9\linewidth]{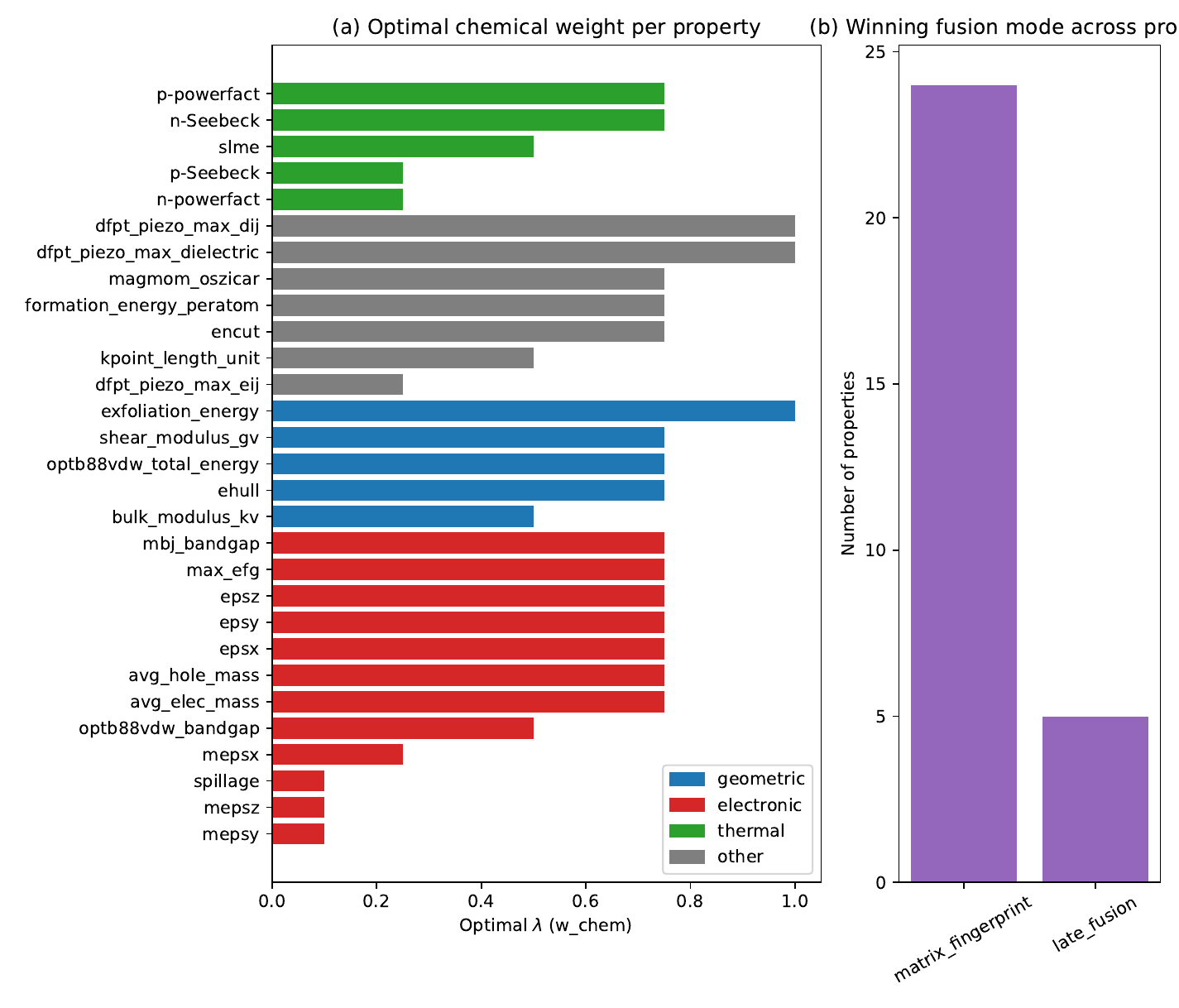}
  \caption{Chemical weight and fusion-mode landscape of the JARVIS-DFT
  benchmark.  (a) Optimal $\lambda$ per property for late fusion, grouped
  by property type.  Electronic properties favour low $\lambda$;
  energetic and mechanical properties tolerate higher chemical weight.
  (b) Winning fusion mode across the 29 properties.  The matrix
  fingerprint wins on 25 of 29.}
  \label{fig:supp_lambda_landscape}
\end{figure}

\suppsubsection{Linearity along physical interpolation paths}
\label{sec:linearity}
\label{sec:single_dof}

A distance is a faithful proxy for physical dissimilarity along a path
when the representation of an interpolated structure stays close to
the straight line between the endpoint representations.  We quantify
the deviation with the linearity error
\begin{equation}
  \delta(x) = \frac{\norm{R(S_x) - \bigl[(1{-}x)\,R(S_0) + x\,R(S_1)\bigr]}}
       {\norm{R(S_1) - R(S_0)}},
  \label{eq:linearity}
\end{equation}
where $S_x$ is the physically interpolated structure at
$x\in[0,1]$.  Three families of single-degree-of-freedom paths were
built from $1{,}000$ Alex-MP-20 parents, varying strain (hydrostatic,
uniaxial, shear; $6{,}000$ paths per mode), atomic displacement
($17{,}998$ paths), or fractional-occupancy substitution towards the
Pettifor-nearest element ($13{,}525$ paths), each sampled at 11
points (Section~\ref{sec:methods_linearity}).  Because one
physical variable changes per path, atom correspondence is exact.
Blocks of $\Rfull$ that must stay constant along a path (composition
under strain; lattice and composition under displacement; all
geometric blocks under substitution) do so to $<10^{-14}$
(Table~\ref{tab:hard_zero}).  The baselines are ORB v3
pooled node features~\citep{rhodesOrbv3AtomisticSimulation2025}, the
composition-only Roost
GNN~\citep{goodallPredictingMaterialsProperties2020}, six SOAP
variants, the Coulomb eigenspectrum, the geometric AMD, and a
deterministic random-embedding null.

\begin{table}[!htbp]
\centering
\footnotesize
\caption{Median $\delta_{\mathrm{total}}$ (Eq.~\ref{eq:linearity})
at $x=0.5$ for each path family.  $R$ is the early-fusion metric
representation ($\lambda=0.5$, $k=40$; Section~\ref{sec:Rcanon}).  MF is
the matrix fingerprint ($\wchem=0.5$, $k=40$, PCA-15).  LF is
$\Rfull$ ($k=40$, PCA-15 $\AMD_{\mathrm{chem}}$, NMF-30 composition;
Section~\ref{sec:Rfull}) in three orderings of $\AMD_{\mathrm{chem}}$:
spatially ordered, chemically sorted, and chemically sorted within the
primitive cell (fixed-cell; Section~\ref{sec:supp_construction_details}).
Bold marks the best per column; Roost and
geometric AMD are excluded from bolding on paths where they are
invariant by construction ($\delta=0$ or N/A).
Baselines: ORB v3 interatomic potential~\citep{rhodesOrbv3AtomisticSimulation2025}, Roost composition-only
GNN~\citep{goodallPredictingMaterialsProperties2020}, random
null ($\sqrt{3/4}\approx0.866$ at $x=0.5$), SOAP
(full species-resolved and $\mu_1\nu_1$
compressed)~\citep{bartokRepresentingChemicalEnvironments2013,darbyCompressingLocalAtomic2022},
Coulomb matrix
eigenspectrum~\citep{ruppFastAccurateModeling2012}, and geometric
AMD~\citep{widdowsonAverageMinimumDistances2022}.
$^\dagger$Fixed-cell $\AMD_{\mathrm{chem}}$ is worse on chemistry
paths because the few intra-cell neighbour pairs produce a
discretized AMD vector that snaps to the nearest pure-species value
under fractional occupancy.  The $\mu_1\nu_1$ row is qualified in the
text; its chemistry median is an artefact of exact-zero deviations on
discretised paths and its construction is linear in species population.  ``N/A'' marks descriptors
that are invariant to the varied DOF by construction.}
\label{tab:linearity_summary}
\begin{tabular}{l ccccc}
\toprule
& \makecell{Strain\\hydro.} & \makecell{Strain\\uniax.} & \makecell{Strain\\shear} & \makecell{Displ.} & \makecell{Chem.\\single-el.} \\
\midrule
$R$ (early fusion)          & \textbf{0.0004} & 0.0135 & 0.0133 & 0.0111 & \textbf{0.0344} \\
MF ($\wchem{=}0.5$)         & \textbf{0.0000} & 0.3225 & 0.4278 & 0.3622 & 0.1384 \\
LF (spatial)                & \textbf{0.0000} & 0.4601 & 0.4634 & 0.4552 & 0.0659 \\
LF (chem-sort)              & \textbf{0.0000} & 0.0226 & 0.0202 & 0.0137 & 0.0421 \\
LF (fixed-cell)             & \textbf{0.0000} & 0.0139 & 0.0126 & 0.0095 & 0.2430$^\dagger$ \\
ORB v3                      & 0.0076 & \textbf{0.0029} & \textbf{0.0020} & \textbf{0.0058} & 0.2815 \\
Roost                       & 0.0000 & 0.0000 & 0.0000 & 0.0000 & 0.7912 \\
Random null                 & 0.8659 & 0.8662 & 0.8658 & 0.8659 & 0.8665 \\
SOAP (full)                 & 0.0168 & 0.0094 & 0.0111 & 0.0128 & 0.2472 \\
SOAP ($\mu_1\nu_1$)         & 0.0166 & 0.0095 & 0.0112 & 0.0124 & 0.0075 \\
Coulomb (eigen)             & 0.0006 & \textbf{0.0000} & \textbf{0.0001} & 0.0349 & 0.4092 \\
Geo.\ AMD                   & \textbf{0.0000} & 0.0154 & 0.0159 & 0.0154 & N/A \\
\bottomrule
\end{tabular}
\end{table}

Table~\ref{tab:linearity_summary} shows that hydrostatic strain is
exactly linear for every AAMD configuration, because the AMD is
homogeneous of degree one and the scale--shape split absorbs the
dilation.  The dominant source of nonlinearity elsewhere is
neighbour-shell crossing.  Constructions that fix the neighbour order
by spatial rank and then attach chemistry to it, the spatially ordered
late fusion and the matrix fingerprint, change discontinuously when two
shells cross under anisotropic strain or displacement ($\delta\approx
0.32$--$0.46$).  Sorting the chemical AMD by chemistry instead
($\delta\approx0.01$--$0.02$) or restricting it to the primitive cell
($\delta\le0.014$) removes most of the geometric nonlinearity, the
latter at the cost of chemistry paths ($\delta=0.24$).  Early fusion,
the construction of $R$, is linear on every family
($\delta\le0.034$), because geometric and chemical contributions are
combined in each pair distance before sorting.

\begin{figure}[!htbp]
  \centering
  \includegraphics[width=0.9\linewidth]{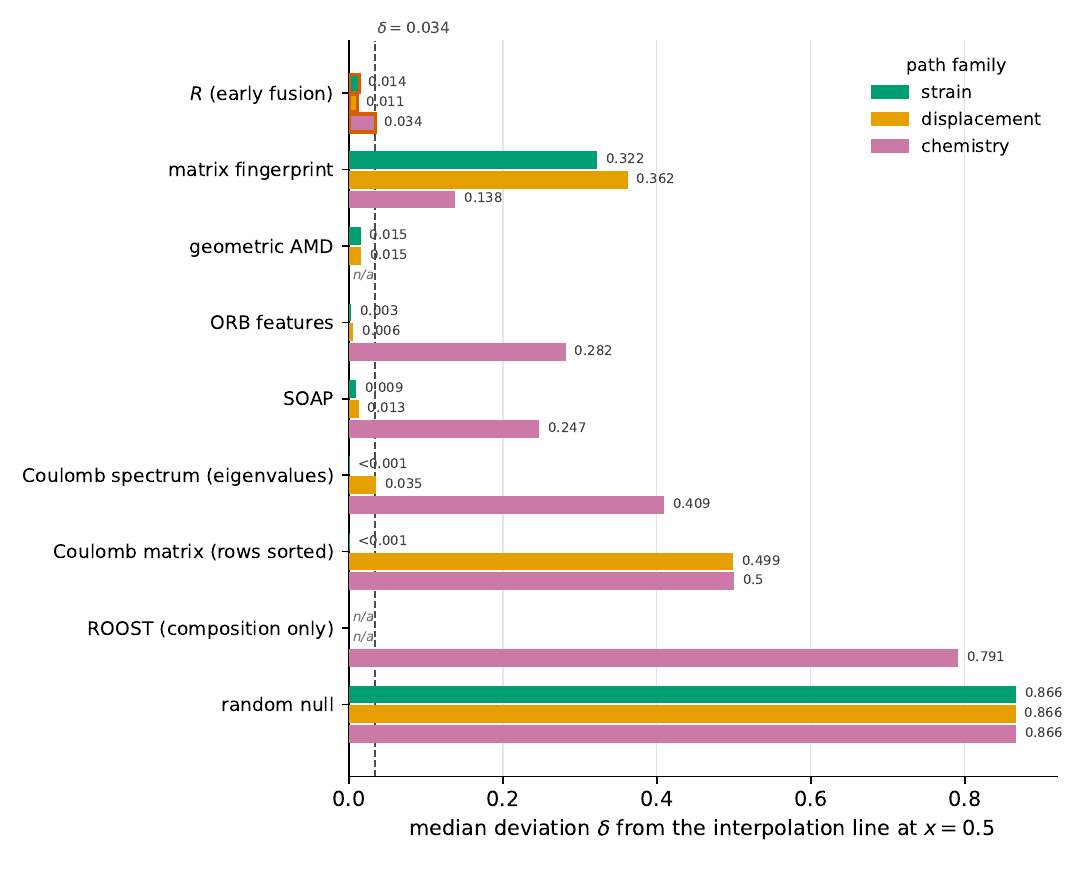}
  \caption{Linearity of the tested representations on the three path
  families.  Bars give the median deviation $\delta$ from the straight
  line between the endpoint representations at the path midpoint
  $x=0.5$, over the uniaxial strain, displacement, and single-element
  substitution paths.  The dashed line marks $\delta=0.034$; the early
  fusion of $R$ is the only tested representation below it on every
  family; $\mu_1\nu_1$ SOAP, which is linear in species populations by
  construction, lies outside the comparison (Section~\ref{sec:linearity}).  n/a marks representations that do not change along a path
  family (every interior deviation below $10^{-4}$), the geometric AMD on
  substitution paths and the composition-only ROOST embedding on strain
  and displacement paths, for which $\delta$ is not defined.  The Coulomb matrix is shown as its
  eigenvalue spectrum and as the full matrix with rows sorted by norm.
  The spectrum is linear on the structural paths, whereas sorting the
  rows reorders symmetry-equivalent atoms as soon as a displacement
  breaks their equal norms, which makes the sorted matrix jump at the
  start of every displacement path.  The random null is the Gaussian
  reference representation.}
  \label{fig:supp_linearity_comparison}
\end{figure}

The baselines are linear on one family and nonlinear on the other.
ORB v3 is the most linear representation on structural paths
($\delta\le0.008$) but gives $\delta=0.28$ under substitution.  Roost is
invariant to structure and gives $\delta=0.79$ under substitution, full
SOAP gives $0.25$ as cross-species power-spectrum terms switch on, and
the Coulomb eigenspectrum gives $0.41$ through its $Z_iZ_j$ products.
The low median of $\mu_1\nu_1$ SOAP on chemistry paths ($0.008$)
does not measure resolved chemical interpolation.  The $\mu_1\nu_1$
contraction is linear in species populations by construction, the same
compression that \citet{darbyCompressingLocalAtomic2022} show cannot
distinguish environments that the full power spectrum separates, so a
linear response to substitution reflects collapsed species channels
rather than chemically resolved interpolation.  The median is further
corrupted by the discretised-path artefacts described in
Section~\ref{sec:methods_linearity}: $46\%$ of its single-element
paths deviate by exactly zero at $x=0.5$, and its mean deviation at
the midpoint is $0.155$, far above the $0.047$ of $R$.  Both degenerate cases lie outside the class of representations the
test compares.  Representations invariant to the varied quantity score
zero trivially, as the geometric AMD does on substitution paths and
Roost does on structural paths, and representations linear in
composition by construction pass trivially, as $\mu_1\nu_1$ does.
Neither case measures interpolation quality.  Among the representations
that respond nonlinearly to the varied quantity, $R$ is the only tested
representation with $\delta<0.035$ on all five path families
(Fig.~\ref{fig:supp_linearity_comparison}).

\paragraph{The locality--linearity trade-off.}
Together, the two benchmarks show that the fusion construction controls
a trade-off.  Constructions that keep geometry and chemistry in
separate, spatially ordered channels (matrix fingerprint, late fusion)
give the best property locality ($\mathrm{nMAE}=0.455$--$0.527$) and the
largest shell-crossing nonlinearity ($\delta$ up to $0.46$).  Early
fusion gives weaker locality ($0.540$) and the smallest worst-case
nonlinearity among the AAMD constructions and the chemistry-resolving
baselines.  This is the basis for using
early fusion in the metric representation $R$, which is intended for
comparison, interpolation, and novelty scoring, and separate blocks in
$\Rfull$, which is intended for property learning and recovery.

\begin{figure}[!htbp]
  \centering
  \includegraphics[width=\linewidth]{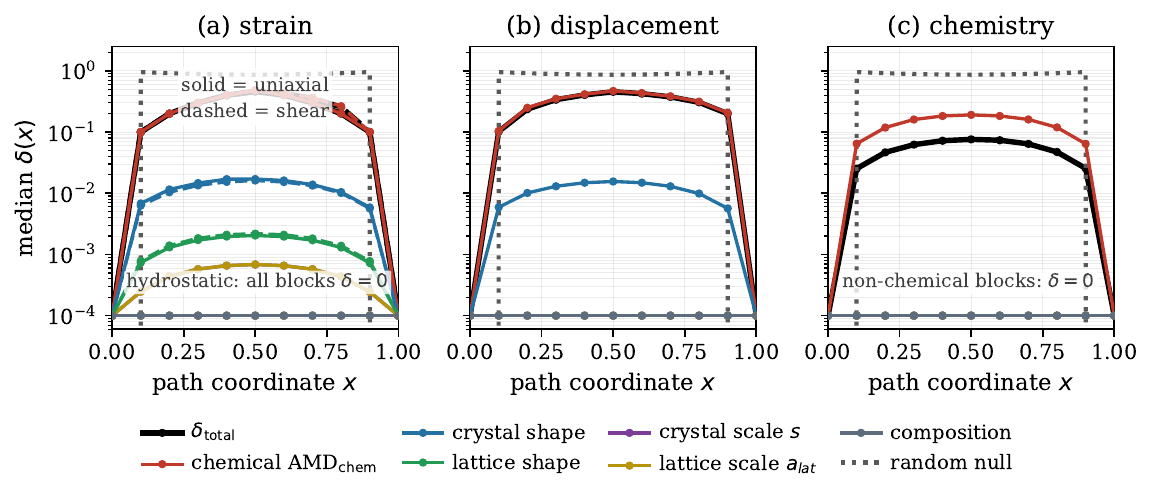}
  \caption{Per-block deviation $\delta(x)$ of the late-fusion
  construction (PCA-15 chemical AMD, NMF-30 composition) along the three
  path families, solid for uniaxial strain and dashed for shear in the
  first panel.  The curves locate the nonlinearity of the spatially
  ordered constructions in the chemically weighted neighbour shells,
  whose entries switch rank when two shells cross; the scale blocks
  remain linear throughout.  The total deviation of the early fusion of
  $R$ on the same paths is shown in Fig.~\ref{fig:supp_linearity_comparison}.}
  \label{fig:supp_linearity_perblock}
\end{figure}

\label{sec:methods_linearity}

\paragraph{Path construction.}
Three single-degree-of-freedom path builders are used
(Section~\ref{sec:single_dof}).  Each takes one parent structure and a
scalar path parameter $x \in [0,1]$ and returns a new
\texttt{pymatgen} \texttt{Structure} with exactly one physical DOF
varied:

\begin{itemize}
  \item \textbf{Strain.}  The deformation gradient is
    $\mathbf{F} = \mathbf{I} + \mathbf{E}$, where
    $\mathbf{E} = x\,\varepsilon_{\max}\,\mathbf{M}(\text{mode})$ and
    $\mathbf{M}$ is the unit strain tensor for the selected mode
    (hydrostatic: $\mathbf{I}$; uniaxial: $\mathrm{diag}(1,0,0)$;
    shear: $\mathbf{e}_1\mathbf{e}_2^\top + \mathbf{e}_2\mathbf{e}_1^\top$).
    The new lattice is $\mathbf{A}' = \mathbf{A}\,\mathbf{F}^\top$;
    fractional coordinates are unchanged.  We set
    $\varepsilon_{\max}=0.05$.

  \item \textbf{Displacement.}  A random displacement pattern
    $\mathbf{d} \in \mathbb{R}^{n\times3}$ is drawn from a standard
    normal, centred to remove the rigid-translation component
    ($\mathbf{d} \leftarrow \mathbf{d} - \bar{\mathbf{d}}$), and
    normalised to unit Frobenius norm.  Cartesian positions are shifted
    by $x\,f_{\max}\,d_{\min}\,\mathbf{d}$, where $d_{\min}$ is the
    parent's minimum interatomic distance (making $f_{\max}$ a
    dimensionless amplitude comparable across chemistries).  We set
    $f_{\max}=0.15$.  A physicality gate rejects intermediates where
    the closest pair drops below $0.7\times$ the sum of covalent radii.

  \item \textbf{Chemistry.}  For each substituted site, the
    species is set to a fractional occupancy
    $\{$orig:$1{-}x$, target:$x\}$.  The target element is the nearest
    neighbour of the original on the modified Pettifor
    scale~\citep{glaweOptimalOneDimensional2016}.  In the
    \emph{single-element} scope, only sites of one element type are
    substituted; in the \emph{all-elements} scope, every element type is
    substituted simultaneously.  Lattice and coordinates are unchanged.
\end{itemize}

\paragraph{Fractional occupancy across representation classes.}
The chemistry paths are exact only for representations that evaluate
fractional occupancy natively, as the AMD constructions of $R$ and
$\Rfull$ do through species-weighted pair distances and ORB v3 does
through occupancy-weighted atom features.  The SOAP variants and the
Coulomb matrices accept only ordered species, so for these baselines
each interpolated structure is replaced by a deterministic ordered
approximation in which exactly $\mathrm{round}(xM)$ of the $M$
substituted sites carry the target species, distributed evenly over the
sites.  Two consequences qualify the comparison.  First, the test
measures a discretised configurational staircase for these baselines
and exact continuous chemical interpolation for the others, so the two
classes are not strictly commensurable on this family.  Second, the
staircase corrupts the midpoint median.  On stretches of $x$ where no
site has yet flipped the descriptor is pinned at the endpoint value and
the deviation follows $x$ by pure algebra, and configurations whose
flipped subset leaves the descriptor on the interpolation line score
exactly zero; $46\%$ of the $\mu_1\nu_1$ paths vanish exactly at
$x=0.5$, against none for the full SOAP on the same structures.  The
exact test passed by the representations that accept fractional
occupancy is the more stringent measurement of the two.

\paragraph{$\delta(x)$ computation.}
The linearity error is computed per block as
\begin{equation}
  \delta_{\mathrm{block}}(x) =
  \frac{\|\mathbf{b}_x - [(1{-}x)\,\mathbf{b}_0 + x\,\mathbf{b}_1]\|}
       {\|\mathbf{b}_1 - \mathbf{b}_0\|},
\end{equation}
where $\mathbf{b}_x$ is the block vector at path position $x$.  A
scale-aware floor of $1\%$ of the block magnitude prevents division by
near-zero for blocks that are essentially constant along a given path
(e.g.\ the composition block on a strain path).  This is a
relative-accuracy convention, and all blocks and all
paths are reported.  The seven blocks are: \texttt{lc\_geo} (crystal
scale), \texttt{geo\_shape} (crystal AMD / scale),
\texttt{chem} (chemical embedding distances), \texttt{lc\_lat} (lattice
scale), \texttt{lat\_shape} (lattice AMD / scale),
\texttt{composition} (embedding composition vector), and
\texttt{total} (full $R$ vector).

\paragraph{Scale and blocks that are constant by construction.}
\label{sec:supp_linearity_details}
All experiments use 1{,}000 parent structures from
alex-mp-20~\citep{omatgAlexMP20}, an 11-point grid
$x\in\{0,0.1,\ldots,1.0\}$, and $k=40$ neighbour shells, ten fewer than
the $k=50$ of $R$ and $\Rfull$ in the main text.  The entries of each AMD
block do not depend on $k$, so the 40-shell vectors are the leading 40
entries of each block of the 50-shell vectors, with the scale,
composition, and Gaussian components unchanged, and the per-block
results apply to these shared coordinates.  Each strain
mode is applied at six amplitudes from $10^{-5}$ to $0.1$.  Displacement
paths that fail the physicality gate and chemistry paths without a valid
substitution target are excluded, which gives $17{,}998$ and $13{,}525$
paths.  Results with the full 832-dimensional embedding are essentially
identical to those with PCA-15.  Blocks of $\Rfull$ that are constant by
construction along a path family remain constant to floating-point
precision (Table~\ref{tab:hard_zero}).  On the all-elements stress test,
in which every element type of $3{,}903$ parents is substituted
simultaneously, $R$ gives $\delta=0.1032$, the chemically sorted late
fusion $0.1060$, SOAP ($\mu_2$+$Z$) $0.0422$, and ORB v3 $0.3878$.
The per-mode, per-block, and per-scope breakdowns and the illustrative
paths are in \texttt{benchmarks/linearity/} (\texttt{results/},
\texttt{illustrative\_examples/}).

\begin{table}[!htbp]
\centering
\footnotesize
\caption{Hard-zero verification.  Blocks of $\Rfull$ that are
mathematically constant along each path family, and the maximum
observed $\delta$ (Eq.~\ref{eq:linearity}) over all paths and
interpolation points.  Values at $10^{-14}$--$10^{-15}$ are
floating-point noise, confirming exact separation of physical degrees
of freedom.}
\label{tab:hard_zero}
\begin{tabular}{lll}
\toprule
Experiment & Block(s) expected zero & Max observed $\delta$ \\
\midrule
Strain & composition & $9.6\times10^{-15}$ \\
Hydrostatic & geo\_shape, chem & $0$ (median) \\
Displacement & lc\_lat, lat\_shape, composition & $2.2\times10^{-14}$ \\
Chemistry & lc\_geo, geo\_shape, composition & $2.7\times10^{-15}$ \\
\bottomrule
\end{tabular}
\end{table}

\suppsubsection{Baseline descriptors}
\label{sec:methods_baselines}
\label{sec:supp_soap_variants}

The baselines of the property-locality benchmark
(Section~\ref{sec:jarvis}) and of the linearity experiments
(Section~\ref{sec:linearity}) are listed here, and their invariances are
analysed in Section~\ref{sec:supp_table_justification}.  Distances are
Euclidean unless stated otherwise.
\begin{itemize}
  \item \textbf{Composition-only.}  The stoichiometric sum of the
    elemental embeddings used in the composition block of $\Rfull$
    (Eq.~\ref{eq:Rfull}), one fixed-length vector per structure without
    geometric information, with the 832-dimensional Hull and Global
    dictionaries and a 15-dimensional PCA compression of the Global
    embeddings.
  \item \textbf{Lattice-only.}  The AMD of the bare primitive lattice
    ($\AMDlat$) under the $L^\infty$ norm.
  \item \textbf{XRD-pattern distance.}  The $L^1$ distance between
    simulated powder XRD patterns.
  \item \textbf{SOAP}~\citep{bartokRepresentingChemicalEnvironments2013},
    as implemented in
    \texttt{dscribe}~\citep{himanenDScribeLibraryDescriptors2020}, with
    $r_{\mathrm{cut}} = 6$\,\AA, $n_{\mathrm{max}} = 8$,
    $l_{\mathrm{max}} = 8$, $\sigma=0.5$\,\AA, averaged over all atomic
    environments.  Six variants differ in how species information is
    retained, (i)~\emph{full}, the species-resolved power spectrum with
    all cross-species terms ($\sim$2{,}100 dimensions for 2--3 species),
    (ii)~$\mu_1\nu_1$, the tensor reduction
    of \citet{darbyCompressingLocalAtomic2022}, linear in the number of
    species, followed by PCA to 832 dimensions, (iii)~$\mu_2$, with all
    species mapped to a single dummy (252 dimensions), (iv)~$\mu_2$+$Z$,
    $\mu_2$ with atomic-number species weighting, (v)~\emph{crossover},
    with the within-species terms only, and (vi)~\emph{geo-only}, the
    full spectrum with all atoms mapped to one dummy species.  The JARVIS
    benchmark uses (ii) and (iv), because the dimension of (i) grows
    quadratically with the number of species ($\sim$3.1\,million for 89
    elements).  The linearity experiments use all six, since paths
    involve only 2--3 species.  On chemistry paths the cross-species
    terms of (i) are absent at the pure endpoints and activated under
    mixing, while (ii) collapses them into one concentration-weighted
    combination.
  \item \textbf{Coulomb matrix}~\citep{ruppFastAccurateModeling2012},
    periodic, as eigenspectrum and as sorted row-norm variant, padded to
    $n_{\mathrm{atoms}}^{\mathrm{max}} = 100$ (JARVIS) or $20$
    (linearity).
  \item \textbf{MatterVial features.}  The pooled per-structure readouts
    of the pretrained MatterVial models (ROOST, MEGNet, MVL,
    ORB)~\citep{gouveaCombiningFeaturebasedApproaches2026}, which are not
    trained on the JARVIS properties.
  \item \textbf{GNN Chamfer.}  The node embeddings of the same models
    before pooling, so that each atom's representation depends on its
    local environment.  For structures $A$ and $B$ with node embeddings
    $\{\mathbf{h}_{a_1}, \ldots, \mathbf{h}_{a_N}\}$ and
    $\{\mathbf{h}_{b_1}, \ldots, \mathbf{h}_{b_M}\}$,
    \begin{equation}
      D_C(A,B) = \frac{1}{N}\sum_{i=1}^{N}\min_j
        \|\mathbf{h}_{a_i} - \mathbf{h}_{b_j}\|_2
        + \frac{1}{M}\sum_{j=1}^{M}\min_i
        \|\mathbf{h}_{b_j} - \mathbf{h}_{a_i}\|_2,
      \label{eq:chamfer}
    \end{equation}
    computed on GPU with padding and masking, an $O(n^2)$ proxy for the
    Earth Mover's Distance with $r=0.997$
    (Section~\ref{sec:supp_emd_proxy}).
  \item \textbf{Random null.}  A deterministic random vector seeded by a
    SHA-256 hash of the species, fractional coordinates, and lattice,
    with the block dimensions of late fusion.  Its $\delta$ at $x=0.5$
    is $\sqrt{(1+(1{-}x)^2+x^2)/2} \approx 0.866$.
  \item \textbf{Roost}~\citep{goodallPredictingMaterialsProperties2020},
    a composition-only GNN pretrained on OQMD formation energies, which
    accepts fractional occupancies through the \texttt{pymatgen}
    \texttt{Composition} and is invariant to structural changes by
    construction.
  \item \textbf{ORB v3}~\citep{rhodesOrbv3AtomisticSimulation2025}, the
    conservative (inf-OMat) interatomic potential, pooled as the
    concatenation of the mean-pooled initial atom embedding, the encoder
    node-MLP output, and every GNN-stack node-MLP output (1{,}792
    dimensions).  For fractional occupancy the embedding lookup
    $h_i = W[Z_i]$ is replaced by $h_i = \sum_Z \mathrm{occ}_Z \, W[Z]$
    over the learned $118 \times d$ embedding matrix $W$, which
    reproduces ordered structures to $<10^{-5}$, and the graph is built
    from the majority species.
  \item \textbf{Geometric AMD}~\citep{widdowsonAverageMinimumDistances2022}
    with $k=40$, invariant to chemistry by construction.
\end{itemize}
SOAP and the Coulomb matrix require ordered configurations.  On
chemistry paths each disordered site is assigned the original or the
target species by a deterministic proportional rule that gives exactly
$\mathrm{round}(xM)$ substituted sites out of $M$ fractional sites,
distributed evenly, and the descriptor is computed on this ordered
structure.  This keeps the nonlinearity of species-resolved descriptors
under mixing, including the activation of cross-species terms, and
reduces to the endpoint representation at $x=0$ and $x=1$.

\suppsubsection{Polymorph discrimination and chemical hierarchy}
\label{sec:polymorphs}
\label{sec:hierarchy}
\label{sec:supp_e7}
\label{sec:supp_e8}

A structure--chemistry distance should separate near-duplicates from
genuine polymorphs of the same formula, and it should rank structural
and chemical changes in a physically sensible order.  For
near-duplicate detection, $1{,}500$ formula groups from Alex-MP-20
provide $1{,}500$ positives (random symmetric strain up to $2\%$ volume
change and $\le0.01$\,\AA\ coordinate noise) and $2{,}032$ screened true
polymorphs as negatives.  $\Rlf$, with the mean of its per-block
$L^\infty$ distances, reaches an average precision of $0.944$,
against $0.836$ for the geometric AMD and $0.680$ for an XRD-like
distance; the lattice block alone reaches $0.923$.  With a Euclidean
distance on the full descriptor vector, the protocol used for the
extended baselines, $\Rlf$ reaches $0.964$.  The Coulomb eigenspectrum
scores higher under that protocol ($0.978$) but is not
supercell-invariant
and rates a crystal and its own supercell as $\sim10^{4}$ times more
different than two near-duplicates.  Among the descriptors that are
supercell-invariant to machine precision ($\Rlf$, AMD, SOAP), $\Rlf$ has the
highest average precision (Table~\ref{tab:supp_e7_baselines}).

\begin{figure}[!htbp]
  \centering
  \includegraphics[width=\linewidth]{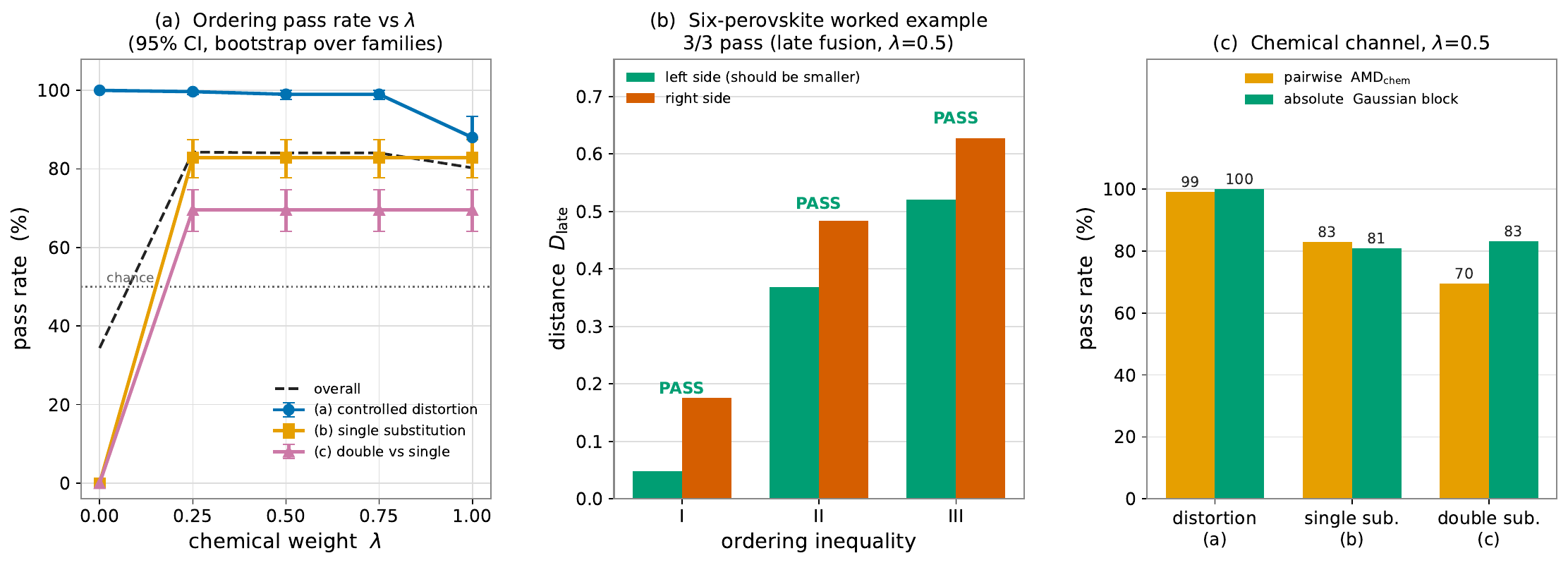}
  \caption{Chemical-hierarchy results.
  (a)~Pass rate by triplet type and chemical weight $\lambda$, with
  bootstrap $95\%$ CIs ($872$ triplets, $100$ families). The optimal
  $\lambda$ is interior.
  (b)~Six-perovskite worked example.  Under late fusion ($\lambda=0.5$)
  the three ordering inequalities are satisfied (under early fusion, one
  of three).
  (c)~Ablation using the Gaussian block $g$ (Eq.~\ref{eq:gaussian},
  MatterVial embedding) as the chemical channel, which raises the
  double-substitution and distortion-at-$\lambda{=}1$ rates.}
  \label{fig:hierarchy}
\end{figure}

The chemical--geometric hierarchy was tested with triplets that share a
base structure and therefore have an unambiguous ordering, comparing a
near with a far chemical substitution, a small with a large structural
distortion, and a single with a double substitution.  Over $872$
triplets from $100$ prototype families, purely geometric distances
($\lambda=0$) tie all substitution triplets and purely chemical ones
($\lambda=1$) fail on distortion triplets.  An interior weight
($\lambda\in[0.25,0.75]$) gives the highest pass rate, $84.3\%$, and
using the Gaussian block with the MatterVial embedding as the chemical
channel raises it to $88.2\%$ (Fig.~\ref{fig:hierarchy}).  Late fusion
passes all three inequalities on a perovskite worked example where
early fusion fails two, and the deployed $\Rfull$ chemical term
reaches $88.1\%$.  On $1{,}000$
polymorph pairs, the $L^\infty$ distance between augmented AMD vectors
$\AMDr$ ($k=50$, $\lambda=0.5$, static MatterVial embeddings)
correlates with Chamfer distances between environment-dependent GNN node
embeddings at $r=0.546$.  Under a pure $5\%$ volumetric strain, the
static embeddings are unchanged while the GNN node embeddings shift
(see below).

\paragraph{Near-duplicate detection with extended baselines.}
Table~\ref{tab:supp_e7_baselines} compares all baselines on the same
$1{,}500$ positive and $2{,}032$ negative pairs with a Euclidean distance
on the full descriptor vector, together with a supercell-invariance audit
(worst of $2{\times}1{\times}1$ and $2{\times}2{\times}2$ over $200$
structures).  The sorted Coulomb variant is likewise not
supercell-invariant, and the XRD distance fails the anisotropic
$2{\times}1{\times}1$ case, because a uniform dilation cancels in the
normalised $d_{hkl}$ list and an anisotropic one does not.  Among the
blocks of $\Rlf$ the primitive-lattice block gives the highest average
precision alone, because a strain of at most $2\%$ barely moves it,
whereas a different polymorph has a different primitive lattice.

\begin{table}[!htbp]
\centering
\caption{\textbf{Extended baselines and supercell-invariance
audit.}  Average precision on the near-duplicate task with a Euclidean
distance on the full descriptor vector of every method (the $0.944$ of
Section~\ref{sec:polymorphs} uses the block distance of $\Rlf$), and worst-case
distance from a crystal to a supercell of itself (median over $200$
structures).  A crystal distance must return $0$.}
\label{tab:supp_e7_baselines}
\small
\begin{tabular}{lcc}
\toprule
Descriptor & AP & supercell error \\
\midrule
$\Rlf$                    & $0.964$ & $1.7\times10^{-15}$ \\
SOAP (full)                      & $0.829$ & $4.7\times10^{-13}$ \\
SOAP (geometry only)             & $0.750$ & $1.7\times10^{-12}$ \\
SOAP ($\mu_1\nu_1$)              & $0.814$ & $8.6\times10^{-13}$ \\
SOAP ($\mu_2$)                   & $0.750$ & $1.7\times10^{-12}$ \\
SOAP ($\mu_2$+$Z$)              & $0.766$ & $2.6\times10^{-9}$  \\
SOAP (crossover)                 & $0.812$ & $3.2\times10^{-13}$ \\
Coulomb matrix (eigenspectrum)              & $0.978$ & $5.4\times10^{4}$   \\
Sorted-L2 Coulomb matrix         & $0.920$ & $5.9\times10^{4}$   \\
XRD ($d_{hkl}$)                  & $0.773$ & $3.9\times10^{-16}$ \\
Geometric AMD                    & $0.819$ & $2.4\times10^{-14}$ \\
Random null                      & $0.427$ & $4.4\times10^{1}$   \\
\bottomrule
\end{tabular}
\end{table}

\paragraph{Energy above the hull.}
For $4{,}000$ formulas with at least three polymorphs ($14{,}532$
pairs), the Spearman correlation between the $\Rlf$ distance to the
ground state and $\Delta E_{\mathrm{hull}}$ is $+0.259$
($p\approx10^{-222}$; median per-formula $\rho=+0.300$ over the
$1{,}206$ formulas with at least four comparison points).  On the same
pairs the SOAP variants reach $\rho\approx0.33$--$0.38$, the geometric
AMD $0.32$, and the XRD profile $0.29$, while the Coulomb matrices reach
$0.10$--$0.11$ and the random null zero.  For same-formula polymorphs
the chemical block is identical, so the distance is geometric, and the
sampled polymorphs span $\Delta E_{\mathrm{hull}}$ up to
$\sim0.1$\,eV/atom.  The correlation of the learned featurisers on the
MP-20 polymorph pairs is reported in Section~\ref{sec:n5}.  The scripts
are \texttt{e7\_polymorph.py}, \texttt{e7\_baselines.py},
\texttt{e7\_ehull\_baselines.py}, and \texttt{e7\_retrieval\_baselines.py}
in \texttt{benchmarks/metric\_properties/}.

\paragraph{Hierarchy triplets.}
Triplets are constructed from database base structures, so the physical
ordering is guaranteed by construction.  Type~(a) applies a controlled
distortion at $1\%$ and $5\%$ amplitude along the same mode, type~(b)
substitutes one site with a chemically near or far element, and type~(c)
substitutes one or two sites.  The distance is
$D(\lambda) = (1{-}\lambda)\,\norm{\Delta\AMD_{\mathrm{geom}}}_\infty
+ \lambda\,\norm{\Delta\AMD_{\mathrm{chem}}}_\infty$ for
$\lambda \in \{0, 0.25, 0.5, 0.75, 1\}$, without the lattice block
because every triplet holds the cell fixed.  Bootstrap intervals
resample families, and ties count as failures
(Table~\ref{tab:supp_e8_passrates}).  Substitution plateaus below
$100\%$ because the chemical block is bounded by, and not proportional
to, the displacement of the elemental embedding.  Using the Gaussian
block $g$ as the chemical channel raises the double-substitution rate
from $69.6\%$ to $83.2\%$ and the distortion rate at $\lambda=1$ from
$88.0\%$ to $99.7\%$.  The deployed $\Rfull$ chemical term,
$\max(\norm{\Delta\AMD_{\mathrm{chem}}}_\infty, \norm{\Delta g}_\infty)$
with PCA-15 $\AMD_{\mathrm{chem}}$ and raw-Pettifor $g$, peaks at
$88.1\%$, and the 5-dimensional raw-Pettifor $g$ already recovers most of
the Gaussian gain ($83.6$--$88.4\%$ overall, against $88.2\%$ for the
$4{,}160$-dimensional MatterVial $g$).  Defining the far element by the
$75$th percentile of embedding distance in place of the maximum leaves the
aggregate rates unchanged to three decimal places.  In the perovskite
example of Fig.~\ref{fig:hierarchy}(b), late fusion satisfies the three
inequalities with margins $0.049 < 0.175$, $0.368 < 0.484$, and
$0.520 < 0.627$, and early fusion fails two of them by less than $1\%$
($0.0123$ against $0.0122$, $0.2027$ against $0.2011$)
(\texttt{benchmarks/metric\_properties/e8\_hierarchy.py}).

\begin{table}[!htbp]
\centering
\caption{\textbf{Pass rates (\%) with bootstrap 95\% CIs.}
  Three triplet types across $\lambda$; $872$ triplets from $100$
  families. The optimal $\lambda$ is interior, since distortion requires
  $\lambda<1$ and substitution requires $\lambda>0$.}
\label{tab:supp_e8_passrates}
\small
\begin{tabular}{lccccc}
\toprule
Triplet type & $\lambda{=}0$ & $\lambda{=}0.25$ & $\lambda{=}0.5$ & $\lambda{=}0.75$ & $\lambda{=}1$ \\
\midrule
(a) distortion       & $100.0$ & $99.7$ & $99.0$ & $99.0$ & $88.0$ \\
(b) single subst.\    & $0.0$   & $82.9$ & $82.9$ & $82.9$ & $82.9$ \\
(c) double vs.\ single & $0.0$  & $69.6$ & $69.6$ & $69.6$ & $69.6$ \\
\midrule
overall              & $34.4$  & $\mathbf{84.3}$ & $84.1$ & $84.1$ & $80.3$ \\
\bottomrule
\end{tabular}
\end{table}

\paragraph{Static and environment-dependent embeddings.}
\label{sec:supp_isometry_leak}
Over $1{,}000$ polymorph pairs, AAMD distances with static Global
embeddings correlate with Chamfer distances between environment-dependent
GNN node embeddings at $r=0.546$ ($p<10^{-78}$), and the correlation
stays at $r\approx0.53$ for PCA dimensions from 2 to 832.  On $1{,}000$
random database pairs with unconstrained chemistries it falls to
$r=0.117$, and against the full ten-model ensemble it is $r=0.604$.
Under a $5\%$ volumetric strain of 20 structures the static embeddings
are unchanged ($\Delta e=0$), while the MatterVial node embeddings shift
by $\Delta e=16.64\pm3.48$.  Between cubic and tetragonal BaTiO$_3$
($c/a=1.05$) the static distance is $0.121$ and the GNN Chamfer distance
$0.883$, a factor of 7.3.  On 500 alchemical substitution pairs with
identical coordinates, the AAMD distance is exactly $0$ at $\wchem=0$
and rises monotonically with $\wchem$.

\paragraph{Chamfer distance as a proxy for the EMD.}
\label{sec:supp_emd_proxy}
The symmetric Chamfer distance (Eq.~\ref{eq:chamfer}) is an $O(n^2)$
proxy for the exact Earth Mover's Distance with uniform weights, which
matches each atom of one structure to exactly one atom of the other
(Hungarian algorithm for equal sizes, POT otherwise).  On the $658$
pairs where exact matching was viable the Chamfer--EMD correlation is
$r=0.997$, and the AAMD--EMD correlation over the $1{,}000$ polymorph
pairs is $r=0.539$ (CI [0.50, 0.58]), close to the AAMD--Chamfer value.

\suppsubsection{Polymorph energetics and stability-sensitive variants}
\label{sec:n5}

CFTD motivates features of pretrained interatomic potentials by the implicit energy
information they carry.  On 997 same-formula polymorph pairs, the
correlation between $|\Delta E_{\mathrm{hull}}|$ and pairwise distance
is highest for the ecumetric (Spearman $\rho=0.70$) and projected
MACE-MP-0b3 features ($\rho=0.68$), whose intervals overlap, followed by
MatterVial node-embedding and pooled distances
($\rho\approx0.61$), and lowest for the unweighted $R$ ground cost
($\rho=0.20$; Table~\ref{tab:n5_stability}).  The chemically augmented
AMD without scale--shape factorisation reaches $\rho=0.48$.
Because the $R$ ground cost is the maximum of its block differences,
the block that sets the distance can be recorded for every pair.  This
attribution localises the loss to three scale mismatches between the
blocks.
\begin{enumerate}
  \item The lattice-shape block realises the unweighted maximum on
    $85\%$ of pairs (median $0.329$ against $0.015$ for
    $|\Delta\log\ellc|$) but correlates at only $\rho=0.17$, because
    primitive-cell aspect ratios change across polytypes and cell
    settings without energetic meaning.
  \item Within the crystal blocks, the packing-density scale
    $|\Delta\log\ellc|$ alone reaches $\rho=0.48$ but realises the
    maximum of the full tuple on fewer than $1\%$ of pairs ($3\%$ of the
    maximum over the two crystal blocks), because the median
    crystal-shape difference is nine times larger.
  \item By point-density scaling $\AMDr(j)/\ellc\propto j^{1/3}$, so an
    unweighted $L^\infty$ difference weights the 50th shell almost four
    times more than the first coordination shell.
\end{enumerate}
Each mismatch is addressed by a reweighting of the same blocks without
retraining (Eqs.~\ref{eq:r_weighted}--\ref{eq:r_dual}).
Block weights
give $R_{\mathbf w}$ ($\rho=0.511$), the parameter-free shell
normalisation $j^{-1/3}$ gives $R_{\mathrm{stab}}$ ($\rho=0.532$), and
combining $\log\ellc$, $\log a_0$, and the root-mean-square shape
deviation gives $R_{\mathrm{stab}}^{\mathrm{dual}}$ ($\rho=0.545$,
$r=0.537$).  The block weights of $R_{\mathbf w}$ and the lattice
weight of $R_{\mathrm{stab}}$ were selected on the same 997 pairs;
refitting them by five-fold cross-validation grouped by composition
gives held-out $\rho=0.494\pm0.049$ for $R_{\mathbf w}$ and
$0.525\pm0.055$ for $R_{\mathrm{stab}}$, against $0.483$ for
$|\Delta\log\ellc|$ alone.  Refitting the shape weight of
$R_{\mathrm{stab}}^{\mathrm{dual}}$ on the same folds gives
$0.563\pm0.064$, and the published weight gives $0.535\pm0.046$ on the
held-out folds.  All three retain exact isometry and supercell invariance
($\mathrm{AUC}=1.000$ on the memorisation equivalence sets).  The
remaining gap to MACE-MP-0b3 ($r=0.67$) reflects many-body energetic
information learned from DFT energies and forces.  A learned embedding
returns a single distance per pair and does not admit this
attribution, so a weak correlation in such a space can be addressed
only by changing the training.

\begin{table}[!htbp]
\centering\small
\caption{Correlation between $|\Delta E_{\mathrm{hull}}|$ and pairwise
distance across 997 same-formula polymorph pairs (MP-20-restricted
Alexandria sample; $m$-out-of-$n$ bootstrap 95\% CIs).  Correlations
of the weighted variants are in-sample; held-out values are given in
the text.  Definitions of
$R_{\mathbf{w}}$, $R_{\mathrm{stab}}$, and $R_{\mathrm{stab}}^{\mathrm{dual}}$
are given in Section~\ref{sec:methods_rstab}.}
\label{tab:n5_stability}
\resizebox{\linewidth}{!}{%
\begin{tabular}{lcccc}
\toprule
Distance & Spearman $\rho$ & $\rho$ 95\% CI & Pearson $r$ & $r$ 95\% CI \\
\midrule
Reference $R$, full unweighted tuple & $0.203$ & $[0.11,\ 0.30]$ & $0.167$ & $[0.07,\ 0.27]$ \\
$R$ lattice blocks only ($\log \alat$, $\AMDlat/\alat$) & $0.201$ & $[0.10,\ 0.29]$ & $0.166$ & $[0.07,\ 0.27]$ \\
$R$ crystal blocks only ($\log\ellc$, $\AMDr/\ellc$) & $0.442$ & $[0.35,\ 0.52]$ & $0.342$ & $[0.26,\ 0.42]$ \\
$R$ crystal scale only ($|\Delta\log\ellc|$) & $0.483$ & $[0.40,\ 0.56]$ & $0.490$ & $[0.36,\ 0.61]$ \\
Augmented AMD $\AMDr$ alone ($k=50$, $\lambda=0.5$, $L^\infty$) & $0.481$ & $[0.40,\ 0.55]$ & $0.430$ & $[0.33,\ 0.52]$ \\
\midrule
Block-weighted $R_{\mathbf{w}}$ $(1, 0.25, 0.02, 0.01, 1)$ & $0.511$ & $[0.43,\ 0.58]$ & $0.433$ & $[0.29,\ 0.57]$ \\
Shell-equalised $R_{\mathrm{stab}}$ ($j^{-1/3}$ crystal shape) & $0.532$ & $[0.45,\ 0.60]$ & $0.460$ & $[0.32,\ 0.58]$ \\
Dual-scale $R_{\mathrm{stab}}^{\mathrm{dual}}$ ($\log\ellc$, $\log a_0$, RMS shape) & $0.545$ & $[0.47,\ 0.62]$ & $0.537$ & $[0.41,\ 0.64]$ \\
\midrule
pooled MatterVial (832-d) & $0.607$ & $[0.53,\ 0.67]$ & $0.514$ & $[0.44,\ 0.58]$ \\
Chamfer, MatterVial node emb.\ & $0.611$ & $[0.54,\ 0.68]$ & $0.493$ & $[0.43,\ 0.55]$ \\
EMD, MatterVial node emb.\ & $0.613$ & $[0.55,\ 0.68]$ & $0.498$ & $[0.44,\ 0.56]$ \\
MACE-MP-0b3 (projected) & $0.676$ & $[0.61,\ 0.73]$ & $0.669$ & $[0.53,\ 0.80]$ \\
ecumetric & $0.697$ & $[0.63,\ 0.75]$ & $0.736$ & $[0.67,\ 0.79]$ \\
\bottomrule
\end{tabular}}
\end{table}

\paragraph{Stability-sensitive variants of \texorpdfstring{$R$}{R}.}
\label{sec:methods_rstab}

Let $R(A) = (s^A,\ \tilde{\mathbf{c}}^A,\ \alat^A,\ \tilde{\mathbf{l}}^A,\
\mathbf{g}^A)$ denote the five-block representation of structure $A$ at
neighbour order $k$, where $\tilde{\mathbf{c}}^A = \AMDr^A(k)/s^A \in
\mathbb{R}^k$ is the normalised crystal-shape vector, $\tilde{\mathbf{l}}^A
= \AMDlat^A(k)/\alat^A \in \mathbb{R}^k$ is the normalised primitive
lattice-shape vector, and $\mathbf{g}^A = g_{\mathrm{Pettifor}}^A \in
\mathbb{R}^5$ is the $a_0$-anchored Gaussian antistructure block.  Denote
the five unweighted block differences by
\begin{equation}
\begin{aligned}
  d_s(A,B) &= \bigl|\log s^A - \log s^B\bigr|, &
  d_{\mathrm{crys}}(A,B) &= \bigl\|\tilde{\mathbf{c}}^A - \tilde{\mathbf{c}}^B\bigr\|_\infty, \\
  d_{\mathrm{lat},s}(A,B) &= \bigl|\log \alat^A - \log \alat^B\bigr|, &
  d_{\mathrm{lat}}(A,B) &= \bigl\|\tilde{\mathbf{l}}^A - \tilde{\mathbf{l}}^B\bigr\|_\infty, \\
  d_{\mathrm{gauss}}(A,B) &= \bigl\|\mathbf{g}^A - \mathbf{g}^B\bigr\|_\infty,
\end{aligned}
\label{eq:r_blocks_methods}
\end{equation}
so that the unweighted log-scale tuple metric of
Sec.~\ref{sec:evaluation} is
$R(A,B) = \max\bigl(d_s,\, d_{\mathrm{crys}},\, d_{\mathrm{lat},s},\,
d_{\mathrm{lat}},\, d_{\mathrm{gauss}}\bigr)$.  Three stability-sensitive
metrics are constructed on the same five blocks.

\begin{description}
  \item[Block-weighted $L^\infty$ metric ($R_{\mathbf{w}}$)]
    Applies positive block weights
    $\mathbf{w} = (w_s,\, w_c,\, w_{\mathrm{lat},s},\, w_{\mathrm{lat},c},\, w_g)$
    prior to the segmentwise maximum,
    \begin{equation}
      R_{\mathbf{w}}(A,B) = \max\bigl(
        w_s\,d_s,\; w_c\,d_{\mathrm{crys}},\;
        w_{\mathrm{lat},s}\,d_{\mathrm{lat},s},\;
        w_{\mathrm{lat},c}\,d_{\mathrm{lat}},\;
        w_g\,d_{\mathrm{gauss}}
      \bigr),
      \label{eq:r_weighted}
    \end{equation}
    with $\mathbf{w} = (1,\,0.25,\,0.02,\,0.01,\,1)$.  The weight
    $w_c = 0.25$ compensates for the factor-of-four growth of
    $\tilde{c}_j$ across $k=50$ shells, while $w_{\mathrm{lat},s} = 0.02$
    and $w_{\mathrm{lat},c} = 0.01$ prevent primitive-cell aspect-ratio
    differences from masking crystal-level changes while keeping both
    lattice blocks strictly active as tie-breakers on homometric pairs.

  \item[Shell-equalised metric ($R_{\mathrm{stab}}$)]
    In a three-dimensional point set of atomic number density
    $\rho_0 = \ellc^{-3}$, the expected distance to the $j$-th nearest
    neighbour scales asymptotically as
    $r_j \sim (3j / 4\pi\rho_0)^{1/3} = (3j/4\pi)^{1/3}\ellc$, so the
    normalised coordinates $\tilde{c}_j = \AMDr(j)/s$ grow as $j^{1/3}$
    with shell rank $j$.  Dividing each shell difference by $j^{1/3}$
    places all $k$ shells on a common $O(1)$ dimensionless scale
    without empirical shape weights,
    \begin{equation}
      \begin{gathered}
      d_{\mathrm{crys}}^{\mathrm{eq}}(A,B)
        = \max_{1 \le j \le k}\, j^{-1/3}\,\bigl|\tilde{c}_j^A - \tilde{c}_j^B\bigr|,
      \\
      R_{\mathrm{stab}}(A,B) = \max\Bigl(
        d_s,\; d_{\mathrm{crys}}^{\mathrm{eq}},\;
        \varepsilon_{\mathrm{lat}}\,\max(d_{\mathrm{lat},s},\, d_{\mathrm{lat}}),\;
        d_{\mathrm{gauss}}
      \Bigr),
      \end{gathered}
      \label{eq:r_stab}
    \end{equation}
    with $\varepsilon_{\mathrm{lat}} = 0.01$.  Both $R_{\mathbf{w}}$ and
    $R_{\mathrm{stab}}$ are positive diagonal rescalings of the
    107-component vector $[\log s,\ \tilde{\mathbf{c}},\ \log\alat,\
    \tilde{\mathbf{l}},\ \mathbf{g}]$ under the Chebyshev norm; they
    therefore satisfy positivity, symmetry, the triangle inequality, and
    exact rigid-isometry, permutation, and supercell invariance on
    $R$-equivalence classes.

  \item[Dual-scale crystal metric ($R_{\mathrm{stab}}^{\mathrm{dual}}$)]
    Whereas $\log\ellc$ measures atomic volume and $\log a_0$ measures
    the first-shell bond length, their difference
    $\log(\ellc/a_0)$ measures the dimensionless packing ratio
    separating open framework or tetrahedral polymorphs from close-packed
    phases.  Combining both characteristic scales with the
    root-mean-square crystal-shape deviation and the Gaussian block
    gives the Euclidean crystal metric
    \begin{equation}
      R_{\mathrm{stab}}^{\mathrm{dual}}(A,B)
        = \Biggl[
          \bigl(\log\ellc^A - \log\ellc^B\bigr)^2
          + \bigl(\log a_0^A - \log a_0^B\bigr)^2
          + \frac{w_c^2}{k}\bigl\|\tilde{\mathbf{c}}^A - \tilde{\mathbf{c}}^B\bigr\|_2^2
          + \bigl\|\mathbf{g}^A - \mathbf{g}^B\bigr\|_2^2
        \Biggr]^{1/2},
      \label{eq:r_dual}
    \end{equation}
    with $w_c = 0.25$.
\end{description}

\paragraph{Block-level diagnostics.}
\label{sec:supp_n5_variants}
On the 997 pairs the median block distances are $0.0147$ for
$d_s=|\Delta\log\ellc|$, $0.0286$ for $d_{\mathrm{lat},s}$, $0.1302$ for
$d_{\mathrm{crys}}$, $0.3293$ for $d_{\mathrm{lat}}$, and $0.0056$ for
$d_{\mathrm{gauss}}$.  The lattice-shape block realises the unweighted
maximum on $85.1\%$ of pairs and the lattice-scale block on a further
$9.9\%$.  Dividing the $j$-th shell difference by $j^{1/3}$
(Eq.~\ref{eq:r_stab}) reduces the median crystal-shape difference from
$0.1302$ to $0.0610$ and raises the shell-only correlation from
$\rho=0.429$ to $0.491$.  Under $R_{\mathrm{stab}}$ the maximum is set
by the shell-equalised crystal shape on $84.0\%$ of pairs, the crystal
scale on $9.3\%$, and the Gaussian block on $6.6\%$.  On the memorisation
and supercell-equivalence benchmark (3\,000 rigid-isometry and 3\,000
random-supercell copies against the 20\,000-structure MP-20 training
reference), $R_{\mathbf w}$ and $R_{\mathrm{stab}}$ both reach a ROC AUC
of $1.000$.  The block analysis is in
\texttt{benchmarks/novelty\_distance/b5\_blocks.py}, and the held-out
weights (five folds grouped by composition) in
\texttt{benchmarks/novelty\_distance/b5\_cv\_weights.py}.

\begin{figure}[!htbp]
  \centering
  \includegraphics[width=0.65\linewidth]{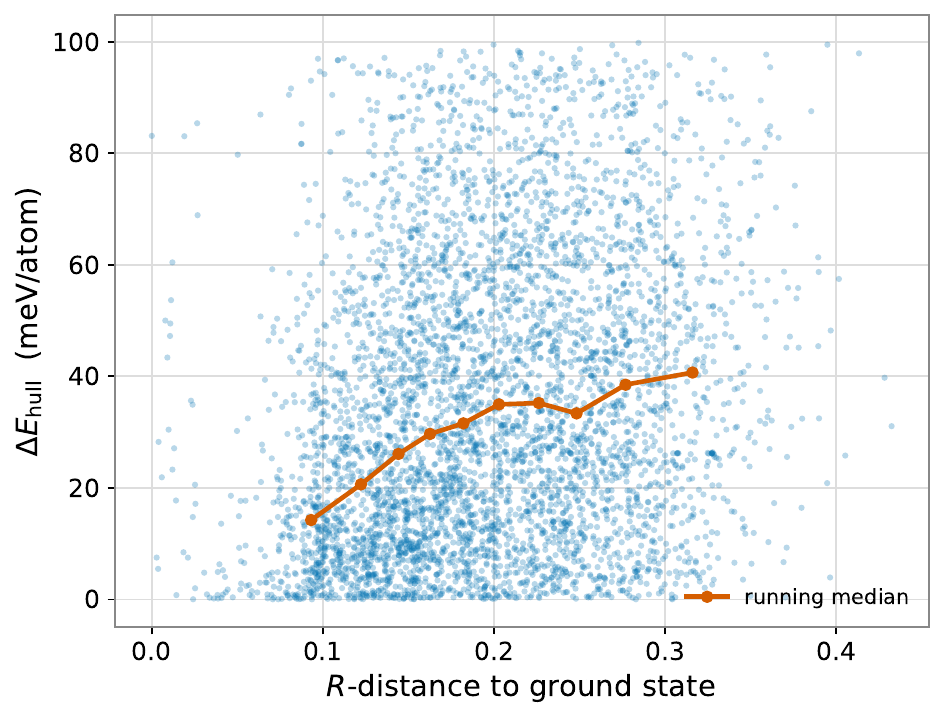}
  \caption{Energy above the hull against the $R$ distance to the
  ground-state polymorph for the same-formula polymorph pairs.  The
  running median rises monotonically with the distance over the
  low-distance region that carries most pairs.}
  \label{fig:supp_e7_ehull}
\end{figure}

\begin{figure}[!htbp]
  \centering
  \includegraphics[width=0.95\linewidth]{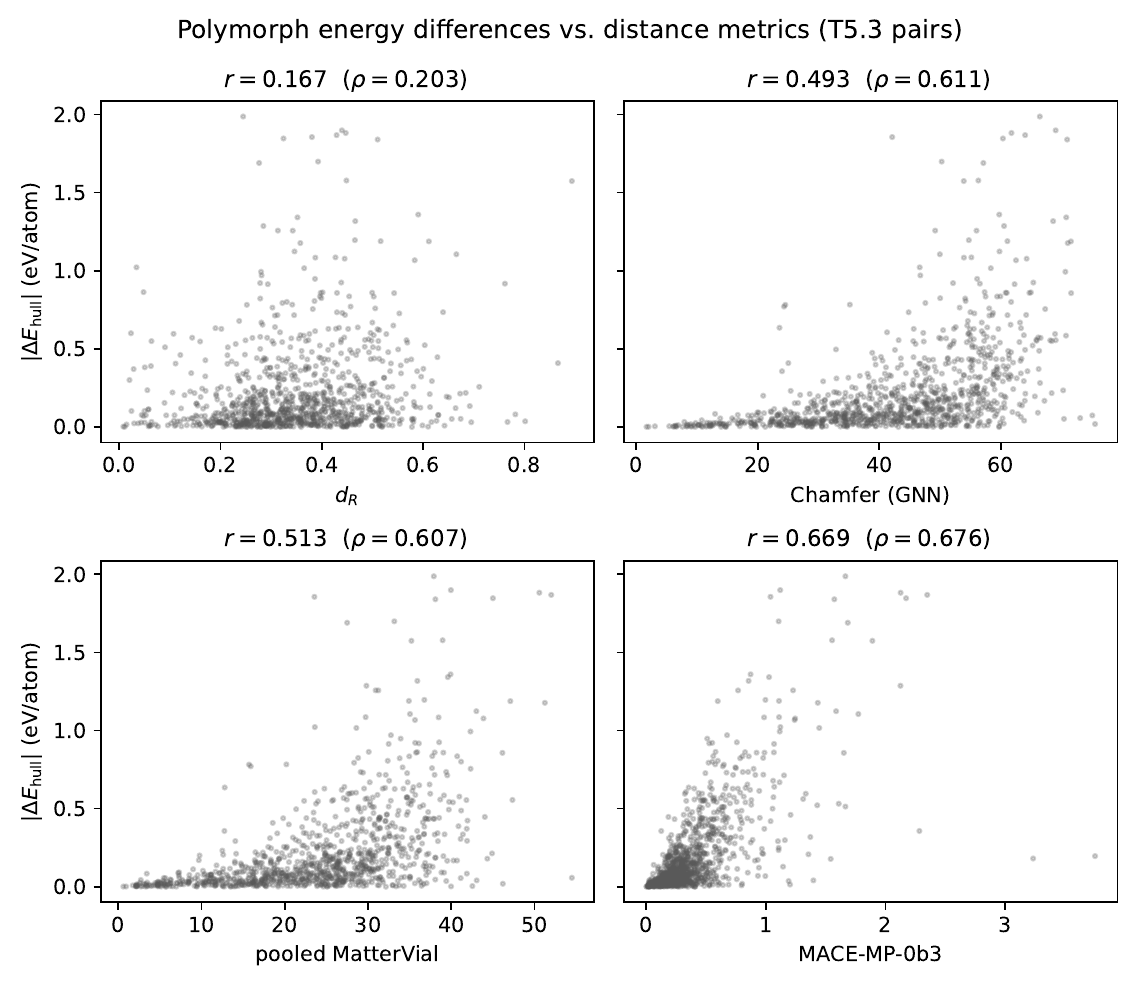}
  \caption{$|\Delta E_{\mathrm{hull}}|$ against pairwise distance on the
  997 same-formula polymorph pairs under the unweighted $R$, the
  shell-equalised $R_{\mathrm{stab}}$, Chamfer on MatterVial node
  embeddings, pooled MatterVial features, and projected MACE-MP-0b3
  features.  Panel titles give the Pearson and Spearman correlations.}
  \label{fig:supp_n5_stability}
\end{figure}

\suppsubsection{Stratification and retrieval}
\label{sec:stratification}

\begin{figure}[!htbp]
  \centering
  \includegraphics[width=\linewidth]{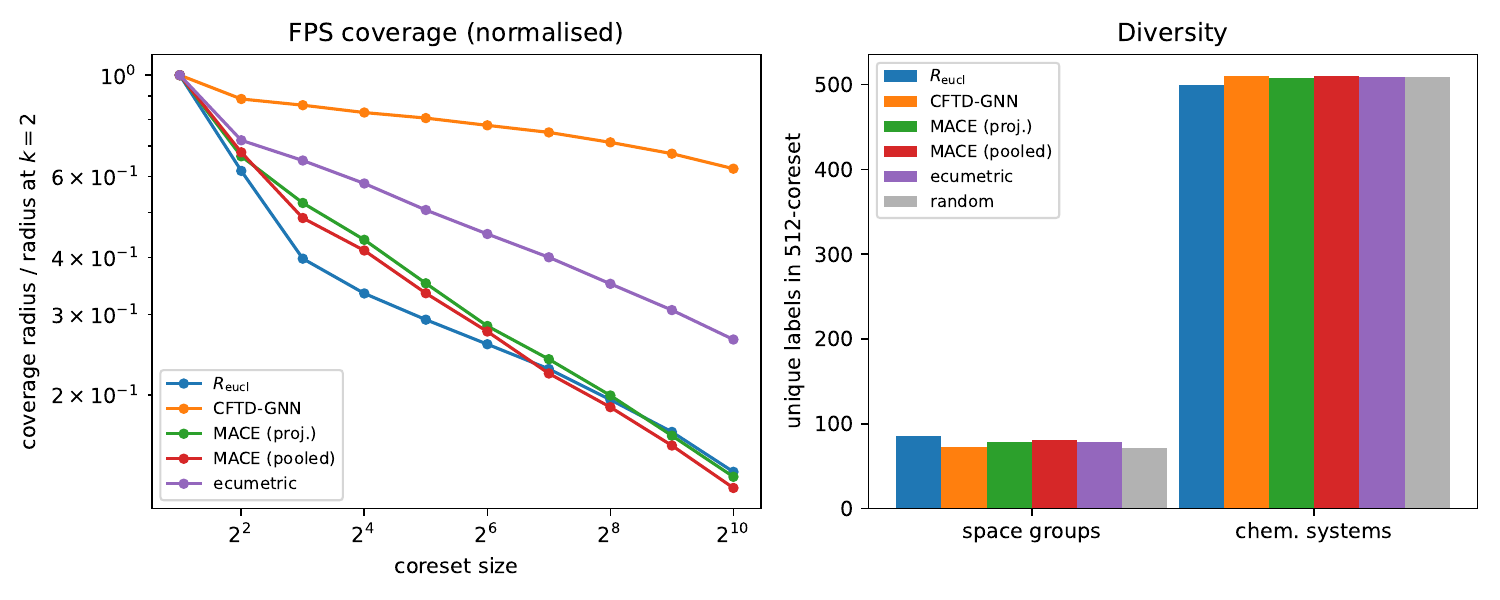}
  \caption{FPS stratification on the 8\,000-structure Alex-MP-20
  validation pool.  (a) Coverage radius normalised to its value at
  $k=2$, against coreset size (absolute radii are not commensurable
  across feature spaces; the decay factor is the comparable
  quantity).  (b) Unique space groups and chemical systems in the
  512-point coresets against the random-subset median.}
  \label{fig:n4_fps}
\end{figure}

\paragraph{Coreset stratification by farthest-point sampling.}
\label{sec:n4}
Farthest-point sampling (FPS) adds, at each step, the pool member
farthest from the current selection.  A descriptor that keeps resolving
new territory produces coresets whose coverage radius keeps shrinking;
one that has saturated adds near-duplicates under its own geometry.  On
an $8{,}000$-structure Alex-MP-20 pool (Fig.~\ref{fig:n4_fps}), the
coverage radius under $R_{\mathrm{eucl}}$ falls by a factor of $\sim7$
between 2 and 1024 picks, the two MACE variants by $8$ and $7.5$, the
ecumetric by $3.8$, and the contrastive GNN by only $1.6$, of which a
factor $1.3$ falls between 16 and 1024 picks.  The 512-point
$R_{\mathrm{eucl}}$ coreset contains 86 unique space groups against a
random-subset median of 72, while the learned descriptors remain within
noise of random (73--81); chemical-system counts are at the random level
for every descriptor.  FPS under the non-Euclidean instantiations
(unweighted $L^\infty$, and the stability-sensitive $R_{\mathbf w}$ and
$R_{\mathrm{stab}}$ of Section~\ref{sec:interpretability}) gives coverage decays of
$8$--$29\times$ and 83--87 space groups (Table~\ref{tab:supp_n4_rvariants}), so the result does not depend on
the Euclidean vectorisation.  The ecumetric, for which FPS is the
designed application, organises structures by similarity of
potential-energy-surface behaviour.  Its coreset gives the largest
improvement in 10-NN band-gap regression over the random median
(nMAE $0.526$ against $0.564$; $R_{\mathrm{eucl}}$ $0.778$ against
$0.785$, while the GNN and MACE coresets are above their medians).  For
energy-above-hull regression no coreset improves on its random median
by more than $0.001$ (FPS nMAE $0.856$--$0.903$ against medians
$0.846$--$0.863$).  Stratification
quality is therefore relative to the axis a coreset should preserve,
crystallographic variety for $R$ and property-relevant coverage for the
ecumetric.

\paragraph{Perturbed-query retrieval.}
\label{sec:n6}
\label{sec:extreme_retrieval}
When 300 queries from a $100{,}000$-structure Alex-MP-20 database are
perturbed by lattice strain and Cartesian noise, the ecumetric returns
the unperturbed source at rank 1 for every query at every tested
magnitude, MACE for $99\%$ and the contrastive GNN for $88\%$ at the
largest perturbation ($\sigma_{\mathrm{lat}}=0.02$,
$\sigma_{\mathrm{pos}}=0.05$\,\AA).  $R_{\mathrm{eucl}}$ ($0.567$) and the
$R$ ground cost ($0.497$) degrade smoothly, and the geometric AMD and
the Coulomb eigenspectrum also exceed $R$ on this protocol (Tables~\ref{tab:supp_n6} and~\ref{tab:supp_e7_retrieval_baselines}).
The learned featurisers encode structures at a resolution coarser than
these perturbations, whereas a $0.05$\,\AA\ displacement is a resolved
move in $R$-space that can bring the copy closer to another database
structure.  Perturbed-query retrieval therefore measures perturbation
invariance, and the two featuriser families answer different questions
under it.  On a complementary task, retrieving neighbours that share
the extreme tail of a JARVIS-DFT property for 70 curated queries,
$\Rfull$ and the PettiforSTR
composite~\citep{cerqueiraNonorthogonalRepresentationMaterials2026}, which
concatenates a CrystalNN site-statistics structure fingerprint with a
composition embedding on the Pettifor scale,
retrieve largely different neighbourhoods (mean overlap $4.2$ of $20$).
PettiforSTR leads on properties dominated by elemental identity
(formation and total energy of near-elemental solids, Seebeck
coefficient), and $\Rfull$ on properties set by bonding geometry
(exfoliation energy, electric-field gradient, low dielectric constant).
\begin{table}[!htbp]
\centering\small
\caption{FPS under the non-Euclidean instantiations of $R$ on the
raw tuple (no $z$-scoring): unweighted $L^\infty$, the
block-weighted $R_{\mathbf w}$ weights $(1,0.25,0.02,0.01,1)$, and
the shell-equalised $R_{\mathrm{stab}}$ weights
$(1,j^{-1/3},0.01,0.01,1)$, on the same 8\,000-structure pool under
both scale conventions.  Decay is the coverage radius at two picks
divided by the radius at 1024 picks.  For reference, the
$R_{\mathrm{eucl}}$ coresets contain 86 ($\ell_c$) and 89 ($a_0$)
unique space groups, and the random-subset medians are $72$ unique
space groups and $509$ chemical systems.}
\label{tab:supp_n4_rvariants}
\begin{tabular}{llccc}
\toprule
scale & instantiation & coverage decay & unique space groups
  & unique chem.\ systems \\
\midrule
$a_0$ & $R$ ($L^\infty$)        & $16.2\times$ & 83 & 495 \\
$a_0$ & $R_{\mathbf w}$         & $28.6\times$ & 83 & 502 \\
$a_0$ & $R_{\mathrm{stab}}$     & $19.5\times$ & 87 & 500 \\
$\ell_c$ & $R$ ($L^\infty$)     & $7.7\times$  & 85 & 497 \\
$\ell_c$ & $R_{\mathbf w}$      & $29.2\times$ & 86 & 501 \\
$\ell_c$ & $R_{\mathrm{stab}}$  & $18.9\times$ & 84 & 501 \\
\bottomrule
\end{tabular}
\end{table}

\paragraph{Retrieval baselines and block ablation.}
Tables~\ref{tab:supp_n6} and~\ref{tab:supp_e7_retrieval_baselines} give
the full retrieval metrics.  A block ablation on the same 300 queries
shows that the crystal-shape block sets the retrieval quality of
$R_{\mathrm{eucl}}$.  Without it, top-1 falls from $0.957$ to $0.647$
at $\sigma_{\mathrm{lat}}=0.005$, $\sigma_{\mathrm{pos}}=0.01$\,\AA.
Removing the lattice-shape block raises top-1 to $0.973$, because the
lattice AMD changes under strain, and the scale and Gaussian blocks have
no measurable effect.  The Coulomb eigenspectrum, with top-1 accuracy
$1.000$ at every level, is not supercell-invariant
(Table~\ref{tab:supp_e7_baselines}), so perturbation invariance and
supercell invariance measure different properties of a descriptor.

\paragraph{Extreme-property retrieval.}
\label{sec:supp_retrieval_details}
$\Rfull$ and PettiforSTR were evaluated on 70 curated query structures
from the extreme tails (top or bottom decile) of 29 JARVIS-DFT-3D
properties, each retrieving its top-20 neighbours from the full
75,993-structure database.  Overlap@20 counts the structures shared by
the two top-20 lists, and tail purity is the fraction of retrieved
neighbours that fall in the queried tail.  PettiforSTR leads, for
example, on the formation energy of N (tail purity 1.00 against 0.25)
and the total energy of Pu (0.95 against 0.15), and $\Rfull$ on the
exfoliation energy of NbS$_2$ (1.00 against 0.20) and the electric-field
gradient of AlAs (1.00 against 0.42).  Both descriptors have zero tail
purity on a substantial fraction of queries.  Per-query results are
produced by \texttt{benchmarks/jarvis/pettiforstr\_eval.py}.

\begin{table}[!htbp]
\centering\small
\caption{Full retrieval metrics on the 100\,k-structure Alex-MP-20
database (300 queries, MRR / top-1 / top-10).  Learned features of the
perturbed queries were computed by the same featurisers as the
database.}
\label{tab:supp_n6}
\resizebox{\linewidth}{!}{%
\begin{tabular}{ccccccc}
\toprule
$\sigma_{\mathrm{lat}}$ & $\sigma_{\mathrm{pos}}$ &
$R_{\mathrm{eucl}}$ & $R$ & CFTD-GNN & MACE-0b3 & ecumetric \\
\midrule
0 & 0 & 1.000/1.000/1.000 & 1.000/1.000/1.000
  & 1.000/1.000/1.000 & 1.000/1.000/1.000 & 1.000/1.000/1.000 \\
0.005 & 0.01 & 0.972/0.957/0.990 & 0.946/0.913/0.990
  & 0.994/0.990/1.000 & 1.000/1.000/1.000 & 1.000/1.000/1.000 \\
0.01 & 0.02 & 0.864/0.803/0.970 & 0.811/0.730/0.957
  & 0.982/0.973/0.993 & 1.000/1.000/1.000 & 1.000/1.000/1.000 \\
0.02 & 0.05 & 0.655/0.567/0.837 & 0.592/0.497/0.793
  & 0.921/0.880/0.990 & 0.994/0.990/1.000 & 1.000/1.000/1.000 \\
\bottomrule
\end{tabular}}
\end{table}
\begin{table}[!htbp]
\centering
\caption{\textbf{Retrieval baselines on the same database and
queries.}  Top-1 / MRR per perturbation level (unperturbed queries give
$100\%$ top-1 under every descriptor and are omitted).  $\Rlf$ and the
geometric-block restriction use mean per-block $L^\infty$; the
remaining rows are Euclidean distances on the descriptor vector.}
\label{tab:supp_e7_retrieval_baselines}
\small
\resizebox{\linewidth}{!}{%
\begin{tabular}{l ccc ccc ccc}
\toprule
& \multicolumn{3}{c}{$0.005$/$0.01$} & \multicolumn{3}{c}{$0.01$/$0.02$} & \multicolumn{3}{c}{$0.02$/$0.05$} \\
\cmidrule(lr){2-4}\cmidrule(lr){5-7}\cmidrule(lr){8-10}
Descriptor & MRR & t1 & t10 & MRR & t1 & t10 & MRR & t1 & t10 \\
\midrule
$\Rlf$                       & 0.888 & .850 & .953 & 0.739 & .653 & .890 & 0.537 & .433 & .727 \\
$\Rlf$ (geometric blocks)    & 0.830 & .773 & .943 & 0.724 & .647 & .870 & 0.525 & .430 & .700 \\
Geometric AMD (Euclid.)   & 0.941 & .927 & .960 & 0.863 & .830 & .917 & 0.675 & .587 & .820 \\
XRD ($d_{\mathrm{hkl}}$)  & 0.191 & .153 & .270 & 0.149 & .113 & .223 & 0.118 & .090 & .160 \\
Coulomb eigenspectrum     & 1.000 & 1.000 & 1.000 & 1.000 & 1.000 & 1.000 & 1.000 & 1.000 & 1.000 \\
\bottomrule
\end{tabular}}
\end{table}

\begin{figure}[!htbp]
  \centering
  \includegraphics[width=0.95\linewidth]{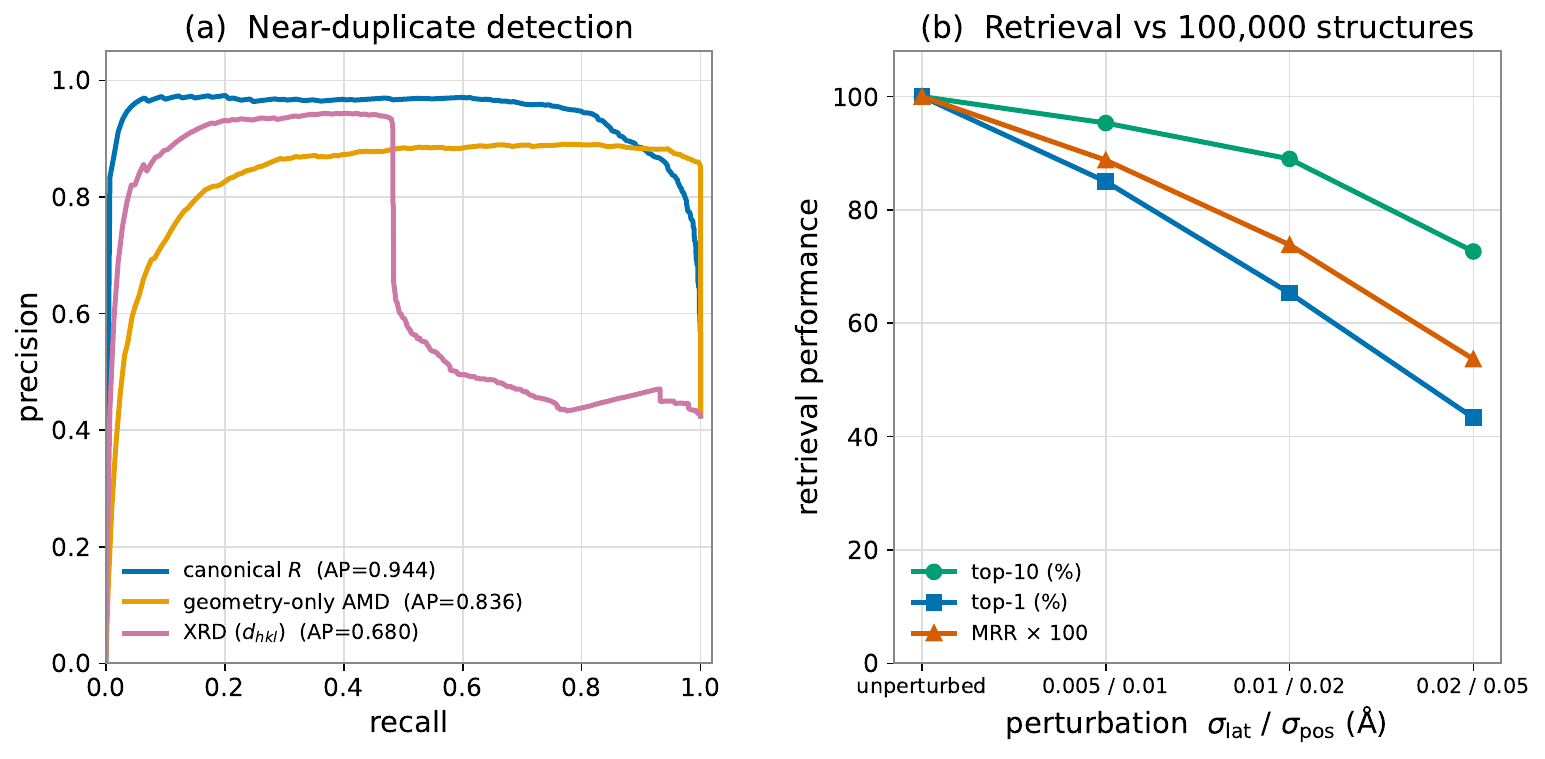}
  \caption{Near-duplicate detection and perturbed-query retrieval.
  (a) Precision--recall curves for $R$, the geometry-only AMD, and the
  XRD distance.  (b) Retrieval performance against a $100{,}000$-structure
  database as a function of the perturbation magnitude.}
  \label{fig:supp_e7_retrieval}
\end{figure}

\begin{figure}[!htbp]
  \centering
  \includegraphics[width=0.95\linewidth]{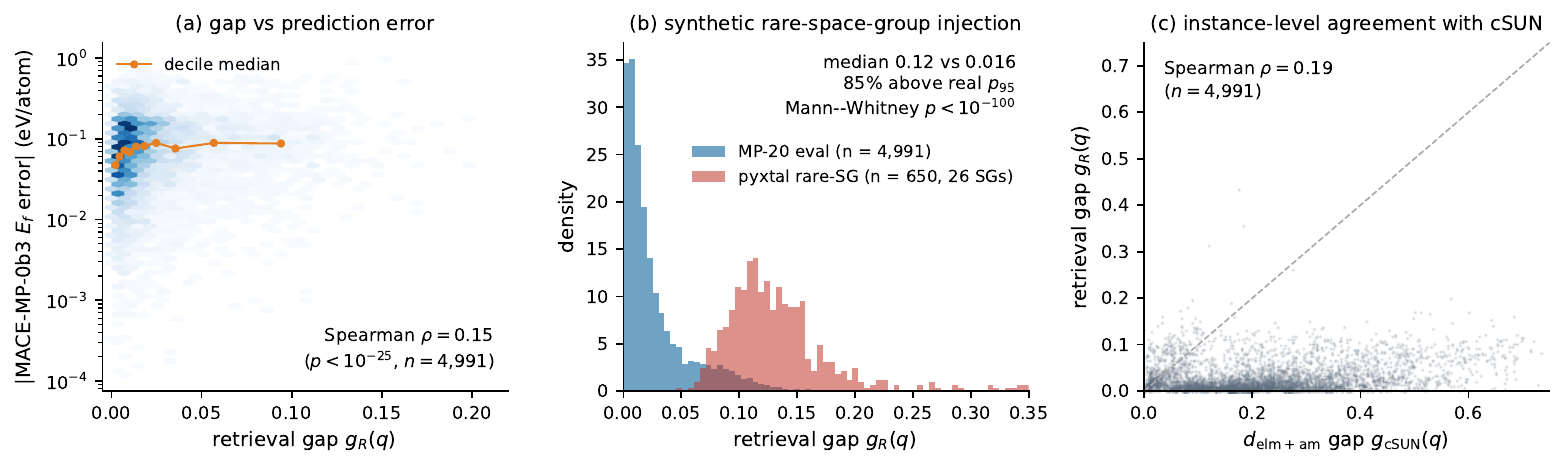}
  \caption{Instance-level novelty scoring.  (a) Retrieval gap against the
  absolute MACE-MP-0b3 formation-energy error per atom.  (b) Retrieval-gap
  distributions for the evaluation set and for \texttt{pyxtal} structures
  generated in space groups with few training occurrences.  (c) Per-query
  $R$-based against composition-based retrieval gap.}
  \label{fig:supp_novelty_scoring}
\end{figure}

\suppsubsection{Database near-duplicate structure}
\label{sec:e6_dedup}
\label{sec:supp_e6_dedup}

Applying a threshold-based grouping to the $67{,}521$-structure
Alex-MP-20 validation split at $\tau^\star=0.192$ (the MatterGen Goldilocks
calibration) finds $9{,}646$ pairs with $R_{\mathrm{eucl}}$ distance
below $\tau^\star$.  These pairs involve $4{,}734$ structures ($7.0\%$)
and form $1{,}224$ connected components, the largest containing
$1{,}705$ structures.  Keeping one representative per component retains
$64{,}011$ structures ($94.8\%$).  The fraction of structures with a
neighbour within $\tau$ increases from $1.8\%$ at $\tau=0.10$ to
$14.6\%$ at $\tau=0.30$ (Table~\ref{tab:supp_e6_dedup}).  A StructureMatcher audit of $500$
pairs sampled from below the threshold finds no exact crystal-structure
matches, indicating that the near-similar groups contain geometrically
related but structurally distinct entries.  The crystal-only
$R_{\mathrm{crys}}$ variant (without lattice or Gaussian blocks)
identifies a consistently larger near-similar set ($9.2\%$ of
structures at $\tau^\star$), since the lattice geometry provides
additional discrimination between structural families.
\begin{table}[!htbp]
\centering\small
\caption{Near-duplicate structure of the Alex-MP-20 validation set
  ($67{,}521$ structures) under $R_{\mathrm{eucl}}$ and the
  crystal-only $R_{\mathrm{crys}}$ variant (lattice blocks removed),
  as a function of the distance threshold $\tau$.}
\label{tab:supp_e6_dedup}
\begin{tabular}{lrrrrrr}
\toprule
 & \multicolumn{3}{c}{$R_{\mathrm{eucl}}$} &
   \multicolumn{3}{c}{$R_{\mathrm{crys}}$} \\
\cmidrule(l){2-4}\cmidrule(l){5-7}
$\tau$ & \% unique & components & pairs
       & \% unique & components & pairs \\
\midrule
0.10 & 99.3 & 440  & 937   & 99.2 & 549  & 1\,212  \\
0.15 & 98.8 & 778  & 4\,096 & 98.5 & 1\,055 & 5\,278 \\
0.19 & 98.2 & 1\,224 & 9\,646 & 97.7 & 1\,614 & 12\,398 \\
0.20 & 98.0 & 1\,321 & 11\,084 & 97.5 & 1\,736 & 14\,264 \\
0.25 & 97.1 & 1\,944 & 23\,179 & 96.4 & 2\,447 & 29\,604 \\
0.30 & 96.4 & 2\,464 & 41\,068 & 95.4 & 2\,932 & 53\,310 \\
\bottomrule
\end{tabular}
\end{table}

\suppsection{Evaluation of generated crystals}
\label{sec:supp_evaluation}

\suppsubsection{Memorisation, relaxation, and novelty profile}
\label{sec:supp_two_axis}
Table~\ref{tab:two_axis} gives the fractions of the four groups of the
two-axis profile of Section~\ref{sec:evaluation} for every set.

\begin{table}[!htbp]
\centering\small
\caption{Generated and MP-20 test structures by relaxation distance and
novelty after relaxation (reference $R$, $t=0.03$ on both axes, MACE-MP-0b3
relaxation; $5{,}000$ structures per set).  Fractions of each set.}
\label{tab:two_axis}
\begin{tabular}{lcccc}
\toprule
Set & near, relaxed & near, unrelaxed & novel, relaxed & novel, unrelaxed \\
\midrule
MP-20 test & 0.71 & 0.03 & 0.22 & 0.05 \\
MatterGen  & 0.25 & 0.03 & 0.27 & 0.45 \\
Chemeleon-DNG  & 0.35 & 0.05 & 0.11 & 0.49 \\
DiffCSP    & 0.28 & 0.05 & 0.08 & 0.59 \\
DiffCSP++  & 0.31 & 0.10 & 0.05 & 0.54 \\
ADiT       & 0.31 & 0.39 & 0.01 & 0.28 \\
CDVAE      & 0.00 & 0.07 & 0.01 & 0.92 \\
\bottomrule
\end{tabular}
\end{table}

\paragraph{Dependence on the formulation.}
The correlation between the distance to the relaxed structure and the
energy released by the relaxation (Spearman $0.87$ for the reference
formulation) holds across all formulations tested ($\rho$ ranging from
$0.72$ to $0.89$).  For $\Rfull$, the Euclidean norm gives

$\rho=0.81$; applying $L^\infty$ reduces it to $0.72$, dropping the
composition block leaves it at $0.81$, and down-weighting the lattice
block reduces it to $0.79$.  The stability-sensitive weighting
$R_{\mathrm{stab}}$ gives the highest correlation ($0.89$) and
$R_{\mathbf w}$ gives $0.83$; PCA-15
($0.87$), $\lambda=0.75$ ($0.86$), and $R_{\mathrm{crys}}$ ($0.87$)
are all close to the reference formulation ($0.87$).

The profile was repeated for every formulation whose relaxed structures
were featurised (all except the Pettifor and $\lambda=1$ formulations).

The thresholds are calibrated per formulation
and axis so that the fraction of MP-20 test structures below the
threshold equals that of the reference $R$ at $t=0.03$ ($0.93$ for the
relaxation distance and $0.73$ for novelty after relaxation), and the
novel, relaxed fraction of the test set is $22\%$ under every
formulation.  The order of the six generators by novel, relaxed fraction
agrees with the reference $R$ with a Spearman correlation of $0.94$ to
$1.00$ (at most one adjacent pair exchanged) for every formulation except
$\Rfull$ with the $L^\infty$ norm ($0.71$).  The group of each generated
structure is the same as under the reference $R$ for $98$--$99\%$ of the
structures under PCA-15, and for $51$--$84\%$ under $\Rfull$ and its
variants.  $\Rfull$ assigns a larger novel, relaxed fraction to every
generator (MatterGen $0.39$, CDVAE $0.12$, against $0.27$ and $0.01$ for
the reference $R$) and places CDVAE above DiffCSP++.  The
stability-sensitive weightings $R_{\mathrm{stab}}$ and $R_{\mathbf w}$
lower the MatterGen fraction to $0.17$.

\suppsubsection{Sets of known composition}
\label{sec:supp_mixtures}

To test which evaluation recovers the composition of a set, each of the
$35{,}000$ test and generated structures was assigned a class from
StructureMatcher and MACE-MP-0b3 alone.  A copy matches a training
structure as generated, a distorted copy matches one only after
relaxation, a stable novel structure matches none, lies within
$0.1$\,eV/atom of the hull after relaxation, and releases less than
$0.02$\,eV/atom on relaxation, and an unrelaxed novel structure matches
none and releases more than $0.1$\,eV/atom.  Sets of $571$ structures
contained a fraction $f$ of copies, distorted copies, or unrelaxed novel
structures, the rest being stable novel structures ($f=0$--$1$, five draws
per level; Table~\ref{tab:mixtures}).  The TNovD and CFTD totals do not
change with the fraction of copies (Spearman $\rho=-0.16$ and $0.11$),
because the memorisation terms stay small ($0.009$ to $0.019$ for TNovD)
while the quality terms decrease.  Both totals increase with distorted
copies and with unrelaxed novel structures, in both cases through the
quality term while the memorisation term decreases, so the two kinds of
set give the same signature.  The per-structure fractions of $R$ follow
the class that is added.  The fraction below the copy threshold rises from
$0.02$ to $0.87$ with copies, the near and unrelaxed fraction from $0.05$
to $0.66$ with distorted copies, and the novel and unrelaxed fraction from
$0.08$ to $0.94$ with unrelaxed novel structures.  Of all distorted
copies, the memorisation terms of TNovD and CFTD flag $14\%$ and $15\%$ of
those whose source lies in their reference sets, and $R$ places $66\%$ in
the near and unrelaxed group.  Ranked by the rate of stable, unique, and
novel structures defined with the same classes (SUN), the seven sets are
ordered identically by the CFTD total (lower is better), with a Spearman
correlation of $0.93$ by the novel and relaxed fraction of $R$, and of
$0.64$ by the TNovD total.

\begin{table}[!htbp]
\centering\small
\caption{Sets of $571$ structures with a known fraction $f$ of one class
in stable novel structures (classes from StructureMatcher and MACE-MP-0b3;
five draws per level).  Spearman correlation between $f$ and the
set-level totals, and mean per-structure fraction of the $R$ group that
corresponds to the added class at $f=0$ and $f=1$ (thresholds of
Table~\ref{tab:two_axis}).}
\label{tab:mixtures}
\resizebox{\linewidth}{!}{%
\begin{tabular}{lcccc}
\toprule
Added class & TNovD total $\rho$ & CFTD total $\rho$ & $R$ group & $R$ fraction, $f=0\to1$ \\
\midrule
Copies & $-0.16$ & $0.11$ & below copy threshold & $0.02\to0.87$ \\
Distorted copies & $0.88$ & $0.98$ & near, unrelaxed & $0.05\to0.66$ \\
Unrelaxed novel & $0.98$ & $0.96$ & novel, unrelaxed & $0.08\to0.94$ \\
\bottomrule
\end{tabular}}
\end{table}

\suppsubsection{Duplicates in generator output and synthetic duplicates}
\label{sec:supp_duplicates}

On synthetic duplicates of MP-20 test structures
(isometry, supercell, site-order permutation, conventional and refined
cells, strain, $0.02$\,\AA\ noise, and MACE and eSEN relaxation), with
same-formula structures as hard negatives, the reference $R$, PCA-15, and
$\lambda=0.75$ separate duplicates from non-duplicates with an area under
the ROC curve between $0.989$ and $1.000$ for every transformation.  Every
formulation reaches at least $0.997$ for the exact transformations
(isometry, supercell, site order, cell setting), and the weighted
variants and $\Rfull$ give $0.93$--$0.99$ for strain, noise, and
relaxation.  Among same-formula pairs within the raw generator outputs,
StructureMatcher labels between $8.5\%$ (CDVAE, $98$ of $1{,}152$) and
$41\%$ (ADiT, $1{,}536$ of $3{,}738$) as duplicates.  The reference $R$
separates these duplicates with an AUC of $0.98$ for MatterGen, $0.91$
for ADiT, $0.90$ for DiffCSP++, $0.88$ for Chemeleon-DNG, and $0.72$ for
DiffCSP, and does not separate the CDVAE duplicates ($0.49$).
$R_{\mathrm{crys}}$ raises the DiffCSP value to $0.95$ and the CDVAE value
to $0.72$, and $R_{\mathrm{eucl}}$ raises the CDVAE value to $0.80$.

\suppsubsection{Relaxation with a second interatomic potential}
\label{sec:supp_mlip}

The first $500$ structures of the MP-20 test set and of each generator
were relaxed with eSEN-30M-OMAT under the same settings as the
MACE-MP-0b3 relaxation (FIRE with a Fr\'echet cell filter,
$f_{\max}=0.05$\,eV/\AA, at most $500$ steps).  Only geometry is compared,
so no potential-specific convex hull is needed.

\begin{table}[!htbp]
\centering\small
\caption{Two-axis group fractions ($t=0.03$) after relaxation with
MACE-MP-0b3 and eSEN-30M-OMAT, first $500$ structures per set, and the
fraction assigned to the same group by both.}
\label{tab:supp_mlip}
\resizebox{\linewidth}{!}{%
\begin{tabular}{lccc}
\toprule
Set & novel, relaxed (MACE / eSEN) & near, unrelaxed (MACE / eSEN) & same group \\
\midrule
MP-20 test & 0.240 / 0.258 & 0.024 / 0.024 & 0.89 \\
MatterGen & 0.290 / 0.286 & 0.028 / 0.032 & 0.75 \\
Chemeleon-DNG & 0.122 / 0.092 & 0.046 / 0.070 & 0.85 \\
DiffCSP & 0.054 / 0.066 & 0.056 / 0.064 & 0.87 \\
DiffCSP++ & 0.046 / 0.038 & 0.104 / 0.112 & 0.85 \\
CDVAE & 0.008 / 0.008 & 0.080 / 0.076 & 0.95 \\
ADiT & 0.006 / 0.002 & 0.414 / 0.438 & 0.88 \\
\bottomrule
\end{tabular}}
\end{table}

\suppsubsection{Substituting \texorpdfstring{$R$}{R} into transport novelty scores}
\label{sec:supp_novelty_results}
\label{sec:novelty_benchmarks}
\label{sec:materials_space}

TNovD couples a generated set to a reference set by optimal transport
under uniform marginals and penalises coupled mass with cost above a
threshold $\tau$ as poor quality and mass below $\tau$ as memorisation,
with weight $M$~\citep{hagemannTransportNoveltyDistance2025}.  CFTD
computes the coupling on a blended cost and assigns the memorisation
judgement to an identity featuriser and the quality judgement to pooled
MACE-MP-0b3 features~\citep{hagemannRepresentationsPretrainedMachine2026}.
In the reference implementations the identity featuriser is a
contrastive GNN trained on MP-20, whose invariances are learned over an
augmentation family of rotations, translations, supercells, small
coordinate noise, and Pettifor-neighbour substitutions.  Because the
transport machinery is agnostic to the feature space, $R$ can be
substituted for that featuriser with every other part of the score held
fixed.  Three instantiations of the reference formulation enter, the $R$
ground cost and $R_{\mathrm{eucl}}$ of Section~\ref{sec:distance}, and
$\Rfull$ ($k=k_{\mathrm{lat}}=40$, PCA-15 chemical AMD, NMF-30
composition block) with $z$-scored graded blocks and the Gaussian block
appended unscaled.  Protocols are in
Section~\ref{sec:supp_novelty_protocols}, and the evaluation under the
$a_0$ convention is summarised in Section~\ref{sec:supp_scale_comparison}.

\paragraph{\texorpdfstring{$R$}{R} in the Transport Novelty Distance.}
\label{sec:n1}
The reference two-neighbour calibration rule of TNovD returns
$\tau\approx0$ at MP-20 density for the $R$ geometries and disables the
memorisation term.  The quantile (Goldilocks) rule of CFTD remains
well-conditioned for all four featurisers ($\tau=0.45$, $M=3.4$ for
$R_{\mathrm{eucl}}$; $\tau=0.011$, $M=3.1$ for $R$; $\tau=1.64$, $M=3.4$
for $\Rfull$; $\tau=0.445$, $M=2.6$ for the GNN) and is used throughout.
On the reference seven-family, eleven-level corruption protocol on MP-20
(training reference of $20{,}000$, evaluation set of $5{,}000$), Gaussian
coordinate noise gives the largest excursion under $R$ ($5.0\times$ the
clean total at $\ell=1$), carried by the quality term.  Substitutions
respond in proportion to how much chemistry they change, and the
supercell sweep is exactly flat under every $R$ instantiation.
Train-leak insertion appears in the memorisation term but changes the
$R$ and $R_{\mathrm{eucl}}$ totals by $3\%$ and $6\%$, because the
uniform-marginal coupling dilutes it at this reference-to-generated size
ratio.  The contrastive GNN shows the converse profile.  Its largest
excursion is train-leak insertion ($0.32\to0.52$), and it responds weakly
to geometric corruption.  $\Rfull$ gives the largest excursion on the
three substitution families.  On six published generator sets
(CDVAE~\citep{xieCrystalDiffusionVariational2022},
DiffCSP~\citep{jiaoCrystalStructurePrediction2023},
DiffCSP++~\citep{jiaoSpaceGroupConstrained2024},
MatterGen~\citep{zeniGenerativeModelInorganic2025},
ADiT~\citep{joshiAllatomDiffusionTransformers2025}, and
Chemeleon-DNG~\citep{parkExplorationCrystalChemical2025}), every $R$
instantiation separates the generated sets from the held-out test floor
more strongly ($1.2$--$2.9\times$) than the learned featuriser
($1.1$--$1.4\times$), and all featurisers rank CDVAE as the largest
deviation.  Half-sample intervals for $R_{\mathrm{eucl}}$
(Table~\ref{tab:supp_generator_tnovd}) separate every generated set from
the held-out test, and the order of ADiT and DiffCSP is not resolved.

\begin{table}[!htbp]
\centering\small
\caption{TNovD ratio of each generator set to the held-out test total
under $R_{\mathrm{eucl}}$, with 95\% intervals from half-sampling
without replacement.  Each of 200 half-samples of the generated set is
scored under 20 calibrations computed from half-samples of the
evaluation set; the training reference is fixed.  The interval is the
point estimate plus the centred percentile deviations.}
\label{tab:supp_generator_tnovd}
\begin{tabular}{lcc}
\toprule
Generator & Point estimate & 95\% CI \\
\midrule
ADiT       & $1.46$ & $[1.40,\ 1.51]$ \\
DiffCSP    & $1.51$ & $[1.45,\ 1.56]$ \\
Chemeleon-DNG  & $1.58$ & $[1.49,\ 1.67]$ \\
DiffCSP++  & $1.30$ & $[1.25,\ 1.36]$ \\
MatterGen  & $1.76$ & $[1.70,\ 1.82]$ \\
CDVAE      & $2.75$ & $[2.67,\ 2.83]$ \\
\bottomrule
\end{tabular}
\end{table}

\paragraph{\texorpdfstring{$R$}{R} as the identity featuriser in CFTD.}
\label{sec:n2}
In CFTD the two judgements share one transport plan computed on the
blended cost $C=\tfrac12D_{\mathrm{id}}+\tfrac12D_{\mathrm{qual}}$, with
$\tau_{\mathrm{mem}}$ at the $20\%$ weighted quantile of the identity
costs and $\tau_{\mathrm{qual}}$ at the $80\%$ quantile of the quality
costs.  The raw identity costs sit at different scales (mean calibration
cost $1.40$ for the GNN, $13.6$ for $R_{\mathrm{eucl}}$, $0.39$ for $R$,
against $0.77$ for MACE), so each channel cost is divided by its mean
calibration cost before coupling and the thresholds are recalibrated.
With this normalisation, the CFTD curves of the four identity featurisers
agree to a mean absolute difference of $0.02$ (maximum $0.05$) in the
units of Table~\ref{tab:n2_gensets} across the corruption sweep,
including the pure-memorisation probes (training set $5.8$--$7.5\times$
the clean floor, full train leak $2.1$--$2.5\times$).  Part of this
agreement follows from the construction, because the quality channel is
shared and the memorisation term is near zero on corruptions that contain
no copies.  Since the descriptor families are not linear images of one
another (global feature reconstruction errors of $0.34$--$0.98$), the
agreement is a property of the CFTD construction and not of a shared
representation geometry.  Lattice shear lowers the total to
$0.4$--$0.6\times$ the clean floor under all featurisers, and
Pettifor-neighbour substitution, flat under TNovD, raises it to
$21$--$27\times$, because the pooled MACE features carry no learned
substitution invariance.  On the generator sets
(Table~\ref{tab:n2_gensets}) the GNN and $R$ agree on the ordering
held-out test $<$ Chemeleon-DNG $<$ DiffCSP $<$ CDVAE, with totals within
$\sim0.03$.  MatterGen scores below the held-out test floor under $R$
(0.046 against 0.051) and above it under the GNN (0.048 against 0.041),
and the two disagree on the order of ADiT and DiffCSP++ (difference
0.005--0.010).  The GNN assigns ADiT a memorisation component of
$0.017$, and the $R$ thresholds almost none.

\begin{table}[!htbp]
\centering\small
\caption{Total CFTD score (quality $+$ weighted memorisation;
memorisation component in parentheses) on MP-20 test sets under the
three identity featurisers, with every channel cost rescaled to unit
mean calibration cost so that the columns sit on a commensurable
scale.  Each column is the same score computed on a different
identity ground metric, so the meaningful comparison is within a
row.}
\label{tab:n2_gensets}
\begin{tabular}{lccc}
\toprule
Set & CFTD-GNN & $R_{\mathrm{eucl}}$ & $R$ \\
\midrule
held-out test & $0.041\ (0.021)$ & $0.053\ (0.027)$ & $0.051\ (0.026)$ \\
training set  & $0.310\ (0.310)$ & $0.310\ (0.310)$ & $0.299\ (0.299)$ \\
Chemeleon-DNG     & $0.066\ (0.015)$ & $0.067\ (0.015)$ & $0.067\ (0.015)$ \\
DiffCSP       & $0.105\ (0.009)$ & $0.095\ (0.008)$ & $0.095\ (0.009)$ \\
DiffCSP++     & $0.135\ (0.008)$ & $0.138\ (0.015)$ & $0.130\ (0.013)$ \\
MatterGen     & $0.048\ (0.008)$ & $0.045\ (0.007)$ & $0.046\ (0.008)$ \\
CDVAE         & $0.124\ (0.000)$ & $0.097\ (0.000)$ & $0.101\ (0.000)$ \\
ADiT          & $0.145\ (0.017)$ & $0.123\ (0.000)$ & $0.125\ (0.000)$ \\
\bottomrule
\end{tabular}
\end{table}

\paragraph{Null featurisers.}
\label{sec:supp_nulls}
To test whether the generator ranking of a transport score is set by the
identity featuriser or by the shared MACE quality channel and by
composition, TNovD and CFTD were recomputed with three null identity
featurisers in place of the contrastive GNN, with every other part of
each score held fixed.  The nulls are the composition-only vector, the
geometric AMD ($k=50$), and Gaussian random projections to 64 and 128
dimensions (20 seeds each).  Each featuriser is scored on the six
generator sets, the held-out test set, and every corruption family, with
200 half-samples of each generated set for the intervals.  The Kendall
$\tau$ of the generator ranking against the GNN is $0.867$ for $R$ under
CFTD, against $0.867$ for the geometric AMD, $1.000$ for the
composition-only null, and a median of $1.000$ for the random nulls.
Under TNovD it is $0.067$ for $R$, against $-0.200$ for the geometric
AMD, $0.333$ for the composition-only null, and medians of $0.867$ and
$1.000$ for the 64- and 128-dimensional random nulls.  The generator
ranking of these transport scores is therefore not set by the learned
identity featuriser.  Results are in
\texttt{benchmarks/novelty\_distance/data/n2\_cftd\_nulls\_v2\_lc.json}
and \texttt{n1\_tnovd\_nulls\_v2\_lc.json}
(\texttt{b2\_nulls\_v2.py}, \texttt{b1\_nulls\_v2.py}).

\paragraph{Instance-level novelty and memorisation.}
\label{sec:novelty}
\label{sec:n3}
The instance-level novelty of cSUN~\citep{negishiContinuousSUNStable2026}
is the mean distance from each generated structure to its nearest
training structure under
$d_{\mathrm{elm+am}}=0.78\,d_{\mathrm{elm}}+0.22\,d_{\mathrm{am}}$, a
combination of the Pettifor-scale ElMD and the $L^\infty$ distance
between AMD(100) vectors.  Under $R$ and under $d_{\mathrm{elm+am}}$,
ADiT is closest and CDVAE furthest, and the four intermediate generators
are ordered differently.  Because $78\%$ of $d_{\mathrm{elm+am}}$ is a
position-independent composition term, it places ADiT, which samples
common MP-20 compositions at new geometries, below the held-out test set
($0.130$ against $0.219$), whereas every $R$ instantiation places all six
generator sets above the test floor.  For $4{,}991$ held-out MP-20
structures, the retrieval gap $g(q)=\min_i d_R(q,s_i)$ to the
$20{,}000$-structure training reference correlates weakly with the
absolute MACE-MP-0b3 formation-energy error (Spearman $\rho=0.16$).  For
$650$ \texttt{pyxtal} structures with MP-20 chemistries in 26 space
groups that occur fewer than ten times in training, the median gap is
$0.12$ and $84\%$ exceed the 95th percentile of the test set.  Per query,
the $R$ and $d_{\mathrm{elm+am}}$ gaps agree only weakly ($\rho=0.19$).
Queries novel under $R$ but not under $d_{\mathrm{elm+am}}$ are
polymorphs of known compositions, and the converse are rare lanthanide
and actinide chemistries on common close-packed lattices.

Memorisation at instance level was tested with $4{,}993$ held-out MP-20
structures as novel queries and $2{,}996$ copies of training members
under a rigid isometry, atom relabelling, or supercell expansion.  All
featurisers separate the two populations (ROC-AUC $\ge0.99$).  The copies
lie at exactly zero under both $R$ instantiations, the contrastive GNN
reaches single-precision noise, and the projected MACE features carry a
tail under rigid isometries (95\% quantile $0.024$), because the
reference wrapper pools node-feature channels that include non-scalar
equivariant components.

\paragraph{Mode collapse, distribution shift, and throughput.}
\label{sec:n7}
\label{sec:n8}
Replacing a fraction $p$ of the evaluation set with isometric copies of
50 training structures raises the $R$ transport cost monotonically
from $0.057$ at $p=0$ to $0.178$ at $p=1$.  Drawing the generated set
entirely from a chemically narrow subpopulation (binaries, ternaries,
quaternaries, oxides, or intermetallics) raises it to
$1.5$--$2.8\times$ the unrestricted baseline.  On one CPU core the $R$
featuriser processes $\sim54$ structures\,s$^{-1}$; the $L^\infty$
ground cost evaluates $\sim2.6\times10^{6}$ pairs\,s$^{-1}$ and the
Euclidean cost on $R_{\mathrm{eucl}}$ $\sim1.6\times10^{7}$
pairs\,s$^{-1}$, so the transport solve dominates wall time at
$10^{3}$--$5\times10^{3}$ points.

\paragraph{Uncertainty intervals for generator scores.}

Uncertainty intervals for the TNovD generator ratios are computed by
half-sampling without replacement, with the training reference held
fixed.  Each of 200 generator replicates scores a random half of the
generated set, and each of 20 calibration replicates recomputes $\tau$
and $M$ from a random half of the evaluation set; every generator
replicate is scored under every calibration.  A half-sample deviates
from the full-sample value with about the full-sample variance, so the
95\% interval is the point estimate plus the 2.5th and 97.5th
percentiles of the replicate deviations from their mean.  Intervals
are reported for $R_{\mathrm{eucl}}$ only.

\suppsubsection{Transport-score protocols}
\label{sec:supp_novelty_protocols}

The $R$ instantiations use the reference formulation ($k=50$,
$\lambda=0.5$, $\ellc$, static 832-dimensional embedding).
$R_{\mathrm{eucl}}=[\log s,\ \AMDr(k)/s,\ \log \alat,\ \AMDlat(k)/\alat,\
g_{\mathrm{Pettifor}}]$ has $2k{+}7=107$ components, of which the
$2k{+}2$ graded coordinates are $z$-scored on the training split.  The
$\Rfull$ instantiation has 157 components, of which the 152 graded
coordinates are $z$-scored and the five Gaussian coordinates are kept
unscaled.  The CFTD identity featuriser is the pretrained contrastive GNN
of \citet{hagemannRepresentationsPretrainedMachine2026}
(\texttt{gcn\_mp20\_petti.pt}, 128-dimensional, $L_2$-normalised).  The
CFTD quality featuriser mean-pools the invariant node features of
MACE-MP-0b3 (medium) at each interaction layer and applies a fixed
Gaussian random projection to 128 dimensions.  The
ecumetric~\citep{chornaHierarchicalUniversalOpen2026} is the released
SPACE checkpoint, pooled as the mean and standard deviation of its
256-dimensional invariant node features (512 dimensions).  The primary
dataset is the MP-20 split in the DiffCSP format (training reference
20\,000, calibration and evaluation sets 5\,000 each), and the generated
samples come from the \texttt{xtalmet} release referenced by the TNovD
codebase.  The coupling is the exact uniform-marginal solution of
\texttt{ot.emd} (POT).  TNovD is
$\sum \pi\,\mathrm{ReLU}(d-\tau) + M\sum \pi\,\mathrm{ReLU}(\tau-d)$
over the coupled cost matrix, and CFTD couples on
$\alpha\,d_{\mathrm{id}}+(1-\alpha)\,d_{\mathrm{qual}}$ with
$\alpha=0.5$, Goldilocks mass $\beta=0.6$, and MACE features scaled by
the mean training norm.  Under the reference d2/9 calibration, $\tau$ is
the 1-NN threshold that best predicts the label $d_1^2\le d_2^2/9$ over
the two nearest reference neighbours, and $M=p_{>}/p_{\le}$ on a
split-half self-transport.  Under the Goldilocks calibration, $\tau$ is
the $0.2$ weighted quantile of the coupled calibration cost matrix and
$M$ the equilibrium ratio on the reference split.  The corruptions are
applied at eleven levels $\ell$, namely train leak (fraction $\ell$ of
items replaced by rigid-isometry copies of training structures), Gaussian
noise (standard deviation $0.2\,\ell$ on fractional coordinates),
lattice shear (random symmetric strain of magnitude $0.1\,\ell$),
supercell (fraction $\ell$ of structures expanded), and random,
same-group, and Pettifor-neighbour substitutions at probability $\ell$.

\suppsection{Inversion}
\label{sec:supp_inversion}
The decoder configurations, success criterion, and evaluation set are
those of Section~\ref{sec:inversion} and Methods.  The decoder results
are in \texttt{inversion/results/} (\texttt{20261126}--\texttt{20261128}).

\suppsubsection{Representation for the atom count and space group}
\label{sec:supp_inv_representation}

On the $65{,}915$ test structures with a recovered lattice, the classifier
of the decoder ($k=50$) predicts the atom count correctly for $99.67\%$
and the space group for $94.68\%$
(Table~\ref{tab:inv_representation_comparison}).  The
$1{,}439$-dimensional $k=200$ version performs as well, with $99.00\%$
and $94.81\%$ on the $66{,}978$ test structures with a recovered
$k_{\mathrm{lat}}=200$ lattice ($98.23\%$ and $94.08\%$ when the $528$
structures without a recovered lattice are counted as failures).  The
lattice parameters contribute no measurable information to this
prediction.  A $k=200$ model trained with the lattice input set to zero
reaches $99.19\%$ and $95.22\%$ on the same rows.  The explicit
composition block of $\Rfull$ raises space-group accuracy from $83.0\%$
for $R$ to $94.7$--$94.9\%$
(Table~\ref{tab:inv_representation_comparison}).

\begin{table}[!htbp]
\centering\small
\caption{Atom-count and space-group prediction on the common
$65{,}915$-structure Alex-MP-20 test subset (rows with a recovered
$k_{\mathrm{lat}}=50$ lattice).  For $\Rfull$ at $k=200$, $487$ rows of
this subset have no recovered $k_{\mathrm{lat}}=200$ lattice; values count
them as failures, with the values on the evaluable rows in brackets.}
\label{tab:inv_representation_comparison}
\begin{tabular}{lcc}
\toprule
Representation & Count top-1 (\%) & SG top-1 (\%) \\
\midrule
$\Rfull$, $k=200$, MatterVial-832 composition & $98.32$ [$99.05$] & $94.16$ [$94.86$] \\
$\Rfull$, $k=50$, NMF-30 composition & $99.67$ & $94.68$ \\
$R$, $k=50$, no explicit composition & $98.16$ & $83.01$ \\
\bottomrule
\end{tabular}
\end{table}

\suppsubsection{Development of the decoder}
\label{sec:supp_inv_development}

With the per-space-group lattice refit used in the initial evaluation,
the reconstruction rate is $45.7\%$, with marked dips at $N=11$ ($0.20$)
and $N=12$ ($0.04$).  Replacing the per-space-group refit with the
primitive cell recovered from the lattice block (Section~\ref{sec:methods_inversion})
and applying a wide coordinate search raises the rate to $57.6\%$
at $k=200$ and $58.3\%$ at $k=50$ (Table~\ref{tab:supp_recon_dev}), with the
composition recovered from the composition block.  The recovered cell
reduces the structures for which a wrong candidate is selected from
$15.5\%$ to $3.7\%$ and those that reach the time limit from $12.1\%$ to
$5.3\%$ ($k=50$).  Of the remaining failures, $14.5\%$ of the structures
are lost in the coordinate search and $9.1\%$ because the search stops at
a wrong candidate ranked ahead of the true one whose geometric residual is
already below the early-stopping threshold; $5.3\%$ reach the time limit
and $3.5\%$ fail in the species assignment.  The true assignment is ranked
outside the $25$ reconstructed candidates for $0.9\%$ of the structures,
and each of the other stages accounts for at most $3.7\%$.
Species-assignment failures are concentrated
at $N=5$, where the true Wyckoff candidate is fitted exactly but the
elements are placed on the wrong orbits for $17$ of the $50$ structures,
the same $17$ for $k=200$ and $k=50$.

Two changes to the search address the species and early-stopping
failures (Methods).  The species assignment was scored with a
re-implementation of the chemical AMD that omits the unit normalisation
of the site embeddings and truncates the last neighbour shell at $k$.
Scored with the chemical AMD of the featuriser itself, the true assignment
reproduces the chemical block exactly and is selected for all $17$
structures at $N=5$, and $32$ of the $33$ species failures are removed.
When the best candidate fits the geometric AMD block only approximately
(residual between $10^{-3}$ and the early-stopping threshold), the search
continues to the next five ranked candidates and replaces the selection
only by a candidate that fits the block to within $10^{-3}$.  The cell
step was also corrected for triclinic and trigonal candidates and for
slightly distorted cells (Methods).  The cell is recovered from the
lattice block with a fit seeded from the successive minima of the
length spectrum, which also uses the cell volume stored in $\Rfull$.  On
the same $950$ structures these changes alter the outcome of $19$
structures without retrieval ($14$ gained, $5$ lost) and of $27$ with it
($23$ gained, $4$ lost).  With these changes
the reconstruction rate at $k=50$ is $64.9\%$
(Table~\ref{tab:recon_by_n}).  The remaining failures are the coordinate
search ($12.4\%$ of the structures), the time limit ($8.1\%$), early
stopping at a wrong candidate ($7.5\%$), selection of a wrong candidate
($3.6\%$), and the enumeration, ranking,
$(N,G)$, and species stages together ($3.5\%$).

\begin{table}[!htbp]
\centering\small
\caption{Reconstruction success by atom count $N$ in the development of
the decoder, with the composition recovered from $\Rfull$.  Initial:
per-space-group lattice refit.  Recovered cell: primitive cell from the
lattice block and wide coordinate search.  The final decoder is in
Table~\ref{tab:recon_by_n}.  Fifty test structures per $N$,
$N=2$--$20$.}
\label{tab:supp_recon_dev}
\setlength{\tabcolsep}{4pt}
\begin{tabular}{lccc}
\toprule
 & Initial & \multicolumn{2}{c}{Recovered cell} \\
$N$ & ($k$=200) & ($k$=200) & ($k$=50) \\
\midrule
2  & 0.86 & 0.92 & 0.96 \\
3  & 0.92 & 0.94 & 0.94 \\
4  & 0.84 & 0.92 & 0.92 \\
5  & 0.60 & 0.58 & 0.58 \\
6  & 0.62 & 0.78 & 0.82 \\
7  & 0.40 & 0.70 & 0.66 \\
8  & 0.58 & 0.72 & 0.80 \\
9  & 0.44 & 0.52 & 0.42 \\
10 & 0.54 & 0.54 & 0.56 \\
11 & 0.20 & 0.36 & 0.58 \\
12 & 0.04 & 0.48 & 0.32 \\
13 & 0.46 & 0.56 & 0.62 \\
14 & 0.24 & 0.32 & 0.32 \\
15 & 0.34 & 0.44 & 0.42 \\
16 & 0.20 & 0.44 & 0.44 \\
17 & 0.48 & 0.48 & 0.48 \\
18 & 0.24 & 0.40 & 0.42 \\
19 & 0.40 & 0.56 & 0.54 \\
20 & 0.28 & 0.28 & 0.28 \\
\midrule
Overall & 0.457 & 0.576 & 0.583 \\
\bottomrule
\end{tabular}
\end{table}

A stage-by-stage analysis on the structures with $N=11$ and $12$ locates the
failures of the first evaluation.  When the correct Wyckoff candidate is
refitted, the per-space-group lattice refit reconstructs $21\%$ and $7\%$ of
these structures.  Using the primitive cell recovered from the lattice
block, together with a wider coordinate search, raises this to $64\%$ and
$63\%$, the level reached when the true cell is supplied ($62\%$ and $51\%$),
so the information needed for reconstruction is present in $\Rfull$ and the
remaining losses come from the search.

\suppsubsection{Initialisation of the coordinate search}
\label{sec:supp_inv_init}

For the structures lost in the coordinate search, the cell is correct and
the true free coordinates reproduce the geometric AMD block exactly; the
search does not find them.  Gradient refinement from the true coordinates
perturbed by Gaussian noise recovers the structure for a standard deviation
of $0.02$ in fractional coordinates and fails at $0.1$, and a tenfold
increase of the random search recovers few of the structures with twelve or
more free coordinates.  Two initialisers supply starting points to the
same refinement in place of part of the random starts, with the number of
refinements unchanged, and the candidate is still selected by its residual
against $\Rfull$.  The retrieval initialiser takes the free Wyckoff
coordinates of the training structures that share the candidate's space
group and Wyckoff assignment and lie nearest in the geometric AMD block.
The coordinate prior is a score-based diffusion model over the free Wyckoff
coordinates conditioned on $\Rfull$ (Methods).  Both use the training split
and the candidate produced by the decoder, and neither returns a structure
that does not reproduce $\Rfull$.  Because both draw on the structure types
present in the training data, the reconstruction rate is reported for the
coordinate search alone and with each initialiser
(Table~\ref{tab:recon_init}).

The two initialisers were first compared on the structures that the
search loses although the true Wyckoff candidate is among those
reconstructed, by refining the true candidate from eight starting points
of each kind (Table~\ref{tab:recon_init}b).  Of the $134$ structures lost
in the coordinate search, retrieved starts recover $88$, against $39$ for
a tenfold random search and $40$ for the coordinate prior ($47$ when the
prior is given no species).  The difference is largest for twelve or more
free coordinates ($34$ of $60$ with retrieval, $3$ with the tenfold
search, $6$--$8$ with the prior).  Combining the prior with retrieval
recovers the same $88$ structures.  The prior uses $\Rfull$.  Among $300$
validation structures with at least six free coordinates, one of $32$
samples falls within $0.05$ of the true coordinates for $25\%$ with the
correct $\Rfull$, $7\%$ with the $\Rfull$ of another structure of the
same space group, and $8\%$ with the mean $\Rfull$.  Its samples
therefore carry information about the target, but fewer of them lie in
the basin of the gradient refinement than the retrieved coordinates.  The
coordinate prior was not run on the full evaluation set.

In the full decoder, retrieval raises the reconstruction rate from
$64.9\%$ to $81.3\%$ (Table~\ref{tab:recon_init}a).  It recovers $159$
structures and loses $4$.  The gains come from the coordinate search
($81$), the time limit ($34$), early stopping at a wrong candidate
($28$), selection ($14$), and other stages ($2$).  They
increase with the number of free coordinates, from $83$ to $143$ of $214$
structures with six to eleven and from $5$ to $54$ of $136$ with twelve or
more.  The remaining failures are the time limit ($4.6\%$), early
stopping ($4.5\%$), the coordinate search ($3.8\%$), selection
($2.2\%$), and the other stages together ($3.6\%$).

\begin{table}[!htbp]
\centering\small
\caption{Initialisation of the coordinate search ($k=50$, recovered
composition and cell).  (a) Full decoder on the $950$-structure evaluation
set, by number of free Wyckoff coordinates of the target.  (b) Refinement
of the true Wyckoff candidate from eight starting points per initialiser
(random sampling with the decoder's budget and with ten times that
budget), on the structures lost in the coordinate search ($134$, of which
$60$ have twelve or more free coordinates) and on those lost by early
stopping at a wrong candidate ($85$), in the configuration before the
extended stopping rule.  Coordinate prior, with species input and without
it in brackets.  Successfully reconstructed control structures refined
in the same way ($30$, of which $23$ for the prior) are recovered in
every column.}
\label{tab:recon_init}
\setlength{\tabcolsep}{4pt}
\begin{tabular}{lccccc}
\toprule
\multicolumn{6}{l}{(a) Full decoder, success by free coordinates} \\
\midrule
 & $0$ & $1$--$5$ & $6$--$11$ & $\geq 12$ & All \\
Structures & $115$ & $485$ & $214$ & $136$ & $950$ \\
Search only & $114$ & $415$ & $83$ & $5$ & $617$ \\
+ retrieval & $115$ & $460$ & $143$ & $54$ & $772$ \\
\midrule
\multicolumn{6}{l}{(b) True candidate, structures recovered} \\
\midrule
 & \multicolumn{2}{c}{Coord.\ search} & \multicolumn{2}{c}{$\geq 12$ free} & Early stop \\
Random, decoder budget & \multicolumn{2}{c}{$7$} & \multicolumn{2}{c}{$0$} & $20$ \\
Random, $\times 10$ & \multicolumn{2}{c}{$39$} & \multicolumn{2}{c}{$3$} & $28$ \\
Retrieval & \multicolumn{2}{c}{$88$} & \multicolumn{2}{c}{$34$} & $62$ \\
Coordinate prior & \multicolumn{2}{c}{$40$ ($47$)} & \multicolumn{2}{c}{$6$ ($8$)} & $29$ ($34$) \\
Retrieval + prior & \multicolumn{2}{c}{$88$} & \multicolumn{2}{c}{$34$} & $63$ \\
\bottomrule
\end{tabular}
\end{table}

\paragraph{Initialisers, implementation.}
Each initialiser takes at most eight of its starts, chosen by their unrefined
residual, and the two together take at most half of the refinements.  The
retrieved starts are refined first, then those of the coordinate prior, then
the random ones.  For both, the free Wyckoff coordinates of the training
structures are expressed in the ITA standard setting of the Wyckoff tables
(spglib refined cell; each orbit is checked by rebuilding it from the
tabulated coordinate triplets, which succeeds for all but $66$ of the
$539{,}971$ training structures).  The coordinate prior is a denoising
score-matching model on the torus of free Wyckoff coordinates, with
wrapped-normal noise between $0.005$ and $0.5$ as in
DiffCSP~\citep{jiaoCrystalStructurePrediction2023}, and restricted to the
free coordinates of a Wyckoff template as in
DiffCSP++~\citep{jiaoSpaceGroupConstrained2024}.  A transformer without
positional encoding acts on one token per orbit (Wyckoff letter,
multiplicity, species, and the noisy coordinates).  It is conditioned on
the standardised $\Rfull$, the cell shape, and the space group.  The target
coordinates are not unique, because each orbit can be represented by any
site that matches the tabulated representative and the cell admits
equivalent origins.  Training therefore samples one representative per
orbit and one origin shift from $\{0,\tfrac14,\tfrac12,\tfrac34\}^3$ that
reproduces every orbit.  Species are dropped with probability $0.3$.
The network (width $256$, six layers, $5.1$ million parameters) was
trained on the free coordinates of the Alex-MP-20 training split for $60$
epochs (batch $512$, AdamW, learning rate $3\times10^{-4}$ with a one-cycle
schedule, weight decay $10^{-4}$, gradient clipping at $1$), and the
checkpoint with the lowest validation loss was kept.  For each candidate,
$64$ samples are drawn with a predictor--corrector sampler of $500$ steps,
and the eight with the lowest unrefined residual enter the refinement.

\suppsubsection{Controls, repeatability, and near misses}
\label{sec:supp_inv_controls}

\paragraph{Controls.}
Returning the nearest training structure in $\Rfull$ reproduces the atom
count of the test structure in $98\%$ of cases, the space group in $95\%$,
and the Wyckoff assignment in $85\%$, but the composition in only $1\%$ and
the crystal structure in $0.7\%$, so the decoder does not reduce to a
database lookup.  The retrieval initialiser differs from this lookup in
what it transfers.  It takes only free Wyckoff coordinates, for the space
group, Wyckoff assignment, and species predicted by the decoder, and these
coordinates are refined against the target $\Rfull$ in the target cell.
The rate with retrieval is $81.3\%$ and without it $64.9\%$
(Table~\ref{tab:recon_init}).  StructureMatcher finds a duplicate in the training split
for $2.8\%$ of the test structures ($3.6\%$ of the stratified evaluation
set).  Excluding them gives $81.3\%$ with retrieval and $64.5\%$ without
it, so the gain from retrieval does not come from duplicated
structures.

\paragraph{Repeatability.}
Repeating the reconstruction stage of the final decoder with retrieval on
$100$ structures of the evaluation set ($5$ or $6$ per $N$) gives the same
outcome for all $100$, and the same selected candidate and residuals for all
those that do not reach the time limit or lack a recovered lattice.

\paragraph{Near misses.}
Comparing the best reconstruction with the target at five progressively
looser matcher tolerances, up to a length tolerance of $0.5$, a site
tolerance of $1.0$, and an angle tolerance of $20^\circ$ (Methods), raises
the rate on the evaluation set from $81.3\%$ to $87.7\%$ with retrieval
and from $64.9\%$ to $80.1\%$ without it, and on the structure types
absent from or rare in training from $32.1\%$ to $54.8\%$ with retrieval.
Of the $178$ failures with retrieval, $28$ match the target when species
are ignored.  After relaxation of the reconstruction and of the target
with MACE-MP-0b3, $12$ of the $108$ failures with an ordered
reconstruction match the relaxed target ($21$ of $219$ without
retrieval), and the median energy difference between the two relaxed
structures is $0.040$\,eV per atom ($0.073$\,eV without retrieval).  Of
the $50$ successes relaxed as controls, $49$ still match after relaxation
with retrieval and all $50$ without it.  Most failed reconstructions therefore remain distinct
structures after relaxation.

\paragraph{Near-miss protocol.}

For the near-miss analysis the best reconstruction is also compared with
the target at the tolerances $(\mathrm{ltol},\mathrm{stol},\theta)=
(0.25,0.4,7^\circ)$, $(0.3,0.5,10^\circ)$, $(0.35,0.6,10^\circ)$,
$(0.4,0.8,15^\circ)$, and $(0.5,1.0,20^\circ)$, the defaults being
$(0.2,0.3,5^\circ)$, and with species ignored.  Every failure with an
ordered reconstruction, $50$ successes per configuration, and the
corresponding targets are relaxed with MACE-MP-0b3 (medium) using FIRE
with cell relaxation to a maximum force of $0.05$\,eV/\AA{} or $500$
steps, and the relaxed structures are compared at the default
tolerances.  The tolerances and the protocol were fixed before the
results were examined.

\suppsubsection{Structure types absent from training and generated crystals}
\label{sec:supp_failure}
\paragraph{Structure types absent from training.}
The structure type of a test structure, its space group and Wyckoff
histogram, occurs in no training structure for $266$ of the $67{,}506$
test structures and in one to ten training structures for $1{,}218$.  The
$252$ unseen-type structures with a recovered lattice and a random sample
of $252$ of the $1{,}142$ rare-type structures with a recovered lattice
were decoded with the final decoder.  The unseen types are reconstructed
in $17.5\%$ of cases without retrieval and $18.7\%$ with it, and the rare
types in $42.1\%$ and $45.6\%$ (Table~\ref{tab:supp_heldout}), against
$59\%$ and $77\%$ for evaluation structures with the same atom counts.
The losses arise mainly in the learned stages.  For the unseen types the
atom-count and space-group, enumeration, and ranking stages account for
$157$ of the $205$ failures, and the true $(N,G)$ pair lies within the
first $25$ ranked pairs for $60\%$ and within the first $400$ for
$87\%$.  When the true space group and Wyckoff assignment are given,
the coordinate search reconstructs $53\%$ of the unseen types ($57\%$
with ten times the search budget), and refinement started from the true
free coordinates in the decoder's cell, an upper bound for the coordinate
stage, reaches $74\%$.  $\Rfull$ therefore
retains most of the information needed to reconstruct these structures
even when their type is absent from training.  The loss occurs mainly
before the coordinate stage, in the learned prediction of the space
group and Wyckoff assignment.  Because types absent from training make
up only $0.4\%$ of the random test split, this failure mode contributes
little to the rates of the random test split.

\begin{table}[!htbp]
\centering\small
\caption{Reconstruction success of the final decoder ($\Rfull$, $k=50$,
composition recovered from $\Rfull$) on fifty test structures per $N$.
Search: coordinate search alone.  + retrieval: the same with retrieved
starting coordinates.  Structure types absent from or rare in training
and generated crystals are reported in
Table~\ref{tab:supp_heldout}.}
\label{tab:recon_by_n}
\setlength{\tabcolsep}{5pt}
\begin{tabular}{lcc}
\toprule
 & Search & + retrieval \\
\midrule
$N=2$  & 0.98 & 0.98 \\
3  & 1.00 & 1.00 \\
4  & 0.98 & 0.98 \\
5  & 0.98 & 0.98 \\
6  & 0.88 & 0.92 \\
7  & 0.92 & 0.94 \\
8  & 0.82 & 0.86 \\
9  & 0.70 & 0.84 \\
10 & 0.60 & 0.78 \\
11 & 0.60 & 0.86 \\
12 & 0.30 & 0.54 \\
13 & 0.62 & 0.84 \\
14 & 0.38 & 0.76 \\
15 & 0.52 & 0.78 \\
16 & 0.38 & 0.58 \\
17 & 0.48 & 0.58 \\
18 & 0.42 & 0.90 \\
19 & 0.48 & 0.76 \\
20 & 0.30 & 0.56 \\
\midrule
Overall ($950$) & 0.649 & 0.813 \\
\bottomrule
\end{tabular}
\end{table}

\begin{table}[!htbp]
\centering\small
\caption{Reconstruction success of the final decoder ($\Rfull$, $k=50$,
composition recovered from $\Rfull$) on structures whose structure type
(space group and Wyckoff histogram) is absent from the training split
(unseen) or occurs in one to ten training structures (rare), and on
crystals generated by MatterGen, DiffCSP, and Chemeleon-DNG that match no
training structure (generated, $N=2$--$20$).  The evaluation set of
Table~\ref{tab:recon_by_n} is given for reference.  Search: coordinate
search alone.  + retrieval: the same with retrieved starting coordinates.
Given $G$, Wyckoff: the coordinate search with the true space group and
Wyckoff assignment, at the decoder budget and, in brackets, at ten times
that budget.  Solver: the full decoder without retrieval with the stage-2
coordinate solver (Section~\ref{sec:supp_solver}); not run on the
generated set.}
\label{tab:supp_heldout}
\setlength{\tabcolsep}{5pt}
\begin{tabular}{lcccc}
\toprule
 & Search & + retrieval & Given $G$, Wyckoff & Solver \\
\midrule
Evaluation set ($950$) & 0.649 & 0.813 & & 0.747 \\
Unseen types ($252$) & 0.175 & 0.187 & 0.528 (0.571) & 0.194 \\
Rare types ($252$) & 0.421 & 0.456 & 0.579 (0.647) & 0.444 \\
Generated ($450$) & 0.287 & 0.291 & 0.349 (0.380) & \\
\bottomrule
\end{tabular}
\end{table}

\paragraph{Crystals from generative models.}
The decoder was also applied to $450$ crystals produced by MatterGen,
DiffCSP, and Chemeleon-DNG ($150$ each, $N$ from $2$ to $20$), all ordered and
matched by StructureMatcher to no structure of the MP-20 or Alex-MP-20
training splits.  It reconstructs $28.7\%$ of them without retrieval and
$29.1\%$ with it, $102$ of the $124$ with $N\leq6$, $25$ of the $144$ with
$7\leq N\leq12$, and $4$ of the $182$ with $N\geq13$.  None of the $122$
crystals with space group $P1$ or $P\bar1$ is reconstructed with retrieval
(one without), and a cell is recovered for all of them.  When the atom count,
space group, and Wyckoff assignment of the generated crystal are given,
the coordinate search reconstructs $157$ of the $450$ ($171$ with ten
times the search budget).  The cell recovered from the lattice block
agrees with the generated cell for $441$ of the $450$ crystals, so the
reconstruction is limited mainly by the
coordinate search for large and triclinic cells.

\suppsubsection{Stage-2 coordinate solver}
\label{sec:supp_solver}
A coordinate solver that relaxes symmetric starts with a MACE-MP
potential before the final polish reconstructs more structures than the
coordinate search at every level of the pipeline
(Table~\ref{tab:supp_heldout}), most strongly where the coordinate stage
is the bottleneck ($62.7\%$ against $52.8\%$ on the unseen types with the
true space group and Wyckoff assignment given).  The MACE-MP potential is
trained on Materials Project relaxations that may include structures of
the test splits, so the decoder results of the main text are given
without the solver.  On the unseen types the learned stages remain the bottleneck
and the solver does not help significantly ($19.4\%$ against $17.5\%$).

\paragraph{Protocol.}
\label{sec:methods_solver}
For each candidate the solver builds $32$ symmetric starts of the free
Wyckoff coordinates in the decoder's cell, relaxes each with MACE-MP
(small, float64, FIRE, maximum force $0.05$\,eV/\AA{}, at most $60$ steps,
cell fixed) on a GPU, polishes it against the geometric $R$, and returns
the start with the lowest residual, with the MACE energy breaking ties
within $10^{-3}$.  Both StructureMatcher tolerance sets, the default and
($0.05$, $0.1$, $2^\circ$), are reported, and comparisons on the same
structures use paired McNemar tests.

The oracle comparison fixes the true space group and Wyckoff assignment
and varies only the cell and species given to the coordinate stage.  Rows
for which no decoder input could be built are counted as failures in
every arm, one of the $252$ unseen-type rows and two of the $304$
development cells.  The default matcher is the StructureMatcher
configuration of the decoder evaluation.  The strict matcher uses
$(0.05,0.1,2^\circ)$.  McNemar tests are exact two-sided tests on the
paired success flags of the same rows.

\paragraph{Unseen-type structures.}
Table~\ref{tab:supp_solver_oracle} compares the solver with the
coordinate search on the $252$ structures whose structure type is absent
from training.  In the decoder setting, with the recovered cell and the
transported species, the solver reconstructs $158$ structures against
$133$ for the coordinate search, with $32$ gained and $7$ lost
($p=7.0\times10^{-5}$).  At the strict tolerances the rates are $57.5\%$
and $46.4\%$, with $33$ gained and $5$ lost ($p=4.3\times10^{-6}$).  The
gain is concentrated in structures with more than four free coordinates,
$72$ of $145$ against $45$ of $145$ ($p=1.4\times10^{-6}$).  For at most
four free coordinates the coordinate search reconstructs $88$ of $107$
and the solver $86$ ($p=0.69$).  The gain is larger on rows with a
Materials Project identifier ($84$ of $129$ against $65$,
$p=6.6\times10^{-5}$) than on Alexandria rows ($74$ of $123$ against
$68$, $p=0.21$).  These rows may occur in the training data of the
MACE-MP potential, which is why the decoder results are reported without
the solver.

\begin{table}[!htbp]
\centering\small
\caption{Oracle comparison of the stage-2 solver and the coordinate
search on the $252$ unseen-type structures.  Rates are percentages, with
successful rows in parentheses.  Every arm uses the true space group and
Wyckoff assignment.  The McNemar test compares solver and search on the
same rows, with the strict-test value in parentheses.}
\label{tab:supp_solver_oracle}
\setlength{\tabcolsep}{3.5pt}
\resizebox{\linewidth}{!}{%
\begin{tabular}{llccccc}
\toprule
Cell & Species & \multicolumn{2}{c}{Default tolerances} & \multicolumn{2}{c}{Strict tolerances} & McNemar $p$ \\
 & & Solver & Search & Solver & Search & default (strict) \\
\midrule
Recovered & Transported & $62.7$ ($158/252$) & $52.8$ ($133/252$) & $57.5$ ($145/252$) & $46.4$ ($117/252$) & $7.0\times10^{-5}$ ($4.3\times10^{-6}$) \\
Recovered & True & $71.8$ ($181/252$) & $54.0$ ($136/252$) & $67.1$ ($169/252$) & $47.6$ ($120/252$) & $7.1\times10^{-11}$ ($5.9\times10^{-12}$) \\
True & True & $86.1$ ($217/252$) & $64.7$ ($163/252$) & $83.7$ ($211/252$) & $61.1$ ($154/252$) & $2.6\times10^{-13}$ ($3.9\times10^{-14}$) \\
\bottomrule
\end{tabular}}
\end{table}

The coordinate search itself benefits little from a larger budget in
this setting.  Its selected minima reconstruct $52.8\%$ of the rows at
the decoder budget and $57.1\%$ at ten times that budget.  The best
minimum found at the decoder budget reconstructs $56.7\%$, and refinement
started at the true free coordinates reconstructs $74.2\%$.  The solver
therefore closes part, but not all, of the gap between the search and the
information present in $\Rfull$.

\paragraph{Selection and polish ablations.}
On the unseen-type rows in the decoder setting, the Wyckoff-space polish
against $\Rfull$ reconstructs $61.9\%$, against $43.7\%$ for the
all-coordinate polish against the reference target of the independent
solver ($p=1.3\times10^{-8}$).  The solver's advantage concentrates in
cells with few free coordinates; at fifteen or more free coordinates its
strict reconstruction rate falls to $29.7\%$.  Selection by the lowest $\Rfull$ residual
alone reconstructs $60.3\%$, not significantly below the energy-assisted
selection ($p=0.125$), whereas selection by the MACE energy alone after
a contact screen reconstructs $34.5\%$ ($p=9.4\times10^{-16}$).  Changing
the near-tie window from $10^{-4}$ to $10^{-3}$ and $10^{-2}$ changes the
rate from $61.5\%$ to $61.9\%$ and $61.1\%$.  Replacing the small MACE-MP
potential by MACE-MP-0b3 medium gives $63.5\%$, with no significant
paired difference ($p=0.424$).

\paragraph{End-to-end decoder.}
Through the full decoder without retrieval, the solver reconstructs
$710$ of the $950$ evaluation structures ($74.7\%$), against $617$
($64.9\%$) for the coordinate search, with $105$ gained and $12$ lost
($p=1.0\times10^{-19}$).  On the $830$ rows that reach the time limit in
neither run, $81$ are gained and $4$ lost ($p=1.1\times10^{-19}$).  The
largest failure-category changes are coordinate-search failures from
$118$ to $66$ and selection failures from $34$ to $13$, while early
stops change from $71$ to $54$ and timeouts from $77$ to $84$.  Rows
with a Materials Project identifier contribute $6$ gained and none lost;
Alexandria rows contribute $99$ gained and $12$ lost.  On the held-out
structure types, the solver reconstructs $49$ of $252$ unseen-type rows
against $44$ ($11$ gained, $6$ lost, $p=0.332$) and $112$ of $252$
rare-type rows against $106$ ($18$ gained, $12$ lost, $p=0.362$).
Timeouts on the unseen-type rows increase from $32$ to $69$ because the
solver evaluates more starts per candidate.

The oracle run on the unseen-type rows uses a mean of $92.7$ GPU-s per
row for the MACE relaxations and $146.6$ CPU-s per row for the
Wyckoff-space polish, against $94.4$ CPU-s per row for the coordinate
search.  In the end-to-end evaluation the solver fits a mean of $1.36$
candidates per row, against $1.66$ for the coordinate search, and the
mean wall times are $209$ and $248$ s per row.  These wall times are not
a like-for-like cost comparison because the solver run also uses a GPU.

\suppsubsection{Decoding noisy and interpolated vectors}
\label{sec:supp_latent}

A generative model that samples in $\Rfull$ produces vectors that are not
exactly the representation of any crystal.  Two tests measure what the
decoder (search + retrieval) returns for such vectors (Methods).  In the
first, Gaussian noise with a standard deviation of $\sigma$ times the
per-dimension spread of the test set is added to the $\Rfull$ vectors of
$220$ test structures ($20$ for each $N$ from $2$ to $12$), and the decoded
structure is compared with the original crystal
(Table~\ref{tab:latent_noise}).  The cell is recovered from the noisy
lattice block.  With the cell recovered again and no noise, $188$
structures are reconstructed, against $190$ in the evaluation above.  The
rate falls to $75.5\%$, $69.5\%$, and $50.5\%$ at $\sigma=0.01$, $0.03$,
and $0.1$.  The additional failures are spread over the stages.  A cell
is recovered at every noise level, and at
$\sigma=0.1$ the coordinate search accounts for $42$ of the $109$
failures.  Structures with up to six atoms are more robust ($69$ of
$100$ reconstructed at $\sigma=0.1$) than larger ones ($42$ of $120$).
Without the retrieval initialiser $162$, $148$, $141$, and $108$
structures are reconstructed at the four noise levels ($168$ of the same
clean structures without noise).

\begin{table}[!htbp]
\centering\small
\caption{Decoding of noisy $\Rfull$ vectors ($220$ test structures, $20$
per $N$, $N=2$--$12$; search + retrieval).  Noise standard deviation
$\sigma$ in units of the per-dimension standard deviation of $\Rfull$ over
the test split.  Success is a StructureMatcher match with the original
crystal.  The search-only row uses the decoder without the retrieval
initialiser.  At $\sigma=0$ only the cell is recovered again from the lattice
block.}
\label{tab:latent_noise}
\begin{tabular}{lcccc}
\toprule
$\sigma$ & $0$ & $0.01$ & $0.03$ & $0.1$ \\
\midrule
Reconstructed & $188$ ($85.5\%$) & $166$ ($75.5\%$) & $153$ ($69.5\%$) & $111$ ($50.5\%$) \\
Reconstructed, search only & $162$ ($73.6\%$) & $148$ ($67.3\%$) & $141$ ($64.1\%$) & $108$ ($49.1\%$) \\
\quad $N\leq 6$ (of $100$) & $96$ & $91$ & $88$ & $69$ \\
\quad $N\geq 7$ (of $120$) & $92$ & $75$ & $65$ & $42$ \\
$(N,G)$ predicted correctly & $197$ & $190$ & $183$ & $174$ \\
\bottomrule
\end{tabular}
\end{table}

The second test decodes points on the straight line
$x(t)=(1-t)\,x_A+t\,x_B$ between the $\Rfull$ vectors of two test
structures, at $t=0.25$, $0.5$, and $0.75$, with the endpoints as
controls.  For $30$ pairs of isostructural compounds (same space group,
Wyckoff histogram, and $N$) that differ by the substitution of one element
by another of the same group of the periodic table, a structure is
decoded at $27$, $27$, and $28$ of the $30$ interior points.  The
composition recovered from the composition block is the integer
composition nearest to the interpolated one at all $90$ interior points.
The candidate with the lowest geometric residual has the framework of the
parent structure (StructureMatcher with species ignored) at $21$ of the
decoded points for each $t$, against $27$ and $23$ at the two endpoints,
and satisfies the minimum-distance criterion at all but one.  Without the
retrieval initialiser the framework is kept at $19$, $19$, and $20$
decoded points, and the composition and decoding counts are unchanged.  On these
points the volume per atom deviates from the linear interpolation of the
endpoint volumes by a median of less than $0.1\%$.  For cells of the same shape the
lattice AMD scales linearly with the cell length, so this agreement with
Vegard's law reflects the lattice block.  The number of substituted atoms
per orbit at interior points is in general not an integer, and $43$ of the
$82$ interior decodes carry mixed site occupancies, which the species
assignment spreads over several orbits.  For $20$ pairs of polymorphs
(same composition and $N$, different space groups) the interpolated
lattice block is far from that of any cell (median best-fit residual
$0.42$ at $t=0.5$, against $0.02$ for the substitution pairs), and a
structure is decoded at only $11$ of the $60$ interior points.  All
$11$ are ordered and satisfy the minimum-distance criterion, and eight
differ from both endpoints.  After relaxation with MACE-MP-0b3 they lie
$0$--$0.32$\,eV per atom (median $0.08$\,eV) above the lower-energy
endpoint (without retrieval $11$ decoded, seven distinct, $0$--$0.19$\,eV).  The $\Rfull$ vectors of the images on a geometric path between
the two polymorphs are far from the straight line (median standardised
distance $12.0$ at $t=0.5$), and the decoder reconstructs $16$ of the
$40$ such images that differ from both endpoints
(Section~\ref{sec:supp_midpoint}).  Linear
paths in $\Rfull$ therefore stay decodable between compounds of the same
structure type and leave the decodable set between different structure
types.

\paragraph{Protocols.}

The latent-space tests use the decoder with and without retrieval and the
settings above.  They are restricted to $N\leq12$, for which the decoder
reconstructs $88\%$ of the evaluation structures with retrieval ($80\%$
without), against $72\%$ ($45\%$) for $N$ from $13$ to $20$, so that a
failure reflects the sampled vector more than the decoder.  For the noise test, the first $20$ structures of each $N$ from $2$
to $12$ of the evaluation set receive $x'=x+\sigma s\varepsilon$, with $s$
the per-dimension standard deviation of $\Rfull$ over the test split,
$\varepsilon\sim\mathcal{N}(0,I)$ (one draw per structure and level, seed
$1$), and $\sigma\in\{0,0.01,0.03,0.1\}$.  The primitive cell is
recovered from the noisy lattice block by the same procedure as for the
clean vectors, but the best-fitting cell is kept without the exactness
check, since a noisy lattice block is in general not realisable.
Success is a StructureMatcher match with the clean crystal.  For the
interpolation test, pairs were drawn from the test split among structures
with $N\leq12$ and a recovered lattice (seed $0$).  Substitution pairs
share space group, Wyckoff histogram, and $N$, and their compositions
differ only by one element replaced by an element of the same group of
the periodic table with the same count ($30$ pairs, at most three per
space group; $12$ are exchanges between lanthanides).  Polymorph pairs
share composition and $N$ and differ in space group ($20$ pairs, one per
composition).  Interpolation is linear in $\Rfull$, which is equivalent
to linear interpolation of the standardised vectors.  For each point the
structure selected by the decoder and the fitted candidate with the
lowest geometric residual are both stored, and the analysis uses the
latter for the substitution pairs, since the selection by chemical
residual cannot represent a non-integer number of substituted atoms per
orbit (the selected structure gives $19$, $20$, and $21$ framework
matches).  A structure is valid when every pair of atoms within
$3.5$\,\AA{} is at least half the sum of their covalent radii
(occupancy-weighted for mixed sites).  Framework matches use
StructureMatcher with species ignored and volumes scaled.  Ordered
decoded structures and the endpoints are relaxed with MACE-MP-0b3
(medium) using FIRE with cell relaxation to a maximum force of
$0.05$\,eV/\AA{} or $300$ steps.

\paragraph{Baseline samplers (main-text moved material).}
Two samplers built from the training vectors alone serve as baselines
(Methods), $60$ vectors for each $N$ from $2$ to $12$.  The Gaussian
sampler draws from a Gaussian in the ten leading principal directions of
the training vectors of one $(N,G)$ group, and the interpolation sampler draws a
point on the segment between a training vector and one of its five
nearest neighbours in the same group.  The lattice block of the Gaussian
samples is far from that of any cell (median best-fit residual $0.93$), although a cell is
recovered for every vector and a structure is decoded for $607$ of the $660$.  The interpolation samples lie nearer to the training vectors
(median distance to the nearest training vector of the same $N$ $0.51$
times that of unseen test crystals, against $2.86$ for the Gaussian
samples), and $641$ of the $660$ are decoded, $292$ of them to training
structures.  With the coordinate search and novelty with respect to the
Alex-MP-20 training split, $8.9\%$ [$6.8$, $11.2$] of the interpolation
samples and $3.8\%$ [$2.4$, $5.3$] of the Gaussian samples decode to
new, unique, valid, ordered structures within $0.1$\,eV per atom of the
hull, against $23.0\%$ for the flow model.

\paragraph{Second interatomic potential and LeMat-Bulk.}
\label{sec:supp_uma}
With retrieved starting coordinates and UMA as the interatomic
potential~\citep{woodUMAFamilyUniversal2025}
and a hull computed from UMA energies, $254$ of the $520$ ordered
structures lie within $0.1$\,eV per atom of the hull ($19.2\%$ of the
vectors), and the hull distances of the two potentials have a Spearman
correlation of $0.84$.  Compared with
LeMat-Bulk~\citep{sironLeMatBulkAggregatingDeduplicating2025},
which merges the Materials Project, Alexandria, and
OQMD~\citep{saalMaterialsDesignDiscovery2013},
$253$ of the $308$ structures decoded with retrieved starting coordinates
that are new with respect to the Alex-MP-20 training split and lie within
$0.1$\,eV per atom of the Materials Project hull ($82\%$) match no LeMat entry.

\suppsubsection{Decoding geometric paths between interpolation endpoints}
\label{sec:supp_midpoint}

The straight line between the $\Rfull$ vectors ($k=k_{\mathrm{lat}}=50$, NMF-30
composition block) of two polymorphs leaves
the set of vectors from which a cell can be recovered (main text).  This
section compares the straight line with the representation of an explicit
geometric path between the two endpoint structures and decodes the
representation of that path with the final decoder (search + retrieval).
The $50$ pairs are those of the interpolation test ($30$ substitution and
$20$ polymorph pairs), at $t=0.25$, $0.5$, and $0.75$.

\paragraph{Paths.}
Both endpoints are reduced to Niggli cells.  A lattice correspondence is
chosen among the integer matrices with determinant $+1$ and entries
between $-2$ and $2$ that act on the basis of $B$, by the smallest
Frobenius norm of $U-I$, where $U$ is the stretch tensor of the
deformation that maps the cell of $A$ onto that of $B$.  Atoms are assigned
per species with the Hungarian algorithm under the minimum-image
convention, and the origin shift is chosen among the translations that
put one atom of the rarest species of $A$ onto an atom of the same species
of $B$.  For substitution pairs the substituted element of $B$ is
identified with that of $A$ for the assignment.  The metric tensor is
interpolated along the affine-invariant geodesic
$G(s)=G_A^{1/2}\bigl(G_A^{-1/2}G_BG_A^{-1/2}\bigr)^{s}G_A^{1/2}$ and the
fractional coordinates linearly.  On the Bain path from fcc to bcc iron the
selected correspondence reproduces the analytic principal stretches to
machine precision.  The polymorph pairs have a median stretch
$\lVert U-I\rVert_F$ of $0.56$ and a median root-mean-square atomic
displacement of $1.24$\,\AA, and the substitution pairs $0.066$ and
$0.054$\,\AA.  $51$ of the $60$ interior polymorph images have space group
$P1$ or $P\bar1$ (spglib, symprec $0.1$), against $6$ of the $90$
substitution images, since the image retains only the symmetry common to
both endpoints under the correspondence.

\paragraph{Distance to the straight line.}
At $t=0.5$ the median standardised $L^2$ distance between the $\Rfull$
vector of the path image and the straight-line point is $12.0$ for the
polymorph pairs ($10.3$ in the geometric and lattice blocks) and $2.3$ for
the substitution pairs ($0.23$).  The image on the path nearest to the
straight-line point at $t=0.25$ is endpoint $A$ in $19$ of the $20$
polymorph pairs, the image nearest to the point at $t=0.75$ is endpoint $B$
in $18$, and at $t=0.5$ the nearest image is an endpoint in $10$ (median
distance $6.4$).  Along these paths the realisable structures nearest to
the straight-line midpoint are therefore mostly the endpoints.

\paragraph{Decoding the path images.}
Substitution images carry mixed sites, so an ordered image is decoded
instead, in which $\mathrm{round}(tn)$ of the $n$ substituted sites carry the
element of $B$, choosing the subset with the highest space group.  Images
that the decoder's StructureMatcher already matches to an endpoint ($20$ of
the $60$ polymorph and $30$ of the $90$ substitution images) are excluded
from the match counts.  All $150$ vectors are decoded.  For $16$ of the
remaining $40$ polymorph images the decoded structure matches the image
($19$ with $\mathrm{ltol}=0.3$, $\mathrm{stol}=0.5$, and $10^\circ$), and
none matches an endpoint.  The geometric AMD block is reproduced to within
$10^{-3}$ for $18$ of the $60$ polymorph images, $38$ of the $60$ decoded
structures are $P1$ or $P\bar1$, and $59$ satisfy the minimum-distance
criterion.  For the substitution images the geometric block is reproduced
for $62$ of $90$, and the ordered image is recovered for $16$ of the $60$
interior images.  The unrelaxed polymorph images lie $0.32$, $0.65$, and
$0.34$\,eV per atom above the line between the relaxed endpoint energies
at $t=0.25$, $0.5$, and $0.75$, and relax onto it with MACE-MP-0b3.  The
$48$ ordered polymorph decodes relax to a median of $0.006$\,eV per atom
above the line, and $23$ of them to at most $0.005$\,eV per atom above it.
The decoder thus reconstructs part of the low-symmetry intermediates of a
geometric path when their representation is given, and for polymorph pairs
the straight line in $\Rfull$ is far from that representation.

\suppsubsection{Chemistry recovery for disordered structures}
\label{sec:perovskite_decode}
A chemistry-recovery stage for disordered structures was tested on the
(Sr$_{1-x}$Pb$_x$)TiO$_3$ solid-solution series, with the geometry
recovered first.  Symmetry orbits are inferred from the recovered
geometry, the averaged site embedding of each orbit is sparsely
decomposed to identify a small candidate element set, and the occupancy
ratios on this set are refined by minimising
$\|\AMD_{\mathrm{chem}}(\mathrm{occ})-
\AMD_{\mathrm{chem}}^{\mathrm{target}}\|^2$.  With position noise
$\sigma_{\mathrm{pos}}=0.05$, lattice noise $\sigma_{\mathrm{lat}}=0.02$,
and embedding noise $\sigma_{\mathrm{chem}}=0.1$, the method recovers
Sr/Pb fractions $0.7466/0.2534$ for the true $0.75/0.25$ composition
(chemical fingerprint residual $0.0006$) and the $0.50/0.50$ case exactly
to reported precision.  At $x=0.75$ the minor component is identified as
Ba in place of Sr and the residual increases to $0.0399$.  Site
embeddings are therefore needed to identify the elements, while the
spatial chemical fingerprint refines the occupancies once an element set
is fixed.  Multiplicity averaging is required to avoid an arbitrary
selection within degenerate neighbour shells.

\suppsubsection{Comparison with published generators: full funnel}
\label{sec:supp_generators}

\begin{table}[H]
\centering\small
\caption{Generation in $\Rfull$ against published generators ($2\leq N\leq12$
after primitive reduction; xtalmet sample sets; relaxation with
MACE-MP-0b3 and energy above the Materials Project hull as in
Section~\ref{sec:evaluation}).  Rate is the fraction of samples (for the
flow model, of sampled vectors) that give a new, unique, valid, ordered
crystal within $0.1$\,eV per atom of the hull, where new means matched to
no structure of the Alex-MP-20 or MP-20 training splits; $95\%$ bootstrap
intervals in brackets.  N-balanced weights $N=2$--$12$ equally.  New vs
own training is the fraction of samples matched to no structure of the
model's own training split.  The flow model is sampled at temperature
$0.4$ with $120$ vectors per $N$, and its rate includes decoder losses.
Full funnel, Alex-MP-20-only and own-training rates in Supplementary
Section~\ref{sec:supp_generators}.}
\label{tab:supp_generators_full}
\setlength{\tabcolsep}{3.5pt}
\resizebox{\linewidth}{!}{%
\begin{tabular}{lllcccc}
\toprule
Generator & Training & Samples & Valid, ordered & New vs own & Rate & N-balanced \\
 & data & & (\%) & training (\%) & (\%) & rate (\%) \\
\midrule
Flow in $\Rfull$, search & Alex-MP-20 & $1{,}320$ & $54.5$ & $83.1$ & $22.5$ [$20.2$, $24.8$] & $22.5$ \\
Flow in $\Rfull$, retrieval & Alex-MP-20 & $1{,}320$ & $54.8$ & $82.6$ & $22.9$ [$20.7$, $25.2$] & $22.9$ \\
\midrule
MatterGen & MP-20 & $4{,}029$ & $100.0$ & $90.2$ & $36.7$ [$35.2$, $38.2$] & $36.3$ \\
DiffCSP & MP-20 & $3{,}326$ & $100.0$ & $86.7$ & $32.7$ [$31.1$, $34.3$] & $33.2$ \\
DiffCSP++ & MP-20 & $3{,}394$ & $100.0$ & $85.5$ & $21.6$ [$20.2$, $23.0$] & $20.9$ \\
CDVAE & MP-20 & $3{,}685$ & $99.9$ & $98.9$ & $35.3$ [$33.8$, $36.8$] & $34.4$ \\
ADiT & MP-20 & $3{,}361$ & $99.1$ & $34.6$ & $16.8$ [$15.5$, $18.0$] & $15.8$ \\
Chemeleon-DNG & MP-20 & $3{,}435$ & $99.9$ & $81.8$ & $32.0$ [$30.4$, $33.5$] & $32.2$ \\
\bottomrule
\end{tabular}}
\end{table}

\begin{figure}[!htbp]
  \centering
  \includegraphics[width=\linewidth]{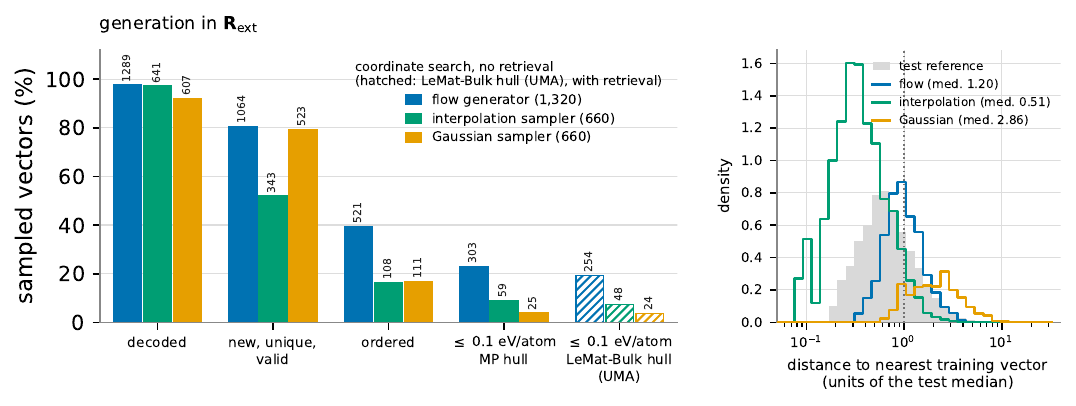}
  \caption{Generation in $\Rfull$.  Left, outcomes per
  sampled vector for the flow model ($1{,}320$ vectors) and the interpolation
  and Gaussian samplers ($660$ each), coordinate search alone; hatched
  bars give the LeMat-Bulk hull with UMA energies in the retrieval
  configuration.  Right,
  distribution of the distance to the nearest training vector of the
  same atom count, in units of the test-split median at that atom
  count, for the three samplers and the test-split reference vectors
  (grey).  The decoder stages and the reconstruction success against
  the atom count are shown in Fig.~\ref{fig:inversion} of the main
  text.}
  \label{fig:supp_inversion_full}
\end{figure}
For each generator the summary file \texttt{inversion/results/20261210/generator\_comparison.json} gives the full
funnel (samples, valid, ordered, unique, new against Alex-MP-20, MP-20 and their
union, within $0.1$\,eV per atom, hits, median hull distance), the rate with
novelty against Alex-MP-20 alone and against the model's own training split,
the N-balanced rates, and the differences to the flow model with bootstrap
intervals.  For the flow model the rate with novelty against Alex-MP-20 alone
is $23.0\%$ (search) and $23.3\%$ (retrieval); six structures of each
configuration match an MP-20 training structure absent from Alex-MP-20, which
gives the union rates of Table~\ref{tab:generators}.  The MACE-MP-0b3
relaxations of the published samples are those of
Section~\ref{sec:supp_two_axis}; re-relaxing 300 of them gives a median energy
difference of $1.8\times10^{-12}$\,meV per atom and the same
hull label for $100\%$ of them.

\suppsection{Invertibility in the literature}
\label{sec:supp_inv_literature}

The inversion results of the main text sit in a literature that uses the
word \emph{invertible} for three different constructions, and the
differences determine what a reconstruction rate measures in each case.
Table~\ref{tab:inv_comparison} collects the methods, and this section
discusses the comparison.

\paragraph{Three routes to an invertible representation.}
The first route embeds the crystallographic answer in the feature
vector.  FTCP concatenates CIF-like matrices (element identities,
lattice parameters, fractional coordinates, site occupancies) with
reciprocal-space Fourier features, so a crystal can always be read back
from the real-space block~\citep{renInvertibleCrystallographicRepresentation2022}.
Inversion is then a formatting operation, and the difficulty of the
framework lives in the generative decoding of continuous matrix values,
which requires rounding and discretisation.  Because the coordinates and
lattice are stored verbatim, the representation is invariant to none of
translation, rotation, atom permutation, or supercell choice, a
limitation the authors discuss explicitly.

The second route removes continuous geometry from the representation.
SLICES encodes the chemical composition and the bonding topology of the
quotient graph, with integer edge labels for the translational
periodicity, as a string~\citep{xiaoInvertibleInvariantCrystal2023};
SLICES-PLUS adds discrete space-group symmetry
tokens~\citep{wangSLICESPLUS2025}.  Invariance is guaranteed by
construction because no continuous geometric quantity is ever encoded,
and the same construction makes the encoding non-injective, since
permuting atom and edge orderings gives many strings for one crystal.
Reconstruction proceeds in three rule-based steps: a barycentric
embedding of the quotient graph, an optimization towards bond lengths
and angles predicted by a modified GFN-FF force field, and a relaxation
with a universal machine-learned interatomic potential, first M3GNet
and later CHGNet~\citep{zhangImprovingSLICES2025}.  The continuous
geometry of the reconstructed crystal is therefore produced by the
force fields, not recovered from the string, which never contained it.
The measured match rate quantifies how often force-field relaxation of
a topology-consistent guess lands in the basin of the original
structure.  The pipeline is fast and training-free, but it applies only
where its components do.  Structures with atomic numbers above 86 and
low-dimensional structures with fragmented quotient graphs are excluded
($10.8\%$ of MP-20), and the reconstruction of metal--organic
frameworks reaches $6.2\%$ under the loose criterion.

The third route keeps a geometric descriptor and accepts that inversion
is an inverse problem.  Fung et al.\ invert pooled atom-centered
symmetry functions by gradient descent through the
descriptor~\citep{fungAtomicStructureGeneration2022}; Cobelli et al.\
invert the local bispectrum of atomic environments in
molecules~\citep{cobelliInversionChemical2022}; and FUCrIMODo recovers
structures from averaged SOAP vectors with a multi-stage genetic
algorithm~\citep{bohmFUCrIMODo2026}.  These descriptors are genuinely
geometric, but they are not complete, in the sense that distinct
structures can share one descriptor~\citep{pozdnyakovIncompletenessAtomic2020},
so the inverse problem is ill-posed and the missing information is
supplied from outside.  The atom count and the lattice parameters are
inputs of the reconstruction of Fung et al., the atom count is an input
parameter of FUCrIMODo, and the demonstration of Cobelli et al.\ is
restricted to the local environments of molecules.  Within these limits
the recovered information is real.  FUCrIMODo reconstructs cell shape and
atomic positions from the descriptor values alone and matches $93.3\%$
of $958$ MP-20 structures under the strict criterion, at the cost of
about three hours of CPU time per structure and a restriction to cells
of at most ten atoms.  That cost, reported in 2026 for the strongest
published inversion of a geometric descriptor, measures the difficulty
the problem still carries when the descriptor does not determine the
atom count.  The genetic algorithm must search a space the descriptor
leaves open, and the search is repeated when the atom count itself is
unknown.  The decoder of this work answers the inversion within a
budget of fifteen minutes per structure, because the fingerprint
determines the atom count, the lattice, and the composition before
the search starts, and only the continuous coordinates remain to be
fitted.

\paragraph{Dimensionality of the inverted object.}
The inversion of FUCrIMODo also differs in the object inverted.  Its
averaged SOAP power spectrum carries $252$ values per species pair,
between $756$ and $2{,}520$ dimensions for the binary to quaternary
compositions typical of MP-20, and the length and layout of the vector
depend on the species of the target structure, so the vectors of
different structures are in general not commensurable.  $\Rfull$ is a
vector of $187$ dimensions for every crystal, independent of
composition, and this uniformity is what makes the distances,
retrieval, copy detection, and novelty scoring of the other sections
possible at database scale.  The longer descriptor does not determine
the atom count it requires as input; the shorter one is inverted
completely.

\paragraph{What the present decoder recovers.}
The decoder of this work occupies a position none of these methods
occupy, because the fingerprint it inverts is complete.  The lattice,
the atom count, the composition, the species assignment, and the
continuous coordinates are all recovered from the fingerprint values,
and nothing structural is supplied from outside.  This is the same
information that the fingerprint provably contains, so a successful
reconstruction is the empirical confirmation of the completeness
proved in the main text: the inverse problem has a solution because the
representation is injective, and finding it is hard because the
information is distributed across the fingerprint values.  The comparison with the three routes is therefore a
comparison of what is being recovered.  FTCP reads back information it
stored; the SLICES pipeline tests whether force fields can re-invent
geometry consistent with a topology; the optimization-based inversions
recover part of the geometry while the remainder is given as input; and
the present decoder recovers the geometric content of a complete
invariant representation.

\paragraph{Reading the rates.}
The numerical comparison requires care because the rates measure
different quantities, and the matching criteria differ.  The strict
criterion of the SLICES benchmarks (lattice tolerance $0.2$, site
tolerance $0.3$, angle tolerance $5^\circ$) is the default tolerance of
pymatgen's StructureMatcher, which is exactly the criterion under which
the reconstruction rates of this work are measured, so the strict
columns of Table~\ref{tab:inv_comparison} are directly comparable in
criterion.  They are not directly comparable in meaning.  The
$93.9\%$ of CHGNet-SLICES is measured on the subset of MP-20 to which
the pipeline applies, with the geometry supplied by force fields.  The
$93.3\%$ of FUCrIMODo is measured on structures of at most ten atoms
with the atom count given.  The $81.3\%$ of the present decoder is
measured on structures of two to twenty atoms with nothing given, on a
test set that excludes nothing, and the rate without the retrieval
initialiser, $64.9\%$, is the rate at which the fingerprint alone
determines the continuous structure.  Where each method fails is also
informative.  SLICES fails by applicability, before inversion starts.
FUCrIMODo fails by cost and by the incompleteness of the underlying
descriptor, which its authors themselves use inversion to diagnose.
The decoder of this work fails in the continuous coordinate search, the
one stage for which the fingerprint offers no discrete shortcut, and
the failure count of that stage is what the retrieval initialiser
reduces.

\paragraph{Inversion as an audit of the representation.}
A further use of inversion, noted by the FUCrIMODo authors for SOAP and
developed systematically here, is that the inverse problem audits the
representation itself.  Inverting a descriptor tests whether the
descriptor is injective, continuous, and complete in practice, since
any degeneracy or discontinuity appears as a reconstruction that fits
the descriptor but not the structure.  Because the fingerprint of this
work is a vector of independent geometric and chemical blocks, the same
audit quantifies where its information content lives, and the same
machinery supports the uses of the representation that no purely
topological or non-invertible encoding offers: exact deduplication,
copy detection, novelty scoring against a training set, retrieval of
structural prototypes, and the filtering of generated samples by their
decoding residual, each demonstrated in the main text.

{\footnotesize
\setlength{\tabcolsep}{2.5pt}
\setlength{\LTleft}{0pt}
\setlength{\LTright}{0pt}
\begin{longtable}{@{}>{\raggedright\arraybackslash}p{2.05cm}>{\raggedright\arraybackslash}p{2.7cm}>{\raggedright\arraybackslash}p{2.5cm}>{\raggedright\arraybackslash}p{1.7cm}>{\raggedright\arraybackslash}p{1.85cm}>{\raggedright\arraybackslash}p{2.45cm}>{\raggedright\arraybackslash}p{1.5cm}@{}}
\caption{Invertible crystal representations and descriptor inversion.
\emph{Supplied} lists structural information that must be given from
outside the representation for inversion to proceed.  \emph{Geometry}
states where the continuous geometry of the reconstructed crystal comes
from.  Strict and loose are the StructureMatcher settings of the SLICES
benchmarks (strict: lattice tolerance $0.2$, site tolerance $0.3$,
angle $5^\circ$; loose: $0.3$, $0.5$, $10^\circ$); the strict setting is
the pymatgen default used for the reconstruction rates of this work.
Rates are not directly comparable across rows because the recovered
information differs; see text.}
\label{tab:inv_comparison}\\
\toprule
Method & Information encoded & Inversion mechanism & Supplied & Geometry & Reconstruction benchmark & Scope, cost \\
\midrule
\endfirsthead
\toprule
Method & Information encoded & Inversion mechanism & Supplied & Geometry & Reconstruction benchmark & Scope, cost \\
\midrule
\endhead
\bottomrule
\endfoot
FTCP \citep{renInvertibleCrystallographicRepresentation2022} &
CIF-like matrices (elements, lattice, fractional coordinates, occupancies) plus reciprocal-space Fourier features; fixed size, zero-padded; no invariances &
Read-back of the real-space block after VAE decoding, with rounding and discretisation &
Nothing external; the answer is stored in the representation &
Stored verbatim in the features &
$69.9\%$ loose on MP-20 as measured in the CDVAE/SLICES comparisons; design error threshold $20\%$ &
Limited sites per cell by padding; fast \\
\addlinespace
SLICES \citep{xiaoInvertibleInvariantCrystal2023} &
Composition and quotient-graph bonding topology with translational edge labels, as a string; invariant by construction; non-injective (many strings per crystal) &
Rule-based graph embedding (Eon), optimization to GFN-FF target bond geometry, M3GNet relaxation; training-free &
Nothing for inversion; connectivity itself assigned by the EconNN heuristic at encoding &
Not encoded; generated by force fields during reconstruction &
$92.6\%$ strict, $95.0\%$ loose on filtered MP-20 ($89.2\%$ of the set; excludes $Z>86$ and low-dimensional); $84.7\%$ loose on full MP-20; $6.2\%$ loose on MOFs &
Fails for low-dimensional and molecular crystals; $Z\le86$; fast (40k in $\sim$1\,h, 44 cores) \\
\addlinespace
SLICES-PLUS \citep{wangSLICESPLUS2025} &
SLICES plus discrete space-group symmetry tokens (Wyckoff rotations and translations) &
Same SLI2Cry pipeline; symmetry tokens constrain generation &
As SLICES &
As SLICES &
Inherits SLI2Cry rates; benchmarked for symmetry-targeted generation with MatterGPT &
As SLICES \\
\addlinespace
CHGNet-SLICES \citep{zhangImprovingSLICES2025} &
As SLICES &
SLI2Cry with CHGNet replacing M3GNet in the relaxation step; tuned scaling parameters &
As SLICES &
As SLICES &
$93.9\%$ strict, $95.9\%$ loose on filtered MP-20 &
As SLICES \\
\addlinespace
ACSF inversion \citep{fungAtomicStructureGeneration2022} &
Atom-centered symmetry functions pooled over atoms; invariant; non-invertible by design &
Gradient descent on coordinates by automatic differentiation through the descriptor &
Atom count and lattice parameters; demonstrated for a single element &
Coordinates fitted to the fingerprint, the rest given; degeneracy means a consistent structure is found, not necessarily the original &
Proof of concept on sub-nanometer Pt nanoparticles; no periodic crystals &
Non-periodic clusters; fixed small composition \\
\addlinespace
Bispectrum inversion \citep{cobelliInversionChemical2022} &
Local bispectrum of atomic environments; invariant local descriptor &
Gradient descent with noise injection to escape degenerate minima &
Atom count and composition of the local environment &
Local neighbour positions only &
Qualitative reconstruction of molecules (benzene and distorted geometries) &
Molecules; local environments; no lattice or periodicity \\
\addlinespace
FUCrIMODo \citep{bohmFUCrIMODo2026} &
Averaged SOAP vector, $252$ values per species pair ($756$--$2{,}520$ dimensions for binary to quaternary compositions); length and layout depend on the species of the target; invariant; intensive (identical for supercells); not complete &
Multi-stage genetic algorithm (explore, optimize, exploit) over symmetry-constrained random populations &
Atom count is an input parameter; elements read from the species-block layout of SOAP; composition ratios approximated &
Cell shape and coordinates genuinely recovered by sampling &
$94.4\%$ loose, $93.3\%$ strict on $958$ MP-20 structures of $1$--$10$ atoms; success near-total up to $5$ atoms, declining after &
$\le10$ atoms per cell; $\sim$3 CPU-hours per inversion on average (2026), minutes to hours per structure; supercell degeneracy in principle \\
\addlinespace
CDVAE\newline\citep{xieCrystalDiffusionVariational2022} &
Invariant multi-graph of the unit cell; no lattice or coordinates encoded &
Denoising diffusion in the autoencoder latent, not an inversion of the representation &
Atom types and count of the input crystal &
Generated by the diffusion process &
$45.4\%$ loose reconstruction on MP-20 &
Generative model included for calibration \\
\addlinespace
This work ($\Rfull$ + decoder) &
Complete invariant geometric fingerprint of fixed length ($187$ dimensions for every crystal, independent of composition): sorted AMD coefficients, lattice block, composition block with elemental embeddings; injective up to quantified measure-zero degeneracies &
Analytic reading of lattice, atom count, composition; enumeration of Wyckoff assignments; continuous coordinates fitted to the fingerprint itself, with optional retrieval-initialised starts &
Nothing; all structural information is recovered from the fingerprint values &
Decoded from the fingerprint; success verified by exact fingerprint fit, StructureMatcher as independent check &
$64.9\%$ (search) and $81.3\%$ (with retrieval) on $950$ test structures, $N$ from $2$ to $20$, nothing excluded; atom count correct for $99.7\%$, composition for $97.9\%$; criterion is the pymatgen default (the strict setting above) &
$\le20$ atoms in current demonstrations; minutes per structure with $900$\,s budget; failures concentrated in the coordinate search \\
\end{longtable}
}

\paragraph{Utility of a complete invertible representation.}
The uses of inversion extend beyond reconstruction, and they follow
from what the inversion is of.  A representation inverted by reading
back stored fields offers no compression of the crystal and no
invariance, so it cannot deduplicate or compare structures that differ
by rotation, translation, or cell choice.  A representation that
encodes only topology cannot compare or filter continuous geometries at
all, and its reconstruction depends on the force fields that supply the
missing geometry.  A descriptor that is geometric but incomplete cannot
be inverted uniquely even in principle, and the inversion cost of
sampling-based recovery scales with the size of the configuration
space.  The fingerprint of this work is the one case in which
inversion, comparison, and generation operate on the same object.  The
same vector that decodes to the crystal also measures distances between
crystals, detects copies against a database, scores the novelty of a
generated sample, retrieves structural prototypes for initialisation,
and flags unreliable generations through the decoding residual, and
each of these uses is quantitative because the representation is a
complete invariant metric of the full structure.  The cost of this completeness is the difficulty of the
continuous coordinate search documented in the main text, and the
results of the retrieval initialiser and the stage-2 solver show that
the coordinate-search difficulty is algorithmic.  The information
needed for reconstruction is present in the fingerprint, and
progressively faster solvers recover it.

\suppsection{Recommended configurations}
\label{sec:supp_recommended}

The benchmarks show that how geometry and chemistry are fused is a
design decision with measurable consequences.  Separate, spatially
ordered channels maximise property locality but break linearity at
shell crossings, whereas early fusion keeps every tested interpolation
path within $\delta\le0.034$ at the cost of property locality.  The
optimal chemical weight is interior for hierarchy ranking and
property-dependent for regression.  Table~\ref{tab:recommended}
collects the configurations supported by these results for each task.

\begin{table}[!htbp]
\centering\small
\caption{Recommended configurations by task, as supported by the
experiments of Section~\ref{sec:results}.}
\label{tab:recommended}
\begin{tabular}{p{0.30\textwidth}p{0.36\textwidth}p{0.24\textwidth}}
\toprule
Task & Configuration & Evidence \\
\midrule
Copy detection, per-structure novelty & same-formula search, any formulation; reference $R$ with StructureMatcher confirmation & Sec.~\ref{sec:evaluation} \\
Chemistry-sensitive comparison & $\lambda=0.75$ or $\Rfull$ & Sec.~\ref{sec:interpretability} \\
Inversion to the crystal & $\Rfull$, $k=50$, NMF-30 & Sec.~\ref{sec:inversion} \\
Interpolation and path analysis & $R$, early fusion & Sec.~\ref{sec:single_dof} \\
Chemical--geometric ranking & interior $\lambda\in[0.25,0.75]$, Gaussian chemical channel & Sec.~\ref{sec:hierarchy} \\
$k$-NN property regression & matrix fingerprint, $\lambda=1$, PCA-15 & Sec.~\ref{sec:jarvis} \\
Stability-sensitive ranking & $R_{\mathrm{stab}}^{\mathrm{dual}}$ & Sec.~\ref{sec:interpretability} \\
Composition recovery & $\Rfull$ composition block, NMF-30 & Sec.~\ref{sec:assignment_collisions} \\
Crystallographic coreset selection & any $R$ instantiation under FPS & Sec.~\ref{sec:n4} \\
\bottomrule
\end{tabular}
\end{table}

\end{document}